\documentclass[11pt,a4paper]{article}
\usepackage[T1]{fontenc}
\usepackage[utf8]{inputenc}
\usepackage{lmodern,amsmath,amssymb,amsthm,mathrsfs,booktabs,longtable,array,microtype,graphicx}
\usepackage[top=1.5cm,bottom=1.5cm,left=1.7cm,right=1.7cm]{geometry}
\usepackage{xcolor}
\definecolor{linkcolour}{rgb}{0.15,0.15,0.55}
\definecolor{urlcolour}{rgb}{0.15,0.15,0.55}
\definecolor{citecolour}{rgb}{0.15,0.15,0.55}
\usepackage[linktoc=all]{hyperref}
\hypersetup{colorlinks=true,linkcolor=linkcolour,urlcolor=urlcolour,
citecolor=citecolour,hypertexnames=false,unicode=true,
bookmarksnumbered=false,pdfmenubar=true,pdftoolbar=true}
\usepackage{etoolbox}
\usepackage{stmaryrd}
\SetSymbolFont{stmry}{bold}{U}{stmry}{m}{n}
\renewcommand{\sectionautorefname}{Section}
\renewcommand{\subsectionautorefname}{Subsection}
\renewcommand{\subsubsectionautorefname}{Subsubsection}

\NewCommandCopy{\OriginalAutoref}{\autoref}

\ExplSyntaxOn
\RenewDocumentCommand{\autoref}{s m}
  {
    \group_begin:
    \tl_set:Nx \l_tmpa_tl { \getrefnumber{#2} }
    \exp_args:NnV \regex_match:nnT
      { \A [A-Z] ( \. | \Z ) } \l_tmpa_tl
      {
        \cs_set:Npn \sectionautorefname { Appendix }
        \cs_set:Npn \subsectionautorefname { Appendix }
        \cs_set:Npn \subsubsectionautorefname { Appendix }
      }
    \IfBooleanTF{#1}
      { \OriginalAutoref*{#2} }
      { \OriginalAutoref{#2} }
    \group_end:
  }
\ExplSyntaxOff

\usepackage[margin=2cm]{caption}
\usepackage{float}
\usepackage{tocloft}
\allowdisplaybreaks[1]
\theoremstyle{plain}
\newtheorem{theorem}{Theorem}[section]
\newtheorem{lemma}{Lemma}[section]
\newtheorem{proposition}{Proposition}[section]
\newtheorem{corollary}{Corollary}[section]

\theoremstyle{definition}
\newtheorem{definition}{Definition}[section]

\theoremstyle{definition}
\newtheorem{remark}{Remark}[section]

\newcommand{\C}{\mathbb C}\newcommand{\R}{\mathbb R}
\newcommand{\diag}{\operatorname{diag}}
\newcommand{\tr}{\operatorname{tr}}

\newcommand{\HH}{\operatorname{Hess}}\newcommand{\B}{\mathcal B}
\newcommand{\dd}{\mathrm d}\newcommand{\sg}{\sigma_3}
\newcommand{\hh}{\hbar}\newcommand{\as}{\asymp}
\hypersetup{pdftitle={Borel Summation, Exact WKB and the Direct Monodromy Problem for the Six Painleve Equations},
pdfsubject={Gevrey bounds, Borel summation, exact WKB, Morse coordinates and Riemann-Hilbert problems}}
\hypersetup{bookmarksdepth=2}
\numberwithin{equation}{section}

\title{Borel Summation, Exact WKB and the Direct Monodromy Problem for the Six Painlev\'{e} Equations}

\author{$_{1}$Mohamad Alameddine\footnote{Section de math\'{e}matiques, Universit\'{e} de Gen\`{e}ve, Rue du conseil-g\'{e}n\'{e}ral 7-9, 1205 Gen\`{e}ve Switzerland.}\,\,,
$_{2}$Sergej Laub\footnote{Universit\'{e} Jean Monnet Saint-\'{E}tienne, CNRS, Institut Camille Jordan UMR 5208, Les Forges 2, 20 Rue du Dr Annino, 42000 Saint-\'{E}tienne, France.}\,\,,
$_{3}$Olivier Marchal\footnote{Universit\'{e} Jean Monnet Saint-\'{E}tienne, CNRS, Institut Camille Jordan UMR 5208, Institut Universitaire de France, Les Forges 2, 20 Rue du Dr Annino, 42000 Saint-\'{E}tienne, France.}
}

\date{}

\begin{document}
\maketitle
\begin{abstract}
We construct formal power-series solutions in $\hbar$ of the six
Painlev\'e equations and prove their directional Borel summability,
yielding analytic solutions on admissible time domains under
explicit conditions on the monodromy parameters. For the associated Lax systems, we construct formal WKB wave
matrices solving both Lax equations and use directional Borel
summation to obtain corresponding analytic wave matrices on
spatial Stokes regions.
Under suitable regularity conditions, we also establish Borel
summability through ordinary spatial double zeros; after
compatible normalization, the intrinsic connection matrices
at the corresponding quadrivalent vertices are identities.
In the selected chambers, we determine the normalized connection
matrices explicitly in terms of the prescribed monodromy
parameters and $\hbar$, with no additional free constants.
This solves the direct monodromy problem for these
zero-parameter solutions in the selected chambers. The general theorems established
here, concerning both formal solutions and their Borel
summation, open the way to analogous constructions for
general $\mathfrak{gl}_2(\C)$ Lax systems arising from
isomonodromic deformations.
\end{abstract}

\bigskip

\tableofcontents

\setcounter{section}{-1}
\section{Introduction}\label{sec:intro}

The six Painlev\'e equations occupy a central place in the theory of
nonlinear special functions. They emerged from the classification of
second-order differential equations without movable critical points
undertaken by Painlev\'e and Gambier~\cite{Painleve1902,Gambier1910}.
Their solutions combine a rich analytic structure with applications
far beyond this classification problem: they describe distinguished
asymptotic regimes of integrable equations and universal statistical
laws in mathematical physics~\cite{FIKN2006}. Examples include the
Painlev\'e II representation of the Airy-kernel gap probability at the
soft edge of Hermitian random matrices~\cite{TracyWidom1994}, and the
role of Painlev\'e I in critical asymptotics of nonlinear
waves~\cite{DGK}.

A decisive development was the interpretation of these nonlinear
equations as compatibility conditions for linear differential systems
whose generalized monodromy data remain constant under deformation.
The work of Jimbo, Miwa and Ueno~\cite{JimboMiwaUeno,JimboMiwaII}
provides a systematic framework encompassing regular and irregular
singularities. In rank two, the Painlev\'e systems are the basic
examples with one Hamiltonian degree of freedom and a generic
spectral curve of genus one. This perspective places them within
the broader theory of isomonodromic deformations of meromorphic
connections; explicit Hamiltonian descriptions for general
$\mathfrak{gl}_2(\C)$ meromorphic connections and for the ramified Painlev\'e I
hierarchy are developed in
\cite{MarchalOrantinAlameddine2022,MarchalAlameddineP1Hierarchy2023}.
The genus-one description concerns the generic spectral curve before
the specialization to the formal solutions considered below.

For fixed equation parameters, a general local Painlev\'e solution
depends on two integration constants. At special parameter values,
there are also algebraic, rational or classical special-function
solutions, while asymptotic conditions select distinguished
transcendental solutions such as the tronqu\'ee and tritronqu\'ee
solutions originating in Boutroux's analysis~\cite{Boutroux1913,FIKN2006}.
The present article concerns another precise selection: formal power
series in a small parameter $\hbar$, determined by a chosen
nondegenerate leading critical branch of the Hamiltonian. These are
called \emph{zero-parameter solutions} because their coefficients
contain no free integration constants once that branch and the
equation parameters are fixed. The term does not mean that the
monodromy parameters occurring in the equation vanish. More general
asymptotic families involve exponential sectors and transseries
parameters.

Introducing a formal parameter $\hbar$ makes the semiclassical structure explicit. In
the Hamiltonian and Lax equations, it multiplies the derivatives,
so that the limit $\hbar\to0$ selects an algebraic critical branch
and the leading spectral geometry. We use the conventions
of~\cite{IMS}: the relation between such scalings and general
$\mathfrak{sl}_2(\C)$ isomonodromic systems is studied
in~\cite{MarchalOrantin2020}. For $\hbar\ne0$, the changes of variables
in \autoref{sec:rescaling} recover the corresponding $\hbar=1$
systems, including the rescaling of their parameters. Formal expansions
in $\hbar$ are useful because they organize nonlinear perturbation
theory and separate the exponential phases from the amplitudes of
the linear problem:
\[
 \widehat q=\sum_{n\ge0}q_n\hbar^n,\qquad
 \widehat p=\sum_{n\ge0}p_n\hbar^n,\qquad
 \widehat\Psi=\widehat E\,
 e^{\frac{1}{\hbar}\diag(S_+,S_-)}.
\]
Their usefulness is not limited to convergent series: factorially
divergent expansions can still determine analytic objects through
directional Borel summation.

The formal and analytic study of these expansions has a substantial
history. Kawai and Takei developed an exact WKB approach to
Painlev\'e equations with a large parameter~\cite{KawaiTakei1996};
related transformations and connection phenomena are studied
in~\cite{IwakiSegments}. Kamimoto and Koike~\cite{KamimotoKoike2013}
studied Borel summability of zero-parameter solutions of nonlinear
second-order equations with a large parameter, including the
Painlev\'e equations, using the associated time-action differential
and the behavior of its trajectories at their endpoints.
Resurgent semiclassical analysis and nonlinear
Borel summation provide complementary analytic
tools~\cite{DelabaerePham1999,Costin1998}. More recently, Nikolaev
established general results for singularly perturbed nonlinear
systems and Riccati equations~\cite{nikolaev_2022_3,nikolaev_riccati_2023}.
A complementary geometric perspective on Borel summation for
linear differential equations and one-dimensional Lefschetz-thimble
integrals is developed in~\cite{FantiniFenyes2025}.
Rigorous Borel representations are also known for particular
Painlev\'e III, IV and V families~\cite{Xia,CostinV}. For Painlev\'e I, resurgence of the formal Hamiltonian solution
was established in~\cite{AMNO2025}. The subsequent
work~\cite{AMNO2026} constructed the corresponding exact WKB
matrices and determined their normalized connection data.

Passing from formal expansions to monodromy data nevertheless
requires more than coefficient recursions. The \emph{direct monodromy
problem} asks for the monodromy and Stokes data of the linear system
associated with a specified nonlinear solution. Classical connection
formulae and the Riemann--Hilbert approach give extensive answers
in many regimes~\cite{Jimbo,FIKN2006}. Exact WKB methods also yield
explicit formulae from formal constructions, sometimes conditional
on summability assumptions, as in Iwaki's construction of
two-parameter Painlev\'e I solutions~\cite{Iwaki-P1}.
The problem addressed here is to justify the whole passage from
the zero-parameter formal solution to its exact wave matrices and
connection data for all six equations, with explicit domains and
uniform estimates.

Our contribution is a common formal and analytic construction.
\autoref{g:thm:main} establishes formal existence, uniqueness and
factorial bounds for Hamiltonian systems near nondegenerate critical
branches. The general summation theorem (\autoref{b:thm:sum}) then
gives analytic solutions, with its six Painlev\'e applications in
\autoref{b:thm:completed}. On the linear side,
\autoref{w:thm:wkb} and \autoref{w:cor:matrix} construct the normalized
formal WKB wave matrix solving both Lax equations.
\autoref{thm:spatial} gives the general construction of exact
wave matrices on spatial Stokes regions, with its six Painlev\'e
applications in \autoref{x:thm:painleveexact};
\autoref{m:thm:node} establishes Borel summation through the
ordinary spatial double zeros under the stated regularity conditions. Finally,
\autoref{thm:explicitconnections} determines the connection matrices
in the illustrated chambers, and \autoref{thm:graphrhp} gives the
corresponding Riemann--Hilbert characterization. After normalization,
the matrices depend only on the prescribed monodromy parameters and
$\hbar$, with no additional free constants. To our knowledge, this is
the first treatment combining all these steps for the six equations
within a single rigorous framework.

The key geometric mechanism explains why the method extends beyond
individual formulas. On the selected critical branch, the spatial
spectral curve acquires a double zero and its normalization has
genus zero. Although the spatial eigenvalue gap vanishes at this
point, the auxiliary time gap remains nonzero under our hypotheses.
Flatness and suitable moving coordinates allow the auxiliary equation
to control the WKB construction there. The formal and summation
theorems are stated independently of the six explicit systems;
the case computations verify their hypotheses. Applying them to
more general isomonodromic systems requires corresponding geometric
and coefficient estimates. Throughout, summation is directional and
locally uniform on admissible domains. The explicit connection lists
refer to the illustrated spatial chambers, and the Riemann--Hilbert
statements retain their stated nonresonance conditions.

There is also a consequence for topological recursion. The
Eynard--Orantin recursion~\cite{EynardOrantin2007} reconstructs formal
correlators and free energies from spectral data. The identifications established in~\cite{IwakiMarchal2017} for
Painlev\'e II and extended to the six Painlev\'e equations
in~\cite{IMS} relate these outputs to the formal determinantal
correlators and isomonodromic $\tau$-function expansions. Combined with these identifications, our results
give analytic realizations of the associated formal correlators on
the summation domains, canonical once the branch, direction and
normalization are fixed. This provides an analytic completion of
topological recursion in these specific cases. It suggests applications
to Hermitian random-matrix asymptotics, particularly at universal
edges where Painlev\'e functions enter~\cite{TracyWidom1994}.
Identifying the relevant physical solution still requires its boundary
conditions and monodromy data; that additional matching is not
undertaken here.

\bigskip

The paper is organized as follows. \autoref{sec:systems} fixes the notation and presents the six
$\hbar$-dependent Hamiltonians, scalar Painlev\'e equations, and Lax pairs.
\autoref{sec:formal} proves formal existence and factorial bounds.
\autoref{sec:borel} gives a general resummation theorem and its
application to the six Painlev\'e systems; \autoref{b:app:analyticproof}
contains the proof.
\autoref{sec:wkb} proves existence, uniqueness and factorial bounds
for normalized formal WKB waves, including through the spatial node.
\autoref{sec:exact} gives the general construction of spatial
exact waves, verifies sufficient conditions for the six Painlev\'e
systems, and treats double zeros by a uniform Morse construction. \autoref{sec:connections} proves the shared-line
and unitriangular normalization statements, separating Stokes
factors from cut matrices, and gives the six explicit lists.
\autoref{sec:rhp} states the infinity normalizations and the
RHP, then proves realization and uniqueness.
\autoref{sec:rescaling} gives the exact rescaling of all six
Hamiltonian and Lax systems and transports the RHP to $\hbar=1$.
The appendices follow the main-text construction.
\autoref{b:app:analyticproof} proves \autoref{b:thm:sum}.
\autoref{app:section3} proves \autoref{b:thm:completed}
by checking the complete-strip geometry and normalized coefficient bounds.
\autoref{w:app:cases} proves the formal Riccati, column,
continuation and factorial statements, and supplies the Painlev\'e
time-gap checks for \autoref{sec:wkb};
\autoref{app:section5} supplies the coefficient checks and
uniform nodal estimates for \autoref{sec:exact}. Region labels and cuts are specified in the paragraphs on
\hyperref[subsec:spatialregioncounts]{global region labels} and
\hyperref[subsec:casecuts]{spectral and spatial-action cuts}.
\autoref{app:connectioncomputations} gives the short connection
computations. Finally, \autoref{app:section7} gives the endpoint
normalization and matching arguments for \autoref{sec:rhp}.

\paragraph{Acknowledgements.}
{\sloppy M. A. was partially funded by the SNSF under the grant agreement PZ00P2 223297 and by the DFG -- project ID 551478549. O. M. was supported by the fundamental junior IUF grant G752IUFMAR.\par}

\paragraph{Statements.} The authors declare no conflict of interest. AI (Astra 6) was used in the realization of this project in accordance with the Leiden Declaration on Artificial Intelligence and Mathematics.

\section{Notation and the six Painlev\'e systems}\label{sec:systems}
\subsection{Notation and conventions}\label{subsec:notation}
We write $\mathbb N=\{0,1,2,\ldots\}$ and $\llbracket m,n\rrbracket:=\{m,m+1,\ldots,n\}$ for integers $m\le n$. The identity matrix in dimension two is denoted by $I_2$ and Roman numerals label the Painlev\'{e} cases that we consider. For a matrix $M$, its $(i,j)$-entry is denoted by $[M]_{i,j}$. When the matrix symbol carries no subscript, we also use the
abbreviation $M_{i,j}$, including for decorated symbols such as $\widehat A$ and $A^{\rm g}$.

Throughout the paper, $x$ is the spectral/spatial variable, $t$ is the deformation time and $\hbar$ is a small parameter. The parameters $\theta$ or  $(\theta_j)_{j\in \{0,1,t,\infty\}}$ are the monodromy parameters and are held fixed as $\hbar\to 0$. A dot denotes differentiation with respect to the time variable $t$, or to the rescaled time $T$ in the rescaled equations. Primes are used for derivatives with respect to the spatial variable. Derivatives with respect to time-action, spatial-action or cover coordinates are written explicitly.
\medskip

We distinguish the \emph{time-action} $z_J=\int\kappa(t)\,\dd t$
of \eqref{b:eq:actions} from the \emph{spatial-action}
$s=2\int^x y(\xi,t)\,\dd\xi$ of \eqref{eq:spatialdiff},
where $t$ is fixed in the latter integral. Strips, covers,
branches and finite or infinite endpoint values are qualified
by the corresponding coordinate. In particular, an
\emph{infinite-time-action pole} and an
\emph{infinite-spatial-action pole} are distinguished by which
of these integrals diverges. The joint WKB primitive $Z$, with
$\dd Z=y\,\dd x+\rho\,\dd t$, is named separately: at fixed
$t$, $2Z$ differs from the spatial-action by an additive constant.
In the general summation results, $z$ denotes an abstract
normalized coordinate that may represent the time-action or the spatial-action;
there we use \emph{coordinate strip}.
\medskip

Unless otherwise specified, we use the absolute value for scalars, the maximum norm on $\C^n$, and its induced operator norm on matrices:
\[
 \|v\|=\max_{1\le j\le n}|v_j|,\qquad
 \|M\|=\max_{1\le i\le m}\sum_{j=1}^{n}|M_{i,j}|,
 \qquad M\in\C^{m\times n}.
\]
In particular, $\|Mv\|\le\|M\|\|v\|$ and $\|MN\|\le\|M\|\|N\|$ whenever the products are defined. Multilinear maps carry the corresponding induced operator norms. Replacing these by other fixed equivalent finite-dimensional norms changes only the constants in our estimates. Nagumo norms are denoted by $\|f\|_{\mathrm{Nag},n}$. Their domains and boundary-distance weights, as well as other weighted function norms, are specified where they are used.
\medskip

For a formal power series in $\hbar$ with scalar, vector, or matrix
coefficients, we use a hat and write
\[
 \widehat f=\sum_{n\ge0}f_n\hbar^n,\qquad
 [\hbar^n]\widehat f=f_n.
\]
The coefficients $(f_n)_{n\geq 0}$ are holomorphic in the variables under consideration. A locally uniform Gevrey--1 bound on an open domain $U$ means that, on every compact subset $K$ of $U$ (i.e. $K\Subset U$), there are constants $C_K>0$ and $A_K>0$ such that
\[
 \sup_{K}\|f_n\|\le C_K (A_K)^n n!,\qquad \forall \, n\geq 0.
\]
We also refer to a locally uniform Gevrey--1 bound as ``factorial growth''. For any formal series $\widehat f$, including a nonzero constant coefficient $f_0$, we define its Borel transform by
\begin{equation}\label{DefBorelTransform}
 (\B[\widehat f])(\xi)
 :=\sum_{n\ge1}f_n\frac{\xi^{n-1}}{(n-1)!}
 =\sum_{n\ge0}\frac{f_{n+1}}{n!}\xi^n.
\end{equation}
This convention gives $\B [f_0]=0$ and $\B[\widehat f]=\B[\widehat f-f_0]$. The constant coefficient is retained separately: the pair $\left(f_0,\B[\widehat f]\right)$ determines the full formal series. When directional continuation and exponential bounds hold,
we define the Borel--Laplace sum in direction $\alpha$ by
\begin{equation}\label{DefLaplacetransform}
 (\mathrm{s}_\alpha(\widehat f))(\hbar)
 :=f_0+\int_0^{e^{i\alpha}\infty}
 e^{-\frac{\xi}{\hbar}}(\B[\widehat f])(\xi)\,\dd\xi.
\end{equation}
We write $f_\alpha=\mathrm{s}_\alpha(\widehat f)$, or simply
$f=\mathrm{s}(\widehat f)$ when the summation direction $\alpha$ is fixed. \autoref{sec:borel} specifies the admissible directions and domains.
\medskip

In this article, the Hamiltonian is denoted by $H=H(q,p,t;\hbar)$, where $(q,p)$ are Darboux coordinates. This is the generic notation used to consider all Painlev\'{e} cases to state general results. Specific cases regarding each Painlev\'{e} case will be denoted by Roman numerals: for example, $H_{\mathrm{II}}$ stands for the Hamiltonian of the second Painlev\'{e} equation. We write $U=(q,p)^T$, use subscripts for partial derivatives, and write $\HH_U H$ for the Hessian with respect to $U$. In vector notation, $H(U,t;\hbar)$ abbreviates
the same function $H(q,p,t;\hbar)$. The spatial and time Lax matrices are denoted by $L$ and $A$, respectively. Our Hamiltonian and Lax conventions are
\begin{equation}\label{eq:basic}
 \hbar \dot{q}=\partial_p H=H_p,\qquad \hbar \dot{p}=-\partial_q H=-H_q,\qquad
 \hbar \partial_x \Psi=\hbar\Psi_x=L\Psi,\qquad \hbar \partial_t \Psi=\hbar\Psi_t=A\Psi,
\end{equation}
with $\tr L=\tr A=0$. In this paper, we study formal power-series solutions $(\widehat q,\widehat p)$ of the Painlev\'{e} Hamiltonian systems and their corresponding formal WKB solutions for the wave matrix $\hat{\Psi}$. For the Hamiltonian itself, we denote $H_0(U,t):=H(U,t;0)$. After substitution of a formal Hamiltonian solution, $L_0$ and $A_0$ denote the leading Lax coefficients,
evaluated at $\hbar=0$ on the chosen critical branch $U_0$.

\subsection{Hamiltonians and Lax pairs for Painlev\'e I--VI}\label{SectionHam}
We recall the six $\hbar$-deformed Hamiltonians associated to the Painlev\'{e} equations that can be found in \cite{IMS}. Since additive functions of $(t,\hbar)$ have no effect on the Hamilton equations, we may drop these terms in the Hamiltonians. In particular, we omit the additive terms $-t-\frac{\theta_0^2-\theta_\infty^2}{4t}$ for Painlev\'{e} III and
$\frac{((t-1)\theta_0+t\theta_1)(\theta_t-\hbar)}{2t(t-1)}$ for Painlev\'{e} VI that appear in \cite{IMS}.
\begin{align}
H_{\mathrm I}&=\frac{1}{2}p^2-2q^3-tq\label{eq:catalogH1}\\
H_{\mathrm{II}}&=\frac{1}{2}p^2+\left(q^2+\frac{t}{2}\right)p+\theta q \label{eq:catalogH2}\\
H_{\mathrm{III}}&=\frac{1}{t}\left(2q^2p^2+2(-tq^2+\theta_\infty q+t)p
 -(\theta_0+\theta_\infty)tq-\hbar pq\right)\label{eq:catalogH3}\\
H_{\mathrm{IV}}&=qp^2+2(q^2+tq+\theta_0)p+2(\theta_0+\theta_\infty)q\label{eq:catalogH4}\\
H_{\mathrm V}&=\frac{1}{t}\left[q(q-1)^2p^2+
 \left(\frac{\theta_0-\theta_1+\theta_\infty}{2}(q-1)^2+(\theta_0+\theta_1)q(q-1)-tq\right)p
 +\frac{1}{2}\theta_0(\theta_0+\theta_1+\theta_\infty)q\right]\label{eq:catalogH5}\\
H_{\mathrm{VI}}&=\frac{1}{t(t-1)}\Big[q(q-1)(q-t)p^2
 -\left(\theta_0(q-1)(q-t)+\theta_1q(q-t)+(\theta_t-\hbar)q(q-1)\right)p
 \notag\\[-3pt]&
 +\frac{1}{4}(\theta_0+\theta_1+\theta_t-\theta_\infty)
 (\theta_0+\theta_1+\theta_t+\theta_\infty-2\hbar)(q-t)\Big]\label{eq:catalogH6}
\end{align}
In \eqref{eq:catalogH6}, the factor
$\theta_0+\theta_1+\theta_t+\theta_\infty-2\hbar$ corrects the
$-\hbar$ typo printed in \cite[Eq.~(2.27)]{IMS}. This correction is
required by both the scalar Painlev\'{e} VI equation and compatibility of the
Lax pair.
The corresponding Hamiltonian systems are given by
\begin{equation} \label{HamiltonianEquations}\hbar\dot{q}(t)=\frac{\partial H}{\partial p}\qquad \text{ and }\qquad \hbar\dot{p}(t)=-\frac{\partial H}{\partial q}\end{equation} 
Explicitly, the Hamiltonian evolution equations for Painlev\'{e} I--VI are
\begin{align}
 \mathrm I:\quad &\hbar\dot q=p,
 \qquad \hbar\dot p=6q^2+t \label{eq:catalogEv1}\\
 \mathrm{II}:\quad &\hbar\dot q=p+q^2+\frac{t}{2},
 \qquad \hbar\dot p=-2qp-\theta\label{eq:catalogEv2}\\
 \mathrm{III}:\quad &\hbar\dot q=\frac{1}{t}\left(4q^2p-2tq^2+(2\theta_\infty-\hbar)q+2t\right)\notag\\ &\hbar\dot p=\frac{1}{t}\left(-4qp^2+(4tq-2\theta_\infty+\hbar)p+(\theta_0+\theta_\infty)t\right) \label{eq:catalogEv3}\\
 \mathrm{IV}:\quad &\hbar\dot q=2(qp+q^2+tq+\theta_0),\qquad\hbar\dot p=-p^2-(4q+2t)p-2(\theta_0+\theta_\infty) \label{eq:catalogEv4}\\
 \mathrm{V}:\quad& \hbar\dot q=\frac{1}{t}\left[2q(q-1)^2p
+\frac{\theta_0-\theta_1+\theta_\infty}{2}(q-1)^2
+(\theta_0+\theta_1)q(q-1)-tq\right]\notag\\
 &\hbar\dot p=\frac{1}{t}\Bigg[-(q-1)(3q-1)p^2
-\Bigl((\theta_0-\theta_1+\theta_\infty)(q-1)
+(\theta_0+\theta_1)(2q-1)-t\Bigr)p\notag\\
&-\frac{\theta_0(\theta_0+\theta_1+\theta_\infty)}{2}\Bigg]\label{eq:catalogEv5}\\
  \mathrm{VI}:\quad& \hbar\dot q=\frac{1}{t(t-1)}\left[2q(q-1)(q-t)p
-\theta_0(q-1)(q-t)-\theta_1q(q-t)-(\theta_t-\hbar)q(q-1)\right]\notag\\
 &\hbar\dot p=\frac{1}{t(t-1)}\Bigg[-\bigl(3q^2-2(t+1)q+t\bigr)p^2
+\Bigl(\theta_0(2q-t-1)+\theta_1(2q-t)+(\theta_t-\hbar)(2q-1)\Bigr)p\notag\\
&-\frac{1}{4}(\theta_0+\theta_1+\theta_t-\theta_\infty)
(\theta_0+\theta_1+\theta_t+\theta_\infty-2\hbar)\Bigg]\label{eq:catalogEv6}
\end{align}

The associated Painlev\'{e} equations are 
\begin{align}
\mathrm I:\quad \hbar^2\ddot{q}&=6q^2+t,\\
\mathrm{II}:\quad \hbar^2\ddot{q}&=2q^3+tq-\theta+\frac{\hbar}{2},\\
\mathrm{III}:\quad \hbar^2\ddot{q}&=\hbar^2\left(\frac{\dot{q}^2}{q}-\frac{\dot{q}}{t}\right)
 +4q^3-\frac{4}{q}+\frac{4(\theta_0q^2-\theta_\infty+\hbar)}{t},\\
\mathrm{IV}:\quad \hbar^2\ddot{q}&=\frac{\hbar^2\dot{q}^2}{2q}
 +6q^3+8tq^2+2(t^2-2\theta_\infty+\hbar)q-\frac{2\theta_0^2}{q},\\
\mathrm V:\quad \hbar^2\ddot{q}&=\hbar^2\left(\frac{1}{2q}+\frac{1}{q-1}\right)\dot{q}^2
 -\frac{\hbar^2\dot{q}}{t}+\frac{(q-1)^2}{8t^2}\left((\theta_0-\theta_1-\theta_\infty)^2q
 -\frac{(\theta_0-\theta_1+\theta_\infty)^2}{q}\right)
 \notag\\&\quad+\frac{(\theta_0+\theta_1-\hbar)q}{t}
 -\frac{q(q+1)}{2(q-1)},\\
\mathrm{VI}:\quad \hbar^2\ddot{q}&=\frac{\hbar^2}{2}
 \left(\frac{1}{q}+\frac{1}{q-1}+\frac{1}{q-t}\right)\dot{q}^2
 -\hbar^2\left(\frac{1}{t}+\frac{1}{t-1}+\frac{1}{q-t}\right)\dot{q}
 \notag\\[-3pt]&\quad+\frac{q(q-1)(q-t)}{2t^2(t-1)^2}
 \left[(\theta_\infty-\hbar)^2-\frac{\theta_0^2t}{q^2}
 +\frac{\theta_1^2(t-1)}{(q-1)^2}
 +\frac{(\hbar^2-\theta_t^2)t(t-1)}{(q-t)^2}\right],
\end{align}

The Painlev\'{e} Hamiltonian systems admit Lax representations
\begin{equation}\label{LaxPair} \hbar \partial_x \Psi(x,t;\hbar)=L(x,t;\hbar)\Psi(x,t;\hbar),\,\,\text{ and }\,\, \hbar \partial_t \Psi(x,t;\hbar)=A(x,t;\hbar)\Psi(x,t;\hbar)
\end{equation}
whose compatibility condition 
\begin{equation}\label{CompatibilityEquation}
     \hbar\partial_t L(x,t;\hbar)-\hbar\partial_xA(x,t;\hbar)+\left[L(x,t;\hbar),A(x,t;\hbar)\right]=0
\end{equation}
recovers the Painlev\'{e} Hamiltonian systems \eqref{HamiltonianEquations}. These Lax matrices arise from isomonodromic deformations of rank-two meromorphic connections on the Riemann sphere. Denoting $\sigma_3:=\diag(1,-1)$, the Lax matrices are 
\begin{equation}\label{LaxPairP1}
L_{\mathrm I}=\begin{pmatrix}-p&x^2+qx+q^2+\frac{t}{2}\\4(x-q)&p\end{pmatrix},\,\, \quad
A_{\mathrm I}=\begin{pmatrix}0&\frac{x}{2}+q\\2&0\end{pmatrix}.
\end{equation}
\begin{equation}\label{LaxPairP2}
L_{\mathrm{II}}=\begin{pmatrix}x^2+p+\frac{t}{2}&x-q\\-2(xp+qp+\theta)&-x^2-p-\frac{t}{2}\end{pmatrix},\,\, \quad
A_{\mathrm{II}}=\begin{pmatrix}\frac{x+q}{2}&\frac{1}{2}\\-p&-\frac{x+q}{2}\end{pmatrix}.
\end{equation}
\begin{align}\label{LaxPairP3}
L_{\mathrm{III}}={}&\frac{t}{2}\sigma_3
 +\frac{1}{x}\begin{pmatrix}
 -\frac{\theta_\infty}{2}&-pq\\
 -q(p-t)-\theta_\infty+\frac{t(\theta_0+\theta_\infty)}{2p}&\frac{\theta_\infty}{2}
 \end{pmatrix}+\frac{1}{x^2}\begin{pmatrix}
 p-\frac{t}{2}&-p\\p-t&-p+\frac{t}{2}
 \end{pmatrix},\nonumber\\[3pt] 
A_{\mathrm{III}}={}&\frac{x}{2}\sigma_3
 -\frac{1}{tx}\begin{pmatrix}
 p-\frac{t}{2}&-p\\p-t&-p+\frac{t}{2}
 \end{pmatrix}+\frac{1}{t}\begin{pmatrix}
 -\frac{\theta_\infty}{2}+tq+\frac{t(\theta_0+\theta_\infty)}{2p}&-pq\\
 -q(p-t)-\theta_\infty+\frac{t(\theta_0+\theta_\infty)}{2p}&
 \frac{\theta_\infty}{2}-tq-\frac{t(\theta_0+\theta_\infty)}{2p}
 \end{pmatrix}.
\end{align}
\begin{align}\label{LaxPairP4}
L_{\mathrm{IV}}&=x\sigma_3+
 \begin{pmatrix}t&1\\-2(pq+\theta_0+\theta_\infty)&-t\end{pmatrix}
 +\frac{1}{x}\begin{pmatrix}pq+\theta_0&-q\\p(pq+2\theta_0)&-pq-\theta_0\end{pmatrix},\nonumber\\
A_{\mathrm{IV}}&=x\sigma_3+
 \begin{pmatrix}q+t&1\\-2(pq+\theta_0+\theta_\infty)&-q-t\end{pmatrix}.
\end{align}
\begin{align}\label{LaxPairP5}
L_{\mathrm V}={}&\frac{t}{2}\sigma_3+
 \frac{1}{x}\begin{pmatrix}
 pq+\frac{\theta_0}{2}&-pq-\theta_0\\pq&-pq-\frac{\theta_0}{2}
 \end{pmatrix}+\frac{1}{x-1}\begin{pmatrix}
 -pq-\frac{\theta_0+\theta_\infty}{2}&p+\frac{\theta_0-\theta_1+\theta_\infty}{2q}\\
 -q\left(pq+\frac{\theta_0+\theta_1+\theta_\infty}{2}\right)&pq+\frac{\theta_0+\theta_\infty}{2}
 \end{pmatrix},\nonumber\\[3pt]
A_{\mathrm V}={}&\frac{x}{2}\sigma_3+
 \frac{1}{2t}\begin{pmatrix}
 \begin{gathered}
 -p(q-1)^2+\theta_0\\[-2pt]
 -\frac{q(\theta_0+\theta_1+\theta_\infty)}{2}
 -\frac{\theta_0-\theta_1+\theta_\infty}{2q}
 \end{gathered}&
 -2p(q-1)-2\theta_0+\frac{\theta_0-\theta_1+\theta_\infty}{q}\\
 -2pq(q-1)-q(\theta_0+\theta_1+\theta_\infty)&
 \begin{gathered}
 p(q-1)^2-\theta_0\\[-2pt]
 +\frac{q(\theta_0+\theta_1+\theta_\infty)}{2}
 +\frac{\theta_0-\theta_1+\theta_\infty}{2q}
 \end{gathered}
 \end{pmatrix}.
\end{align}
Finally,
\begin{equation}L_{\mathrm{VI}}=\frac{M_0}{x}+\frac{M_1}{x-1}+\frac{M_t}{x-t},\,\quad
A_{\mathrm{VI}}=-\frac{M_t}{x-t}
 -\frac{(q-t)(\theta_\infty-\hbar)\sigma_3}{2t(t-1)},   
\end{equation}
with 
\begin{equation*}M_0:=\begin{pmatrix}z_0+\frac{\theta_0}{2}&-\frac{q}{t}\\\frac{t z_0(z_0+\theta_0)}{q}&-z_0-\frac{\theta_0}{2}\end{pmatrix},\,\,
M_1:=\begin{pmatrix}z_1+\frac{\theta_1}{2}&\frac{q-1}{t-1}\\
 -\frac{(t-1)z_1(z_1+\theta_1)}{q-1}&-z_1-\frac{\theta_1}{2}\end{pmatrix},\,\, 
M_t:=-M_0-M_1-\frac{\theta_\infty}{2}\sigma_3
\end{equation*}
and $(z_0,z_1,z_t)$ are defined by
\begin{align}\label{defz0z1ztPVI}
-\frac{1}{2}(\theta_0+\theta_1+\theta_t+\theta_\infty)&=z_0+z_1+z_t,\\
p&=\frac{z_0+\theta_0}{q}+\frac{z_1+\theta_1}{q-1}
 +\frac{z_t+\theta_t}{q-t},\\
0&=\frac{t z_0(z_0+\theta_0)}{q}
 -\frac{(t-1)z_1(z_1+\theta_1)}{q-1}
 +\frac{t(t-1)z_t(z_t+\theta_t)}{q-t}.
\end{align}

\subsection{Regular critical branches and branch domains}\label{subsec:branch-domains}

For the six Painlev\'e systems, let $\left(\Phi_J(q,t)\right)_{J\in \{\mathrm{I}, \mathrm{II},\dots, \mathrm{VI}\}}$ denote the leading term in the scalar equation, obtained by setting $\hbar=0$ in its right-hand side. Explicitly,
\begin{align}
 \Phi_{\mathrm I}&=6q^2+t,\qquad
 \Phi_{\mathrm{II}}=2q^3+tq-\theta,\qquad
 \Phi_{\mathrm{III}}=4q^3-\frac{4}{q}
                    +\frac{4(\theta_0q^2-\theta_\infty)}{t},\notag\\
 \Phi_{\mathrm{IV}}&=6q^3+8tq^2+2(t^2-2\theta_\infty)q
                    -\frac{2\theta_0^2}{q},\label{PhiJExpression}\\
 \Phi_{\mathrm V}&=\frac{(q-1)^2}{8t^2}
 \left((\theta_0-\theta_1-\theta_\infty)^2q
       -\frac{(\theta_0-\theta_1+\theta_\infty)^2}{q}\right)
 +\frac{(\theta_0+\theta_1)q}{t}-\frac{q(q+1)}{2(q-1)},\notag\\
 \Phi_{\mathrm{VI}}&=\frac{q(q-1)(q-t)}{2t^2(t-1)^2}
 \left(\theta_\infty^2-\frac{\theta_0^2t}{q^2}
       +\frac{\theta_1^2(t-1)}{(q-1)^2}
       -\frac{\theta_t^2t(t-1)}{(q-t)^2}\right)\notag.
\end{align}
For each $J\in\{\mathrm I,\mathrm{II},\ldots,\mathrm{VI}\}$,
let $\Omega_J\subset\C_t\times\C_q$ be the open domain in the
independent variables $(t,q)$ specified by the following \autoref{tab:regular-hamiltonian-domains}.
Here $q$ is an independent coordinate: the leading coefficient
$q_0(t)$ will be chosen below by imposing $\Phi_J(q_0(t),t)=0$.
\begin{table}[H]\centering
\renewcommand{\arraystretch}{1.35}
\begin{tabular}{|l|l|l|l|}
\hline
Equation & Time restrictions & Restrictions on $q$ & $\left(H_{J,0}\right)_{pp}$\\
\hline
I   & none & none & $1$\\
II  & none & none & $1$\\
III & $t\ne0$ & $q\ne0$ & $\frac{4q^2}{t}$\\
IV  & none & $q\ne0$ & $2q$\\
V   & $t\ne0$ & $q\notin\{0,1\}$ & $\frac{2q(q-1)^2}{t}$\\
VI  & $t\notin\{0,1\}$ & $q\notin\{0,1,t\}$
    & $\frac{2q(q-1)(q-t)}{t(t-1)}$\\
\hline
\end{tabular}
\caption{Regular Hamiltonian domains $\Omega_J$ and the nonzero quadratic coefficient.}
\label{tab:regular-hamiltonian-domains}
\end{table}
On $\Omega_J$, each $H_{J,0}(U,t):=H_J(U,t;0)$ is quadratic in $p$ with
$\frac{\partial^2 H_{J,0}(U,t)}{\partial p^2}\neq0$. Consequently, the equation $\partial_p H_{J,0}(U,t)=0$ determines a unique holomorphic function $p_*^J(q,t)$.
Explicitly, these critical momenta are
\begin{align*}
 p_*^{\mathrm I}(q,t)&=0, \qquad  \qquad  p_*^{\mathrm{II}}(q,t)=-q^2-\frac{t}{2},\\
 p_*^{\mathrm{III}}(q,t)&= \frac{tq^2-\theta_\infty q-t}{2q^2},\qquad p_*^{\mathrm{IV}}(q,t)=-q-t-\frac{\theta_0}{q},\\
 p_*^{\mathrm V}(q,t)&=
 -\frac{\theta_0-\theta_1+\theta_\infty}{4q}
 -\frac{\theta_0+\theta_1}{2(q-1)}
 +\frac{t}{2(q-1)^2}, \qquad  p_*^{\mathrm{VI}}(q,t)=
 \frac{1}{2}\left(
 \frac{\theta_0}{q}
 +\frac{\theta_1}{q-1}
 +\frac{\theta_t}{q-t}\right).
\end{align*}

\begin{samepage}
\begin{definition}[Regular and Painlev\'e branch domains]\label{def:branch-domain}
Throughout this definition, $V$ is a connected open time domain,
either in the time plane or on a covering surface on which $t$ is
a local coordinate.
\begin{enumerate}
\item For a Hamiltonian $H(U,t;\hbar)$ with leading term
$H_0(U,t):=H(U,t;0)$, a \emph{regular branch domain} is a pair
$(V,U_0)$, where $U_0=(q_0,p_0)^T:V\to\C^2$ is single valued
and holomorphic and
\[ \forall \, t\in V\,:\, 
 \nabla_U H_0(U_0(t),t)=0,
 \qquad \det\HH_U H_0(U_0(t),t)\ne0.
\]
We also require that, for every $t_0\in V$, there exist a
neighbourhood $\mathcal U\subset\C^2$ of $U_0(t_0)$, a
neighbourhood $D\subset V$ of $t_0$, and $\varepsilon>0$ such
that $H(U,t;\hbar)$ is holomorphic in the independent variables
$(U,t,\hbar)$ on
$\mathcal U\times D\times\{|\hbar|<\varepsilon\}$.

\item For a fixed Painlev\'e equation $J$, a \emph{Painlev\'e
branch domain} is a pair $(V,q_0)$, where $q_0:V\to\C$ is
single valued and holomorphic and, for every $t\in V$,
\begin{equation}\label{g:eq:branch}
 (t,q_0(t))\in\Omega_J,\qquad
 \Phi_J(q_0(t),t)=0,\qquad
 \Delta_J(t):=\partial_q\Phi_J(q_0(t),t)\ne0.
\end{equation}
Here $V$ is the time domain on which the chosen leading branch
is defined. Its associated Hamiltonian branch is
\[
 p_0(t):=p_*^J(q_0(t),t),\qquad
 U_0(t):=(q_0(t),p_0(t))^T.
\]
\end{enumerate}
In both cases, the choice of the branch is part of the data;
we write $V$ for the branch domain when that choice is understood.
\end{definition}
\end{samepage}

The same time domain $V$ occurs in both parts: the lemma below
shows that every Painlev\'e branch domain $(V,q_0)$ determines
a regular branch domain $(V,U_0)$ for its Hamiltonian.
Geometrically, the regular scalar branch curve is
\[
 \mathcal C_J^{\mathrm{reg}}
 =\left\{(t,q)\in\Omega_J:\ \Phi_J(q,t)=0,\quad
                         \partial_q\Phi_J(q,t)\ne0\right\}.
\]
A chosen leading branch is the holomorphic lift
$t\mapsto(t,q_0(t))\in\mathcal C_J^{\mathrm{reg}}$ of the time
domain $V$. Projection to $t$ is locally biholomorphic on this
curve. Thus one may choose a small time disc, or a larger domain
on which the selected root is single valued, passing to a
covering surface if necessary.

The condition $\partial_q\Phi_J(q_0(t),t)\ne0$ is the
branchwise nondegeneracy condition underlying the exclusion
of singular times in \cite[Section~3.1]{IMS}.
Here it is imposed only on the selected branch. If denominators are
cleared to write a polynomial equation, the simple-root condition
is unchanged wherever the cleared denominator is nonzero.

\begin{lemma}[Hessian criterion for branch domains]\label{g:lem:elimination}
Suppose $H_0$ is holomorphic and $H_{0,pp}\ne0$ near a critical
branch. Solve $H_{0,p}(q,p_*(q,t),t)=0$ locally for $p_*(q,t)$
and define
\[
 G_{\mathrm{red}}(q,t):=H_{0,q}(q,p_*(q,t),t),\qquad
 \Phi(q,t)=-H_{0,pp}(q,p_*(q,t),t)G_{\mathrm{red}}(q,t).
\]
Then, at any critical point $(q_0,p_0)$ with $p_0=p_*(q_0,t)$,
\begin{equation}\label{g:eq:detPhi}
 \det\HH_UH_0(q_0,p_0,t)=-\partial_q\Phi(q_0,t).
\end{equation}
For a holomorphic Hamiltonian $H$ with leading term $H_0$,
$\Phi$ is the leading force obtained by eliminating $p$ from
the Hamilton equations~\eqref{HamiltonianEquations}. In particular, every Painlev\'e branch domain $(V,q_0)$ from
\autoref{def:branch-domain} determines a regular branch
domain $(V,U_0)$, and throughout $V$,
\[
 \det\HH_UH_{J,0}(U_0(t),t)=-\Delta_J(t)\ne0.
\]
\end{lemma}

\begin{proof}
Implicit differentiation gives
$\partial_qp_*=-\frac{H_{0,pq}}{H_{0,pp}}$ and therefore
\[
 \partial_qG_{\mathrm{red}}
 =H_{0,qq}-\frac{H_{0,qp}H_{0,pq}}{H_{0,pp}}
 =\frac{\det\HH_UH_0}{H_{0,pp}},
\]
where the derivatives of $H_0$ are evaluated at $(q,p_*(q,t),t)$.
At a critical point $G_{\mathrm{red}}=0$, differentiation of the definition
of $\Phi$ proves~\eqref{g:eq:detPhi}.

To identify the scalar part, differentiate the first Hamilton
equation and use the second:
\[
 \hbar^2\ddot q=\hbar H_{pt}+H_{pq}H_p-H_{pp}H_q.
\]
Since $H_{0,pp}\ne0$, the equation $H_p(q,p,t;\hbar)=v$
has a locally unique holomorphic solution $p=P(q,t,v,\hbar)$
near $v=\hbar=0$, with $P(q,t,0,0)=p_*(q,t)$.
Substitution and evaluation at $v=\hbar=0$ give exactly $\Phi$.
On a formal power-series solution, $v=\hbar\dot q$ has positive
order, so this is also the part at order zero. For the six Painlev\'e Hamiltonians, the substitutions can also
be checked directly. Write
$H_0=\mathfrak a(q,t)p^2+\mathfrak b(q,t)p+\mathfrak c(q,t)$,
with $\mathfrak a\ne0$ on $\Omega_J$. Then
\[
 p_*=-\frac{\mathfrak b}{2\mathfrak a},\qquad
 H_{0,q}(q,p_*,t)=\mathfrak c_q
 -\frac{\mathfrak b\mathfrak b_q}{2\mathfrak a}
 +\frac{\mathfrak a_q\mathfrak b^2}{4\mathfrak a^2},
\]
and hence
\[
 -H_{0,pp}H_{0,q}(q,p_*,t)
 =-2\mathfrak a\mathfrak c_q+\mathfrak b\mathfrak b_q
   -\frac{\mathfrak a_q\mathfrak b^2}{2\mathfrak a}.
\]
In particular, putting $G_J(q,t)=H_{J,0,q}(q,p_*^J(q,t),t)$ gives
the following explicit results for all six substitutions:
\begin{align*}
 G_{\mathrm I}&=-6q^2-t, \qquad \qquad \qquad \quad
 G_{\mathrm{II}} =-2q^3-tq+\theta,\\
 G_{\mathrm{III}}&=-tq+\frac{t}{q^3}-\theta_0
                         +\frac{\theta_\infty}{q^2}, \qquad
 G_{\mathrm{IV}}=-3q^2-4tq-t^2+2\theta_\infty
                         +\frac{\theta_0^2}{q^2},\\
 G_{\mathrm V}&=-\frac{(\theta_0-\theta_1-\theta_\infty)^2}{16t}
 +\frac{(\theta_0-\theta_1+\theta_\infty)^2}{16tq^2}
 -\frac{\theta_0+\theta_1}{2(q-1)^2}
 +\frac{t(q+1)}{4(q-1)^3},\\
 G_{\mathrm{VI}}&=-\frac{1}{4t(t-1)}\left(
 \theta_\infty^2-\frac{\theta_0^2t}{q^2}
 +\frac{\theta_1^2(t-1)}{(q-1)^2}
 -\frac{\theta_t^2t(t-1)}{(q-t)^2}\right).
\end{align*}
Multiplying each $G_J$ by the negative of its $H_{J,0,pp}$
in the table above gives exactly the corresponding $\Phi_J$.
Since $H_{J,0,pp}\ne0$ on $\Omega_J$, the condition
$\Phi_J(q_0,t)=0$ implies $G_J(q_0,t)=0$, so the associated
$U_0$ is a holomorphic critical branch. Identity~\eqref{g:eq:detPhi}
and $\Delta_J\ne0$ give its nondegenerate Hessian.
The Hamiltonians are holomorphic near $(U_0(t),t,0)$ because
their fixed time poles are excluded by $\Omega_J$.
This proves all the conditions for $(V,U_0)$ to be a regular
branch domain.
\end{proof}

For example, in Painlev\'{e} I one chooses a branch
$q_0=\pm\sqrt{-\frac{t}{6}}$ away from $t=0$; in II one chooses a
root of $2q_0^3+tq_0-\theta=0$ with $6q_0^2+t\ne0$ (such a root can be expressed using Cardano's formula).
The restrictions defining $\Omega_J$ are used for the scalar
description of Painlev\'e branch domains. They are not additional
hypotheses of the general Hamiltonian theorem in
\autoref{sec:formal}, which applies to any regular branch
domain. When using the displayed Lax matrices, we also require
$p_0\ne0$ in Painlev\'{e} III and $\theta_\infty\ne0$ in Painlev\'{e} VI for those matrix charts. 

\section{Formal Hamiltonian solutions and factorial bounds}\label{sec:formal}
\subsection{Formal existence, uniqueness and factorial bounds}\label{g:subsec:main}

Existence of formal power-series solutions to the Painlev\'e
equations is recalled in \cite[Proposition~3.3]{IMS}. For completeness, we give a self-contained proof of existence,
uniqueness and the factorial bounds used below.

\begin{theorem}[Formal Hamiltonian solutions and factorial bounds]\label{g:thm:main}
Fix a base time $t_*\in\C$ and a phase-space point
$U_*=(q_*,p_*)^T\in\C^2$. Let $\mathcal U_*\subset\C^2$
be an open neighbourhood of $U_*$, let $D_*$ be a time disc
centred at $t_*$, and let $\varepsilon>0$.
Suppose the Hamiltonian $H(U,t;\hbar)$ is holomorphic in the
independent variables $(U,t,\hbar)$ on $\mathcal U_*\times D_*\times\{|\hbar|<\varepsilon\}$.
Write $H_0(U,t)=H(U,t;0)$, let $U=(q,p)^T$, and set
$\mathbb J:=\left(\begin{smallmatrix}0&1\\-1&0\end{smallmatrix}\right)$.
Consider the Hamiltonian system
\begin{equation}\label{g:eq:ham}
 \hbar\partial_t U=\mathbb J\nabla_UH(U,t;\hbar),
 \qquad\text{i.e.}\qquad
 \hbar\dot q=\partial_pH,\quad
 \hbar\dot p=-\partial_qH.
\end{equation}
Assume that $U_*$ is a nondegenerate critical point of
$H_0(\cdot,t_*)$, namely
\begin{equation}\label{g:eq:hyp}
 \nabla_UH_0(U_*,t_*)=0,
 \qquad \det\HH_UH_0(U_*,t_*)\ne0.
\end{equation}
Then, on a sufficiently small time disc $D\subset D_*$ centred at
$t_*$, the following hold.
\begin{enumerate}
\item There is a unique holomorphic critical branch $U_0(t)$
through $U_*$, with $U_0(t_*)=U_*$ and
$\nabla_UH_0(U_0(t),t)=0$. Its Hessian remains invertible on $D$.
\item There is a unique formal solution of~\eqref{g:eq:ham}
with this leading term,
$\widehat U(t,\hbar)=\underset{n\geq 0}{\sum}U_n(t)\hbar^n$.
All coefficients are holomorphic on $D$ and extend uniquely
to any regular branch domain $(V,U_0)$ extending this local
branch, in the sense of \autoref{def:branch-domain}.
\item On every compact subset $C\Subset V$ of such a regular
branch domain, there are constants $M_C,A_C>0$ such that
\begin{equation}\label{g:eq:gevrey}
 \sup_{t\in C}\|U_n(t)\|\le M_C(A_C)^n n!,\qquad n\ge0.
\end{equation}
\end{enumerate}
The condition $U_0(t_*)=U_*$ selects the leading critical
branch; it does not prescribe an initial value for a solution
at nonzero $\hbar$.
If $H$ and the chosen branch depend holomorphically on additional
parameters, these conclusions and bounds are locally uniform in those
parameters away from the same degeneracy and pole loci.
\end{theorem}

\begin{proof}
For any formal solution
$\widehat U(t,\hbar)=\underset{n\geq 0}{\sum}U_n(t)\hbar^n$,
the left-hand side of~\eqref{g:eq:ham} has no constant
coefficient in $\hbar$. Comparing coefficients of $\hbar^0$
therefore gives $\mathbb J\nabla_UH_0(U_0(t),t)=0$. Since $\mathbb J$ is invertible, this is equivalent to
\[
 \partial_qH_0(q_0(t),p_0(t),t)=0,
 \qquad
 \partial_pH_0(q_0(t),p_0(t),t)=0.
\]
Thus $U_0(t)$ is a critical point of $H_0(\cdot,t)$
for every $t$ in its domain.
In particular, a formal solution with $U_0(t_*)=U_*$ necessarily satisfies $\nabla_UH_0(U_*,t_*)=0$.

Then, \autoref{g:subsec:recursion} applies the implicit-function
theorem at $(U_*,t_*)$ to construct the leading branch,
then derives the explicit recursion for the coefficient $U_n(t)$.
The leading Jacobian $\mathbb J\HH_UH_0(U_0(t),t)$ is invertible
on a sufficiently small time disc, so the recursion
determines each higher coefficient uniquely and
holomorphically. Uniqueness makes these local coefficients
agree on overlaps, proving their continuation to any
regular branch domain extending the chosen local branch.
This establishes the first two assertions.

Finally, \autoref{g:subsec:factorial} proves the factorial growth property in
six steps: normalization, uniform Taylor bounds, Nagumo derivative
estimates, nonlinear coefficient estimates, a convergent scalar
majorant, and passage to compact branch domains by a finite cover.
The same estimates on small parameter neighbourhoods give the
stated local uniformity. These arguments use only joint holomorphy
and the invertibility of the leading linearization.
For the Painlev\'e applications, \autoref{g:lem:elimination} already shows that every Painlev\'e branch domain gives a regular Hamiltonian branch domain.
Thus any $t_*\in V$ and $U_*=U_0(t_*)$ satisfy the hypotheses.

In the end, the Hamiltonian structure provides a common first-order system
and a Hessian criterion whose verification reduces to a simple
algebraic root. The factorial estimate itself uses only the
invertible leading linearization and holomorphic coefficient
bounds.
\end{proof}

Before giving the detailed proofs, let us make some comments about \autoref{g:thm:main}. The bound~\eqref{g:eq:gevrey} is Gevrey order one in $\hbar$. It does not assert divergence or a sharp factorial asymptotic of the series that may have lower growth as $n\to \infty$. If a component contains only even powers of $\hbar$, as
$\widehat q$ does for Painlev\'e I, the theorem bounds its
coefficient of $\hbar^{2m}$ by $M_C(A_C)^{2m}(2m)!$.
For Painlev\'e I, $\widehat p=\hbar\partial_t\widehat q$
contains only odd powers. \autoref{g:thm:main} immediately gives the following corollary that we use in the rest of the paper.

\begin{corollary}[Formal solutions for Painlev\'e I--VI]\label{g:cor:six}
For any of the six normalized Hamiltonian systems described in \autoref{SectionHam}, fix a Painlev\'e branch domain $(V,q_0)$ as in \autoref{def:branch-domain}, satisfying~\eqref{g:eq:branch}, and put $p_0(t)=p_*^J(q_0(t),t)$.
Then there is a unique formal Hamiltonian solution
\begin{equation*}\widehat q= \sum_{n\geq 0}q_n\hbar^n \,,\,\quad \widehat p= \sum_{n\geq 0}p_n\hbar^n
\end{equation*}
with leading term $(q_0,p_0)$ and holomorphic coefficients on $V$.
For every compact subset $C\Subset V$, there are constants
$M_C>0$ and $A_C>0$ such that
\[
 \sup_{t\in C}\bigl(|q_n(t)|+|p_n(t)|\bigr)
 \le M_C(A_C)^n n!,\qquad \forall\, n\ge0.
\]
\end{corollary}
\begin{proof}
\autoref{g:lem:elimination} shows that the associated $(V,U_0)$ is a regular Hamiltonian branch domain. \autoref{g:thm:main} then gives the unique formal solution and the locally uniform factorial bounds.
\end{proof}

\subsection{Construction and uniqueness of formal Hamiltonian solutions}
\label{g:subsec:recursion}
In this section, we prove the first two assertions of  \autoref{g:thm:main}. Set
\[
 F(U,t;\hbar):=\mathbb J\nabla_UH(U,t,\hbar)=\sum_{k\ge0}F_k(U,t)\hbar^k,
 \qquad
 \mathsf H_0(t):=\HH_UH_0(U_0(t),t),\quad {\mathcal J}(t):=\mathbb J \mathsf H_0(t).
\]
Since $\det\mathbb J=1$, the matrix ${\mathcal J}$ is invertible exactly when $\mathsf H_0$ is.
\paragraph{Leading order in $\hbar$.}
At order zero in $\hbar$ the differential equation requires $F_0(U_0,t)=0$,
equivalently $\nabla_UH_0(U_0,t)=0$. The derivative of
$\nabla_UH_0$ with respect to $U$ is $\mathsf H_0$, so the analytic implicit-function theorem gives
the unique local branch $U_0$ through $U_*$. Its derivative is
also explicit: $\dot U_0=-\mathsf H_0^{-1}\partial_t\nabla_UH_0(U_0,t)$,
where $\partial_t$ on the right keeps $U$ fixed.

\paragraph{Recursion at every positive order.}
To obtain higher orders, let $n\geq 1$ and suppose $(U_i)_{0\leq i\leq n-1}$ have been determined and define
\[
 U^{[n-1]}:=\sum_{j=0}^{n-1}U_j\hbar^j,
 \qquad
 R_n:=[\hbar^n]F(U^{[n-1]},t;\hbar).
\]
At order $n\ge1$, the unknown $U_n$ can occur only in the term
linear in $U-U_0$ from $F_0$. A higher Taylor term would also
contain another factor of positive order, and a term from $F_k$
with $k\geq 1$ would have order at least $n+k$. Hence its sole
contribution is ${\mathcal J}(t)U_n$, while the derivative on the left contributes
$\dot U_{n-1}$. Thus
\begin{equation}\label{g:eq:rec}
 U_n={\mathcal J}^{-1}\bigl(\dot{U}_{n-1}-R_n\bigr),\qquad \forall\, n\geq 1.
\end{equation}
In fact, there is an explicit expression for $R_n$ (empty sums are zero by convention):
\begin{equation}\label{g:eq:Rexplicit}
\begin{split}
 R_n={}&F_n(U_0,t)
 +\sum_{k=1}^{n-1}\sum_{m=1}^{n-k}\frac{1}{m!}
   \sum_{\substack{j_1,\ldots,j_m\ge1\\j_1+\cdots+j_m=n-k}}
   D_U^mF_k(U_0,t)[U_{j_1},\ldots,U_{j_m}]\\
 &+\sum_{m=2}^{n}\frac{1}{m!}
   \sum_{\substack{j_1,\ldots,j_m\ge1\\j_1+\cdots+j_m=n}}
   D_U^mF_0(U_0,t)[U_{j_1},\ldots,U_{j_m}].
\end{split}
\end{equation}
Here, $D_U^mF_k$ is the symmetric $m$-linear
derivative:
\begin{align}
D_UF_k(U_0,t)[v]
&=
\partial_qF_k(U_0,t)\,v_q
+\partial_pF_k(U_0,t)\,v_p,\nonumber\\
D_U^2F_k(U_0,t)[v,w]
&=
\partial_q^2F_k(U_0,t)\,v_qw_q
+\partial_q\partial_pF_k(U_0,t)\,
  (v_qw_p+v_pw_q)
+\partial_p^2F_k(U_0,t)\,v_pw_p, \text{ etc}.\label{DefDu}
\end{align}
The inner sums run over all $m$-tuples $(j_1,\ldots,j_m)$
of positive integers with the indicated sum, with no ordering
condition on the entries. In the last line $m\ge2$, so every index
$j_\ell$ is at most $n-1$. The same bound holds in the middle line
because $k\ge1$. Thus the right side uses only previously determined
coefficients and derivatives of the given Hamiltonian.
In particular,
\begin{align*}
 U_1&={\mathcal J}^{-1}\bigl(\dot{U}_0-F_1(U_0,t)\bigr),\\
 U_2&={\mathcal J}^{-1}\left(\dot{U}_1-F_2(U_0,t)
       -D_UF_1(U_0,t)U_1
       -\frac{1}{2}D_U^2F_0(U_0,t)[U_1,U_1]\right).
\end{align*}
For the six Painlev\'{e} Hamiltonians presented in \autoref{SectionHam} , $F_k=0$ for $k\geq 2$. Moreover $F_1=0$ for Painlev\'{e} I, II, IV, V, whereas
\[ 
 F_{1}=\begin{pmatrix}-\frac{q}{t}\\[2pt]\frac{p}{t}\end{pmatrix} \text{ for  }  \mathrm{PIII} \,\, \text{ and }
 F_{1}=\frac{1}{t(t-1)}
 \begin{pmatrix}
 q(q-1)\\ -(2q-1)p+\frac{\theta_0+\theta_1+\theta_t-\theta_\infty}{2}
 \end{pmatrix} \text{ for } \mathrm{PVI}.
\]
Consequently the middle line of \eqref{g:eq:Rexplicit} contains
only $k=1$ in Painlev\'{e} III and Painlev\'{e} VI, and vanishes in the other four cases. The $U$-degrees of $F_0$ are respectively $(2,2,3,2,4,4)$ for Painlev\'{e} $(\mathrm{I},\mathrm{II},\dots, \mathrm{VI})$,
so its Taylor sum also terminates at these orders, independently
of $n$. This makes \eqref{g:eq:rec} a finite algorithm in every case.

\paragraph{Existence, uniqueness, and continuation of coefficients.}
Invertibility of ${\mathcal J}$ proves existence, uniqueness, and holomorphy
by induction in \eqref{g:eq:rec}. Conversely every formal solution
with leading term $U_0$ must obey this same coefficient equation.
There are no integration constants once the leading branch is fixed.
Local constructions agree by uniqueness and therefore patch on any
chosen branch domain satisfying the hypotheses.

\subsection{Proof of the factorial bounds}\label{g:subsec:factorial}

In this section, we prove the third assertion of \autoref{g:thm:main}, namely the factorial growth property of the formal solutions. We prove the local estimate only since a finite covering gives the compact-set statement in \autoref{g:thm:main}. The proof in fact works for a holomorphic vector field $F$ in any finite dimension $N$, provided
$D_UF_0(U_0,t)$ is invertible where $D_U$ is defined by \eqref{DefDu}. Here $N=2$ since $U=(q,p)^T$. Thus, the Hamiltonian structure provides the Hessian criterion while the estimate itself only uses analyticity and invertibility of the leading linearization. The proof requires several steps that we detail below.

\subsubsection*{Step 1: Reduction to a normalized form}

Define the normalized formal unknown $\widehat Y$ by
\[
 \widehat U(t,\hbar)=U_0(t)+\hbar\bigl(U_1(t)+\widehat Y(t,\hbar)\bigr)\, \text{ with }\,
 \widehat Y(t,\hbar)=\sum_{n\ge1}Y_n(t)\hbar^n.
\]
For an independent vector $Y\in\C^N$, set for $\hbar \neq 0$:
\[
\begin{aligned}
 Q(t,\hbar,Y)
 &:=\frac{1}{\hbar^2}\Bigl[
 F\bigl(U_0(t)+\hbar(U_1(t)+Y),t;\hbar\bigr)-\hbar\bigl({\mathcal J}(t)(U_1(t)+Y)+F_1(U_0(t),t)\bigr)\Bigr].
\end{aligned}
\]
The remainder $Q$ extends holomorphically in the independent variables
$(t,\hbar,Y)$ near $(t_*,0,0)$: the constant Taylor term vanishes
because $F_0(U_0(t),t)=0$, and the subtracted linear term removes the
entire coefficient of $\hbar$, so division by $\hbar^2$ is regular.
Define
\[
 \mathcal N(t,\hbar,Y)
 :={\mathcal J}(t)^{-1}\bigl(Q(t,\hbar,Y)-\dot U_1(t)\bigr).
\]
Here ${\mathcal J}$ and $\dot U_1$ depend only on $t$; the dependence
of $\mathcal N$ on $\hbar$ and $Y$ comes from $Q$.
The function $\mathcal N$ is holomorphic near $(t_*,0,0)$. The left side of the differential equation becomes
$\hbar\dot U_0+\hbar^2(\dot U_1+\partial_t\widehat Y)$.
Using $\dot U_0={\mathcal J}(t)U_1+F_1(U_0(t),t)$ therefore gives
\begin{equation}\label{g:eq:V}
 \hbar\partial_t\widehat Y(t,\hbar)
 ={\mathcal J}(t)\Bigl(\widehat Y(t,\hbar)
       +\hbar\mathcal N\bigl(t,\hbar,\widehat Y(t,\hbar)\bigr)\Bigr).
\end{equation}
Consequently, with $Y_0=0$,
\begin{equation}\label{g:eq:Vrec}
 Y_{n+1}(t)={\mathcal J}(t)^{-1}\dot Y_n(t)
 -[\hbar^n]\mathcal N\bigl(t,\hbar,\widehat Y(t,\hbar)\bigr),
 \qquad \forall\, n\ge0.
\end{equation}
The extra factor of $\hbar$ makes every term on the right depend
only on coefficients already known. 

To illustrate the normalized form, we provide explicit formulas
for $\mathcal N(t,\hbar,Y)$ in the Painlev\'e I and II cases. Write $Y=(y_q,y_p)^T$, where $Y$ is an independent vector.
For Painlev\'e I, let $q_0(t)$ be the chosen holomorphic branch
satisfying $6q_0(t)^2+t=0$, with $q_0(t)\ne0$. Then
\[
\mathcal N_{\mathrm I}(t,\hbar,Y)
=
\begin{pmatrix}
\displaystyle
\frac{y_q^2}{2q_0(t)}
+\frac{1}{1728q_0(t)^4}\\[6pt]
0
\end{pmatrix}.
\]

For Painlev\'e II, let $q_0(t)$ be the chosen holomorphic branch
satisfying $2q_0(t)^3+tq_0(t)-\theta=0$ and $6q_0(t)^2+t\ne0$ where $\theta$ is fixed. Using $p_0(t)=-q_0(t)^2-\frac{t}{2}$, we obtain
\[
\mathcal N_{\mathrm{II}}(t,\hbar,Y)
=
\frac{1}{6q_0(t)^2+t}
\begin{pmatrix}
2q_0(t) & 1\\
2q_0(t)^2+t & -2q_0(t)
\end{pmatrix}
\begin{pmatrix}
\displaystyle
\left(y_q-\frac{1}{2(6q_0(t)^2+t)}\right)^2
-\frac{t-6q_0(t)^2}{2(6q_0(t)^2+t)^3}\\[10pt]
\displaystyle
-2\left(y_q-\frac{1}{2(6q_0(t)^2+t)}\right)y_p
\end{pmatrix}.
\]
In these two cases, $\mathcal N_J(t,\hbar,Y)$ is independent
of $\hbar$; explicit $\hbar$-dependence may occur in the
other Painlev\'e cases.

\subsubsection*{Step 2: Uniform bounds for the analytic coefficients}

Choose a disk $D=\{|t-t_*|<r\}$, with $r\leq1$, whose closure lies
inside a slightly larger domain of holomorphy for all these data.
Use the maximum norm for vectors and its induced matrix norm. There
exist constants $M>0$, $C>0$ and $B>0$ such that
\begin{equation}\label{g:eq:coeffbounds}
\begin{aligned}
 \sup_D\|\mathcal J^{-1}\|&\le M,\\
 \mathcal N(t,\hbar,Y)
   &=\sum_{k\ge0,\,\beta\in\mathbb N^N}
       c_{\beta,k}(t)\hbar^kY^\beta, \qquad \text{with} \qquad
 \sup_D\|c_{\beta,k}\|
   \le CB^{k+|\beta|},
   \quad \forall\, (k,\beta)\in\mathbb N^{N+1}.
\end{aligned}
\end{equation}
To justify these bounds, choose radii $r_\hbar>0$, $r_Y>0$ such
that $\mathcal N$ is holomorphic on a neighbourhood of the
compact product
\[
 \overline D\times\{|\hbar|\le r_\hbar\}
 \times\left\{Y\in\mathbb C^N:\ |Y_i|\le r_Y,\ 1\le i\le N\right\}.
\]
Such a choice is possible after shrinking $D$ if necessary.
By compactness, $\|\mathcal N\|\le C$ on this product for
some $C>0$, uniformly in $t\in\overline D$. For each fixed $t$, the coefficients $c_{\beta,k}(t)$ are
Taylor coefficients in the independent variables $(\hbar,Y)$.
The several-variable Cauchy formula gives
\[
 c_{\beta,k}(t)
 =\frac{1}{(2\pi i)^{N+1}}
 \oint_{|\zeta|=r_\hbar}
 \oint_{|z_1|=r_Y}\cdots\,\oint_{|z_N|=r_Y}
 \frac{\mathcal N(t,\zeta,z)}{\zeta^{k+1}\underset{i=1}{\overset{N}{\prod}} z_i^{\beta_i+1}}
 \,dz_N\cdots dz_1\,d\zeta.
\]
Taking norms and using the lengths of the integration circles
therefore yields
\[
 \sup_{t\in D}\|c_{\beta,k}(t)\|
 \le C r_\hbar^{-k}r_Y^{-|\beta|}
 \le CB^{k+|\beta|} \quad \text{ with }\quad
 B:=\max\left\{1,r_\hbar^{-1},r_Y^{-1}\right\}.
\]
No factorial appears here because
$c_{\beta,k}
 =\frac{(\partial_\hbar^k\partial_Y^\beta\mathcal N)(t,0,0)}{
   (k!\,\beta!)}$, where $\beta!:=\underset{i}{\prod}\beta_i!$.
Finally, the bound on ${\mathcal J}^{-1}$ follows from its
holomorphy on a neighbourhood of $\overline D$ and compactness.
All constants are independent of $t$, $k$, and $\beta$.

\subsubsection*{Step 3: Nagumo norms and the derivative estimate}

Let $d(t)=r-|t-t_*|$ and define the Nagumo norms $\left(\|\cdot\|_{\mathrm{Nag},m}\right)_{m\geq 0}$
\[
 \|f\|_{\mathrm{Nag},m}=\sup_{t\in D}d(t)^m\|f(t)\|,\qquad m\ge0.
\]
For all $(m,n)\in \mathbb{N}^2$, products satisfy $\|fg\|_{\mathrm{Nag},m+n}\le\|f\|_{\mathrm{Nag},m}\|g\|_{\mathrm{Nag},n}$ in the compatible scalar, vector, or matrix norms. Moreover,
\begin{equation}\label{g:eq:nagumo} \forall\, m\geq 0\,:\,
 \left\|\dot{f}\right\|_{\mathrm{Nag},m+1}\le e(m+1)\|f\|_{\mathrm{Nag},m}.
\end{equation}
Indeed, for $m\ge1$, apply Cauchy's formula on the circle centred at $t$
of radius $\frac{d(t)}{m+1}$. On this circle,
$d(s)\ge \frac{m d(t)}{m+1}$, giving the factor
$(m+1)(1+\frac{1}{m})^m\leq e(m+1)$. For $m=0$, a circle of radius
$\frac{d(t)}{2}$ gives the bound $2\leq e$.

\subsubsection*{Step 4: Bounds for the nonlinear convolutions}

Set $b_n=\frac{\|Y_n\|_{\mathrm{Nag},n}}{n!}$ and $b_0=0$. We prove inductively that these quantities are finite and derive a recursive bound. By \eqref{g:eq:nagumo}, the derivative term in \eqref{g:eq:Vrec} satisfies
\[ \forall \, n\geq 0\,:\,
 \frac{\|{\mathcal J}^{-1}\dot Y_n\|_{\mathrm{Nag},n+1}}{(n+1)!}
 \le \frac{Me(n+1)\|Y_n\|_{\mathrm{Nag},n}}{(n+1)!}=eM b_n.
\]
For the nonlinear term in \eqref{g:eq:Vrec}, fix $(k,\beta)$ with $m=|\beta|\ge1$.
The coefficient of $\hbar^n$ in $c_{\beta,k}\hbar^k\widehat Y^\beta$ is a sum of terms
\[
 c_{\beta,k}(t)\prod_{\ell=1}^m Y_{j_\ell}^{(i_\ell)}(t),
 \qquad j_\ell\ge1,\qquad
 k+\sum_{\ell=1}^m j_\ell=n,
\]
where the component labels $i_\ell$ repeat according to $\beta$. By definition of the Nagumo norms,
$|Y_{j_\ell}^{(i_\ell)}(t)|
 \le d(t)^{-j_\ell}\|Y_{j_\ell}\|_{\mathrm{Nag},j_\ell}$.
Multiplying these pointwise bounds and using
$n+1-\underset{\ell=1}{\overset{m}{\sum}} j_\ell=k+1$, we obtain, after taking
the supremum over $D$ and applying \eqref{g:eq:coeffbounds},
\begin{equation}
 \left\|c_{\beta,k}\prod_{\ell=1}^m
                  Y_{j_\ell}^{(i_\ell)}\right\|_{\mathrm{Nag},n+1}
 \le CB^{k+m}\sup_D d(t)^{k+1}
                     \prod_{\ell=1}^m\|Y_{j_\ell}\|_{\mathrm{Nag},j_\ell}
 \le CB^{k+m}\prod_{\ell=1}^m j_\ell!\,b_{j_\ell}.
\end{equation}
The second inequality uses $d(t)\le1$ and
$\|Y_j\|_{\mathrm{Nag},j}=j!\,b_j$.
The multinomial coefficient is at least one, so
\[
 \prod_{\ell=1}^m j_\ell!\le
 \left(\sum_{\ell=1}^m j_\ell\right)!
 =(n-k)!\le(n+1)!.
\]
After division by $(n+1)!$, each term is therefore bounded by
$CB^{k+m}\underset{\ell=1}{\overset{m}{\prod}} b_{j_\ell}$. For $m=0$, only $k=n$ contributes, and $\frac{\|c_{0,n}\|_{\mathrm{Nag},n+1}}{(n+1)!}\le \frac{CB^n}{(n+1)!}\le CB^n$.

There are $\binom{N+m-1}{m}$ multi-indices $\beta$ of degree $m$.
Summing the preceding bounds in \eqref{g:eq:Vrec} therefore yields for all $n\geq 0$:
\begin{equation}\label{Inequalitybn}
 \frac{\|Y_{n+1}\|_{\mathrm{Nag},n+1}}{(n+1)!}
 =b_{n+1}
 \le eMb_n+CB^n+C\sum_{k=0}^{n-1}\sum_{m=1}^{n-k}
 \binom{N+m-1}{m}B^{k+m}
 \sum_{\substack{j_1,\ldots,j_m\ge1\\
                 j_1+\cdots+j_m=n-k}}
 \prod_{\ell=1}^m b_{j_\ell}.
\end{equation}
Here empty sums are zero. In particular, $b_1\le C$.
In the last formula, every sum is finite and every index on the right is at most $n$. This inequality thus proves finiteness by induction and supplies
the recursive estimate used in the next step.

\subsubsection*{Step 5: Construction of a convergent scalar majorant}

Let $b(s)=\underset{n\ge1}{\overset{}{\sum}}b_ns^n$, initially regarded only as a formal
series with nonnegative coefficients. For $0\le k\le n$ and $m\ge1$, the Cauchy product formula gives
\[
 \left[s^{n-k}\right]\,b(s)^m
 =
 \sum_{\substack{j_1,\ldots,j_m\ge1\\
                 j_1+\cdots+j_m=n-k}}
 \prod_{\ell=1}^m b_{j_\ell}.
\]
The sum runs over ordered $m$-tuples: each $j_\ell$ is chosen
from the $\ell$-th factor of $b(s)^m$. Distinct tuples contribute
separately, even when their products coincide. Thus this
coefficient reproduces exactly the sum of products appearing
in the r.h.s. of \eqref{Inequalitybn}, with the correct multiplicities and
no additional combinatorial factor.
For $m=0$, we use $b(s)^0=1$, so the coefficient is one if
$k=n$ and zero otherwise, accounting for the term $CB^n$.
Also,
\[
 \sum_{\beta\in\mathbb N^N}B^{|\beta|}b(s)^{|\beta|}
 =\prod_{i=1}^N\left(\sum_{r\ge0}(Bb(s))^r\right)
 =(1-Bb(s))^{-N}.
\]
Thus no multiplicity from the vector-valued nonlinearity is omitted.
Using these generating-function identities,
\eqref{Inequalitybn} becomes
\begin{equation}\label{g:eq:majorantineq}
 b_{n+1}\le eMb_n+
 C[s^n]\frac{1}{(1-Bs)(1-Bb(s))^N},\qquad \forall \,n\ge0.
\end{equation}
Note that only $(b_j)_{1\leq j\leq n}$ occur on the right after the expansion $[s^n]$. In particular, the estimate is recursive and does not presume convergence of the formal power series $b(s)$. Consider the implicit equation
\begin{equation}\label{g:eq:majorant}
 W=eMsW+\frac{Cs}{(1-Bs)(1-BW)^N},\qquad W(0)=0.
\end{equation}
Define the function of two independent complex variables
$\mathscr F(s,w)
 :=w-eMsw-\frac{Cs}{(1-Bs)(1-Bw)^N}$. 
It is holomorphic for $|Bs|<1$ and $|Bw|<1$, and satisfies
$\mathscr F(0,0)=0$ and $\partial_w\mathscr F(0,0)=1$.
The analytic implicit-function theorem therefore provides
a unique holomorphic germ $W$ at $s=0$ such that
$W(0)=0$ and $\mathscr F(s,W(s))=0$.
Equivalently, $W$ satisfies \eqref{g:eq:majorant} and admits
a convergent Taylor expansion $W(s)=\underset{n\geq 1}{\sum}w_ns^n$.
To make the coefficient comparison explicit, write
\[
 \mathscr M(s,w):=\frac{1}{(1-Bs)(1-Bw)^N}
 =\sum_{k,m\ge0}\binom{N+m-1}{m}B^{k+m}s^kw^m.
\]
All coefficients of this two-variable series are nonnegative.
For $n\ge1$, define
\[
 P_n(x_1,\ldots,x_n)
 :=[s^n]\mathscr M\left(s,\sum_{j=1}^n x_js^j\right),
 \qquad P_0:=1.
\]
Each $P_n$ is a polynomial with nonnegative coefficients.
Since $W(s)-\underset{j=1}{\overset{n}{\sum}} w_js^j=O\left(s^{n+1}\right)$, we have
\[
 CP_n(w_1,\ldots,w_n)
 =[s^n]\frac{C}{(1-Bs)(1-BW(s))^N}
 =[s^{n+1}]\frac{Cs}{(1-Bs)(1-BW(s))^N}.
\]
Comparing coefficients of $s^{n+1}$ in
\eqref{g:eq:majorant} therefore gives, with $w_0=0$,
\[
 w_{n+1}=eMw_n+C P_n(w_1,\ldots,w_n),
 \qquad \forall\, n\ge0.
\]
In particular, $w_1=C$, and induction shows that $w_n\ge0$
for all $n$.

On the other hand, \eqref{g:eq:majorantineq} reads
\[
 b_{n+1}\le eMb_n+C P_n(b_1,\ldots,b_n).
\]
For $n=0$, we have $b_0=w_0=0$. For $n=1$ we have $b_1\le C=w_1$.
If $0\le b_j\le w_j$ for $1\le j\le n$, positivity of the
coefficients of $P_n$ gives
\[
 b_{n+1}
 \le eMb_n+C P_n(b_1,\ldots,b_n)
 \le eMw_n+C P_n(w_1,\ldots,w_n)
 =w_{n+1}.
\]
Thus $b_n\le w_n$ for every $n\ge1$.

\subsubsection*{Step 6: Factorial bounds on compact branch domains}

Choose $\rho>0$ so that $W$ is holomorphic on a neighbourhood of
$|s|\le\rho$, and put $C_0=\underset{|s|=\rho}{\max}|W(s)|$.
Cauchy's estimate and $b_n\leq w_n$ from the last step give
\[ \forall\, n\geq 0\,:\, 
 b_n\le w_n\le C_0\rho^{-n} \,\Rightarrow\,
 \|Y_n\|_{\mathrm{Nag},n}\le C_0\rho^{-n}n!.
\]
For a compact set $K\Subset D$, let
$\delta_K=\underset{{t\in K}}{\inf} d(t)>0$. We obtain the explicit interior bound
\begin{equation}\label{g:eq:interiorbound}
 \sup_{t\in K}\|Y_n(t)\|
 \le C_0(\rho\delta_K)^{-n}n!,\qquad \forall\, n\ge1.
\end{equation}
Since $U_n=Y_{n-1}$ for $n\ge2$, this bounds the original coefficients
by $M_K(A_K)^n n!$ after choosing
$A_K\ge\max\left\{1,(\rho\delta_K)^{-1}\right\}$ and increasing $M_K$ to
include the bounded terms $(U_0,U_1)$.

For a compact subset of a larger branch domain, cover it by finitely
many smaller discs compactly contained in discs of the type $D$.
The recursive solutions agree on overlaps. Taking the maximum of
the finitely many constants proves the compact-set statement.
For holomorphic parameter families, the implicit-function theorem,
the choice of discs and polydiscs, and the bounds $M>0$, $C>0$ and $B>0$ are uniform on sufficiently small parameter neighbourhoods; a finite cover gives
uniformity on compact regular parameter sets. This proves
\autoref{g:thm:main}.

\section{Borel summation of formal Hamiltonian solutions}\label{sec:borel}

The purpose of this section is to turn the formal solutions
$(\widehat q,\widehat p)$ of \autoref{sec:formal} into holomorphic
solutions of the six Hamiltonian systems. We first give one
resummation theorem (\autoref{b:thm:sum}), allowing polynomial, holomorphic, or already Borel-summable coefficients, and then apply it to the six equations.
The proof is given in \autoref{b:app:analyticproof}. It uses the
characteristic and convolution method developed for Painlev\'e I
in~\cite{AMNO2025}. \autoref{b:subsec:applications}
defines the time Stokes graphs and distinguishes two questions:
the choice of a summation phase for fixed monodromy parameters, and
the exceptional parameters for a prescribed phase. It gives universal
admissibility for Painlev\'{e} I, the exact exceptional rays for Painlev\'{e} II, and a real-analytic genericity theorem for Painlev\'{e} III--VI,
separately from the algebraic conditions on folds and endpoints.
The time-Stokes graph illustrations precede the chamber summation theorem, \autoref{b:thm:completed}.
\autoref{app:section3} verifies the hypotheses of the general
resummation theorem (\autoref{b:thm:sum}) for the six Painlev\'{e} systems.

\subsection{Time-action coordinates and normalized Painlev\'e equations}
Recall the notation of \autoref{sec:systems}:
\begin{equation}\label{b:eq:ham}
 U=(q,p)^{\mathsf T},\qquad
 \hbar\partial_tU=F(U,t;\hbar)=\mathbb J\nabla_UH(U,t,\hbar),\qquad
 \mathbb J=\begin{pmatrix}0&1\\-1&0\end{pmatrix}.
\end{equation}
On a regular critical branch $U_0$ of $H_0=H|_{\hbar=0}$, put
$\mathsf H_0=\underset{U}{\HH}\,H_0(U_0(t),t)$ and $\mathcal J=\mathbb J \mathsf H_0$, with
$\det \mathsf H_0\ne0$. \autoref{sec:formal} gives a unique formal
solution $\widehat U=\underset{n\geq 0}{\sum}U_n\hbar^n$ and, on every compact
subset $K\Subset V$ of a regular branch domain $V$, a bound
$\underset{K}{\sup}\|U_n\|\le C_K(A_K)^n n!$. Hence the shifted Borel transform
\begin{equation}\label{b:eq:borel}
 b(t,\xi):=\bigl(\B[\widehat U(t,\hbar)]\bigr)(\xi)
   =\sum_{n\ge0}U_{n+1}(t)\frac{\xi^n}{n!}
\end{equation}
also defined in \eqref{DefBorelTransform} is a jointly holomorphic germ at $\xi=0$. To take its Laplace transform, we still need continuation along a ray and an exponential growth bound there. The eigenvalues of $\mathcal J$ and the associated time-action are
\begin{equation}\label{b:eq:actions}
 \pm\kappa(t),\qquad \kappa^2=-\det \mathsf H_0,\qquad
 \lambda=\kappa(t)\,\dd t,\qquad z=\int\lambda.
\end{equation}
We work on a cover selecting $U_0$ and $\kappa$, and, when necessary,
on a further cover on which $z$ is single valued. The quadratic
differential
\begin{equation}\label{b:eq:quadratic}
 \varphi=\lambda^2=-\det \mathsf H_0(t)\,\dd t^2
\end{equation}
is independent of the sign of $\kappa$. It is the time-action,
distinct from the spatial-action, that enters the theorem below.

Fix a summation direction $\alpha\in\R/2\pi\mathbb Z$ and a
reference value $z_*\in\C$ of the chosen time-action coordinate $z$.
A \emph{time-action strip} is a holomorphic lift to the regular time
curve of a full strip
\begin{equation}\label{b:eq:strip}
 H_d(z_*):=\{z:\ |\operatorname{Im}(e^{-i\alpha}(z-z_*))|<d\} \quad \text{ with }\quad 
 d>0,
\end{equation}
with pullback $\lambda=\dd z$ and single-valued chosen data.
The value $z_*$ fixes the central line $z_*+e^{i\alpha}\R$ of the
strip. In the lifted time domain it may be written as $z_*=z(t_*)$
for a chosen regular reference point $t_*$ on the central trajectory.
It contains both complete translations $z\mapsto z\pm se^{i\alpha}$,
$s\ge0$, corresponding to the two eigenvalues. The time domains
provided by the theorem are unions of such lifted strips on which
the stated coefficient bounds hold. For the Hamiltonian equation, choose a holomorphic invertible
matrix $P$ satisfying $P^{-1}\mathcal JP=\kappa\Lambda$, where
$\Lambda:=\diag(1,-1)$. With $U=U_0+Pf$, the equation becomes
\begin{equation}\label{b:eq:normal}
 \hbar\partial_zf=\mathcal F(z,\hbar,f),\qquad
 \mathcal F=\kappa^{-1}P^{-1}F(U_0+Pf,t;\hbar)
       -\hbar P^{-1}(\partial_zU_0+(\partial_zP)f).
\end{equation}
For these Hamiltonians, $\mathcal F$ is holomorphic in $\hbar$ near
$0$, with $(z,f)$ held fixed. Its leading field
$\mathcal F_0(z,f):=\mathcal F(z,0,f)$ therefore satisfies
$\mathcal F_0(z,0)=0$ and $\partial_f\mathcal F_0(z,0)=\Lambda$.
Other holomorphic normalizations with these properties may also be
used. For the six Painlev\'e applications, we use the following
explicit normalization after eliminating the momentum.

\paragraph{The six normalized Painlev\'e fields.}
Set $v=\hbar\dot q$. The scalar equations in
\autoref{SectionHam} take the exact form
\begin{equation}\label{b:eq:scalarall}
 \hbar\dot q=v,\qquad
 \hbar\dot v=B_J^{\mathrm{sc}}(q,t)v^2+\hbar C_J^{\mathrm{sc}}(q,t)v+
 \Phi_J(q,t)+\hbar\Phi_{J,1}(q,t)+\hbar^2\Phi_{J,2}(q,t).
\end{equation}
Here $\Phi_J$ retains its definition as the leading scalar force
in \eqref{PhiJExpression}; $\Phi_{J,1}$ and $\Phi_{J,2}$ are its
explicit $\hbar$-correction coefficients. All remaining coefficients
are listed in \autoref{b:tab:scalarcoefficients}. The superscript
$\mathrm{sc}$ distinguishes these scalar coefficients from the
spectral-polynomial coefficients $B_J,C_J$ of
\eqref{w:eq:residualquadratics}.
The index $J$ labels the Painlev\'e equation; the second index of
$\Phi_{J,j}$ is the power of $\hbar$.

\begin{table}[H]\centering\small
\setlength{\tabcolsep}{4pt}
\renewcommand{\arraystretch}{1.9}
\begin{tabular}{|c|c|c|c|c|}
\hline
$J$ & $B_J^{\mathrm{sc}}(q,t)$ & $C_J^{\mathrm{sc}}(q,t)$ & $\Phi_{J,1}(q,t)$ & $\Phi_{J,2}(q,t)$\\
\hline
I & $0$ & $0$ & $0$ & $0$\\
\hline
II & $0$ & $0$ & $\frac{1}{2}$ & $0$\\
\hline
III & $\frac{1}{q}$ & $-\frac{1}{t}$ & $\frac{4}{t}$ & $0$\\
\hline
IV & $\frac{1}{2q}$ & $0$ & $2q$ & $0$\\
\hline
V & $\frac{1}{2q}+\frac{1}{q-1}$ & $-\frac{1}{t}$
 & $-\frac{q}{t}$ & $0$\\
\hline
VI & $\frac{1}{2}\left(\frac{1}{q}+\frac{1}{q-1}+\frac{1}{q-t}\right)$
 & $-\frac{1}{t}-\frac{1}{t-1}-\frac{1}{q-t}$
 & $-\frac{\theta_\infty q(q-1)(q-t)}{t^2(t-1)^2}$
 & $\begin{gathered}
 \frac{q(q-1)(q-t)}{2t^2(t-1)^2}\\[-2pt]
 {}+\frac{q(q-1)}{2t(t-1)(q-t)}
 \end{gathered}$\\[3pt]
\hline
\end{tabular}
\caption{Scalar coefficients determining the six normalized fields
$\mathcal F_J^{[\sigma]}$ in \eqref{b:eq:painlevefields}.}
\label{b:tab:scalarcoefficients}
\end{table}

Equation~\eqref{b:eq:scalarall} uses $(q,v)$ as dependent variables,
$t$ as the independent variable, and $\hbar$ as a parameter. We now
make an invertible change of variables to normalize the leading
linear part and prepare the uniform coefficient estimates.
Fix a lifted time-action strip and a leading branch $q_0$ satisfying
$\Phi_J(q_0,t)=0$. The function $\kappa$ is determined by
$\kappa^2=\partial_q\Phi_J(q_0,t)$, once a nonvanishing branch of
the square root is fixed. The time-action coordinate satisfies
$\dd z=\kappa\,\dd t$, so that $t=t(z)$ on the chosen lift and
$\partial_z=\frac{1}{\kappa}\partial_t$; $\hbar$ is unchanged.

We first choose a holomorphic nonvanishing scale $\sigma(z)$,
independent of $\hbar$, and then define
\[
 u=\frac{q-q_0}{\sigma},\qquad
 w=\frac{v}{\kappa\sigma},\qquad
 f_\pm^{[\sigma]}=\frac{u\pm w}{2},\qquad
 f^{[\sigma]}=(f_+^{[\sigma]},f_-^{[\sigma]})^{\mathsf T}.
\]
The superscript records the dependence of the normalized unknown
on this choice. The inverse transformations are
\[
 \begin{aligned}
 u&=f_+^{[\sigma]}+f_-^{[\sigma]},&
 w&=f_+^{[\sigma]}-f_-^{[\sigma]},\\
 q&=q_0+\sigma\bigl(f_+^{[\sigma]}+f_-^{[\sigma]}\bigr),&
 v&=\kappa\sigma\bigl(f_+^{[\sigma]}-f_-^{[\sigma]}\bigr).
 \end{aligned}
\]
Thus $(q,v)$, $(u,w)$ and $f^{[\sigma]}$ describe the same unknown
in different coordinates. The translation centres the leading
equilibrium $(q_0,0)$ at the origin, the time-action coordinate normalizes
the leading eigenvalues from $\pm\kappa$ to $\pm1$, and the variables
$f_\pm^{[\sigma]}$ diagonalize the leading linear part.

The scale $\sigma$ is a coordinate normalization, not an additional
equation parameter or an integration constant. It is chosen before
solving the normalized equation. Although any holomorphic
nonvanishing scale gives an invertible change of variables, we need
a choice for which the transformed coefficients are bounded on the
full time-action strip and holomorphic on one fixed ball in the normalized
unknown. The initial choices are collected in
\autoref{b:tab:normalizationscales}; their endpoint bounds and any
corrections needed to remove interior zeros or poles are established
in \autoref{b:app:coefficientcheck}.

\begin{table}[H]\centering\small
\renewcommand{\arraystretch}{1.65}
\begin{tabular}{|c|c|}
\hline
$J$ & Initial scale $\sigma^{\mathrm{init}}$\\
\hline
I & $q_0$\\
\hline
II & $\kappa$\\
\hline
III & $q_0$\\
\hline
IV & $q_0$\\
\hline
V & $\displaystyle\frac{q_0(q_0-1)}{q_0-c_*}$\\[3pt]
\hline
VI & $\displaystyle\frac{q_0(q_0-1)(q_0-t)}
                         {\mathsf c_{20}q_0^2+\mathsf c_{11}q_0t+\mathsf c_{10}q_0+\mathsf c_{01}t}$\\[3pt]
\hline
\end{tabular}
\caption{Initial normalization scales for the six Painlev\'e equations.
All functions are evaluated at $t=t(z)$. The holomorphic nonvanishing
scale $\sigma$ is obtained from these expressions, if necessary, by
the corrections described in \autoref{b:app:coefficientcheck}.}
\label{b:tab:normalizationscales}
\end{table}
For Painlev\'e V, $c_*$ avoids $\{0,1\}$ and the finite endpoint values
of $q_0$. For Painlev\'e VI, the constants satisfy $\mathsf c_{20}+\mathsf c_{11}+\mathsf c_{10}+\mathsf c_{01}=0$
and avoid the finitely many linear conditions that cancel a required
leading denominator at either endpoint. These constants only specify
the normalization.

For the chosen scale, the equation is
$\hbar\partial_z f^{[\sigma]}
=\mathcal F_J^{[\sigma]}(z,\hbar,f^{[\sigma]})$. Its components
can first be written using the abbreviations $u,w,q$ above:
\begin{align}
 &\mathcal F_{J,\pm}^{[\sigma]}(z,\hbar,f^{[\sigma]})
 =\pm f_\pm^{[\sigma]}
 -\frac{\hbar}{2}\left(\frac{q_{0,z}}{\sigma}
                         +(\log\sigma)_z u\right)\notag\\
 &\quad\pm\frac{1}{2}\left[
 \frac{\Phi_J(q,t)-\kappa^2\sigma u
       +\hbar\Phi_{J,1}(q,t)+\hbar^2\Phi_{J,2}(q,t)}
      {\kappa^2\sigma}
 +\sigma B_J^{\mathrm{sc}}(q,t)w^2
 +\hbar\left(\frac{C_J^{\mathrm{sc}}(q,t)}{\kappa}
                  -(\log(\kappa\sigma))_z\right)w
 \right].\label{b:eq:painlevefields}
\end{align}
Equivalently, substituting
$u=f_+^{[\sigma]}+f_-^{[\sigma]}$,
$w=f_+^{[\sigma]}-f_-^{[\sigma]}$ and, in particular,
$q=q_0+\sigma(f_+^{[\sigma]}+f_-^{[\sigma]})$ in every scalar
coefficient gives a formula involving only the normalized unknown:
\begin{align}
 &\mathcal F_{J,\pm}^{[\sigma]}(z,\hbar,f^{[\sigma]})
 =\pm f_\pm^{[\sigma]}
 -\frac{\hbar}{2}\left[\frac{q_{0,z}}{\sigma}
       +(\log\sigma)_z(f_+^{[\sigma]}+f_-^{[\sigma]})\right]
 \pm\frac{\Phi_J\bigl(q_0+\sigma(f_+^{[\sigma]}+f_-^{[\sigma]}),t\bigr)
          -\kappa^2\sigma(f_+^{[\sigma]}+f_-^{[\sigma]})}
                    {2\kappa^2\sigma}\notag\\
 &\quad\pm\frac{\sigma}{2}
 B_J^{\mathrm{sc}}\bigl(q_0+\sigma(f_+^{[\sigma]}+f_-^{[\sigma]}),t\bigr)
                 (f_+^{[\sigma]}-f_-^{[\sigma]})^2
 \pm\frac{\hbar}{2\kappa^2\sigma}
 \Phi_{J,1}\bigl(q_0+\sigma(f_+^{[\sigma]}+f_-^{[\sigma]}),t\bigr)\notag\\
 &\quad\pm\frac{\hbar}{2}
 \left[\frac{C_J^{\mathrm{sc}}\bigl(q_0+\sigma(f_+^{[\sigma]}+f_-^{[\sigma]}),t\bigr)}{\kappa}
       -(\log(\kappa\sigma))_z\right]
                 (f_+^{[\sigma]}-f_-^{[\sigma]})\pm\frac{\hbar^2}{2\kappa^2\sigma}
 \Phi_{J,2}\bigl(q_0+\sigma(f_+^{[\sigma]}+f_-^{[\sigma]}),t\bigr).
 \label{b:eq:painlevefields-f}
\end{align}
Here $q_0=q_0(t(z))$, $\kappa=\kappa(t(z))$, $t=t(z)$ and
$\sigma=\sigma(z)$ are known functions of $z$, independent of
$\hbar$. $q_{0,z}$ and the logarithmic derivatives are also prescribed.
Since $\Phi_J(q_0,t)=0$ and
$\partial_q\Phi_J(q_0,t)=\kappa^2$, the field satisfies
$\mathcal F_J^{[\sigma]}(z,0,0)=0$ and
$\partial_f\mathcal F_J^{[\sigma]}(z,0,0)=\diag(1,-1)$.
Its explicit dependence on $\hbar$ is polynomial of degree at most
one for Painlev\'e I--V and at most two for Painlev\'e VI. Changing the scale $\sigma(z)$ changes the normalized unknown and its equation.
For two suitable choices representing the same $(q,v)$, one has
$f^{[\widetilde\sigma]}=\frac{\sigma}{\widetilde\sigma}f^{[\sigma]}$.
Applied to the uniquely determined formal solution, this identity
persists under directional Borel summation on common summation
domains, since the factor is holomorphic and independent of $\hbar$.
Thus the reconstructed $(q,v)$ do not depend on the normalization (see \autoref{b:app:sumconclusion}).

\subsection{A general Borel summation theorem}
In the following theorem, $z$ is an abstract normalized coordinate.
It will be a time-action coordinate in the Hamiltonian application
and in the moving nodal construction, and a spatial-action
coordinate in the spatial WKB application. Accordingly, the
theorem uses the neutral term \emph{complete coordinate strip}.
\begin{theorem}[Borel summation on complete coordinate strips]
\label{b:thm:sum}
Let $m\ge1$ be an integer, fix a direction
$\alpha\in\R/2\pi\mathbb Z$, a reference coordinate value $z_*\in\C$,
and $d>0$, and let $H_d(z_*)$ be the complete strip defined
in~\eqref{b:eq:strip}, centred on $z_*+e^{i\alpha}\R$.
Consider
\begin{equation}\label{dff}
   \hbar\partial_zf=\mathcal F(z,\hbar,f),\qquad f\in\C^m,  
\end{equation}
where $\C^m$ is equipped with the maximum norm.
Assume either of the following uniform coefficient hypotheses on
the explicit dependence of $\mathcal F$ on the independent parameter
$\hbar$. Each hypothesis also defines the leading field
$\mathcal F_0(z,f)$.

\begin{enumerate}
\item[(A)] \emph{Holomorphic coefficients.}
The field $\mathcal F$ is bounded and jointly holomorphic on $H_d(z_*)\times\{|\hbar|<r\}\times\{\|f\|<\rho\}$
for some $r>0$, $\rho>0$, including at $\hbar=0$.
Thus, with $(z,f)$ held fixed, $\mathcal F$ has a convergent
Taylor expansion
\[
 \mathcal F(z,\hbar,f)
 =\sum_{k\ge0}\mathcal F_k(z,f)\hbar^k \,\text{ and we define }
 \mathcal F_0(z,f):=\mathcal F(z,0,f).
\]
In particular, a finite polynomial in $(\hbar,f)$ with bounded
holomorphic coefficients on the full strip qualifies.

\item[(S)] \emph{Borel-summable coefficients.}
Write $\mathcal F(z,\hbar,f)
 =\underset{\beta\in\mathbb N^m}{\sum}c_\beta(z,\hbar)f^\beta$. Each $c_\beta$ is the direction-$\alpha$ Borel sum of a formal series $\widehat c_\beta(z,\hbar)
 =\underset{k\geq 0}{\sum}c_{\beta,k}(z)\hbar^k$.
Assume that there exist $\rho>0$, $\delta_0>0$, $C>0$ and $c>0$, independent of
$\beta$, with the following properties.
The constant terms $c_{\beta,0}$ are holomorphic on $H_d(z_*)$,
and the shifted Borel transforms $\B[\widehat c_\beta]$ extend
jointly holomorphically to
$H_d(z_*)\times\Xi_{\alpha,\delta_0}$, where
\[
 \Xi_{\alpha,\delta}
 :=\left\{\xi\in\C:
 \operatorname{dist}\bigl(\xi,e^{i\alpha}\R_{\ge0}\bigr)<\delta
 \right\}
\]
is the open $\delta$-neighbourhood of the ray
$e^{i\alpha}\R_{\ge0}$.
On these domains, they satisfy the uniform bounds
\begin{equation}\label{b:eq:coefficientbounds}
 \|c_{\beta,0}(z)\|\le C\rho^{-|\beta|},
 \qquad
 \|\B[\widehat c_\beta(z,\cdot)](\xi)\|
 \le C\rho^{-|\beta|}e^{c|\xi|}.
\end{equation}
Moreover, for some $R_0>0$ with $R_0^{-1}>c$, the exact
coefficients satisfy
\[
 c_\beta(z,\hbar)
 =c_{\beta,0}(z)
 +\int_0^{e^{i\alpha}\infty}
 e^{-\frac{\xi}{\hbar}}\B[\widehat c_\beta(z,\cdot)](\xi)\,\dd\xi,
 \qquad
 \forall\, (z,\hbar)\in H_d(z_*)\times S_{\alpha,R_0},
\]
where $S_{\alpha,R_0}$ is a Borel disk:
\[
 S_{\alpha,R_0}
 :=\left\{\hbar\ne0:
 \operatorname{Re}\left(\frac{e^{i\alpha}}{\hbar}\right)
 >R_0^{-1}\right\}.
\]
We define $\mathcal F_0(z,f)
 :=\underset{\beta\in\mathbb N^m}{\sum}c_{\beta,0}(z)f^\beta$.
Here $\mathcal F_0$ is the coefficient of $\hbar^0$ in the
formal expansion. A holomorphic extension of $\mathcal F$
across $\hbar=0$ is not required in case~(S).
The formal equation is understood by replacing each $c_\beta$
with its formal expansion $\widehat c_\beta$.
\end{enumerate}

In either case, assume that, for all $z\in H_d(z_*)$,
\[
 \mathcal F_0(z,0)=0,
 \qquad
 \partial_f\mathcal F_0(z,0)=\Lambda
 =\diag(\varepsilon_1,\ldots,\varepsilon_m) \text{ with some } 
 \varepsilon_j\in\{1,-1\}.
\]
Then the equation \eqref{dff} admits a unique formal solution with zero
constant term,
\[
 \widehat f(z,\hbar)=\sum_{n\ge1}f_n(z)\hbar^n,
\]
where each coefficient $f_n:H_d(z_*)\to\C^m$ is holomorphic.
Moreover, for every $0<d'<d$, this solution is uniformly Borel summable
in direction $\alpha$ on $H_{d'}(z_*)$.
More precisely, there exist $\delta>0$, $M>0$, $c_1>0$, $A>0$, $R>0$, all possibly depending on $d'$, such that:
\begin{enumerate}
\item
The shifted Borel transform $\widetilde f=\B[\widehat f]$ continues
jointly holomorphically to
$H_{d'}(z_*)\times\Xi_{\alpha,\delta}$ and satisfies
$\|\widetilde f(z,\xi)\|\le Me^{c_1|\xi|}$
throughout this domain.

\item
The Laplace integral
\[
 f_\alpha(z,\hbar)
 =\int_0^{e^{i\alpha}\infty}
 e^{-\frac{\xi}{\hbar}}\widetilde f(z,\xi)\,\dd\xi,
 \qquad
 \hbar\in S_{\alpha,R}
 :=\left\{\hbar\ne0:
 \operatorname{Re}\left(\frac{e^{i\alpha}}{\hbar}\right)
 >R^{-1}\right\},
\]
is holomorphic on $H_{d'}(z_*)\times S_{\alpha,R}$ and solves \eqref{dff}.
The constant $R$ is chosen so that $R^{-1}>c_1$,
with $R<r$ in case~(A) and $R\le R_0$ in case~(S).

\item
For every $N\ge1$ and every $\hbar\in S_{\alpha,R}$,
\[
 \sup_{z\in H_{d'}(z_*)}
 \left\|
 f_\alpha(z,\hbar)
 -\sum_{n=1}^{N-1}f_n(z)\hbar^n
 \right\|
 \le MA^NN!|\hbar|^N.
\]
Among holomorphic functions on
$H_{d'}(z_*)\times S_{\alpha,R}$, these factorial remainder
estimates on the whole Borel disk uniquely specify the sum,
by the Nevanlinna--Sokal theorem~\cite{Sokal1980}.
\end{enumerate}

All conclusions are uniform on smaller spectator-parameter domains
when the strips and the hypotheses are uniform there.
Summability and factorial remainder bounds are preserved, locally
in the original variables, by substitutions holomorphic near the
leading values and $\hbar=0$.
Sums obtained on overlapping strips agree wherever they represent
the same formal branch and direction.
\end{theorem}

\begin{proof}The proof of the theorem, including the analytic
closure properties used there, is in \autoref{b:app:analyticproof}.
\end{proof}

The holomorphic-coefficient case~(A) is applied in
\autoref{b:thm:completed} to establish directional Borel
summability of the formal Hamiltonian solutions for the
six Painlev\'e equations on admissible time domains.

The scalar case $m=1$, with $\Lambda=\pm1$ and hypothesis~(S),
is applied in \autoref{sec:exact} to the Riccati equations
for the projective ratios of the WKB columns. It supplies
the summation step in the proofs of
\autoref{thm:spatial} (sectorial exact WKB matrices) and
\autoref{m:thm:node} (summation through an ordinary node).

\subsection{Time-Stokes graphs and admissibility}
\label{b:subsec:applications}
The purpose of the time-Stokes geometry is to identify domains on
which \autoref{b:thm:sum} applies to the explicit fields
\eqref{b:eq:painlevefields}. \autoref{b:thm:sum} requires complete time-action
strips $H_d(z_*)$ as in \eqref{b:eq:strip}, stable under both
translations $z\mapsto z\pm se^{i\alpha}$, $s\ge0$, corresponding
to the leading eigenvalues $\pm1$. We must therefore determine
where the local time-action coordinate extends to such strips.
For the six Painlev\'{e} systems, under the regularity and endpoint conditions
used below, admissibility of the time-Stokes graph supplies a
sufficient geometric condition: each time-action chamber can be
covered by lifted complete time-action strips, as proved in
\autoref{b:app:stripgeometry}. The uniform coefficient bounds on
these strips are the remaining analytic requirement, verified in
\autoref{b:app:coefficientcheck}.

For Painlev\'e II--VI, the time Stokes graph depends on the
monodromy parameters as well as on the direction $\alpha$. We first
define its vertices, its Stokes lines, and admissibility. Three
propositions then give the explicit answer for Painlev\'{e} I and II, generic
admissibility for Painlev\'{e} III--VI at any prescribed direction, and the
existence of an admissible direction for fixed parameters. We finally
apply \autoref{b:thm:sum} on the resulting chambers, extending the
Painlev\'e I construction of \cite{AMNO2025,AMNO2026}. Failure of the
graph condition means that this global chamber argument does not
apply; it does not by itself imply failure of Borel summability.
Here ``monodromy parameters'' means the constants $\theta_j$ in
the Hamiltonians, rather than the full Stokes and connection data
of an exact solution. They remain fixed as $\hbar\to0$.

\subsubsection{Definition of the time-Stokes graph}
\label{b:subsub:graph}
\label{b:par:leadingcurve}
Let $\mathcal C_J$ be the compact normalization of the reduced
leading curve $\Phi_J(q,t)=0$, formed from its locus in $\Omega_J$.
At a degenerate parameter value we retain only curve components
on which the time-action differential is not identically zero.
The time projection is $\pi_J:\mathcal C_J\to\left(\mathbb P^1\right)_t$.
On a Painlev\'e branch domain set
$U_0=(q_0,p_*^J(q_0,t))^T$. By \autoref{g:lem:elimination},
\begin{equation}\label{b:eq:Delta}
 \Delta_J(t):=-\det\HH H_{J,0}(U_0(t),t)
 =\partial_q\Phi_J(q_0(t),t),\qquad
 \lambda_J=\sqrt{\Delta_J(t)}\,\dd t,\qquad
 \varphi_J=\lambda_J^2.
\end{equation}
The $q$-derivative is taken at fixed $t$ before restriction to the
leading curve. The forces in \eqref{PhiJExpression} therefore determine all six
time-action differentials. The sufficient parameter conditions for
chamber summation are stated in \autoref{b:def:generic}.
Let $\Sigma_J$ denote the normalized square-root cover carrying the
single-valued one-form $\lambda_J$; its primitive $z_J=\int\lambda_J$
may require a further time-action cover.

For fixed monodromy parameters and $\alpha$, the differential
$e^{-2i\alpha}\varphi_J$ determines one graph on $\mathcal C_J$.
The variable $t$ runs along this graph: selecting a regular time
and a leading branch marks a point on it.
All incidences below are on the normalized leading curve, not
on the superposed projection to the $t$-plane.

\begin{definition}[Time Stokes graph and admissibility]
\label{b:def:chambers}
Fix the monodromy parameters and a direction
$\alpha\in\R/2\pi\mathbb Z$. Recall that the time-action is a local primitive
$z_J(t)=\int^t\lambda_J=\int^t\sqrt{\Delta_J(s)}\,\dd s$,
with the leading branch and square root fixed.
\begin{enumerate}
\item \emph{Vertices.}
The vertices are the zeros and poles of $\varphi_J$ on
$\mathcal C_J$, together with the points added when compactifying the leading
curve in $\Omega_J$. We denote their set by $\mathcal V_J$.
Their projections are the vertices in the compactified $t$-plane;
in particular, vertices over $t=\infty$ are included. Away from
the chart punctures, the critical times $t_c$ are determined by
\[
 \Phi_J(q_c,t_c)=0,\qquad \partial_q\Phi_J(q_c,t_c)=0.
\]
No simplicity or nondegeneracy assumption is imposed on these
vertices. A vertex is called a \emph{critical endpoint} if the
time-action $\int\lambda_J$ has a finite limit there; their set is
$\mathcal C_J^{\mathrm{fin}}$. The remaining vertices are
\emph{infinite-time-action pole ends}. Here finite time-action does not
mean finite $t$.

\item \emph{Stokes lines.}
For each critical endpoint $c\in\mathcal C_J^{\mathrm{fin}}$,
a time Stokes line issuing from $c$ is the maximal continuation
through regular points of an arc $\gamma$ satisfying
\begin{align}
 \omega_{c,\gamma}(t)&:=\int_{c,\gamma}^{t}
       \sqrt{\Delta_J(s)}\,\dd s,
       \qquad \omega_{c,\gamma}(c)=0,
       \label{b:eq:singulant}\\
 \operatorname{Im}\bigl(e^{-i\alpha}\omega_{c,\gamma}(t)\bigr)&=0.
       \label{b:eq:stokes}
\end{align}
The leading branch and square root are continued along the arc
$\gamma$: only arcs issuing from $c$ are included. We denote by $\mathcal G_{J,\alpha}$ the collection of these time Stokes lines.
\item \emph{Time-Stokes graph.} We define the time-Stokes graph $\mathscr S_{J,\alpha}$ as 
\begin{equation}\label{b:eq:allStokes}
 \mathscr S_{J,\alpha}
 =\mathcal V_J\cup
   \bigcup_{\Gamma\in\mathcal G_{J,\alpha}}\Gamma.
\end{equation}
Its drawing in the $t$-plane is its projection by $\pi_J$.
Incidences are understood on $\mathcal C_J$: a projected crossing
of different sheets is not a connection.

\item \emph{Admissibility.}
The time-Stokes graph $\mathscr S_{J,\alpha}$ is \emph{admissible in direction $\alpha$} if no Stokes line joins two distinct critical endpoints and no
Stokes line returns to its initial critical endpoint. These
forbidden configurations are called a \emph{saddle connection}
and a \emph{saddle loop}, respectively. Equivalently, we say that the graph
is \emph{saddle-free} when it is admissible. Lines ending at infinite-time-action poles are allowed.

\item \emph{Time-action chambers.} Assume that $\mathscr S_{J,\alpha}$ is admissible. A \emph{time-action chamber}, or \emph{regular time-Stokes region},
is a connected component of $\operatorname{Int}_{\mathcal C_J}
 \bigl(\mathcal C_J\setminus\mathscr S_{J,\alpha}\bigr)$.
Chambers are defined on the normalized leading curve
$\mathcal C_J$: their projections to the $t$-plane are understood
with the leading branch retained.
\end{enumerate}
\end{definition}

The time-action differentials $\varphi_J$ are defined by
\eqref{b:eq:Delta} from the six explicit leading forces $\Phi_J$
listed in \eqref{PhiJExpression}. The following sketches illustrate
the two trajectory configurations excluded by admissibility.

\begin{figure}[H]
\centering
\includegraphics[width=\textwidth]{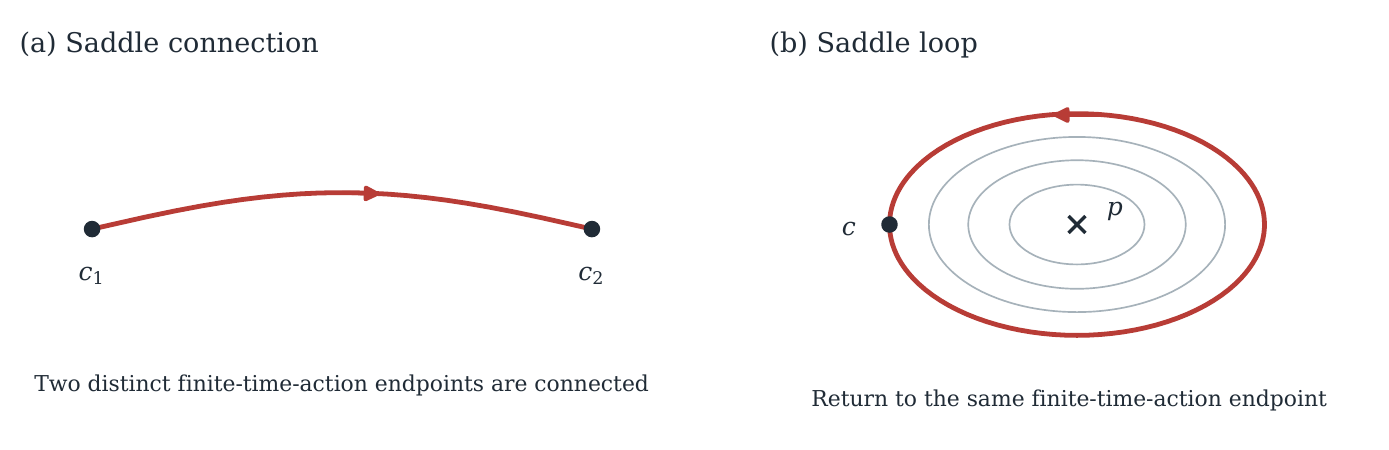}
\caption{Two configurations forbidden by \autoref{b:def:chambers}:
(a) a saddle connection between distinct finite-time-action endpoints;
(b) a saddle loop returning to its initial endpoint, here bounding
closed trajectories around an infinite-time-action pole $p$.
The differentials $\varphi_J$ are determined by \eqref{b:eq:Delta}
and the six leading forces in \eqref{PhiJExpression} and their
infinite-time-action endpoint balances are listed in
\autoref{b:tab:endpointbounds}.
Concrete Painlev\'e II examples are given in
\autoref{fig:timeI-II-overview}(c)--(d): for $\theta\ne0$, the
inadmissible phases satisfy
$\alpha\equiv\arg\theta+\frac{\pi}{2}\pmod\pi$, by
\eqref{b:eq:PIIadmissiblephase} and panel (d) exhibits saddle connections.}
\label{fig:time-trajectory-obstructions}
\end{figure}

The finite-time-action qualification is needed only to make the
normalization $\omega_{c,\gamma}(c)=0$ meaningful. It includes
every zero, every simple pole of $\varphi_J$, and every marked
puncture where $\varphi_J$ is holomorphic. At a double or
higher-order pole of $\varphi_J$, the time-action diverges: such a pole is still a
vertex, but cannot serve as the base point of this integral. A regular trajectory satisfies
\begin{equation}\label{b:eq:trajectory}
 \operatorname{Im}\left(e^{-i\alpha}z_J\right)=\text{constant}.
\end{equation}
For a Stokes line issuing from $c$, the normalization
$\omega_{c,\gamma}(c)=0$ fixes this constant.

\subsubsection{Time-admissibility for Painlev\'e I and II}
\begin{figure}[H]
\centering
\includegraphics[width=\textwidth]{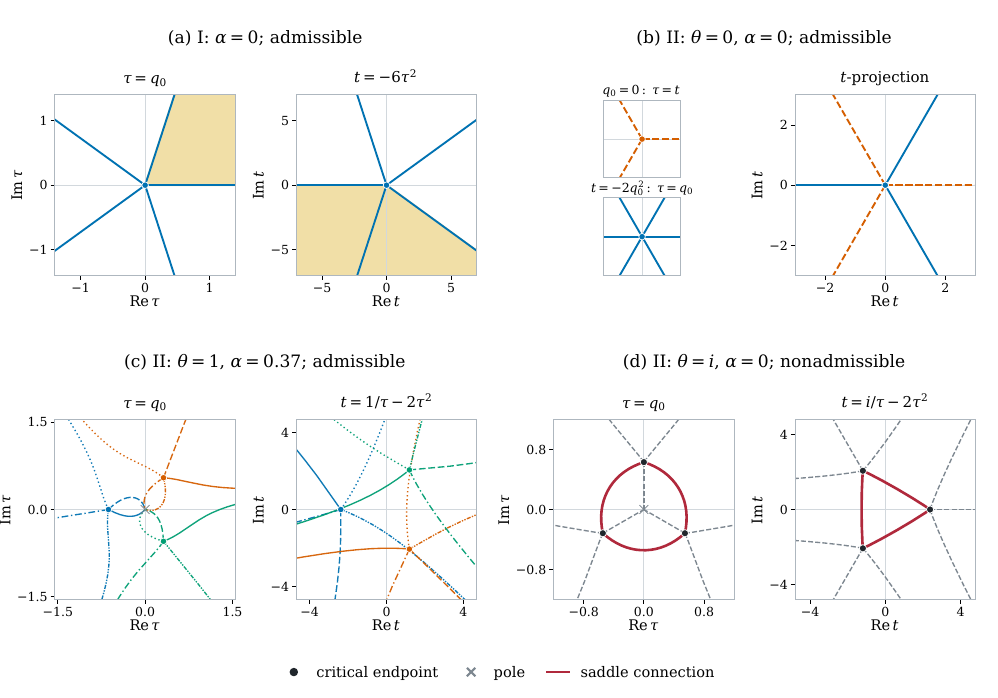}
\caption{Time-Stokes graphs for Painlev\'e I and II, with paired views
on the leading curve and in the $t$-plane. The parameters and directions
are indicated above each pair. In (a), shading follows one chamber under
$t=-6\tau^2$. A similar picture can be found in \cite{AMNO2025}. In (b), the two normalized components are drawn separately
on the left: orange dashed rays belong to $q_0=0$, blue solid rays to
$t=-2q_0^2$. In (c), colours distinguish the three folds and follow the
same trajectories in both panels. In (d), the three red saddle connections
make the graph nonadmissible.}
\label{fig:timeI-II-overview}
\label{fig:chamberI}\label{fig:chamberII}\label{fig:PIIexceptional}
\end{figure}

\begin{proposition}[Admissibility of the time-Stokes graph for Painlev\'{e} I]\label{PropAdminP1} For Painlev\'e I there is no monodromy parameter and thus for each fixed direction $\alpha$, there is only one time-Stokes graph. It is admissible for every direction $\alpha$.
\end{proposition}
\begin{proof}We refer to \cite{AMNO2025} for the proof. A picture of the time-Stokes graph is also given in \autoref{fig:chamberI}(a).
\end{proof}
    
\begin{proposition}[Admissibility of the time-Stokes graph for Painlev\'{e} II]
\label{b:prop:PIIclassification}
For $\theta\ne0$, the time Stokes graph
is admissible exactly when
\begin{equation}\label{b:eq:PIIadmissiblephase}
 \operatorname{Re}\left(e^{-i\alpha}\theta\right)\ne0
 \quad\Longleftrightarrow\quad
 \alpha\not\equiv\arg\theta+\frac{\pi}{2}\pmod\pi.
\end{equation}
Thus the nonadmissible parameters at fixed $\alpha$ are precisely
the two rays
\begin{equation}\label{b:eq:PIIbadparameters}
 \mathcal E_{\mathrm{II},\alpha}
 =\left\{r e^{i\left(\alpha+\frac{\pi}{2}\right)}:r>0\right\}
  \cup\left\{r e^{i\left(\alpha-\frac{\pi}{2}\right)}:r>0\right\}
 =i e^{i\alpha}(\R\setminus\{0\}).
\end{equation}
For $\theta=0$, the time Stokes graph on the normalized reduced
leading curve is admissible for every direction $\alpha$.
\end{proposition}
\begin{proof}
First let $\theta\ne0$. The leading equation
$\Phi_{\mathrm{II}}(q,t)=2q^3+tq-\theta=0$ is parametrized by
$\tau=q_0$, with
\[
 t=\frac{\theta}{\tau}-2\tau^2,\qquad
 \Delta_{\mathrm{II}}=6\tau^2+t=\frac{4\tau^3+\theta}{\tau},
 \qquad
 \varphi_{\mathrm{II}}
 =\frac{(4\tau^3+\theta)^3}{\tau^5}\,\dd\tau^2.
\]
The square root needed for the time-action is
$\sqrt{\Delta_{\mathrm{II}}}$. To make it single valued, pass
from the $\tau$-sphere to the normalized double cover
$\Sigma_{\mathrm{II}}$ defined by
\[
 w^2=4+\frac{\theta}{\tau^3},\qquad
 \sqrt{\Delta_{\mathrm{II}}}=\tau w.
\]
Since $\dd t=-\tau w^2\,\dd\tau$, the time-action differential on
this cover is
\[
 \lambda_{\mathrm{II}}=\sqrt{\Delta_{\mathrm{II}}}\,\dd t
 =-\tau^2w^3\,\dd\tau
 =\theta\frac{2w^4}{3(w^2-4)^2}\,\dd w.
\]
Thus a local primitive of $\lambda_{\mathrm{II}}$ is
\[
 z_{\mathrm{II}}=\theta F(w),\qquad
 F(w)=\frac{2}{3}w-\frac{4w}{3(w^2-4)}
             +\log\frac{2-w}{2+w},\qquad
 \partial_wF(w)=\frac{2w^4}{3(w^2-4)^2}.
\]
In particular, $\dd z_{\mathrm{II}}=\lambda_{\mathrm{II}}$;
we are integrating the time-action differential, not the leading
force $\Phi_{\mathrm{II}}$.

The three folds are the critical points of the time projection:
\[
 \frac{\dd t}{\dd\tau}=0
 \quad\Longleftrightarrow\quad
 \tau_j^3=-\frac{\theta}{4},\qquad t_j=-6\tau_j^2.
\]
They are distinct points, each with a unique lift $c_j$ to
$\Sigma_{\mathrm{II}}$, and $w(c_j)=0$ for all three. The
function $w$ therefore does not distinguish these points; it is
not a global coordinate on the cover.

Consider a path $\gamma$ between two such lifts, possibly the
same one, avoiding the poles. Normalize the logarithm in $F$
to zero at the starting point and continue it along $\gamma$.
At both endpoints the rational part of $F$ vanishes and
$\frac{2-w}{2+w}=1$. The continued logarithm at the endpoint can
nevertheless equal $2\pi i n$, where $n\in\mathbb Z$ records
its winding along the path. Consequently
\begin{equation}\label{b:eq:PIIrelativeactions}
 Z_\gamma:=\int_\gamma\lambda_{\mathrm{II}}
          =2\pi i n\theta,\qquad n\in\mathbb Z.
\end{equation}
If $\gamma$ is a lifted saddle connection or saddle loop, orient
it so that $e^{-i\alpha}\lambda_{\mathrm{II}}$ is positive along
its regular part. Its time-action is then $Z_\gamma=e^{i\alpha}L$,
where $L=\int_\gamma|\lambda_{\mathrm{II}}|>0$ is its time-action
length. Thus $n\ne0$ and
\[
 0=\operatorname{Im}(e^{-i\alpha}Z_\gamma)
   =2\pi n\operatorname{Re}(e^{-i\alpha}\theta).
\]
This proves admissibility when
$\operatorname{Re}(e^{-i\alpha}\theta)\ne0$ because such $\gamma$ cannot exist.

Conversely, suppose $e^{-i\alpha}\theta=i\beta$ with
$\beta\in\R\setminus\{0\}$. Although $F$ is multivalued, the
function
\[
 H=\operatorname{Re}F(w)
 =\operatorname{Re}\left(\frac{2}{3}w-\frac{4w}{3(w^2-4)}\right)
   +\log\left|\frac{2-w}{2+w}\right|
\]
is single valued and harmonic away from the poles. It vanishes
at every $c_j$, and
$\operatorname{Im}(e^{-i\alpha}z_{\mathrm{II}})=\beta H$.
Hence the arcs of $H=0$ issuing from the folds are precisely
their phase-$\alpha$ Stokes lines on the cover. Here is the count on this one level set. Near each $c_j$, $w$
is a local coordinate and the branch with $F(0)=0$ satisfies
$F(w)=\frac{w^5}{120}+O\left(w^7\right)$. The level $H=0$ therefore has ten
incident half-arcs, giving $3\times10=30$ at the three folds.
The quadratic differential $\varphi_{\mathrm{II}}$ has poles
of orders five and eight at $\tau=0$ and $\tau=\infty$.
The double cover is ramified over $0$ and unramified over
$\infty$, so $\lambda_{\mathrm{II}}$ has three poles of order
four: one over $0$ and two over $\infty$. At each, a local
primitive has leading term $a s^{-3}$, $a\ne0$, so $H=0$ has
six ends, giving only $3\times6=18$ pole ends.

After small pole disks are removed, $H=0$ is a compact finite
graph: locally it is a regular arc or one of the finite stars
just described. A branch issuing from a fold must therefore
reach a fold or a pole end; it cannot merge into a regular
closed component or accumulate on another arc. If no two fold
half-arcs were joined, all thirty would have to reach distinct
pole ends, of which there are only eighteen. Thus a fold-to-fold
trajectory exists, possibly returning to its initial fold.
Its projection to the leading curve is a saddle connection or
saddle loop, proving nonadmissibility. 

Finally, suppose $\theta=0$. The reduced leading curve is $q(2q^2+t)=0$,
whose normalization separates the two components $q=0$ and
$t=-2q^2$. Since $\Delta_{\mathrm{II}}=6q^2+t$, their
time-actions are, up to sign and additive constant,
\[
 q=0:\quad z=\frac{2}{3} t^{\frac{3}{2}},
 \qquad
 t=-2q^2:\quad z=-\frac{8}{3} q^3.
\]
Normalizing these time-actions to vanish at $t=0$, the condition
$\operatorname{Im}(e^{-i\alpha}z)=0$ gives the following six
Stokes rays in the $t$-plane:
\[
 t=r\exp\!\left(i\left(\frac{2\alpha}{3}+\frac{k\pi}{3}\right)\right),
 \qquad r\ge0,\qquad k\in \llbracket 0, 5\rrbracket.
\]
The even values of $k$ come from the component $q=0$, and the
odd values from $t=-2q^2$; each component therefore contributes
three projected rays.
On the first component, passing to the square-root cover
$t=u^2$ gives the single-valued primitive $z=\frac{2}{3}u^3$;
on the second component, the displayed primitive is already
single valued. Each component has only one finite-time-action
critical endpoint, lying over $t=0$, so no Stokes line can
join two distinct critical endpoints. A saddle loop would
have zero time-action because the primitive is single valued,
whereas an oriented nonconstant Stokes segment has time-action
$e^{i\alpha}L$ with $L>0$. Thus no saddle loop exists either.
The graph is therefore admissible for every direction $\alpha$.
\end{proof}

Note also that the criterion of \autoref{b:prop:PIIclassification} agrees with \cite[Section~3.3]{IwakiSegments} (where $c$ corresponds to $-\theta$ in our notation). We can illustrate the admissibility results for the Painlev\'{e} I and II cases with the following picture.

\subsubsection{Generic time-admissibility for Painlev\'{e} III--VI}
\label{b:subsub:parameterwalls}
For $J\in\{\mathrm{II},\ldots,\mathrm{VI}\}$ write
$\boldsymbol\theta\in\C^{n_J}$, with
$(n_{\mathrm{II}},n_{\mathrm{III}},n_{\mathrm{IV}},n_{\mathrm V},n_{\mathrm{VI}})
=(1,2,2,3,4)$ so that $n_J$ gives the dimension of the space of monodromy parameters. The following result concerns geometric
admissibility as the monodromy parameters vary.

\begin{proposition}[Generic time-admissibility at a fixed phase]
\label{b:prop:parameterwalls}
Fix $\alpha\in\R/2\pi\mathbb Z$ and
$J\in\{\mathrm{II},\ldots,\mathrm{VI}\}$.
For almost every $\boldsymbol\theta\in\C^{n_J}$, the time-Stokes
graph is defined and admissible in direction $\alpha$.
More precisely, the exceptional monodromy parameters for which the time-Stokes graph is nonadmissible are contained in a
countable union of smooth real-analytic submanifolds of positive
codimension in $\C^{n_J}$. This union has Lebesgue measure zero,
empty interior, and Hausdorff dimension at most $2n_J-1$.
\end{proposition}
\begin{proof}
The leading curves and their time-action differentials depend
algebraically on the monodromy parameters. After omitting a proper complex
algebraic subset, their normalized compactifications and square-root
covers form smooth holomorphic families, with marked points of
constant local type. Indeed, normalize the generic fibers and extend
their equations, maps, and marked divisors over a nonempty
Zariski-open subset of parameter space.

On a sufficiently small simply connected chart
$U$ in this open set, let $\mathcal P$ be the
poles of $\lambda_J$ on its square-root cover $\Sigma_J$, and let
$\mathcal A$ be the lifts of the critical endpoints. Transport the
countable group
$\Gamma_J=H_1(\Sigma_J\setminus\mathcal P,\mathcal A;\mathbb Z)$
over $U$. The relative time-actions
$Z_\gamma(\boldsymbol\theta)=\int_\gamma\lambda_J$ are holomorphic.
A saddle connection or saddle loop has, after orientation,
$Z_\gamma=e^{i\alpha}L$ with $L>0$. Thus, writing
$\mathcal E_{J,\alpha}$ for the parameters giving a nonadmissible graph,
\begin{equation}\label{b:eq:parameterwalls}
\mathcal E_{J,\alpha}\cap U
 \subseteq\bigcup_{\gamma\in\Gamma_J}W_{\gamma,\alpha},\qquad
 W_{\gamma,\alpha}
 :=\{\boldsymbol\theta\in U:Z_\gamma\ne0,\quad
            \operatorname{Im}(e^{-i\alpha}Z_\gamma)=0\}.
\end{equation}
For $s$ near $1$, replace $\boldsymbol\theta$ by
$s\boldsymbol\theta$ and use the following coordinate changes,
with fractional powers continued from $s=1$:
\begin{table}[H]\centering
\[
\begin{array}{|c|c|c|c|c|c|}\hline
 J&\mathrm{II}&\mathrm{III}&\mathrm{IV}&\mathrm V&\mathrm{VI}\\\hline
 T_s(q,t)&(s^{\frac{1}{3}}q,s^{\frac{2}{3}}t)&(q,st)&
 (s^{\frac{1}{2}}q,s^{\frac{1}{2}}t)&(q,st)&(q,t)\\\hline
\end{array}
\]
\caption{Coordinate changes accompanying the monodromy scaling $\boldsymbol\theta\mapsto s\boldsymbol\theta$.}
\label{b:tab:parameterscaling}
\end{table}
Direct substitution in~\eqref{PhiJExpression}, followed by
differentiation in $q$ at fixed $t$, gives
$T_s^*\varphi_{J,s\boldsymbol\theta}=s^2\varphi_{J,\boldsymbol\theta}$.
Continuing the square root and the relative class therefore gives
$Z_{\gamma_s}(s\boldsymbol\theta)=sZ_\gamma(\boldsymbol\theta)$.
At an aligned nonzero period, taking $s=e^{i\varepsilon}$ yields
\[
 \left.\frac{\dd}{\dd\varepsilon}\right|_{\varepsilon=0}
 \operatorname{Im}\bigl(e^{-i\alpha}e^{i\varepsilon}Z_\gamma\bigr)
 =\operatorname{Re}(e^{-i\alpha}Z_\gamma)\ne0.
\]
Hence every nonempty $W_{\gamma,\alpha}$ is a smooth real-analytic
hypersurface. A countable collection of charts suffices to cover
the open monodromy parameter set. The omitted proper algebraic subset admits
a finite stratification into smooth complex submanifolds, all of
real codimension at least two. Combining these strata with the
countably many hypersurfaces proves the assertion, including the
measure and dimension bounds in the full monodromy parameter space.
\end{proof}

No classification of exceptional monodromy parameters is asserted here. In \autoref{b:prop:PIIclassification}, we presented the complete classification of Painlev\'{e}~II but the classification is unknown for Painlev\'{e} III-VI. We leave this question for future work.
Algebraically degenerate monodromy parameters may still give admissible
graphs, as $\theta=0$ does for Painlev\'{e} II. Likewise, alignment
of a nonzero relative time-action is necessary for a saddle trajectory,
but need not produce one. The admissible monodromy parameters form a dense
set of full measure in the complex parameter space (hence the terminology ``generic") but this statement may not persist on an arbitrary real slice.

\bigskip

The parameter scaling in \autoref{b:tab:parameterscaling}
relates direction $\alpha$ to direction $\alpha=0$. It multiplies
$\lambda_J$ by $s$ when $\boldsymbol\theta$ is replaced by
$s\boldsymbol\theta$ and the leading coordinates are changed by
$T_s$.
Taking $s=e^{-i\alpha}$ gives the precise rotation rule
\begin{equation}\label{b:eq:graphrotation}
 T_{e^{-i\alpha}}^*\varphi_{J,e^{-i\alpha}\boldsymbol\theta}
       =e^{-2i\alpha}\varphi_{J,\boldsymbol\theta},\qquad
 \boldsymbol\theta\in\mathcal E_{J,\alpha}
 \ \Longleftrightarrow\
 e^{-i\alpha}\boldsymbol\theta\in\mathcal E_{J,0}.
\end{equation}
This rotation concerns the leading time geometry. It selects a
direction for the original, fixed monodromy parameters and those parameters
are unchanged in the Hamiltonian solution that is subsequently summed.
The next proposition follows directly by counting the possible
phases of nonzero relative time-actions at fixed parameters.

\begin{proposition}[Admissible directions $\alpha$ for fixed monodromy parameters]\label{b:prop:fixedphase}
Let $J\in\{\mathrm{II},\ldots,\mathrm{VI}\}$. Fix any monodromy parameters $\boldsymbol{\theta}$ for which the reduced leading
locus defines a curve, and retain its normalized components on
which $\varphi_J\not\equiv0$. With their finite set of marked
critical endpoints, the nonadmissible directions form an at most
countable subset of $\R/2\pi\mathbb Z$. Hence an admissible
direction $\alpha$ always exists. This geometric assertion does not
require algebraic genericity of the monodromy parameters.
\end{proposition}
\begin{proof}
Normalize the fixed reduced leading curve and its square-root
cover $\Sigma_J$. Let $\mathcal P$ be the poles of $\lambda_J$
and $\mathcal A$ the lifts of the critical endpoints. The group
$H_1(\Sigma_J\setminus\mathcal P,\mathcal A;\mathbb Z)$ is
countable. Every saddle connection or saddle loop has an oriented
lift with
\begin{equation}\label{b:eq:saddlephases}
 Z_\gamma=\int_\gamma\lambda_J=e^{i\alpha}L_\gamma,
 \qquad L_\gamma>0.
\end{equation}
Each nonzero $Z_\gamma$ therefore permits only
$\alpha\equiv\arg Z_\gamma\pmod\pi$, and a zero period cannot
support such a trajectory. Excluding these countably many phases
proves the assertion, including at degenerate parameter
values where the stated nonzero differential exists.
\end{proof}

The qualification $\varphi_J\not\equiv0$ is essential. For
example, with all four monodromy parameters zero in the Painlev\'{e} VI case, $\Phi_{\mathrm{VI}}$ is identically zero: there is no nondegenerate scalar critical branch of the type used here and no associated time-action
coordinate. Rotating a direction cannot repair this algebraic
degeneracy. Even when a nonzero differential exists at a
degenerate parameter value, geometric admissibility alone does
not supply the endpoint coefficient bounds required for summation.
\medskip

\begin{figure}[p]
\centering
\makebox[\textwidth][c]{\includegraphics[width=1.06\textwidth]{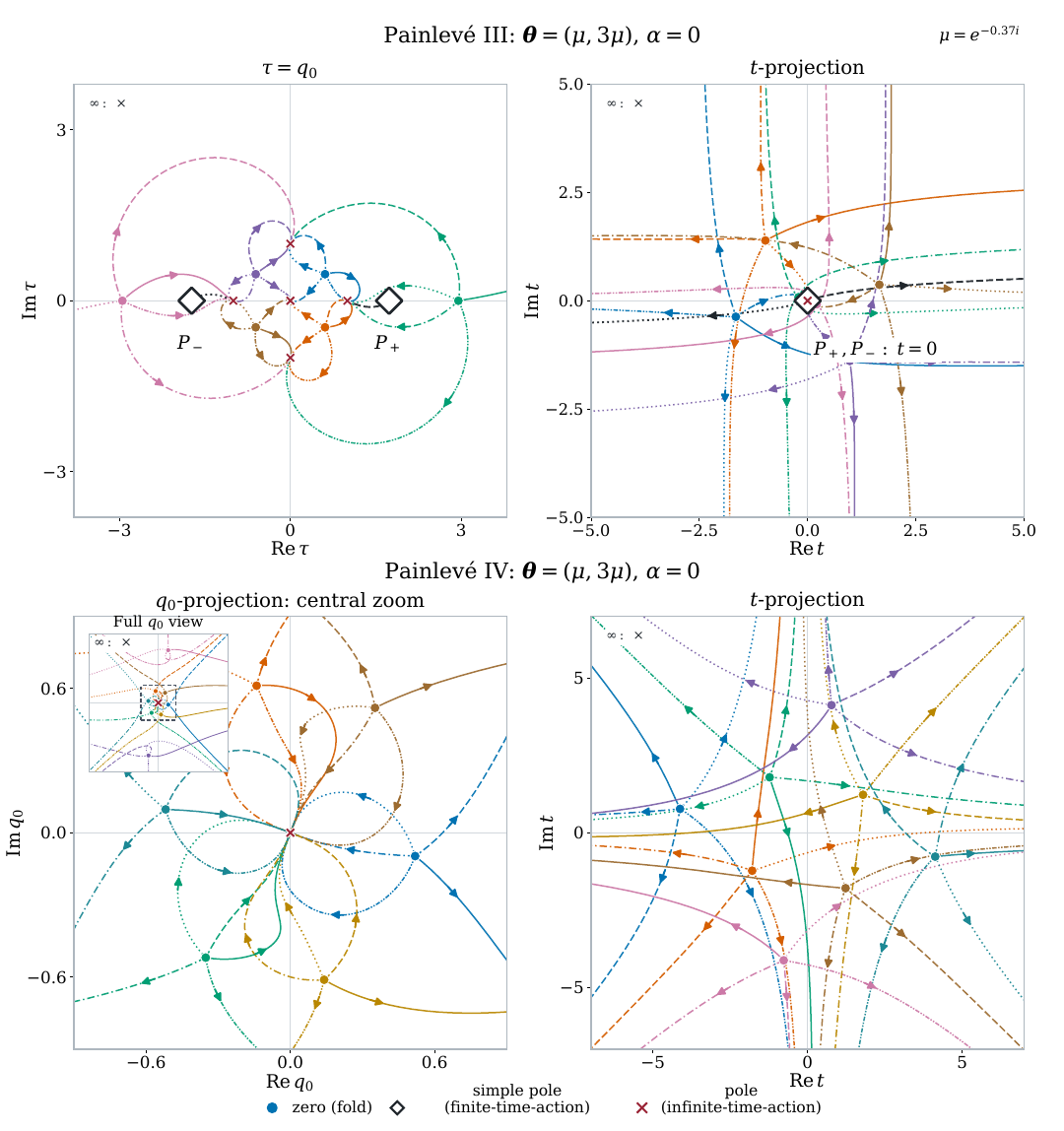}}
\captionsetup{font=small,singlelinecheck=false}
\caption[Oriented time-Stokes graphs for III--IV at direction zero.]{Time-Stokes graphs for Painlev\'{e} III and Painlev\'{e} IV at $\alpha=0$, with
$\mu=e^{-0.37i}$ and $(\theta_0,\theta_\infty)=(\mu,3\mu)$.
The coordinate relations are
\begin{equation*} \mathrm{III}:\quad \tau=q_0,
                       \quad t=\mu\,\frac{\tau(3-\tau^2)}{\tau^4-1} ,\qquad
 \mathrm{IV}:\quad t=-2q_0\pm\sqrt{q_0^2+6\mu+\frac{\mu^2}{q_0^2}}.\end{equation*} 

The Painlev\'{e} IV panel enlarges the central $q_0$-region; its inset shows the full
view, with a dashed box marking the enlargement. The branch is retained.
Matching colours and styles identify lifted trajectories; arrows follow
increasing time-action length $L$ from their finite-time-action source.
Circles mark zeros of $\varphi_J$ (folds), diamonds its simple poles
(finite-time-action critical endpoints), and red crosses its infinite-time-action
poles. In Painlev\'{e} III, the diamonds are placed exactly at
$P_\pm:\tau=\pm\sqrt3$, and both project to $t=0$.
Black lines issue from simple poles. Unmarked crossings may involve different sheets.}
\label{fig:timeIII-IV-overview}
\label{fig:timeIII-VI-overview}
\label{fig:chamberIII}\label{fig:chamberIV}
\end{figure}

\begin{figure}[p]
\centering
\makebox[\textwidth][c]{\includegraphics[width=1.06\textwidth]{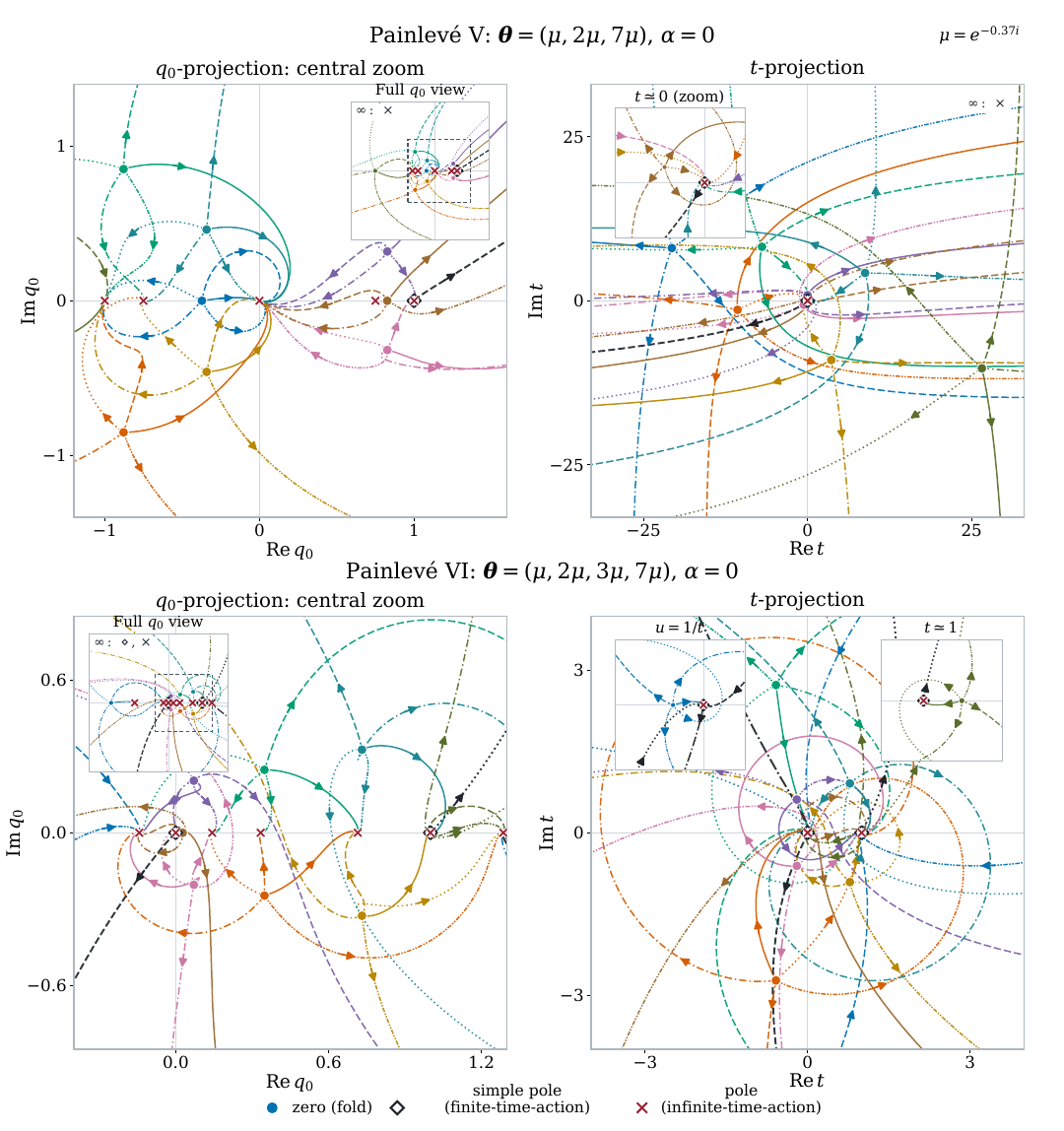}}
\captionsetup{font=small,singlelinecheck=false}
\caption[Oriented time-Stokes graphs for V--VI at direction zero.]{Time-Stokes graphs for Painlev\'{e} V and  Painlev\'{e} VI at $\alpha=0$, with $\mu=e^{-0.37i}$,
$(\theta_0,\theta_1,\theta_\infty)=(\mu,2\mu,7\mu)$ for Painlev\'{e} V, and
$(\theta_0,\theta_1,\theta_t,\theta_\infty)=(\mu,2\mu,3\mu,7\mu)$ for Painlev\'{e} VI.
The coordinate relations are $t=\mu\,\frac{(q_0-1)\bigl(3q_0\pm\sqrt{16q_0^4-16q_0^2+9}\bigr)}{q_0(q_0+1)}$ for Painlev\'{e} V and $49-\frac{t}{q_0^2}+\frac{4(t-1)}{(q_0-1)^2}-\frac{9t(t-1)}{(q_0-t)^2}=0$ for Painlev\'{e} VI.
The large $q_0$-panels enlarge the central region: their insets show the
full view, with dashed boxes marking the enlargements. The branches of
the displayed relations are retained. Colours and styles match lifted
trajectories; arrows follow increasing time-action length $L$ from the source.
As in \autoref{fig:timeIII-IV-overview}, circles mark folds, diamonds
finite-time-action simple poles, and red crosses infinite-time-action poles;
superposed symbols represent distinct lifts. Black lines issue from
simple poles. The time insets resolve nearby points or use $u=\frac{1}{t}$ in Painlev\'{e} VI: a source over $t=\infty$ may have finite time-action. Unmarked crossings may involve different sheets.}
\label{fig:timeV-VI-overview}
\label{fig:chamberV}\label{fig:chamberVI}
\end{figure}

\autoref{fig:timeIII-IV-overview} and \autoref{fig:timeV-VI-overview}
illustrate the time-Stokes graphs for Painlev\'{e} III--VI at $\alpha=0$.
The left panels use the leading coefficient $q_0$ in
$\widehat q(t,\hbar)=q_0(t)+O(\hbar)$, which is independent of $\hbar$.
For Painlev\'{e} III, $\tau=q_0$ is a global rational coordinate.
For Painlev\'{e} IV--VI, the $q_0$-projection superposes different sheets of
$\mathcal C_J$. Continuing the pair $(q_0,t)$ retains the leading
branch and gives the time image on the right.
Arrows point away from the finite-time-action source $c$ in increasing
time-action length $L=|\omega_{c,\gamma}|$. Equivalently, the sign of the
square root can be chosen on each oriented arm so that
$\omega_{c,\gamma}=L>0$ at $\alpha=0$.

\clearpage 
\subsection{Borel summation on time-action chambers of admissible time-Stokes graphs}
\begin{definition}[Algebraically generic time-action data]
\label{b:def:generic}
For each Painlev\'{e} equation, we call the monodromy parameters
\emph{algebraically generic} for the time-action geometry when the
following sufficient conditions hold:
\begin{table}[H]\centering
\renewcommand{\arraystretch}{1.15}
\begin{tabular}{|c|l|}
\hline
I & no condition\\
II & $\theta\ne0$\\
III & $\theta_0\theta_\infty(\theta_0^2-\theta_\infty^2)\ne0$\\
IV & $\theta_0(\theta_0^2-\theta_\infty^2)\ne0$\\
V & $\mathsf a_{\mathrm V}\mathsf b_{\mathrm V}\mathsf c_{\mathrm V}
      (\mathsf a_{\mathrm V}+\mathsf b_{\mathrm V})\ne0$
    and $\theta_0\theta_1
      \bigl((\theta_0+\theta_1)^2-\theta_\infty^2\bigr)\ne0$\\
VI & $\theta_j\ne0$ and $\theta_i^2\ne\theta_j^2$ for $i\ne j$,
     and $\theta_\infty+\epsilon_0\theta_0+\epsilon_1\theta_1
     +\epsilon_t\theta_t\ne0$ for all sign choices\\
\hline
\end{tabular}
\caption{Sufficient algebraic genericity conditions for the time-action geometry.}
\label{tab:generic-time-data}
\end{table}
Here, for Painlev\'{e} V, we use
\begin{equation}\label{b:eq:Vconstants}
 \mathsf a_{\mathrm V}:=\frac{(\theta_0-\theta_1-\theta_\infty)^2}{8},\qquad
 \mathsf b_{\mathrm V}:=-\frac{(\theta_0-\theta_1+\theta_\infty)^2}{8},\qquad
 \mathsf c_{\mathrm V}:=\theta_0+\theta_1.
\end{equation}
For Painlev\'{e} VI, we have $(i,j)\in\{0,1,t,\infty\}^2$ and each sign $\epsilon_j$ is independently $\pm1$.
\end{definition}

For the differentials $\varphi_J$ determined by
\eqref{b:eq:Delta} and the six-case list \eqref{PhiJExpression},
the generic infinite-time-action endpoint balances are given in
\autoref{b:tab:endpointbounds}. The following Painlev\'e II example
illustrates how the endpoint type changes when the algebraic
genericity condition fails.

\begin{figure}[H]
\centering
\includegraphics[width=\textwidth]{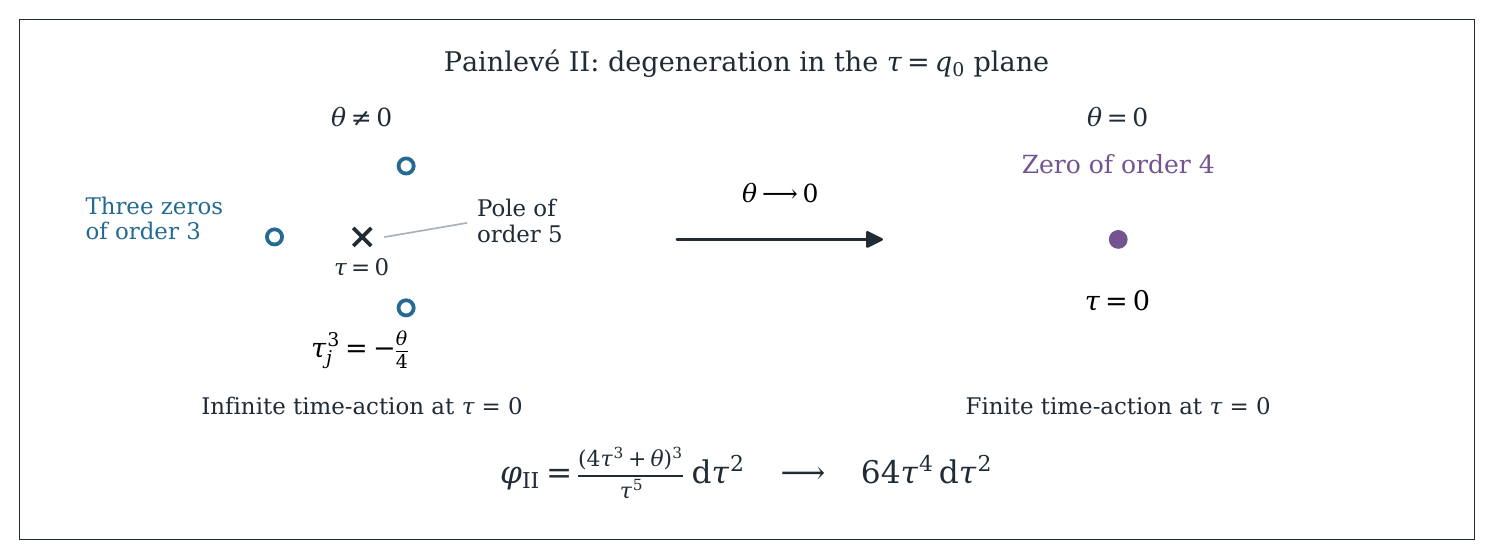}
\caption{An algebraic degeneration excluded by
\autoref{b:def:generic}, illustrated for Painlev\'e II in the
$\tau=q_0$ plane. For $\theta\ne0$, the cross at $\tau=0$ is
a pole of order five of $\varphi_{\mathrm{II}}$, and the three
circles are its distinct zeros of order three. As $\theta\to0$,
these points coalesce into an order-four zero on the limiting
component $t=-2\tau^2$, changing this endpoint from infinite to
finite time-action. The pole at $\tau=\infty$ is outside the sketch.
The time-action formulas are given by \eqref{b:eq:Delta} and
\eqref{PhiJExpression}, with the generic endpoint balances in
\autoref{b:tab:endpointbounds}.
This algebraic degeneration does not imply nonadmissibility or
failure of Borel summability: the case $\theta=0$ is treated in
\autoref{b:prop:PIIclassification} and \autoref{b:rem:PIIzero}.}
\label{fig:time-algebraic-degeneration}
\end{figure}

The explicit conditions of \autoref{b:def:generic} ensure simple finite folds and the endpoint configurations used in the proof of \autoref{b:thm:completed}. They are only sufficient conditions and Borel summability may hold even if the conditions of \autoref{b:def:generic} are not satisfied.

\begin{theorem}[Borel summation for Painlev\'e I--VI]\label{b:thm:completed}
Use the Hamiltonians and conventions of \autoref{sec:systems} and fix an algebraically generic monodromy parameter vector $\boldsymbol{\theta}$ as in \autoref{b:def:generic}.
For Painlev\'{e} I take any phase $\alpha$. For Painlev\'{e} II--VI take an admissible phase $\alpha$ as in \autoref{b:def:chambers}.
Then, on every time-action chamber of the time-Stokes graph defined in \autoref{b:def:chambers}, the formal Hamiltonian solution
$\widehat U=(\widehat q,\widehat p)$ of \autoref{sec:formal} is
\emph{locally uniformly Borel summable in direction $\alpha$}
in the following sense. For every compact subset $K$ of the time-action chamber
with its chosen time-action lift, the shifted Borel transform $b=\B[\widehat U]$ in
\eqref{b:eq:borel} continues jointly holomorphically in $t$ near $K$
and in $\xi$ on a common tube
\[
 \Xi_{\alpha,\delta_K}
 :=\{\xi:\operatorname{dist}(\xi,e^{i\alpha}\R_{\ge0})<\delta_K\},
 \qquad \delta_K>0,
\]
and, for some $C_K>0$, $c_K>0$, satisfies the uniform bound
\[
 \sup_{t\in K}\|b(t,\xi)\|\le C_K e^{c_K|\xi|},
 \qquad \forall \,\xi\in\Xi_{\alpha,\delta_K}.
\]
Consequently, for some $R_K>0$ with $(R_K)^{-1}>c_K$, its Laplace sum
$U_\alpha=(q_\alpha,p_\alpha)^{\mathsf T}$ is holomorphic near
$K\times S_{\alpha,R_K}$, with the Borel disk
$S_{\alpha,R_K}=\left\{\hbar\ne0:\operatorname{Re}\left(\frac{e^{i\alpha}}{\hbar}\right)>R_K^{-1}\right\}$
as in \autoref{b:thm:sum}, and is given by
\begin{equation}\label{b:eq:laplace}
 U_\alpha(t,\hbar)=U_0(t)+
 \int_0^{e^{i\alpha}\infty}e^{-\frac{\xi}{\hbar}}b(t,\xi)\,\dd\xi.
\end{equation}
It solves the exact Hamiltonian system, and hence $q_\alpha$ solves
the corresponding scalar Painlev\'e equation.
There are $M_K>0$ ,$A_K>0$ such that, for all $N\ge0$ and
$\hbar\in S_{\alpha,R_K}$,
\begin{equation}\label{b:eq:remainder}
 \sup_{t\in K}\left\|U_\alpha(t,\hbar)-
 \sum_{n=0}^{N-1}U_n(t)\hbar^n\right\|
 \le M_K(A_K)^NN!|\hbar|^N.
\end{equation}
\end{theorem}

\begin{proof}
The two hypotheses play different roles. The \emph{algebraic
conditions} of \autoref{b:def:generic} are independent of the
summation phase: they ensure the simple finite folds and the
nondegenerate endpoint balances used in \autoref{app:section3}.
They do not assert admissibility of the Stokes graph for a given
phase $\alpha$.

On the contrary, the \emph{admissibility condition} of \autoref{b:def:chambers}
concerns the global trajectories in the chosen direction $\alpha$:
it excludes saddle connections and saddle loops. With the
endpoint structure supplied by the algebraic conditions,
\autoref{b:app:stripgeometry} then covers each time-action chamber
by lifted complete time-action strips $H_d(z_*)$.

On each such strip, choose the scale $\sigma$ from
\autoref{b:tab:normalizationscales}, with the holomorphic correction
of \autoref{b:app:coefficientcheck}, and use the explicit field
$\mathcal F_J^{[\sigma]}$ in \eqref{b:eq:painlevefields-f}.
Its leading linearization is $\diag(1,-1)$ and it is polynomial in
$\hbar$. The scalar poles stay outside one fixed ball in the
normalized unknown. On the compact middle part, holomorphy and
compactness give coefficient bounds; the endpoint estimates of
\autoref{b:app:coefficientcheck} extend them to both full ends.
Thus $\mathcal F_J^{[\sigma]}$ is bounded and jointly holomorphic on
$H_d(z_*)\times\{|\hbar|<r\}\times\{\|f\|<\rho\}$ for some
$r,\rho>0$, verifying hypothesis~(A) of \autoref{b:thm:sum}.

\autoref{b:thm:sum} then gives the Borel sum of
$\widehat f^{[\sigma]}$. Restoring
$q=q_0+\sigma(f_+^{[\sigma]}+f_-^{[\sigma]})$,
$v=\kappa\sigma(f_+^{[\sigma]}-f_-^{[\sigma]})$, and $p$ from $H_p=v$
preserves summability locally by holomorphic substitution, since
$H_{pp}\ne0$ on the regular Hamiltonian domain. Formal uniqueness
identifies the resulting series with $\widehat U$. Agreement on
overlapping strips and a finite covering of each compact set give
the asserted sums and uniform estimates, as detailed in
\autoref{b:app:sumconclusion}.
\end{proof}

\begin{remark}[Painlev\'{e} II with $\theta=0$]
\label{b:rem:PIIzero}
The case $\theta=0$ is excluded by \autoref{b:def:generic}, but
on both normalized leading components, $q_0=0$ and $t=-2q_0^2$,
Borel summation holds on every time-action chamber, for every
direction $\alpha$, with the conclusions of \autoref{b:thm:completed}.
Here is a direct verification. Set
$q=q_0+\kappa u$, $v=\hbar\dot q=\kappa^2w$, $\dd z=\kappa\,\dd t$,
and choose
\[
 (q_0,\kappa,z,a)=
 \begin{cases}
 \left(0,\sqrt t,\frac{2}{3}t^{\frac{3}{2}},0\right),&q_0=0,\\
 \left(\tau,2\tau,-\frac{8}{3}\tau^3,\frac{1}{2}\right),&t=-2\tau^2.
 \end{cases}
\]
The scalar equation $\hbar^2\ddot q=2q^3+tq+\frac{\hbar}{2}$ becomes
\[
 \hbar u_z=w-\frac{\hbar}{3z}(u+a),\qquad
 \hbar w_z=u+6au^2+2u^3+\frac{\hbar}{3z}(1-3a-2w).
\]
The choice $\sigma=\kappa$ and the change $u=f_+^{[\kappa]}+f_-^{[\kappa]}$, $w=f_+^{[\kappa]}-f_-^{[\kappa]}$ give leading eigenvalues
$(1,-1)$. A chosen time-action lift of each chamber is a half-plane
bounded by $e^{i\alpha}\R$; through any of its points, choose a
full strip whose closure avoids $z=0$. All normalized coefficients
are constants or multiples of $z^{-1}$, so \autoref{b:thm:sum}(A)
applies. Returning to $q$ and $p=v-q^2-\frac{t}{2}$, and covering compact
subsets by finitely many strips, gives the asserted summability
and estimates. Thus the algebraic conditions are sufficient,
but are not necessary for Borel summation.
\end{remark}

\section{The formal WKB wave matrix}\label{sec:wkb}

Fix an admissible direction $\alpha$ and a time-action chamber $V$ from
\autoref{sec:borel}, with a chosen regular leading branch
$(q_0,p_0)$. Inserting the solutions
$q=\mathrm s_\alpha(\widehat q)$ and $p=\mathrm s_\alpha(\widehat p)$
constructed there into the Lax pair gives the analytic connection
\eqref{LaxPair} on its regular charts. At the formal level, the same
substitution defines $\widehat L$ and $\widehat A$ and leads to the
formal WKB solutions $\widehat\Psi$ studied below. The factorial
estimates for $(\widehat q,\widehat p)$ proved in \autoref{g:cor:six} pass to the Lax coefficients by analytic composition away from their poles.

In this section, we follow the construction of
\cite{AMNO2026}. We first study the formal time Riccati solutions,
then the normalized columns, their wave matrix and continuation,
and finally their factorial estimates. The proofs, adapted from
\cite{AMNO2026}, are collected in \autoref{w:app:cases}. The key choice is to construct the component ratio from the time equation, whose leading eigenvalues
remain distinct at the spatial double points. These scalar ratios
and their amplitude reconstruction will also be used in
the resummation procedure of \autoref{sec:exact}.

\subsection{The formal system and its spectral cover}
\label{w:subsec:spectral}

Substitution of the formal Hamiltonian solution into the Lax pair
defines traceless matrices
\[
 \widehat L=\sum_{n\geq0}L_n(x,t)\hbar^n,\qquad
 \widehat A=\sum_{n\geq0}A_n(x,t)\hbar^n.
\]
Their coefficients are holomorphic on the regular charts under
consideration. The formal system and its zero-curvature identity are
\begin{align}
 \hbar\partial_x\widehat{\mathbf v}=\widehat L\widehat{\mathbf v},
 \qquad \hbar\partial_t\widehat{\mathbf v}=\widehat A\widehat{\mathbf v},
 &\label{w:eq:lax}\\
 \hbar\partial_t\widehat L-\hbar\partial_x\widehat A
             +[\widehat L,\widehat A]=0.
 &\label{w:eq:flat}
\end{align}
All formal equalities and derivatives are understood coefficientwise in the $\hbar$ expansion. Equation \eqref{w:eq:lax} also applies to the formal wave matrix $\widehat\Psi$ column by column.

More generally, the construction applies to any traceless rank-two
formal system satisfying \eqref{w:eq:flat}. Its regular auxiliary
spectral cover is
\begin{equation}\label{w:eq:timegap}
 \mathring{\mathsf\Sigma}
 =\{(x,t,\rho):\rho^2=\chi(x,t):=-\det A_0(x,t)\ne0\},
\end{equation}
over a domain where all coefficients are holomorphic. In the
Painlev\'e cases we also require $t\in V$ and the regular-branch
conditions of \autoref{def:branch-domain}. Leading order in $\hbar$ of the flatness condition gives $[L_0,A_0]=0$. Thus the eigenlines of $A_0$, with ordered eigenvalues $\pm\rho$, are also eigenlines of $L_0$. Their ordered
spatial eigenvalues are $\pm y$, where
\begin{equation}\label{w:eq:eigenform}
 y=\frac{\tr(L_0A_0)}{2\rho},\qquad y^2=-\det L_0.
\end{equation}
The one-form $y\,\dd x+\rho\,\dd t$ is closed, as proved in
\autoref{AppendixC3}. We shall write $\dd Z=y\,\dd x+\rho\,\dd t$ locally, or on
the universal cover. Unlike the polynomial primitive in the
Painlev\'e I example of \cite{AMNO2026}, $Z$ need not be
single-valued on the whole regular cover; a primitive is always defined locally. Both points above a
spatial double point are retained whenever $\rho\ne0$.

For the component-ratio formulas, use a projective chart with
\begin{equation}\label{w:eq:projectivechart}
 [A_0]_{1,2}\ne0,\qquad
 r_{\varepsilon,0}
   :=\frac{\varepsilon\rho-[A_0]_{1,1}}{[A_0]_{1,2}},
 \qquad \forall \, \varepsilon\in\{+1,-1\}.
\end{equation}
Then $(1,r_{\varepsilon,0})^T$ are the common eigenvectors of $A_0$ and $L_0$.
We denote this chart of $\mathring{\mathsf\Sigma}$ by
$\mathring{\mathsf\Sigma}_{\rm pr}$. The condition $[A_0]_{1,2}\neq 0$
is only a choice of scalar coordinate: near any point with
$\rho\ne0$, a constant change of basis makes the first component
of both eigenvectors nonzero, and hence makes $[A_0]_{1,2}\ne0$.
It imposes no additional intrinsic exclusion on the connection.
We now list the spectral curves and the intrinsic exclusions for the six
Painlev\'{e} cases.

\paragraph{The six classical spectral curves.}
\label{w:subsec:painleve}

Fix a regular time in the chosen chamber. The classical spatial and auxiliary
spectral curves are, respectively,
\[
 \Sigma_{J,t}:\quad y^2=-\det L_{J,0}(x,t),\qquad
 \Sigma^{\mathrm{aux}}_{J,t}:\quad \rho^2=-\det A_{J,0}(x,t).
\]
We call $(a_J(t),0)$ a \emph{node} of the spatial spectral
curve when, locally,
\[
 y^2=(x-a_J(t))^2U_J(x,t),
 \qquad U_J(a_J(t),t)\ne0,
\]
with $U_J$ holomorphic. This is an ordinary double point:
the two local branches
$y=\pm(x-a_J(t))\sqrt{U_J(x,t)}$ have distinct tangent lines
and are separated by normalization.
By abuse of notation, we also call its spatial coordinate
$a_J(t)$ the \emph{spatial node}. It is a double zero of
the quadratic differential $\varphi_0=y^2\,\dd x^2$ and
corresponds to a quadrivalent vertex of the spatial Stokes graph.
All formulas below are evaluated at $(q_0(t),p_0(t))$ on the
chosen critical branch.
For Painlev\'{e} II--VI, set
\begin{equation}\label{w:eq:residualquadratics}
 Q_J(x):=x^2+B_Jx+C_J,
\end{equation}
where, explicitly,
\begin{align*}
 B_{\mathrm{II}}&:=2q_0,
 &C_{\mathrm{II}}&:=3q_0^2+t,\\
 B_{\mathrm{III}}&:=-2\left(\frac{\theta_\infty}{t}+\frac{1}{q_0}\right),
 &C_{\mathrm{III}}&:=q_0^2,\\
 B_{\mathrm{IV}}&:=2(q_0+t),
 &C_{\mathrm{IV}}&:=\frac{\theta_0^2}{q_0^2},\\
 B_{\mathrm V}&:=\frac{\theta_1^2}{t^2(1-k_{\mathrm V})^2}-1-C_{\mathrm V},
 &C_{\mathrm V}&:=\frac{\theta_0^2}{t^2k_{\mathrm V}^2},\\
 B_{\mathrm{VI}}&:=\frac{\theta_1^2(t-1)^2}{\theta_\infty^2(q_0-1)^2}
                     -1-C_{\mathrm{VI}},
 &C_{\mathrm{VI}}&:=\frac{\theta_0^2t^2}{\theta_\infty^2q_0^2}.
\end{align*}
Here $k_{\mathrm V}$ denotes the finite spatial node of the
Painlev\'e V Lax pair \eqref{LaxPairP5} from
\autoref{sec:systems}, evaluated at $(q,p)=(q_0,p_0)$:
\begin{equation}\label{w:eq:Vnode}
 k_{\mathrm V}
 :=\frac{p_0q_0+\theta_0}{p_0(q_0-1)+\theta_0-\frac{\theta_0-\theta_1+\theta_\infty}{2q_0}}.
\end{equation}
The explicit determinant formulas for the six Painlev\'{e} cases are
\begin{table}[H]\centering
\[
\renewcommand{\arraystretch}{2.3}
\begin{array}{|c|c|c|}\hline
 J& y^2=-\det L_{J,0}&\rho^2=\chi_J=-\det A_{J,0}\\ \hline
 \mathrm I&4(x-q_0)^2(x+2q_0)&x+2q_0\\
 \mathrm{II}&(x-q_0)^2Q_{\mathrm{II}}(x)&\frac{1}{4}Q_{\mathrm{II}}(x)\\
 \mathrm{III}&\displaystyle\frac{t^2\left(x+\frac{1}{q_0}\right)^2}{4x^4}Q_{\mathrm{III}}(x)
 &\displaystyle\frac{\left(x-\frac{1}{q_0}\right)^2}{4x^2}Q_{\mathrm{III}}(x)\\
 \mathrm{IV}&\displaystyle\frac{(x-q_0)^2}{x^2}Q_{\mathrm{IV}}(x)
 &Q_{\mathrm{IV}}(x)\\
 \mathrm V&\displaystyle\frac{t^2(x-k_{\mathrm V})^2}{4x^2(x-1)^2}Q_{\mathrm V}(x)
 &\frac{1}{4}Q_{\mathrm V}(x)\\
 \mathrm{VI}&\displaystyle\frac{\theta_\infty^2(x-q_0)^2}{4x^2(x-1)^2(x-t)^2}Q_{\mathrm{VI}}(x)
 &\displaystyle\frac{\theta_\infty^2(q_0-t)^2}{4t^2(t-1)^2(x-t)^2}Q_{\mathrm{VI}}(x)\\\hline
\end{array}
\]
\caption{Leading spatial and time spectral determinants for Painlev\'e I--VI.}
\label{w:tab:casecurves}
\end{table}

The determinant formulas share important features: we have a double point at  $a_J$ and possible finite simple turning points $(b_{J,j})_{j\in \{1,2\}}$ as well as possible finite spatial poles $\mathcal P_J$. For completeness, we list them below: 
\begin{table}[H]
\centering
\renewcommand{\arraystretch}{1.8}
\begin{tabular}{|c|l|l|l|}
\hline
$J$ & $a_J$ & $b_{J,1},b_{J,2}$ & $\mathcal P_J$\\
\hline
I & $q_0$ & $b_{\mathrm I,1}=-2q_0$ & none\\

II & $q_0$ & $-q_0\mp\sqrt{-2q_0^2-t}$ & none\\

III & $-\frac{1}{q_0}$ &
$\frac{\theta_\infty}{t}+\frac{1}{q_0}
\mp\sqrt{\left(\frac{\theta_\infty}{t}+\frac{1}{q_0}\right)^2-q_0^2}$
& $\{0\}$\\

IV & $q_0$ &
$-(q_0+t)\mp\sqrt{(q_0+t)^2-\frac{\theta_0^2}{q_0^2}}$
& $\{0\}$\\

V & $k_{\mathrm V}$ &
$\frac{-B_{\mathrm V}\mp\sqrt{B_{\mathrm V}^2-4C_{\mathrm V}}}{2}$
& $\{0,1\}$\\

VI & $q_0$ &
$\frac{-B_{\mathrm{VI}}\mp\sqrt{B_{\mathrm{VI}}^2-4C_{\mathrm{VI}}}}{2}$
& $\{0,1,t\}$\\
\hline
\end{tabular}
\caption{Double zeros, simple turning points and finite poles of the spatial spectral curves.}
\label{tab:spatial-zero-pole-data}
\end{table}
The signs in each pair of roots are fixed locally and continued with the chosen
branches. Note that Painlev\'{e} I has only one finite simple turning point. Thus, away from the listed poles, the time-gap zero sets are
\begin{equation}\label{w:eq:excludedpoints}
\begin{aligned}
 \mathcal Z_{\mathrm I}&:=\{b_{\mathrm I,1}\},\qquad
 \mathcal Z_{\mathrm{III}}:=\left\{\frac{1}{q_0},b_{\mathrm{III},1},b_{\mathrm{III},2}\right\},\\
 \mathcal Z_J&:=\{b_{J,1},b_{J,2}\},\qquad \forall\, J\in\{\mathrm{II},\mathrm{IV},\mathrm V,\mathrm{VI}\}.
\end{aligned}
\end{equation}
Thus the upcoming formal construction excludes
$x\in\mathcal P_J\cup\mathcal Z_J$. Note that in the Painlev\'{e} III case,  the additional time-gap zero $\frac{1}{q_0}$ is distinct from the spatial node $-\frac{1}{q_0}$.
The time and phase-space restrictions of \autoref{def:branch-domain} also remain in place. The Painlev\'{e} III Lax
chart also requires $p_0\ne0$, and the Painlev\'{e} VI chart requires
$\theta_\infty\ne0$. Formula~\eqref{w:eq:Vnode} is used where its
denominator is nonzero and $k_{\mathrm V}\notin\{0,1\}$.

\subsection{Formal projective ratios and Riccati equations}
\label{w:subsec:riccati}

To construct formal WKB columns, we first consider the ratio of
their second component to their first component. Whenever the
quotient $\widehat r:=\frac{\widehat v_2}{\widehat v_1}$ is defined for
a column $\widehat{\mathbf v}:=(\widehat v_1,\widehat v_2)^T$
solving \eqref{w:eq:lax}, its time and spatial derivatives give
the two Riccati equations:
\begin{align}
 \hbar\partial_t\widehat r&=\mathcal R_t(\widehat r;\hbar),
 &\mathcal R_t(r;\hbar)&:=\widehat A_{2,1}
    +(\widehat A_{2,2}-\widehat A_{1,1})r-\widehat A_{1,2}r^2,
       \label{w:eq:timeRiccati}\\
 \hbar\partial_x\widehat r&=\mathcal R_x(\widehat r;\hbar),
 &\mathcal R_x(r;\hbar)&:=\widehat L_{2,1}
    +(\widehat L_{2,2}-\widehat L_{1,1})r-\widehat L_{1,2}r^2.
       \label{w:eq:spaceRiccati}
\end{align}
Here $\widehat A_{i,j},\widehat L_{i,j}$ denote matrix entries,
whereas $[A_n]_{i,j},[L_n]_{i,j}$ denote their coefficients of
$\hbar^n$. Since the matrix entries are formal power series,
$\mathcal R_t$ admits the formal expansion
\[
 \mathcal R_t(r;\hbar)=\sum_{n\geq0}\mathcal R_{t,n}(r)\hbar^n,
 \qquad
 \mathcal R_{t,n}(r)=[A_n]_{2,1}
       +\bigl([A_n]_{2,2}-[A_n]_{1,1}\bigr)r-[A_n]_{1,2}r^2,
\]
and similarly for $\mathcal R_x$. These coefficients are
polynomials of degree at most two in $r$, with holomorphic
coefficients in $(x,t)$ on the regular chart.

At order $\hbar^0$, the time Riccati equation requires
$\mathcal R_{t,0}(r_{\varepsilon,0})=0$. This is exactly the condition
that $(1,r_{\varepsilon,0})^T$ span an eigenline of $A_0$:
\[
 A_0\binom{1}{r}
 =\bigl([A_0]_{1,1}+[A_0]_{1,2}r\bigr)\binom{1}{r}
       +\binom{0}{\mathcal R_{t,0}(r)}.
\]
Choosing the eigenvalue $\varepsilon\rho$ therefore gives
$[A_0]_{1,1}+[A_0]_{1,2}r_{\varepsilon,0}=\varepsilon\rho$,
which is precisely the definition \eqref{w:eq:projectivechart}.
Thus $r_{+,0}$ and $r_{-,0}$ are the two roots of
$\mathcal R_{t,0}=0$, and the leading time polynomial factors as
\[
 \mathcal R_{t,0}(r)=-[A_0]_{1,2} (r-r_{+,0})(r-r_{-,0}),\qquad
 (\partial_r\mathcal R_{t,0})(r_{\varepsilon,0})=-2\varepsilon\rho.
\]
We now construct simultaneous formal solutions of the two
Riccati equations, without assuming a previously constructed
WKB column.

\begin{proposition}[Formal solutions of the time and spatial Riccati equations]
\label{w:prop:riccati}
Assume formal flatness \eqref{w:eq:flat} and work on
$\mathring{\mathsf\Sigma}_{\rm pr}$, where $\rho [A_0]_{1,2}\ne0$.
For each $\varepsilon\in\{+1,-1\}$, set
\[
 r_{\varepsilon,0}
      :=\frac{\varepsilon\rho-[A_0]_{1,1}}{[A_0]_{1,2}}
\]
and define the higher coefficients recursively by
\begin{equation}\label{w:eq:rrecursion}
 r_{\varepsilon,n}
 :=\frac{1}{2\varepsilon\rho}\left(
   [\hbar^n]\mathcal R_t\!\left(\sum_{j=0}^{n-1}
                      r_{\varepsilon,j}\hbar^j;\hbar\right)
       -\partial_t r_{\varepsilon,n-1}\right),\qquad \forall \, n\geq1.
\end{equation}
Then the formal power series
\[
 \widehat r_\varepsilon
     :=\sum_{n\geq0}r_{\varepsilon,n}(x,t)\hbar^n
\]
has holomorphic coefficients and satisfies both the time
Riccati equation \eqref{w:eq:timeRiccati} and the spatial
Riccati equation \eqref{w:eq:spaceRiccati}. It is the unique
formal power series with this prescribed leading term solving
both equations. In fact, the time equation alone already
determines it uniquely. No nonvanishing condition on $y$ is
required, so these assertions also hold at the regular spatial
double points.
\end{proposition}
\begin{proof}
At order zero, the time equation is
$\mathcal R_{t,0}(r_{\varepsilon,0})=0$, which holds by the choice of
$r_{\varepsilon,0}$. Suppose the coefficients through order $n-1$
have been determined, and write
\[
 r_\varepsilon^{<n}:=\sum_{j=0}^{n-1}r_{\varepsilon,j}\hbar^j.
\]
Adding the next term $\hbar^n r_{\varepsilon,n}$ gives
\[
 \mathcal R_t(r_\varepsilon^{<n}+\hbar^n r_{\varepsilon,n};\hbar)
 =\mathcal R_t(r_\varepsilon^{<n};\hbar)
   +\hbar^n(\partial_r\mathcal R_{t,0})(r_{\varepsilon,0})r_{\varepsilon,n}
   +O\left(\hbar^{n+1}\right).
\]
Indeed, the terms involving $\mathcal R_{t,k}$ with $k\geq1$
contribute the new coefficient only at order at least $n+1$,
and the square of the new term has order $2n\geq n+1$.
Using tracelessness and \eqref{w:eq:projectivechart}, we obtain
\begin{equation*}
 (\partial_r\mathcal R_{t,0})(r_{\varepsilon,0})=[A_0]_{2,2}-[A_0]_{1,1}
     -2[A_0]_{1,2}r_{\varepsilon,0}=-2[A_0]_{1,1}-2(\varepsilon\rho-[A_0]_{1,1})
 =-2\varepsilon\rho.
\end{equation*}
On the left-hand side of the time equation, the prefactor
$\hbar$ shifts the derivative by one order:
$[\hbar^n](\hbar\partial_t\widehat r_\varepsilon)
=\partial_t r_{\varepsilon,n-1}$. Thus the equation at order
$\hbar^n$ is precisely
\begin{equation}\label{w:eq:riccaticoefficient}
 \partial_t r_{\varepsilon,n-1}
 = [\hbar^n]\mathcal R_t(r_\varepsilon^{<n};\hbar)
       -2\varepsilon\rho\,r_{\varepsilon,n}.
\end{equation}
Solving this algebraic equation gives \eqref{w:eq:rrecursion}.
In particular, $\partial_t r_{\varepsilon,n}$ first occurs at
order $\hbar^{n+1}$, so no differential equation or integration
constant remains to be chosen at order $n$. Since $\rho\ne0$,
induction proves formal existence, holomorphy and uniqueness for
the time equation. Formal flatness then forces the spatial Riccati
defect to vanish coefficientwise, as proved in
\autoref{AppendixC1}.
\end{proof}

For the Painlev\'e I gauge of \autoref{sec:systems},
$\mathcal R_t(r)=2-\left(\frac{x}{2}+\widehat q\right)r^2$ and
$r_{\varepsilon,0}=\frac{2\varepsilon}{\rho}$. Exchanging the two
components gives the gauge of \cite{AMNO2026}, its time Riccati
equation $\hbar\partial_t r=\frac{x}{2}+\widehat q-2r^2$, and its
leading ratio $\frac{\varepsilon\rho}{2}$.

\subsection{Formal WKB columns and wave matrices}
\label{w:subsec:existence}

In this section, we use the finite-exponential convention of \cite{AMNO2026}.

\begin{definition}[Formal exponential expressions and the constant algebra]
\label{w:def:formal-algebra}
At a fixed point $P_*$ with local coordinates $(x_*,t_*)$, a formal exponential expression is a
finite sum
\[
 \sum_{j=1}^{N}\widehat f_j(x,t;\hbar)e^{\frac{S_j(x,t)}{\hbar}},
 \qquad
 \widehat f_j\in\mathcal O_{P_*}[[\hbar]],\quad
 S_j\in\mathcal O_{P_*},
\]
where $\mathcal O_{P_*}$ is the ring of holomorphic germs at
$P_*$. The exponentials are formal symbols: distinct phase
germs label independent summands, $e^{\frac{0}{\hbar}}=1$, and
$e^{\frac{S}{\hbar}}e^{\frac{T}{\hbar}}=e^{\frac{S+T}{\hbar}}$. Differentiation is
defined by
\[
 \hbar\partial_u(\widehat f e^{\frac{S}{\hbar}})
   =\bigl(\hbar\partial_u\widehat f
                  +(\partial_uS)\widehat f\bigr)e^{\frac{S}{\hbar}},
 \qquad u\in\{x,t\}.
\]
The algebra of constant formal exponential expressions is
\begin{equation}\label{w:eq:constant-algebra}
 \mathcal T_0:=\C[[\hbar]]\, [e^{\frac{a}{\hbar}}\,\text{ with }\, a\in\C].
\end{equation}
Explicitly, its elements are finite sums
$\underset{j=1}{\overset{N}{\sum}}\widehat c_j(\hbar)e^{\frac{a_j}{\hbar}}$, with
$\widehat c_j\in\C[[\hbar]]$ and $a_j\in\C$, subject to the
same multiplication rule and independence of distinct phases.
Only finite exponential support is allowed. Negative powers of
$\hbar$ are admitted only in the Laurent localisation.
\end{definition}

The common kernel of $\hbar\partial_x$ and $\hbar\partial_t$
in this algebra of germs is exactly $\mathcal T_0$, as proved in
\autoref{AppendixC2}.

\begin{theorem}[Local existence and uniqueness of formal WKB columns]
\label{w:thm:wkb}
Fix a point $P_*=(x_*,t_*,\rho_*)$ of
$\mathring{\mathsf\Sigma}_{\rm pr}$. For each
$\varepsilon\in\{+1,-1\}$ and nonzero transmonomial
\[
 \widehat c_\varepsilon(\hbar)
   =\hbar^{m_\varepsilon}\widehat b_\varepsilon(\hbar)
                          e^{-\frac{\kappa_\varepsilon}{\hbar}},
 \qquad m_\varepsilon\in\mathbb Z_{\geq0},\quad
 \widehat b_\varepsilon\in\C[[\hbar]]^\times,\quad
 \kappa_\varepsilon\in\C,
\]
there is a unique germ at $P_*$ of a formal WKB column solving
both equations in \eqref{w:eq:lax}. Writing $P=(x,t,\rho)$ for a nearby
point of the spectral cover, this column has the form
\begin{equation}\label{w:eq:column}
 \widehat{\mathbf v}_\varepsilon
  =\hbar^{m_\varepsilon}\widehat a_\varepsilon(P;\hbar)
       \binom{1}{\widehat r_\varepsilon(P;\hbar)}e^{\frac{S_\varepsilon(P)}{\hbar}},
 \qquad S_\varepsilon
  =\varepsilon\bigl(Z(P)-Z(P_*)\bigr)-\kappa_\varepsilon,
\end{equation}
where $\widehat r_\varepsilon$ is the simultaneous Riccati
solution of \autoref{w:prop:riccati}. The series
$\widehat a_\varepsilon=\underset{n\geq 0}{\sum}a_{\varepsilon,n}\hbar^n$
has holomorphic coefficients on a sufficiently small connected
neighbourhood $U$ of $P_*$, and $a_{\varepsilon,0}$ is nowhere
zero there. Its normalization is
\begin{equation}\label{w:eq:columninitial}
 \widehat a_\varepsilon(P_*;\hbar)=\widehat b_\varepsilon(\hbar).
\end{equation}
Thus the first component of $\widehat{\mathbf v}_\varepsilon$
at $P_*$ is exactly $\widehat c_\varepsilon$.
Equivalently, $\dd S_\varepsilon=\varepsilon\,\dd Z$ and
$S_\varepsilon(P_*)=-\kappa_\varepsilon$.

More explicitly, set
\begin{equation}\label{w:eq:PT}
 \widehat P_\varepsilon=\widehat L_{1,1}
                            +\widehat L_{1,2}\widehat r_\varepsilon,
 \qquad
 \widehat T_\varepsilon=\widehat A_{1,1}
                            +\widehat A_{1,2}\widehat r_\varepsilon.
\end{equation}
Then $P_{\varepsilon,0}=\varepsilon y$,
$T_{\varepsilon,0}=\varepsilon\rho$, and
$\partial_t\widehat P_\varepsilon=\partial_x\widehat T_\varepsilon$.
The ordinary formal one-form
\begin{equation}\label{w:eq:beta}
 \widehat\beta_\varepsilon
  =\frac{\widehat P_\varepsilon-\varepsilon y}{\hbar}\,\dd x
   +\frac{\widehat T_\varepsilon-\varepsilon\rho}{\hbar}\,\dd t
\end{equation}
is closed and has holomorphic coefficients on
$\mathring{\mathsf\Sigma}_{\rm pr}$. The amplitude is
\begin{equation}\label{w:eq:amplitudeprimitive}
 \widehat a_\varepsilon
   =\widehat b_\varepsilon
       \exp\!\left(\int_{P_*}^{P}\widehat\beta_\varepsilon\right),
 \qquad
 a_{\varepsilon,0}
   =b_{\varepsilon,0}
       \exp\!\left(\int_{P_*}^{P}\beta_{\varepsilon,0}\right).
\end{equation}
Integrals are coefficientwise on a sufficiently small simply
connected neighbourhood, or along a prescribed path on the
universal cover.
\end{theorem}
\begin{proof}
The proof is given in \autoref{AppendixC3}.
\end{proof}

\begin{corollary}[Formal WKB wave matrices]\label{w:cor:matrix}
For the prescribed ordered normalizations $\widehat c_+$ and
$\widehat c_-$, the two columns of \autoref{w:thm:wkb} give
the uniquely normalized formal WKB wave matrix
\begin{equation}\label{w:eq:normalizedwkb}
 \widehat\Psi=[\widehat{\mathbf v}_+\ \widehat{\mathbf v}_-]
   =\widehat E\exp\!\left(\frac{1}{\hbar}\diag(S_+,S_-)\right),
\end{equation}
where
\begin{equation}\label{w:eq:prefactor}
 \widehat E=
 \begin{pmatrix}
  \widehat a_+&\widehat a_-\\
  \widehat a_+\widehat r_+&\widehat a_-\widehat r_-
 \end{pmatrix}\diag(\hbar^{m_+},\hbar^{m_-})
   =\sum_{n\geq0}E_n\hbar^n.
\end{equation}
After restriction to a common neighbourhood $U$, all $E_n$ are
holomorphic. If $m_+=m_-=0$, the matrix $\widehat E$ is invertible
over holomorphic formal power series and
\begin{equation}\label{w:eq:leadingprefactor}
 E_0=
 \begin{pmatrix}1&1\\r_{+,0}&r_{-,0}\end{pmatrix}
     \diag(a_{+,0},a_{-,0}),\qquad
 \det E_0=-\frac{2\rho}{[A_0]_{1,2}}a_{+,0}a_{-,0}
    =-\frac{2\rho_*}{[A_0(P_*)]_{1,2}}b_{+,0}b_{-,0}\ne0.
\end{equation}
For arbitrary $m_\pm\geq0$, $\widehat E$ is invertible over
formal Laurent series. The initial condition is
\begin{equation}\label{w:eq:basenormalization}
 \widehat\Psi(P_*;\hbar)=
 \begin{pmatrix}1&1\\
       \widehat r_+(P_*;\hbar)&\widehat r_-(P_*;\hbar)
 \end{pmatrix}\diag(\widehat c_+,\widehat c_-).
\end{equation}
In particular, this prescribes arbitrary nonzero scalar initial
data on the two ordered formal solution lines.
\end{corollary}
\begin{proof}
The proof is given in \autoref{AppendixC4}.
\end{proof}

Taking $\widehat c_+=\widehat c_-=1$ specifies the
\emph{well-normalized} matrix at $P_*$. Each first component is
then $1$ at $P_*$, coefficientwise in $\hbar$, and
\[
 \widehat\Psi(P_*;\hbar)
  =\begin{pmatrix}1&1\\\widehat r_+(P_*;\hbar)&\widehat r_-(P_*;\hbar)
    \end{pmatrix}
  =\begin{pmatrix}1&1\\r_{+,0}(P_*)&r_{-,0}(P_*)\end{pmatrix}
     +O(\hbar).
\]
Thus its leading initial matrix is the common eigenvector matrix,
with each eigenvector normalized to have first component $1$.

\begin{proposition}[Basis and continuation of formal WKB solutions]
\label{w:prop:continuation}
Assume $m_+=m_-=0$, so the prescribed normalizations
$\widehat c_\pm$ are units of $\mathcal T_0$. The columns of
$\widehat\Psi$ form a $\mathcal T_0$-basis of the formal solutions
in the algebra of germs of \autoref{w:def:formal-algebra}.
With the ordered phases
fixed, two such WKB matrices differ by a unique diagonal matrix
of units of $\C[[\hbar]]$, independent of $(x,t)$. Allowing
additive constants in the phases introduces the corresponding
constant exponential factors; interchanging the eigenlines
interchanges the columns.

Each formal WKB column continues coefficientwise along every path
in $\mathring{\mathsf\Sigma}_{\rm pr}$, hence to its universal
cover. Its $\hbar$-adic order and the nonvanishing of its leading
amplitude are preserved. The same assertions hold for the wave
matrix. On overlapping projective charts the component ratios
transform by the corresponding fractional linear maps, and the
columns describe the same horizontal sections. Thus the local
column construction is available throughout
$\mathring{\mathsf\Sigma}$, using such charts when needed.
\end{proposition}
\begin{proof}
The proof is given in \autoref{AppendixC5}.
\end{proof}

\subsection{Factorial bounds for the WKB coefficients}
\label{w:subsec:factorial}

\begin{theorem}[Factorial bounds for the formal ratios and amplitudes]
\label{w:thm:gevrey}
Assume the hypotheses of \autoref{w:thm:wkb}, and suppose
that $\widehat L,\widehat A$ are locally uniformly of factorial
type: for every compact regular set $K$ there are $M_K>0$, $B_K>0$
such that
\[
 \sup_K(\|L_n\|+\|A_n\|)\leq M_K (B_K)^n n!,\qquad \forall\, n\geq0.
\]
Suppose also that the ordinary formal series
$\widehat b_\varepsilon$ in the prescribed normalizations are of
factorial type. Then the ratios $\widehat r_\varepsilon$, scalar amplitudes
$\widehat a_\varepsilon$, and the coefficients of
$\widehat P_\varepsilon,\widehat T_\varepsilon,
\widehat\beta_\varepsilon$ are locally uniformly of factorial
type. The same holds for the normalized primitives of
$\widehat\beta_\varepsilon$.

Consequently, both the reduced column prefactors
$\hbar^{-m_\varepsilon}e^{-\frac{S_\varepsilon}{\hbar}}
\widehat{\mathbf v}_\varepsilon
=\widehat a_\varepsilon(1,\widehat r_\varepsilon)^T$
and the full prefactors
$e^{-\frac{S_\varepsilon}{\hbar}}\widehat{\mathbf v}_\varepsilon$
are locally uniformly of factorial type (Gevrey--1).
In particular, for every compact subset $K$ of the universal
cover of $\mathring{\mathsf\Sigma}_{\rm pr}$, there are
$C_K,B_K>0$ such that
\begin{equation}\label{w:eq:gevrey}
 \sup_{P\in K}\|E_n(P)\|\leq C_K B_K^n n!,\qquad n\geq0.
\end{equation}
The constants may depend on $K$ and the prescribed normalizations,
but are independent of $n$. The estimates hold on a full
neighbourhood of every regular spatial double point with
$\det A_0\ne0$.
\end{theorem}
\begin{proof}
The proof is given in \autoref{AppendixC6}. It applies Nagumo
norms to \eqref{w:eq:rrecursion}, then uses the amplitude
reconstruction in \autoref{w:thm:wkb}, following
\cite[Appendix~B.3]{AMNO2026}.
\end{proof}

Factorial coefficient bounds alone do not prove summability.
The continuation and growth of the Borel transforms, followed
by the reconstruction of exact columns, are addressed separately
in \autoref{sec:exact}.

\subsection{Application to the six Painlev\'e systems}
\label{w:subsec:applications}

We now apply the formal results to the six Lax pairs, using the
spectral curves and exclusions listed in \autoref{w:subsec:spectral}.

\begin{corollary}[Formal WKB solutions for the six Painlev\'e systems]
\label{w:cor:painleve}
Let $J\in\{\mathrm I,\ldots,\mathrm{VI}\}$ and fix a regular
leading branch in a time-action chamber of \autoref{b:thm:completed}.
Insert its formal Hamiltonian solution $(\widehat q,\widehat p)$
into the Lax pair of \autoref{sec:systems}. Away from the
Lax poles and the auxiliary zero set $\det A_{J,0}=0$, the
resulting formal system has the unique formal Riccati solutions
of \autoref{w:prop:riccati}, and the local normalized
WKB columns and wave matrix of \autoref{w:thm:wkb} and
\autoref{w:cor:matrix}. Their
continuation, reconstruction and basis properties hold, and
their ordinary formal prefactors are locally uniformly of
factorial type (Gevrey--1), with the estimates
\eqref{w:eq:gevrey}, whenever the prescribed normalization
series are Gevrey--1. These estimates hold on every compact
subset of the regular cover avoiding
$x\in\mathcal P_J\cup\mathcal Z_J$. The excluded points are
the listed simple turning points and poles, together with
$x=\frac{1}{q_0(t)}$ in Painlev\'{e} III, which is an additional zero of the auxiliary spectral curve (see \eqref{w:eq:excludedpoints}).

In particular, at each ordinary spatial double point $a_J(t)$
on a regular finite-node chart,
\begin{equation}\label{w:eq:gapidentity}
 L_{J,0}(a_J(t),t)=0,\qquad
 4\bigl(-\det A_{J,0}(a_J(t),t)\bigr)
       =\Delta_J(t)=\partial_q\Phi_J(q_0(t),t)\ne0.
\end{equation}
Thus the ratios, amplitudes and wave-matrix
prefactors are jointly holomorphic through the moving double
point and satisfy the locally uniform factorial estimates there.
\end{corollary}
\begin{proof}
Formal flatness follows from the Hamiltonian equations, and
analytic composition transfers their factorial bounds to the
Lax coefficients. \autoref{w:subsec:casechecks} verifies
the six time gaps and projective charts, including
\eqref{w:eq:gapidentity}. The preceding results therefore apply.
\end{proof}

\section{Spatial Stokes graphs and exact WKB wave matrices}\label{sec:exact}
We upgrade the formal WKB data of \autoref{sec:wkb} to analytic
wave matrices solving both Lax equations. After defining the
spatial Stokes graphs and their lifts in \autoref{x:subsec:graphs},
\autoref{x:subsec:summation} gives the general construction on
families of regions regular for spatial summation. It first sums
the scalar ratios and then reconstructs the amplitudes from their
closed one-forms. For the six Painlev\'e systems,
\autoref{x:cor:admissiblewaves} then applies this construction
under time and spatial admissibility, using the Hamiltonian
Borel sums of \autoref{b:thm:completed}. In
\autoref{x:subsec:parameterconditions}, explicit parameter and
phase restrictions ensure spatial admissibility at generic
spatially regular times. Finally, \autoref{x:subsec:node} treats ordinary double
zeros by using a moving spatial coordinate and the auxiliary
time equation. The construction follows the Painlev\'e I strategy
of \cite{AMNO2026}.

\subsection{Spatial Stokes graphs, local geometry and region labels}\label{x:subsec:graphs}
The classical spectral curves and all their zeros and poles are
listed in \hyperref[w:subsec:painleve]{the paragraph on the six classical spectral curves}.

\begin{definition}[Spatially regular times]
\label{x:def:spatialregularity}
Fix a Painlev\'e case $J$ and a leading branch
$(q_0,p_0)$ on a branch domain $V$ in the sense of
\autoref{def:branch-domain}.
A time $t\in V$ is called \emph{spatially regular} if the
following conditions hold:
\begin{enumerate}
\item \emph{Regularity of the classical spatial spectral curve.}
The quadratic differential
$\varphi_0=-\det L_0(x,t)\,\dd x^2$
has one finite double zero and the prescribed simple zeros
(one for Painlev\'e I and two for Painlev\'e II--VI).
These zeros are pairwise distinct and distinct from the poles.
The poles and their orders are those specified by
\autoref{w:tab:casecurves}.

\item \emph{Regularity of the displayed Lax matrices.}
Away from their prescribed spatial poles, the Lax matrices
are holomorphic in $(q,p,t,\hbar)$ near
$(q_0(t),p_0(t),t,0)$.
In particular, the Painlev\'e III chart requires $p_0(t)\ne0$,
and the Painlev\'e VI chart requires $\theta_\infty\ne0$.
For Painlev\'e V, the denominator in
\eqref{w:eq:Vnode} is nonzero and
$k_{\mathrm V}(t)\notin\{0,1\}$.
\end{enumerate}
For the chosen leading branch, we denote the set of these
times by
\[
 V_{\mathrm{reg}}
 :=\{t\in V:t\text{ is spatially regular}\}.
\]
\end{definition}
The projective-chart condition $[A_0]_{1,2}\ne0$ in
\eqref{w:eq:projectivechart} is a local choice of scalar
coordinate, not an additional restriction on the time.

\begin{definition}[Spatial-action, covers and trajectories]
\label{x:def:spatialtrajectories}
Fix a direction $\alpha$ and a spatially regular time
$t\in V_{\mathrm{reg}}$ in the sense of
\autoref{x:def:spatialregularity}. Recall the leading spatial
quadratic differential and its spatial-action coordinate
\begin{equation}\label{eq:spatialdiff}
 \varphi_0=-\det L_0(x,t)\,\dd x^2=y(x,t)^2\,\dd x^2,
 \qquad s=2\int^x y(\xi,t)\,\dd\xi.
\end{equation}
The terminology \emph{spectral and spatial-action cover} refers to two successive
choices. First, we pass to the normalization of the spectral curve
$\Sigma_{J,t}$ from \autoref{w:subsec:painleve}; on this two-sheeted
cover, $y$ and the one-form $y\,\dd x$ are single-valued.
Normalization also separates the two local branches at the
spatial double zero.
Second, on its regular part we choose a cover on which the integral
of $y\,\dd x$ is single-valued, for example the universal cover.
Fixing a base point and an additive constant then defines $s$.
This second choice is needed because $y\,\dd x$ may have nonzero
periods, even after the sign of $y$ has been fixed.

A \emph{spatial trajectory of phase $\alpha$} is a maximal curve
through regular points of the $x$-plane whose local lifts satisfy
\[
 \operatorname{Im}\bigl(e^{-i\alpha}s\bigr)=\mathrm{constant}.
\]
Changing a local spatial-action branch replaces $s$ by $s+c$ or $-s+c$:
it therefore leaves these unoriented trajectories unchanged.
A \emph{critical trajectory} is such a trajectory having a zero
of $\varphi_0$ as an endpoint. It is regarded as issuing from that
zero and followed maximally until its other endpoint, if any.
Here and below, regular points exclude the zeros and poles of
$\varphi_0$.
\end{definition}

\begin{definition}[Spatial Stokes graphs and their properties]
\label{x:def:spatialgraph}
With the notation of \autoref{x:def:spatialtrajectories},
we define the spatial Stokes regions and distinguish the
geometric and analytic properties used in the summation
construction.
\begin{enumerate}
\item \emph{Spatial Stokes graph and regions.}
The spatial Stokes graph $\Gamma_{J,\alpha}(t)$ is the union of
the critical trajectories, completed at their endpoints, together
with all zeros and poles of $\varphi_0$, including infinity.
A \emph{spatial Stokes region} is a connected component of the
complement of this graph in the compactified $x$-plane. We write
\[
 \mathbb P^1\setminus\Gamma_{J,\alpha}(t)
       =\bigsqcup_{i=1}^{m_{J,\alpha}(t)} U_i(t),
\]
where $m_{J,\alpha}(t)$ denotes the number of spatial Stokes regions.
For the WKB construction on $U_i(t)$, we subsequently choose a component above it on the spectral cover and a spatial-action cover of that component. These lifts specify the branches of $y$
and $s$ used in the formulas: they do not change the region
$U_i(t)$ or its label in the $x$-plane.

\item \emph{Spatial admissibility.}
The spatial Stokes graph is \emph{spatially admissible in direction $\alpha$}, or
\emph{saddle-free}, if no critical trajectory joins two distinct
zeros and no critical trajectory returns to the zero from which
it issues. Thus spatial admissibility excludes saddle connections and
saddle loops, exactly as in \autoref{b:def:chambers} for the time-Stokes graph. Trajectories ending at infinite-spatial-action poles are allowed.

\item \emph{Time chambers for the spatial Stokes graph.}
A \emph{time chamber for the spatial Stokes graph} is a connected open
domain of spatially regular times on the chosen leading branch
$(q_0,p_0)$, in the sense of
\autoref{x:def:spatialregularity}, on which
the spatial Stokes graphs are spatially admissible and the labels of their
Stokes regions, together with their boundary incidences with
critical trajectories, zeros and poles, persist under continuous
variation of $t$. In particular, $m_{J,\alpha}(t)$ does not depend on $t$ inside this chamber and we shall write it as $m_{J,\alpha}$. Time chambers for the spatial Stokes graph are domains in the time variable but this notion is distinct from a time-action chamber of the time-Stokes graph in \autoref{b:def:chambers}.

\item \emph{Complete-strip property.}
A chosen spectral and spatial-action lift of a spatial Stokes region has the
\emph{complete-strip property} if every point lies in a lifted
complete spatial-action strip $H_d(s_*)$ of \eqref{b:eq:strip}, with a
slightly wider strip still inside the region. Both longitudinal
ends approach infinite-spatial-action poles, possibly the same pole, and
the closure of every narrower portion with bounded longitudinal
coordinate lies in a compact subset of the regular region.
For a family in $t$, these strips must lift holomorphically as
$(s,t)\mapsto(X(s,t),t)$ on a common strip over a small time
neighbourhood. Here $x=X(s,t)$ is the chosen inverse of the
spatial-action coordinate at fixed time:
\[
 s(X(s,t),t)=s,\qquad
 \partial_sX(s,t)=\frac{1}{2y(X(s,t),t)}.
\]
Thus the map returns from spatial-action coordinates $(s,t)$
to the original coordinates $(x,t)$, with the spectral sheet
and the inverse branch fixed by the chosen lift. Since $y\ne0$
inside a spatial Stokes region, this inverse exists locally;
the complete-strip property requires it on the whole common
strip, jointly holomorphically in $(s,t)$.
The endpoint convergence and compact-middle property are uniform
on smaller time neighbourhoods and narrower closed strips.

\item \emph{Regularity for spatial summation.}
A family of lifts is \emph{regular for spatial summation} if it
has the complete-strip property and the following uniform
coefficient condition holds on each strip family, after narrowing
the strip and shrinking the time neighbourhood if necessary.
There is an $\hbar$-independent holomorphic invertible frame $G$
such that $\mathbf v=G\mathbf w$ transforms the exact spatial
equation $\hbar\partial_x\mathbf v=L\mathbf v$ of \eqref{LaxPair},
after the change of coordinate $x=X(s,t)$, into
\[
 \hbar\partial_s\mathbf w
  =\left(\frac{1}{2}\sigma_3+B(s,t;\hbar)\right)\mathbf w,
 \qquad \widehat B=\sum_{n\ge1}B_n(s,t)\hbar^n.
\]
The entries satisfy hypothesis~(S) of \autoref{b:thm:sum}
uniformly on the full strip and smaller time neighbourhoods:
their Borel transforms extend to a common tube
$\Xi_{\alpha,\delta}$ with a bound $Ce^{c|\xi|}$, and
$B=\mathrm s_\alpha(\widehat B)$ on a common Borel disk
$S_{\alpha,R}$ with $R^{-1}>c$. The constants are independent
of the longitudinal strip coordinate.
\end{enumerate}
\end{definition}

\paragraph{Local geometry at zeros and poles of the classical spectral curve.}
At a zero $b$ of order $k$, write
$y^2=c_b(x-b)^k(1+O(x-b))$. There are $k+2$ incident arcs, with
initial tangents
\begin{equation}\label{eq:spatialtangents}
 (k+2)\arg(x-b)=2\alpha-\arg c_b\pmod{2\pi}.
\end{equation}
Thus a simple zero has three incident arcs and the double zero
has four. A pole of order $m>2$ has $m-2$ asymptotic directions;
a double pole is logarithmic. Spatial and time admissibility
now have the same meaning, but concern different graphs.
Neither is a definition of the coefficient bounds needed for
summation.

\paragraph{Geometric choice of the four nodal labels.}
\label{subsec:nodallabels}
The zeros belong to the graph, not to its open complementary
regions: saying that a region meets a zero will mean that the zero
lies in its boundary. We first choose the starting nodal arc
$\gamma_0$ geometrically, as specified case by case below, and
number the other outgoing arcs counterclockwise. Choose the sign
of the eigenvalue $y$ near the double zero $a$ of $y^2$ and the sign of
the Morse coordinate so that
\[
 s_a(x)=2\int_a^x y(\xi,t)\,\dd\xi,\qquad
 \zeta_{\rm lab}^2=e^{-i\alpha}s_a(x),\qquad
 \gamma_j:\ \arg\zeta_{\rm lab}=\frac{j\pi}{2}.
\]
Thus $\gamma_0$ is the positive real ray in the chosen Morse
coordinate; its choice is not independently reset by a principal
argument convention. The local sector germs are
\begin{equation}\label{eq:localABCD}
 \begin{aligned}
 \mathcal S_A:&\ 0<\arg\zeta_{\rm lab}<\frac{\pi}{2},
 &\mathcal S_B:&\ \frac{\pi}{2}<\arg\zeta_{\rm lab}<\pi,\\
 \mathcal S_C:&\ \pi<\arg\zeta_{\rm lab}<\frac{3\pi}{2},
 &\mathcal S_D:&\ \frac{3\pi}{2}<\arg\zeta_{\rm lab}<2\pi.
 \end{aligned}
\end{equation}
In particular $\gamma_0$ separates $D$ from $A$, and the four
labels always run counterclockwise. Different germs may belong to
one global region, as for $U_{BC}$ in V. Wave matrices are indexed
by a region and a chosen lift; $\Psi_A,\Psi_B,\Psi_C,\Psi_D$
denote the specified local germs even when their projected
regions coincide.

\paragraph{Global labels, simple zeros, and outgoing arcs.}
\label{subsec:spatialregioncounts}
For the reference parameters in \autoref{x:tab:figureparameters},
fix the labels by the following geometric rules. At each simple
zero $b_j$, number its three outgoing arcs $\eta_{j,0},
\eta_{j,1},\eta_{j,2}$ counterclockwise from the indicated starting
arc. Complete the names of the previously unlabelled regions at
$b_1$, and then at $b_2$.
\begin{itemize}
\item  \textbf{Painlev\'{e} I.} Let $U_D$ be the unique region whose boundary
contains both the double zero $a$ and the simple zero $b_1$.
Choose $\gamma_0$ as its counterclockwise boundary at $a$, then
label $A,B,C,D$ counterclockwise there. At $b_1$, choose
$\eta_{1,0}$ so that the sector immediately counterclockwise from
it belongs to $U_D$. The three sectors are then $D,E,F$ in
counterclockwise order.
\item \textbf{Painlev\'{e} II.} Let $U_D$ be the unique nodal region whose
boundary also contains a simple zero, and call that zero $b_1$;
the remaining simple zero is $b_2$. Choose $\gamma_0$ from $U_D$
as in Painlev\'{e} I. Starting with the $D$ sector at $b_1$, the counterclockwise sectors are $D,E,F$. The region $U_F$ also meets $b_2$; starting there with its $F$ sector gives $F,G,H$ counterclockwise. In each
triple, $\eta_{j,0}$ is the clockwise boundary of its first sector.
Thus $U_D,U_F$ are the two spatial-action-strip regions, and the remaining
six are spatial-action half-planes.
\item \textbf{Painlev\'{e} III.} Choose the nodal labels by taking $\gamma_0,
\gamma_1$ to be the two consecutive arcs from $a$ to $0$, with
$U_A$ between them counterclockwise; $\gamma_2,\gamma_3$ go to
infinity. The unique simple zero with arcs to $0$ is $b_1$;
the other is $b_2$. At $b_1$, take $\eta_{1,0}$ to be the arc
to $0$ whose counterclockwise side is $U_D$; then $\eta_{1,1}$
goes to infinity and $\eta_{1,2}$ is the other arc to $0$.
The sectors are $D,B,E$: $U_E$ lies between the two $b_1$--$0$
arcs. At $b_2$, all three arcs go to infinity; retain the order
$F,C,G$, so $U_F$ immediately precedes $U_C$ and $U_G$ immediately
follows it counterclockwise.
\item \textbf{Painlev\'{e} IV.} Call $b_1$ the simple zero joined to $0$.
The two nodal regions that also meet $b_1$ are labelled $U_C,U_D$
in counterclockwise order at $a$. Equivalently, $\gamma_3$ is
the nodal arc to $0$, with $U_C$ on its clockwise side and $U_D$
on its counterclockwise side. Take $\eta_{1,0}$ to be the arc
$b_1\to0$; the sectors at $b_1$ are $C,E,D$. The region $U_E$
also meets the other simple zero $b_2$; starting with this sector,
complete the labels $E,F,G$ counterclockwise there.
\item \textbf{Painlev\'{e} V.} The nodal sectors $B,C$ belong to $U_{BC}$,
$b_1$ is the simple zero with an arc to $1$, and $b_2$ is the
other simple zero. The counterclockwise sector triples are
$A,D,E$ at $b_1$ and $F,E,G$ at $b_2$. There are still four
local sectors at $a$: the two sides of $\gamma_2:a\to0$ reconnect
around $0$ inside $U_{BC}$. Choose the spatial-action cut from $0$ to
infinity along $\gamma_2\cup\gamma_1$, through $a$, and draw it
with charcoal dash--dots on these blue trajectories. It adds no
new contour edge and leaves six global regions. The zoom near $0$
marks $\mathcal S_B,\mathcal S_C$ as distinct local sectors of the
same region $U_{BC}$. Indeed,
$y=\pm\frac{\theta_0}{2x}+O(1)$ at $0$, so
$s=\pm\theta_0\log x+\text{holomorphic}$ and a positive circuit
changes $s$ by $\pm2\pi i\theta_0$. This cut fixes the logarithmic
branch without exchanging spectral sheets.
\item \textbf{Painlev\'{e} VI.} Define $b_1$ by its unique outgoing arc to $0$,
and call the other simple zero $b_2$. Set $\eta_{1,0}:b_1\to0$;
the other two arcs go to infinity. Their counterclockwise sector
triple is $E,D,E$: $U_D$ lies between the two infinity arms and
$U_E$ occupies the two sectors adjacent to the arm to $0$.
At $b_2$, start with $\eta_{2,0}:b_2\to t$; the next arcs go to
infinity and $1$, respectively, with sectors $A,C,B$.
At the node, $\gamma_1$ goes to $t$, $\gamma_2$ goes to $1$,
and $\gamma_0,\gamma_3$ go to infinity. These pole incidences fix
all five regions. In particular, $b_2\to1$ is a simple-zero
trajectory and is coloured yellow; the distinct trajectories
$a\to1$ and $a\to t$ are blue.
\end{itemize}
The complete incidence table is therefore
\begin{table}[H]
\centering\small
\renewcommand{\arraystretch}{1.2}
\begin{tabular}{|c|c|c|c|c|}
\hline
Case & Number & Nodal sectors $(A,B,C,D)$ & Sectors at $b_1$ & Sectors at $b_2$\\
\hline
I & 6 & $(A,B,C,D)$ & $(D,E,F)$ & ---\\

II & 8 & $(A,B,C,D)$ & $(D,E,F)$ & $(F,G,H)$\\

III & 7 & $(A,B,C,D)$ & $(D,B,E)$ & $(F,C,G)$\\

IV & 7 & $(A,B,C,D)$ & $(C,E,D)$ & $(E,F,G)$\\

V & 6 & $(A,BC,BC,D)$ & $(A,D,E)$ & $(F,E,G)$\\

VI & 5 & $(A,B,C,D)$ & $(E,D,E)$ & $(A,C,B)$\\
\hline
\end{tabular}
\caption{Region counts and cyclic sector incidences in the illustrated spatial chambers.}
\label{tab:region-incidence}
\end{table}

\begin{proposition}[Region count for an admissible spatial Stokes graph]
\label{prop:spatialregioncount}
Fix a Painlev\'e case $J$, a spatially regular time $t$ in
the sense of \autoref{x:def:spatialregularity}, and a
direction $\alpha$ for which $\Gamma_{J,\alpha}(t)$ is spatially
admissible in the sense of \autoref{x:def:spatialgraph}.
The quadratic differential $\varphi_0$ has one double zero.
Denote by $n_s$ and $n_p$ its numbers of simple zeros and poles,
respectively, including infinity among the poles.
Then the number of spatial Stokes regions is
\begin{equation}\label{eq:spatialregioncount}
 m_{J,\alpha}(t)=5+2n_s-n_p.
\end{equation}
\end{proposition}
\begin{proof}
All poles of $\varphi_0$ have order at least two. Spatial
admissibility therefore leaves only strips and half-planes
in the trajectory decomposition: ring or recurrent domains
would have saddle connections or saddle loops on their
boundaries. The exceptional cylinder without zeros is excluded
by the presence of the double zero. Consequently, the completed critical graph is finite, with every
edge joining a zero to a pole. Its complementary regions are
simply connected, so the graph is connected.
It has $1+n_s+n_p$ vertices and $4+3n_s$ edges, since the
double zero has valency four and each simple zero has
valency three. Euler's formula gives
\[
 m_{J,\alpha}(t)
 =(4+3n_s)-(1+n_s+n_p)+2
 =5+2n_s-n_p.
\]
\end{proof}
The pairs $(n_s,n_p)$ are $(1,1),(2,1),(2,2),(2,2),(2,3),(2,4)$
for Painlev\'{e} I--VI, giving
$m_{J,\alpha}(t)=6,8,7,7,6,5$ as the number of spatial Stokes regions when the spatial Stokes graph is admissible.

\begin{figure}[p]\centering
\includegraphics[width=.97\textwidth]{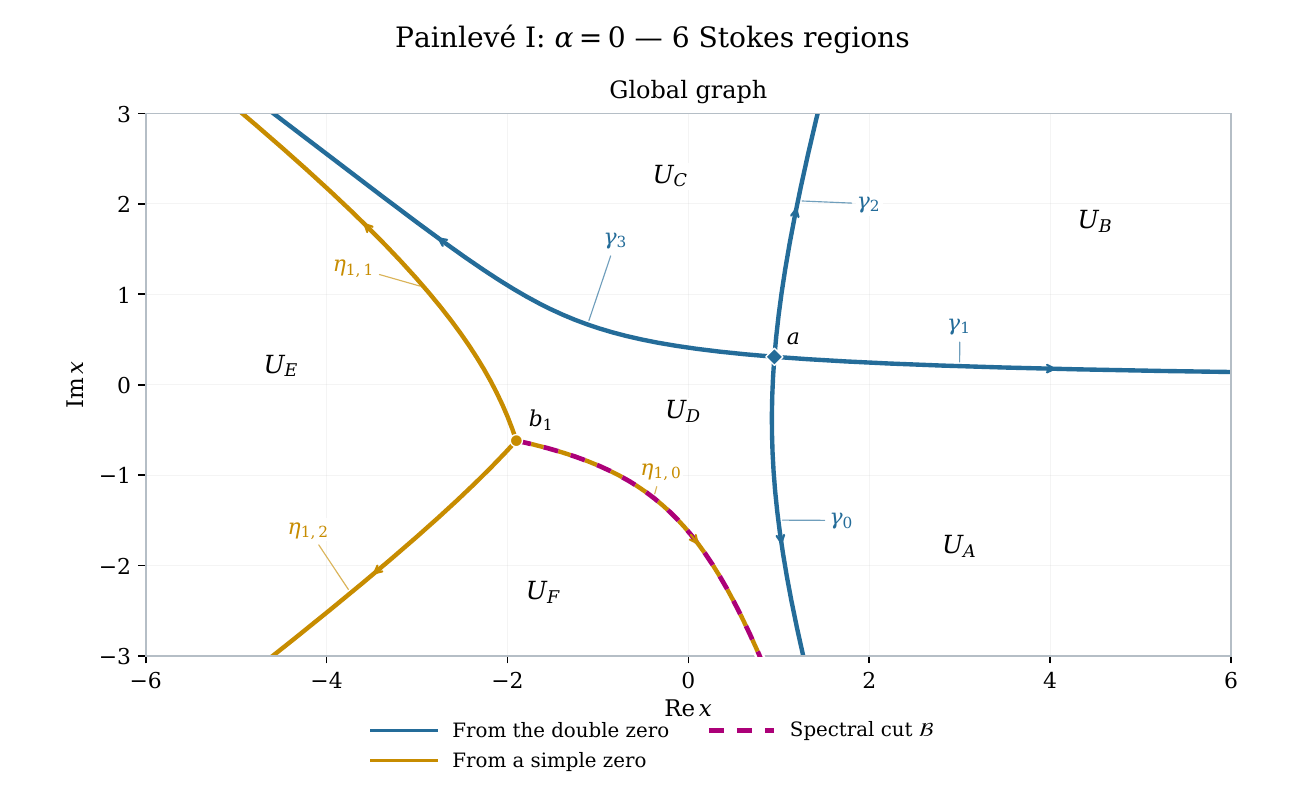}\\[5pt]
\includegraphics[width=.97\textwidth]{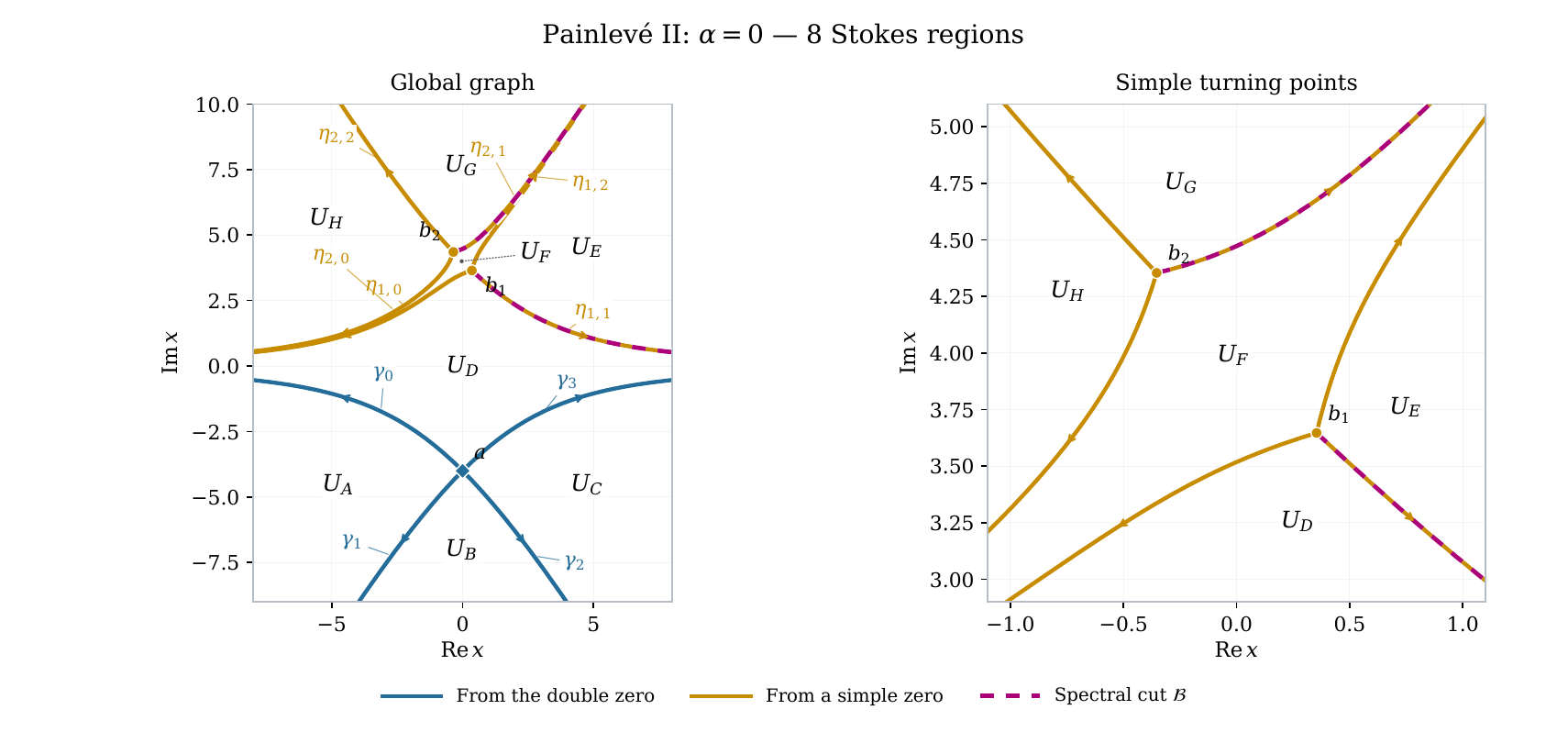}
\caption{Spatial Stokes graphs of Painlev\'{e} I and II at $\alpha=0$, with the
parameters in \autoref{x:tab:figureparameters}. All global regions are
labelled on the main panels, together with every $\gamma_i$ and
$\eta_{j,k}$. The detail in Painlev\'{e} II resolves the two simple turning points. Arrows point away from the zeros. Magenta dashes mark the
\hyperref[subsec:casecuts]{spectral cuts}.}\label{x:fig:I-II}
\end{figure}

\begin{figure}[p]\centering
\includegraphics[width=.97\textwidth]{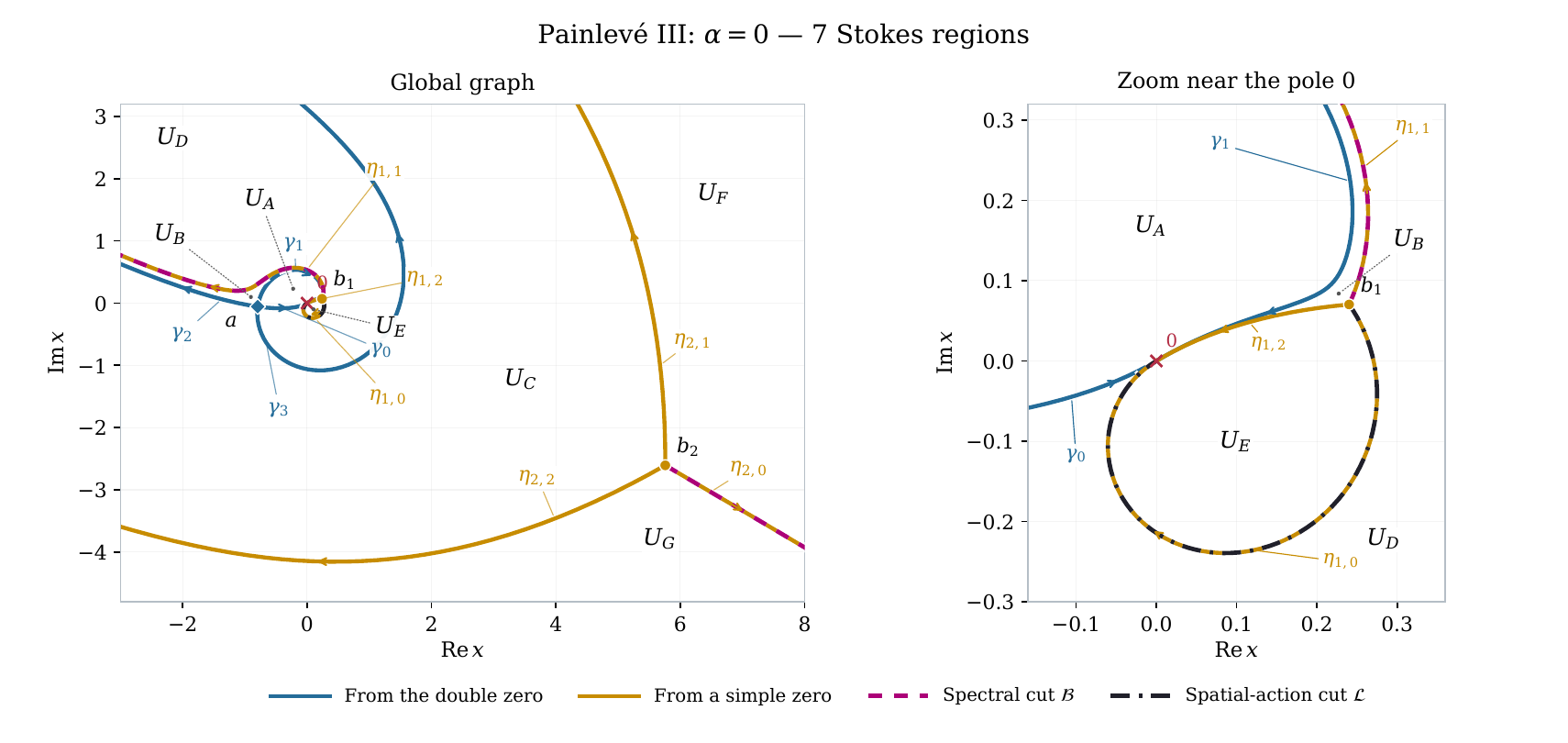}\\[5pt]
\includegraphics[width=.97\textwidth]{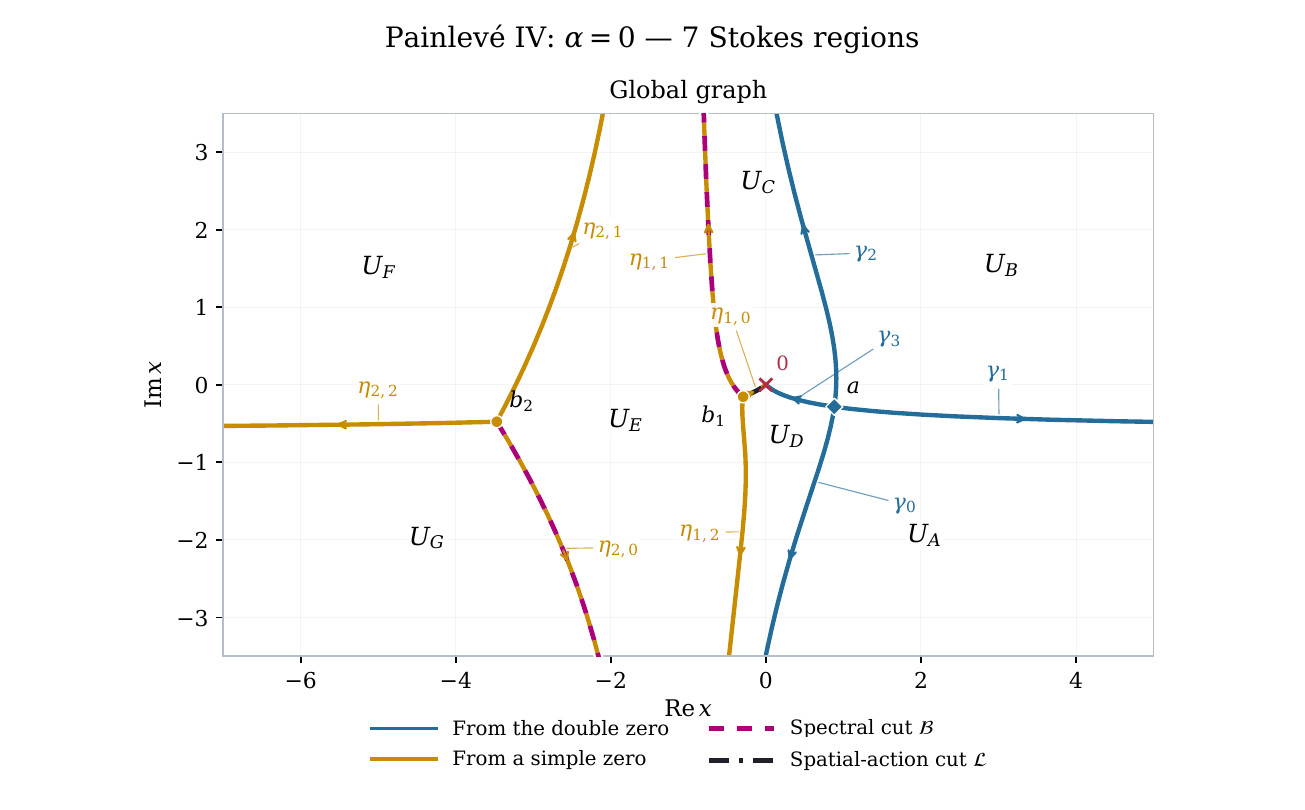}
\caption{Spatial Stokes graphs of Painlev\'{e} III and IV at $\alpha=0$.
The parameters, colours and local labels follow \autoref{x:tab:figureparameters} and \autoref{x:fig:I-II}. All region and arc labels are on the main panels; thin leaders resolve crowded labels in Painlev\'{e} III. The additional Painlev\'{e} III panel magnifies the pole $0$, the nearby simple zero $b_1$, and their incident arcs. Both cases have a finite pole at $x=0$. Bold, white-outlined magenta dashes and charcoal dash--dots mark spectral and additional spatial-action cuts,
respectively.}\label{x:fig:III-IV}
\end{figure}

\begin{figure}[p]\centering
\includegraphics[width=.97\textwidth]{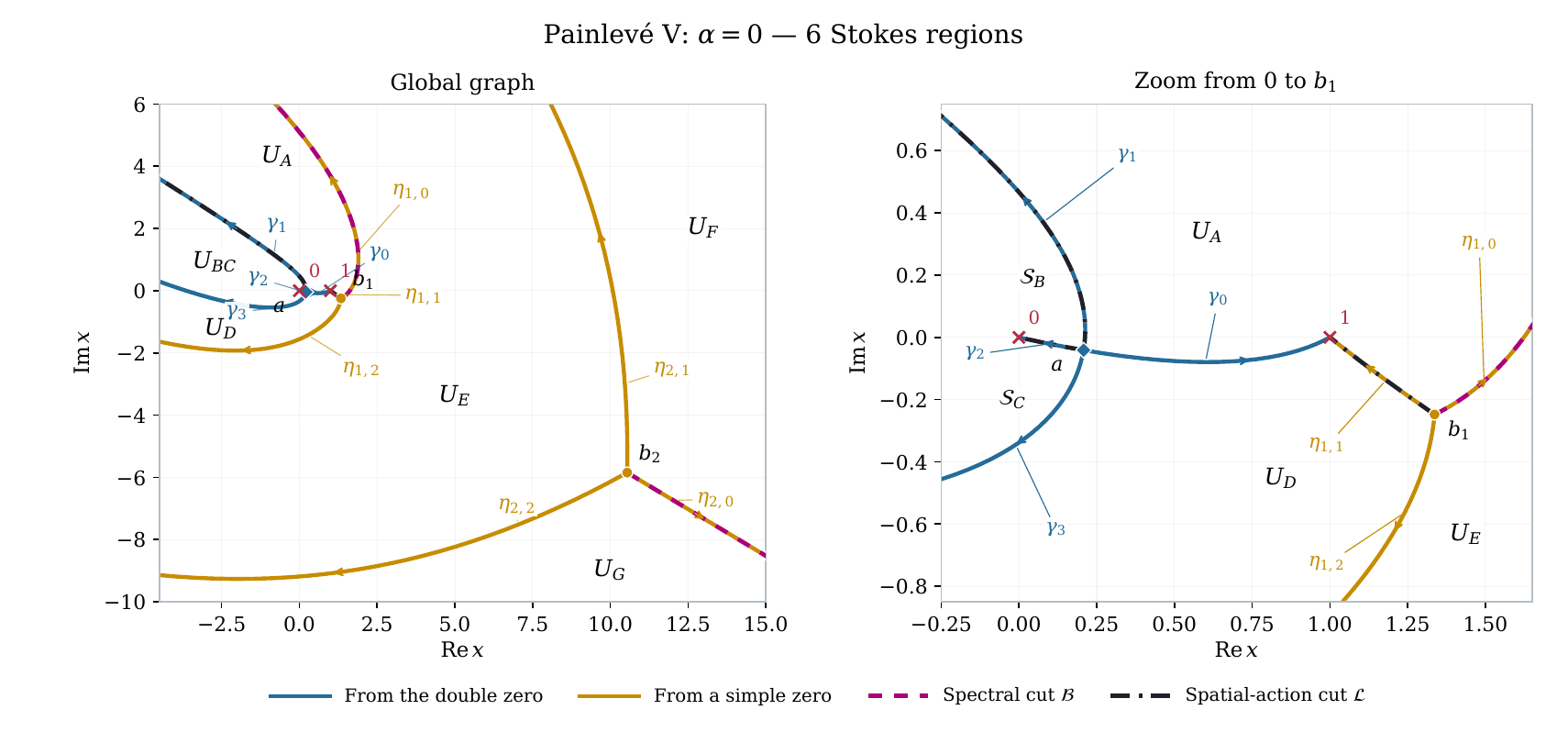}\\[5pt]
\includegraphics[width=.97\textwidth]{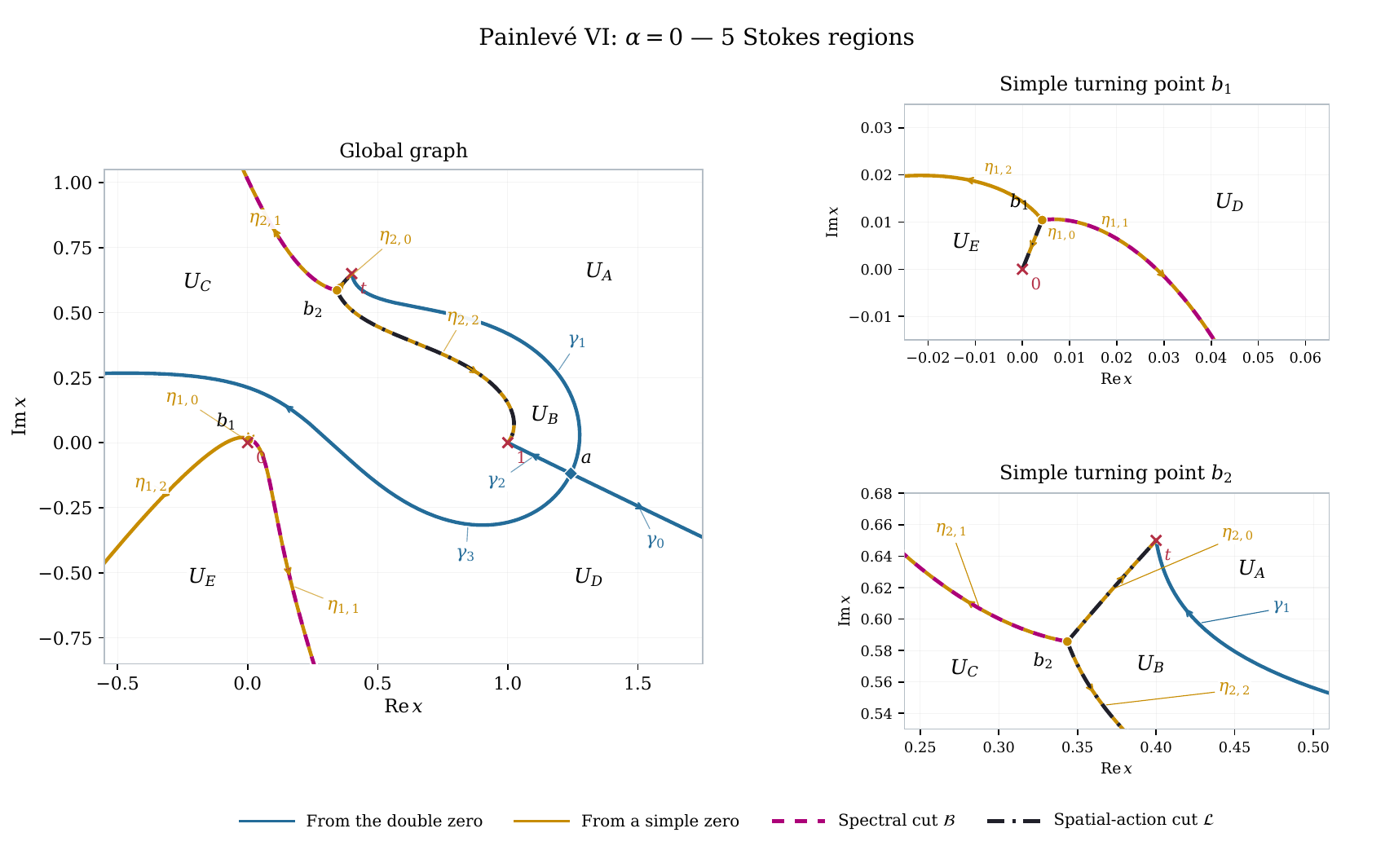}
\caption{Spatial Stokes graphs of Painlev\'{e} V and VI at $\alpha=0$.
The finite poles are $\{0,1\}$ for Painlev\'{e} V and $\{0,1,t\}$ for Painlev\'{e} VI. The main panels carry every region and arc label. The Painlev\'{e} V detail magnifies $0$, the nearby node, and $b_1$: its spatial-action cut follows $\gamma_2\cup\gamma_1$, and $\mathcal S_B,\mathcal S_C$ are local
sectors of the same global region $U_{BC}$. In Painlev\'{e} VI the right-hand
panels show $b_1$ near $0$ above and $b_2$ near $t$ below.
The repeated incidence at $b_1$ belongs to $U_E$.
Cuts and orientations follow \autoref{x:fig:III-IV}.
The Painlev\'{e} VI curve $\eta_{2,2}:b_2\to1$ is yellow, whereas
$\gamma_2:a\to1$ is blue: these are distinct trajectories.}\label{x:fig:V-VI}
\end{figure}

\paragraph{Six illustrations at phase zero.}
\autoref{x:fig:I-II}, \autoref{x:fig:III-IV} and \autoref{x:fig:V-VI} use $\alpha=0$ and
the parameter choices listed below:
\begin{table}[H]\centering
\[
\begin{array}{|c|c|c|}\hline
J&\text{monodromy parameters}&\text{time and branch}\\ \hline
\mathrm I&\text{none}&q_0=e^{\frac{i\pi}{10}},\quad t=-6e^{\frac{i\pi}{5}}\\
\mathrm{II}&\theta=1&q_0=-4i,\quad t=32+\frac{i}{4}\\
\mathrm{III},\mathrm{IV}&(\theta_0,\theta_\infty)=(1,3)&t=1+0.6i\\
\mathrm V&(\theta_0,\theta_1,\theta_\infty)=(1,2,7)&t=1+0.6i\\
\mathrm{VI}&(\theta_0,\theta_1,\theta_t,\theta_\infty)=(1,2,3,7)&t=0.4+0.65i \\\hline
\end{array}
\]
\caption{Parameters and leading branches used in the phase-zero spatial figures.}
\label{x:tab:figureparameters}
\end{table}
For Painlev\'{e} III--VI, choose the root $q_0$ of the corresponding leading
critical equation with largest real part at the displayed time.
The figures specify classical spatial embeddings. Their analytic
use also requires the time-admissibility hypothesis of
\autoref{b:thm:completed}; for Painlev\'{e} III--VI, we do not
assert this independent property for the exact numerical parameters
in \autoref{x:tab:figureparameters}. By
\autoref{b:prop:parameterwalls}, also avoiding the nontrivial residue
hyperplanes of \autoref{x:def:spatialresidue}, both phase conditions
can be satisfied by arbitrarily close monodromy parameters. The
displayed spatially admissible embeddings and algebraic regularity
persist for sufficiently small such perturbations and nearby regular
times. Thus the analytic
connection results apply, under their stated hypotheses, to the
labelled embeddings illustrated here.

Blue trajectories issue from the double zero and yellow trajectories
from the simple zeros; red crosses mark finite poles. Every main
panel displays all region names and all $\gamma_i,\eta_{j,k}$.
Thin leaders identify labels displaced from crowded arcs or regions.
Bold magenta dashes and charcoal dash--dots mark spectral and spatial-action cuts.
Each dash has a white outline separating it from the underlying
trajectory; the blue or yellow colour remains visible in the gaps.
Superposed cuts follow the original trajectory exactly; the display
introduces no geometric offset.
In Painlev\'{e} V, the cut from $0$ to infinity is superposed on
$\gamma_2\cup\gamma_1$; all selected cuts are transported with
the graph.

\clearpage

\begin{remark}[Time and spatial admissibility for Painlev\'e II]
\label{x:rem:PIItimespatial}
Time and spatial admissibility concern different graphs.
For Painlev\'e II with $\theta=i$ and $\alpha=0$, the time-Stokes
graph is nonadmissible by \autoref{b:prop:PIIclassification}.
Nevertheless, the classical spatial Stokes graph is well defined
at every chosen point $(q_0,t)$ of the leading curve
$2q_0^3+tq_0-i=0$ satisfying $6q_0^2+t\ne0$, independently
of the availability of a Borel-summed Hamiltonian solution.
In \autoref{fig:PII-spatial-exceptional}, we exhibit three
configurations along a path on this leading curve:
an admissible saddle-free spatial graph in panel~(a),
two connections from the double zero to the simple zeros
in panel~(b), and a connection between the simple zeros
in panel~(c).

\begin{figure}[H]
\centering
\includegraphics[width=\textwidth]{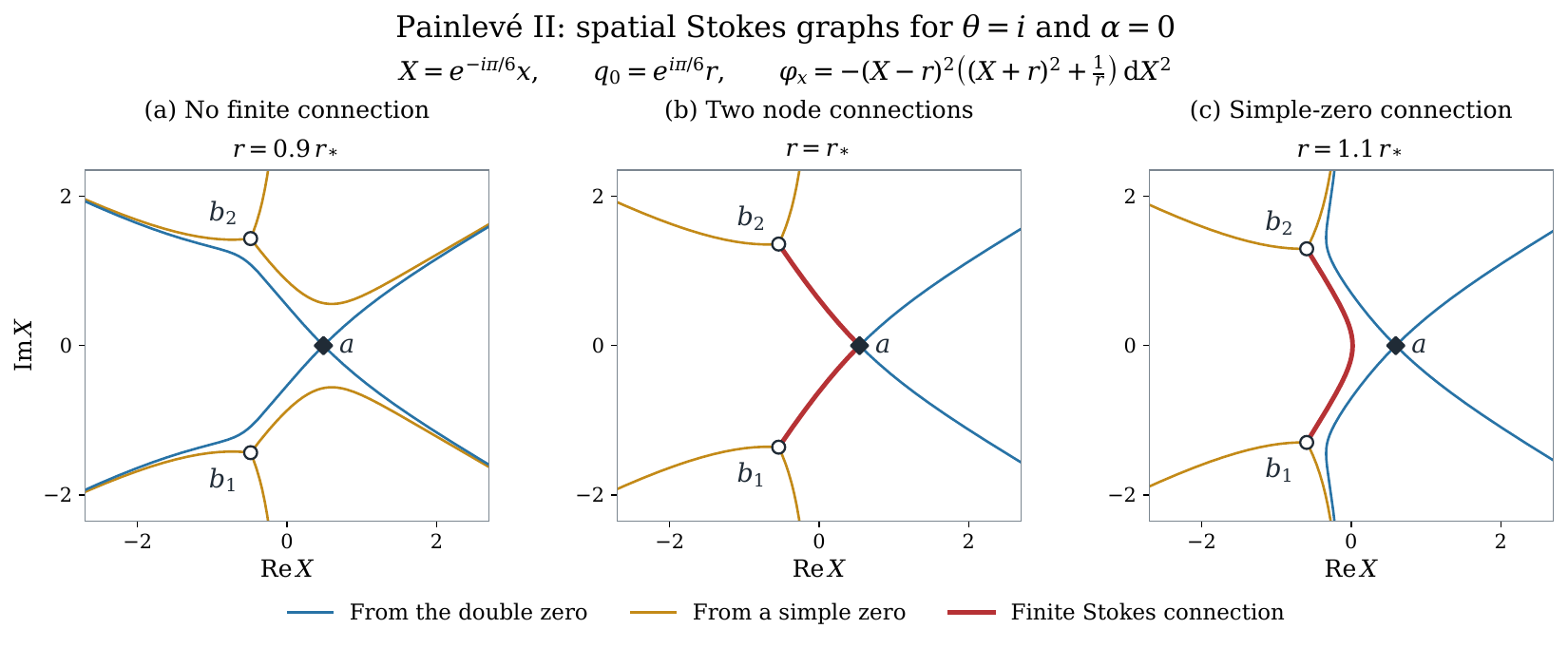}
\caption{Spatial Stokes graphs for Painlev\'e II with $\theta=i$
and $\alpha=0$, drawn in the rotated spatial coordinate
$X=e^{-\frac{i\pi}{6}}x$.
The positive real parameter $r$ describes the chosen path on
the leading curve through
$q_0(r)=e^{\frac{i\pi}{6}}r$ and
$t(r)=e^{\frac{i\pi}{3}}\left(\frac{1}{r}-2r^2\right)$.
The transition value $r_*\approx0.54144$
(i.e. $t\approx0.6303+1.0917i$) is the point where this path
crosses a time saddle connection on the normalized leading curve.
In (a), $r=0.9r_*$ (i.e. $t\approx0.7886+1.366i$):
all critical spatial trajectories tend to infinity.
In (b), $r=r_*$: two adjacent trajectories at the double zero
connect it to the two simple zeros.
In (c), $r=1.1r_*$ (i.e. $t\approx0.4848+0.8397i$):
a single trajectory connects the simple zeros.
The diamond marks the double zero $a$, the circles mark the
simple zeros, and red highlights the finite connections.}
\label{fig:PII-spatial-exceptional}
\end{figure}

Thus failure of time admissibility does not determine spatial
admissibility: it is compatible both with an admissible spatial
graph and with different types of finite spatial connections.
These observations concern only the classical geometry.
In all three cases, \autoref{b:thm:completed} cannot be applied
because its global time-admissibility hypothesis fails.
This does not by itself imply failure of Borel summability
at the selected times.
\end{remark}

\subsection{Borel summation on spatial Stokes regions: exact WKB wave matrices}
\label{x:subsec:summation}
We first give the construction independently of the explicit
Painlev\'e parameter conditions. In this subsection,
\autoref{x:def:spatialtrajectories} and \autoref{x:def:spatialgraph}
are applied to the leading spatial differential
$-\det L_0(x,t)\,\dd x^2$ of the Lax system under consideration.
Regular time domains are domains where its spectral data and
the leading eigenline charts of \autoref{w:subsec:spectral}
persist; no Painlev\'e Hamiltonian branch is required for this
general construction. Fix a direction $\alpha$ and an open
time domain $V\subset\C$. We consider a flat traceless
rank-two Lax system \eqref{LaxPair} whose exact matrices are the
entrywise locally uniform Borel sums
$L=\mathrm s_\alpha(\widehat L)$ and
$A=\mathrm s_\alpha(\widehat A)$ of the formal matrices in
\eqref{w:eq:lax}. On each chosen lifted region family over a
relatively compact time domain in $V$, the exact matrices $L,A$
are assumed jointly holomorphic in $(x,t,\hbar)$ for $\hbar$
in a common sufficiently small Borel disk $S_{\alpha,R}$.
We use the formal ratios $\widehat r_\pm$ constructed in
\autoref{w:prop:riccati} and the formal WKB columns of
\autoref{w:thm:wkb}. The chosen branches of the leading
eigenvalues $y$ and $\rho$ fix the labels $+$ and $-$ of
their common eigenlines, as in \eqref{w:eq:eigenform}.
Scalar ratios are considered on the projective charts of
\autoref{w:subsec:spectral}, where the component used as
denominator has a nonzero leading term. Our purpose is to prove
Borel summability of the formal ratios and amplitudes and
reconstruct the corresponding exact columns.

The analytic hypothesis for this subsection is regularity for
spatial summation, in the sense of the last item of
\autoref{x:def:spatialgraph}: the chosen lifts have persisting
complete spatial-action strips and their constant-gap remainders
satisfy hypothesis~(S) uniformly there. For a general Lax system,
spatial admissibility alone does not provide these uniform
analytic bounds. No explicit Painlev\'e formula or
pole-residue criterion enters the argument below.
The same scalar lemma will also be used on moving time-action
strips in \autoref{x:subsec:node}.

\begin{lemma}[Borel summation for scalar Riccati equations]
\label{x:lem:ratios}
Fix a direction $\alpha$, a reference coordinate value $z_*\in\C$,
a width $d>0$, and an open parameter domain $\mathcal K\subset\C^p$.
The point $z_*$ specifies the central line of the strip
$H_d(z_*)$ and no initial condition at $z_*$ is prescribed. On $H_d(z_*)\times\mathcal K$, consider the column equation
\begin{equation}\label{x:eq:constantgap}
 \hbar\partial_z\mathbf w
 =\left(\frac{1}{2}\sigma_3+B(z,k;\hbar)\right)\mathbf w,
 \qquad
 \widehat B(z,k;\hbar):=\sum_{n\ge1}B_n(z,k)\hbar^n,
\end{equation}
where $\mathbf w=(w_1,w_2)^T$ and $k$ is held fixed under
$\partial_z$. For columns whose leading directions are the
eigendirections $\C e_1$ and $\C e_2$ of
$\frac{1}{2}\sigma_3$, respectively, use the scalar charts
\begin{equation}\label{x:eq:columnratios}
 \mathbf w_+=w_{+,1}\binom{1}{g_+},
 \qquad
 \mathbf w_-=w_{-,2}\binom{g_-}{1},
 \qquad
 g_+=\frac{w_{+,2}}{w_{+,1}},
 \qquad
 g_-=\frac{w_{-,1}}{w_{-,2}}.
\end{equation}
These quotients concern two different columns and are not
reciprocals. Their corresponding Riccati equations are
\begin{align}
 \hbar\partial_zg_+
 &=B_{2,1}+(-1+B_{2,2}-B_{1,1})g_+-B_{1,2}g_+^2,
 \label{m:eq:riccati+}\\
 \hbar\partial_zg_-
 &=B_{1,2}+(1+B_{1,1}-B_{2,2})g_--B_{2,1}g_-^2.
 \label{m:eq:riccati-}
\end{align}

Assume that $B=\mathrm s_\alpha(\widehat B)$ entrywise,
that the coefficients $B_n$ are holomorphic on
$H_d(z_*)\times\mathcal K$, and that hypothesis~(S) of
\autoref{b:thm:sum} holds uniformly on
$H_d(z_*)\times\mathcal K'$ for every
$\mathcal K'\Subset\mathcal K$.

Then \eqref{m:eq:riccati+}--\eqref{m:eq:riccati-} admit unique
formal solutions with zero constant term,
\[
 \widehat g_\pm(z,k;\hbar)
 =\sum_{j\ge1}g_{\pm,j}(z,k)\hbar^j.
\]
For every $0<d'<d$ and $\mathcal K'\Subset\mathcal K$,
these series are uniformly Borel summable in direction $\alpha$
on $H_{d'}(z_*)\times\mathcal K'$. Their Laplace sums
$g_\pm:=\mathrm s_\alpha(\widehat g_\pm)$ are jointly holomorphic
on $H_{d'}(z_*)\times\mathcal K'\times S_{\alpha,R}$ for a common
$R>0$, solve the corresponding Riccati equations there, and,
for every integer $n\ge0$, satisfy
\[
 g_\pm(z,k;\hbar)
 =\sum_{j=1}^{n}g_{\pm,j}(z,k)\hbar^j+O(\hbar^{n+1})
\]
uniformly on $H_{d'}(z_*)\times\mathcal K'$ as $\hbar\to0$
within a common Borel disk $S_{\alpha,R}$.
Here $R>0$ is independent of $n$, while the implied constant
may depend on $n$, $d'$ and $\mathcal K'$.
\end{lemma}

\begin{proof}
Fix $0<d'<d$ and choose
$\mathcal K'\Subset\mathcal K''\Subset\mathcal K$.
The assumption concerns only the entries of $B$.
Explicitly, hypothesis~(S) provides
$\delta_0>0$, $C>0$, $c>0$, $R_0>0$, with $R_0^{-1}>c$, such that the
entrywise Borel transform
\[
 \B[\widehat B(z,k;\cdot)](\xi)
 =\sum_{n\ge1}B_n(z,k)\frac{\xi^{n-1}}{(n-1)!}
\]
continues jointly holomorphically to
$H_d(z_*)\times\mathcal K''\times\Xi_{\alpha,\delta_0}$ and
\begin{equation}\label{x:eq:ratioinput}
 \begin{aligned}&\sup_{(z,k)\in H_d(z_*)\times\mathcal K''}
 \left\|\B[\widehat B(z,k;\cdot)](\xi)\right\|
 \le Ce^{c|\xi|},\,\,\, \forall\,
 \xi\in\Xi_{\alpha,\delta_0}, \\
 &B(z,k;\hbar)
=\int_0^{e^{i\alpha}\infty}
 e^{-\frac{\xi}{\hbar}}
 \B[\widehat B(z,k;\cdot)](\xi)\,\dd\xi,
 \,\,\,\forall\, \hbar\in S_{\alpha,R_0}.
 \end{aligned}
\end{equation}
The Borel tube $\Xi_{\alpha,\delta_0}$ and Borel disk
$S_{\alpha,R_0}$ are defined in \autoref{b:thm:sum}.
The bounds are uniform along the entire strip:
neither end of
$\operatorname{Re}(e^{-i\alpha}(z-z_*))\in\R$
is truncated.

Taking the component quotients in \eqref{x:eq:columnratios}
gives \eqref{m:eq:riccati+}--\eqref{m:eq:riccati-}.
Since $\widehat B=O(\hbar)$, the leading right-hand sides
are $-g_+$ and $g_-$, whose linearizations at zero are
$-1$ and $+1$.
The remaining coefficient functions are entries of $B$
or differences of such entries, so they inherit
hypothesis~(S). The dependence on the scalar unknown
is polynomial of degree at most two.
The scalar case of \autoref{b:thm:sum} therefore applies
to both equations, giving formal uniqueness and uniform
directional Borel summability on
$H_{d'}(z_*)\times\mathcal K'$.

More precisely, choosing common constants for the two equations,
there exist $\delta>0$, $M>0$, $c_1>0$, $A>0$, $R>0$ such that
$\B[\widehat g_\pm]$ continue jointly holomorphically to
$H_{d'}(z_*)\times\mathcal K'\times\Xi_{\alpha,\delta}$ and
\[
 \sup_{(z,k)\in H_{d'}(z_*)\times\mathcal K'}
 \left|\B[\widehat g_\pm(z,k;\cdot)](\xi)\right|
 \le Me^{c_1|\xi|},
 \qquad \forall\,\xi\in\Xi_{\alpha,\delta}.
\]
With $R\le R_0$ and $R^{-1}>c_1$, their Laplace sums are
\[
 g_\pm(z,k;\hbar)
 =\int_0^{e^{i\alpha}\infty}
 e^{-\frac{\xi}{\hbar}}
 \B[\widehat g_\pm(z,k;\cdot)](\xi)\,\dd\xi,
 \qquad \forall\, \hbar\in S_{\alpha,R}.
\]
By the same theorem, these sums are holomorphic solutions
of the corresponding Riccati equations and, for every $N\ge1$,
satisfy
\begin{equation}\label{x:eq:ratiobounds}
 \sup_{(z,k)\in H_{d'}(z_*)\times\mathcal K'}
 \left|
 g_\pm(z,k;\hbar)
 -\sum_{j=1}^{N-1}g_{\pm,j}(z,k)\hbar^j
 \right|
 \le MA^N N!|\hbar|^N,
 \qquad \forall\,\hbar\in S_{\alpha,R}.
\end{equation}
The constants may depend on $d'$ and $\mathcal K'$,
but are independent of $z,k,\hbar$ and $N$.
Taking $N=n+1$ gives the stated remainder estimate,
on the same Borel disk for every $n\ge0$.
\end{proof}

\begin{remark}
This lemma concerns only the scalar Riccati equations.
No companion equation or flatness assumption is needed
for their Borel summation. Compatibility with the second
Lax equation is addressed in \autoref{x:cor:originalratios},
and reconstruction of the exact columns in
\autoref{x:lem:reconstruction}.
\end{remark}

\begin{corollary}[Borel summation of the formal projective ratios]
\label{x:cor:originalratios}
Fix a direction $\alpha$ and an open time domain $V\subset\C$.
Consider a flat traceless rank-two Lax system \eqref{LaxPair}
whose matrices are the entrywise locally uniform Borel sums
$L=\mathrm s_\alpha(\widehat L)$ and
$A=\mathrm s_\alpha(\widehat A)$ of the formal matrices in
\eqref{w:eq:lax}. Let $V_0\Subset V$ be a time chamber for the
spatial Stokes graph in the sense of \autoref{x:def:spatialgraph},
and fix $t_*\in V_0$. Choose a family $t\mapsto U_i(t)$ of
spatial Stokes regions over $V_0$ and a spectral and spatial-action
lift of this family that is regular for spatial summation.
Let $\mathcal U$ be an open subset of this lift on which
$\rho\ne0$ and $[A_0]_{1,2}\ne0$, as in
\eqref{w:eq:projectivechart}.

Then the formal ratios $\widehat r_\pm$ of
\autoref{w:prop:riccati} are locally uniformly Borel
summable in direction $\alpha$ on $\mathcal U$. In other words, their Laplace sums
\begin{equation}\label{x:eq:originalratios}
 r_\pm:=\mathrm s_\alpha(\widehat r_\pm)
\end{equation}
exist and have the following local holomorphy property: for every
relatively compact open subset
$\mathcal U'\Subset\mathcal U$, there exists
$R_{\mathcal U'}>0$ such that $r_\pm$ are jointly
holomorphic on $\mathcal U'\times S_{\alpha,R_{\mathcal U'}}$
and satisfy both Riccati equations
\eqref{w:eq:spaceRiccati} and \eqref{w:eq:timeRiccati} there, 
 with the exact Lax pair $(L,A)$. Moreover,
for every compact $K\Subset\mathcal U$, there exist
$R_K>0$, $C_K>0$, $A_K>0$ such that, for all $N\ge1$ and
$\hbar\in S_{\alpha,R_K}$,
\[
 \sup_{P\in K}\left|r_\pm(P;\hbar)-\sum_{n=0}^{N-1}r_{\pm,n}(P)\hbar^n\right|
 \le C_K (A_K)^N N!|\hbar|^N.
\]
\end{corollary}
\begin{proof}
Regularity for spatial summation supplies precisely the strip
families and coefficient hypothesis of \autoref{x:lem:ratios}.
Apply that lemma to the formal lines of \autoref{w:prop:riccati}
in the normalized frame, and then return to the original frame.
The two formal Riccati identities pass to the sums by the
summation algebra and Cauchy differentiation. The identification
and chart changes are detailed in \autoref{x:app:ratios}.
\end{proof}

\begin{lemma}[Reconstruction of exact WKB columns]\label{x:lem:reconstruction}
Use the Borel sums $r_\pm$ and the exact Lax matrices
$L=\mathrm s_\alpha(\widehat L)$ and
$A=\mathrm s_\alpha(\widehat A)$ of \autoref{x:cor:originalratios}.
Fix a lifted point $P_*=(x_*,t_*,\rho_*)$ in an open
projective chart $\mathcal U$ as in
\autoref{x:cor:originalratios}, and choose a lifted coordinate
polydisc $\Omega\simeq D_x\times D_t\Subset\mathcal U$
about $P_*$, with $D_t\Subset V_0$.
For $\varepsilon\in\{+1,-1\}$, prescribe
formal units $\widehat b_\varepsilon\in\C[[\hbar]]^\times$
that are Borel summable in direction $\alpha$, and set
$b_\varepsilon=\mathrm s_\alpha(\widehat b_\varepsilon)$.
Fix also $\kappa_\varepsilon\in\C$, the constant phase shifts
of \autoref{w:thm:wkb}, independent of $(x,t,\hbar)$.
We take $m_+=m_-=0$.

For a sufficiently small common Borel disk $S_{\alpha,R}$, define
on $\Omega\times S_{\alpha,R}$
\begin{equation} \label{x:eq:reconstruction}
 P_\varepsilon:=L_{1,1}+L_{1,2}r_\varepsilon,\quad
 T_\varepsilon:=A_{1,1}+A_{1,2}r_\varepsilon,\quad
 \beta_\varepsilon:=
 \frac{(P_\varepsilon-\varepsilon y)\,\dd x+
       (T_\varepsilon-\varepsilon\rho)\,\dd t}{\hbar}.
\end{equation}
These quantities are holomorphic on $\Omega\times S_{\alpha,R}$, and $\beta_\varepsilon$ is
closed and equals $\mathrm s_\alpha(\widehat\beta_\varepsilon)$,
where $\widehat\beta_\varepsilon$ is defined in \eqref{w:eq:beta}.
For $P=(x,t,\rho)\in\Omega$, choose a primitive
$\dd Z=y\,\dd x+\rho\,\dd t$ and set
\[
 a_\varepsilon(P;\hbar)=b_\varepsilon(\hbar)
       \exp\left(\int_{P_*}^{P}\beta_\varepsilon\right),
 \qquad
 S_\varepsilon(P)=\varepsilon\bigl(Z(P)-Z(P_*)\bigr)
                         -\kappa_\varepsilon.
\]
The integral is path-independent in $\Omega$, and
$a_\varepsilon(P_*;\hbar)=b_\varepsilon(\hbar)$,
$S_\varepsilon(P_*)=-\kappa_\varepsilon$.
The formal amplitudes of \autoref{w:thm:wkb} and the formal
prefactor \eqref{w:eq:prefactor} are locally uniformly Borel
summable there, with
$a_\varepsilon=\mathrm s_\alpha(\widehat a_\varepsilon)$ and
$E=\mathrm s_\alpha(\widehat E)$. The columns
 $v_\varepsilon=a_\varepsilon\binom{1}{r_\varepsilon}
                    e^{\frac{1}{\hbar}S_\varepsilon}$
form an invertible wave matrix
$\Psi=[v_+\ v_-]=E e^{\frac{1}{\hbar}\diag(S_+,S_-)}$ solving both
Lax equations \eqref{LaxPair}.

Moreover, for each fixed $t\in D_t$ and $\hbar\in S_{\alpha,R}$, these
local columns $v_\pm$ continue uniquely by the spatial Lax equation
throughout the chosen simply connected lift of the spatial
Stokes region containing $D_x$. This continuation is defined
for the columns themselves; their component ratios may require
changes of scalar chart. The Borel estimates are uniform on
compact subsets of the regular summation domains, with a common
disk that may shrink when the compact set is enlarged.
\end{lemma}
\begin{proof}
The algebra and holomorphic-substitution properties of Borel
summation in \autoref{b:thm:sum}, applied to the formal
reconstruction of \autoref{w:thm:wkb} and the sums of
\autoref{x:cor:originalratios}, show that $\beta_\varepsilon$
is the closed Borel sum of $\widehat\beta_\varepsilon$.
Integration on $\Omega$ followed by exponentiation gives
$a_\varepsilon$ and $E$ with the stated compact-set bounds. Direct differentiation,
using the Riccati equations, gives both Lax equations
\eqref{LaxPair}. Invertibility follows from
\eqref{w:eq:leadingprefactor} for sufficiently small $\hbar$.
For fixed $t$ and $\hbar$, the linear spatial equation has
holomorphic coefficients throughout the Stokes region, so the
columns continue uniquely on its chosen simply connected lift.
Flatness preserves the time equation, and tracelessness preserves
the nonzero determinant.
\end{proof}

\begin{theorem}[Exact WKB wave matrices on spatial Stokes regions]\label{thm:spatial}
Fix a direction $\alpha$ and an open time domain $V\subset\C$.
Consider a flat traceless rank-two Lax system \eqref{LaxPair}.
Its formal matrices $\widehat L,\widehat A$ in
\eqref{w:eq:lax} have holomorphic coefficients and satisfy
\eqref{w:eq:flat}. Let $V_0\Subset V$ be a simply connected
time chamber for the spatial Stokes graph in the sense of
\autoref{x:def:spatialgraph}, and fix $t_*\in V_0$.
Denote its labelled spatial Stokes regions by
$U_1(t),\ldots,U_m(t)$, and put
\[
 \mathcal U_i:=\{(x,t):t\in V_0,\ x\in U_i(t)\},
 \qquad \forall\, 1\le i\le m.
\]
Choose simply connected spectral and spatial-action lifts
$\widetilde{\mathcal U}_i$, with simply connected fibres
$\widetilde U_i(t)$, and assume that they are regular for
spatial summation in the sense of \autoref{x:def:spatialgraph}.
For some $R_0>0$, assume that $L,A$ are jointly holomorphic on
each $\widetilde{\mathcal U}_i\times S_{\alpha,R_0}$ and are
the entrywise locally uniform Borel sums
$L=\mathrm s_\alpha(\widehat L)$ and
$A=\mathrm s_\alpha(\widehat A)$ there.

In each $\widetilde U_i(t_*)$, fix a base point $P_{i,*}$
with $\rho\ne0$ in a projective chart
\eqref{w:eq:projectivechart}. Prescribe phase constants
$\kappa_{i,\pm}\in\C$ and direction-$\alpha$ Borel-summable
formal units $\widehat b_{i,\pm}\in\C[[\hbar]]^\times$.
These data determine the formal columns of
\autoref{w:thm:wkb}, with $m_+=m_-=0$ and the ordered
leading eigenlines of \eqref{w:eq:eigenform}.

After shrinking $V_0$ about $t_*$ if necessary, for each $i\in \llbracket 1,m\rrbracket$ 
there exist $0<R_i\le R_0$ and a jointly holomorphic invertible
wave matrix $\Psi_i$ on
$\widetilde{\mathcal U}_i\times S_{\alpha,R_i}$ solving
both equations of the Lax system \eqref{LaxPair}:
\[
 \hbar\partial_x\Psi_i=L\Psi_i,
 \qquad \hbar\partial_t\Psi_i=A\Psi_i.
\]
Thus, for every fixed $t\in V_0$ and
$\hbar\in S_{\alpha,R_i}$, $\Psi_i$ is defined throughout
the lifted spatial Stokes region $\widetilde U_i(t)$.
It has the form
\begin{equation}\label{x:eq:sectorwave}
 \Psi_i=E_i e^{\frac{1}{\hbar}S_i},\qquad
 E_i=\mathrm s_\alpha(\widehat E_i),\qquad
 S_i=\diag(S_{i,+},S_{i,-}),
\end{equation}
where
\[
 S_{i,\varepsilon}(P)
 =\varepsilon\bigl(Z_i(P)-Z_i(P_{i,*})\bigr)
   -\kappa_{i,\varepsilon},
 \qquad \dd Z_i=y\,\dd x+\rho\,\dd t,
\]
and $\widehat E_i$ is the formal prefactor
\eqref{w:eq:prefactor} continued from the prescribed base-point
data. The identity $E_i=\mathrm s_\alpha(\widehat E_i)$
holds locally uniformly: for every compact
$K\Subset\widetilde{\mathcal U}_i$, there are
$0<R_K\le R_i$ and $C_K>0$, $A_K>0$ such that
\begin{equation}\label{x:eq:wavebounds}
 \sup_{P\in K}
 \left\|E_i(P;\hbar)-\sum_{n=0}^{N-1}E_{i,n}(P)\hbar^n\right\|
 \le C_K (A_K)^N N!|\hbar|^N,
 \qquad \forall\,N\ge0,\quad \forall\, \hbar\in S_{\alpha,R_K}.
\end{equation}
The Borel-summed formal data determine $\Psi_i$ uniquely:
constructions with the same continued data agree on overlaps.
Changes of scalar chart for the component ratios do not affect
the wave matrix.
\end{theorem}
\begin{proof}
The assumed regularity for spatial summation permits the use of
\autoref{x:cor:originalratios}.
Apply \autoref{x:lem:reconstruction} at $P_{i,*}$ and set
$\Psi_i=[v_{i,+}\ v_{i,-}]$. This matrix is locally invertible
and solves both equations of \eqref{LaxPair}. The prescribed initial data
and the exact Lax coefficients have a common sufficiently small
Borel disk, after shrinking $V_0$ about $t_*$ if necessary. Linear analytic continuation extends
$\Psi_i$ to $\widetilde{\mathcal U}_i\times S_{\alpha,R_i}$;
flatness preserves the time equation and tracelessness preserves
the nonzero determinant. Along continuation paths, finite chains
of reconstruction charts give the summed prefactor and
\eqref{x:eq:wavebounds} on each compact subset, after shrinking
the Borel disk if necessary. Uniqueness of the Borel sums
identifies the constructions on overlaps and fixes the prescribed
normalization.
\end{proof}

Uniqueness in \autoref{thm:spatial} concerns the Borel sums
of the prescribed formal prefactors, with the full Borel-disk
bounds \eqref{x:eq:wavebounds}. An asymptotic expansion on a
narrow sector alone would not imply this uniqueness.

\begin{corollary}[Exact WKB matrices from time and spatial admissibility]
\label{x:cor:admissiblewaves}
Fix a Painlev\'e case $J$, algebraically generic monodromy
parameters in the sense of \autoref{b:def:generic}, and a
direction $\alpha$ for which the time-Stokes graph is admissible
in the sense of \autoref{b:def:chambers}. Choose a leading branch
and a time-action chamber $V$ as in \autoref{b:thm:completed}.
Let $t_*\in V_{\mathrm{reg}}$, as defined in
\autoref{x:def:spatialregularity}, and assume that
$\Gamma_{J,\alpha}(t_*)$ is spatially admissible in the sense
of \autoref{x:def:spatialgraph}.

Then $t_*$ has a sufficiently small simply connected time
chamber for the spatial Stokes graph $V_0\Subset V_{\mathrm{reg}}$.
Each family of spatial Stokes regions over $V_0$ admits spectral
and spatial-action lifts regular for spatial summation.
Insert the Hamiltonian Borel sums of \autoref{b:thm:completed}
into the Lax matrices and prescribe the normalization data of
\autoref{thm:spatial}. In every spatial Stokes region there is
an invertible exact WKB wave matrix
\[
 \Psi_i=E_i e^{\frac{1}{\hbar}S_i},\qquad
 E_i=\mathrm s_\alpha(\widehat E_i),\qquad
 \hbar\partial_x\Psi_i=L\Psi_i,\qquad
 \hbar\partial_t\Psi_i=A\Psi_i.
\]
It is jointly holomorphic on the chosen simply connected lifted
region family and a sufficiently small Borel disk, with the
domains, uniqueness for prescribed formal data, and compact-set
factorial remainder bounds of \autoref{thm:spatial}.
Thus no strip or coefficient-bound assumption is required in
addition to algebraic time genericity, spatial regularity,
and time and spatial admissibility.
\end{corollary}
\begin{proof}
\autoref{b:thm:completed} supplies the Hamiltonian Borel sums.
\autoref{x:app:admissiblewaves} proves that spatial admissibility
gives persisting complete strips and verifies the uniform
coefficient bounds for the six Lax pairs. Hence their lifted
region families are regular for spatial summation, and
\autoref{thm:spatial} applies.
\end{proof}

\autoref{x:cor:admissiblewaves} applies whenever both time and spatial Stokes
graphs are admissible in the same direction, under the stated
algebraic and regularity conditions. The next subsection gives
explicit restrictions on the monodromy parameters and the phase
that guarantee spatial admissibility outside an exceptional set
of spatially regular times. The time-admissibility hypothesis remains the
one established in \autoref{sec:borel}.

\subsection{Sufficient conditions for exact WKB wave matrices}
\label{x:subsec:parameterconditions}
We now give sufficient parameter and phase conditions for the
spatial-admissibility hypothesis of
\autoref{x:cor:admissiblewaves}. The pole-residue conditions
below imply spatial admissibility at generic spatially regular times.
Together with algebraic time genericity and admissibility of the
time-Stokes graph, they therefore yield exact WKB wave matrices
through \autoref{x:cor:admissiblewaves}. Exceptional times with
finite spatial connections may still occur.

\paragraph{Pole residues and explicit parameter conditions.}
Let $\omega_J=y\,\dd x$ on the compact normalization of the
spatial spectral curve. In Painlev\'{e} II--VI, each spatial pole has two lifts
whose residues are opposite. \autoref{x:tab:spatialresidues}
groups, for each pole, its order as a pole of $\varphi_0$ and
the two residues of $\omega_J$ above it. For Painlev\'{e} I, infinity has a
single lift and its residue is zero.
\begin{table}[H]\centering\small
\renewcommand{\arraystretch}{1.65}
\begin{tabular}{|c|c|c|c|c|}
\hline
Case & $x=\infty$ & $x=0$ & $x=1$ & $x=t$\\
\hline
I & $(7;0)$ & --- & --- & ---\\
\hline
II & $(8;\pm\theta)$ & --- & --- & ---\\
\hline
III & $\left(4;\pm\frac{\theta_\infty}{2}\right)$
 & $\left(4;\pm\frac{\theta_0}{2}\right)$ & --- & ---\\
\hline
IV & $(6;\pm\theta_\infty)$ & $(2;\pm\theta_0)$ & --- & ---\\
\hline
V & $\left(4;\pm\frac{\theta_\infty}{2}\right)$
 & $\left(2;\pm\frac{\theta_0}{2}\right)$
 & $\left(2;\pm\frac{\theta_1}{2}\right)$ & ---\\
\hline
VI & $\left(2;\pm\frac{\theta_\infty}{2}\right)$
 & $\left(2;\pm\frac{\theta_0}{2}\right)$
 & $\left(2;\pm\frac{\theta_1}{2}\right)$
 & $\left(2;\pm\frac{\theta_t}{2}\right)$\\
\hline
\end{tabular}
\caption{Spatial poles, their orders and their spatial-action residues.
An entry $(m;\pm r)$ gives the order $m$ of
$\varphi_0=y^2\,\dd x^2$ at the column's pole and the residues
$\pm r$ of $\omega_J$ at its two spectral lifts. At infinity, the order includes the factor $\dd x^2$. }
\label{x:tab:spatialresidues}
\end{table}

Choose one residue from each opposite pair and collect them in
the tuple $\mathbf r_J^{\rm sp}=(r_{J,\ell}^{\rm sp})_\ell$,
following the column order in \autoref{x:tab:spatialresidues}. The signs chosen for its entries do not
affect the following condition. In Painlev\'e I the tuple is empty.

\begin{definition}[Generic monodromy parameters at a fixed phase]
\label{x:def:spatialresidue}
Fix a Painlev\'e case $J$ and a direction $\alpha$.
Its monodromy parameters are called \emph{generic at phase
$\alpha$} if the following two conditions hold:
\begin{enumerate}
\item \emph{Algebraic time genericity.}
The monodromy parameters satisfy \autoref{b:def:generic}.

\item \emph{Spatial pole-residue condition.}
The spatial residues satisfy
\begin{equation}\label{x:eq:spatialresiduecondition}
 \operatorname{Re}\!\left(e^{-i\alpha}
          \sum_\ell\epsilon_\ell r^{\rm sp}_{J,\ell}\right)\ne0
 \quad\text{whenever}\quad
 \sum_\ell\epsilon_\ell r^{\rm sp}_{J,\ell}\ne0,
 \qquad \forall\,\epsilon_\ell\in\{-1,0,1\}.
\end{equation}
Equivalently, no rotated residue sum belongs to
$i\R^*:=\{ir:r\in\R\setminus\{0\}\}$.
\end{enumerate}
A zero residue sum imposes no phase restriction, but remains
allowed only when it is not excluded by the algebraic conditions
in the first item. For fixed monodromy parameters $\boldsymbol\theta$, denote by
\[
 \mathcal E^{\rm sp}_{\rm res}(\boldsymbol\theta)
 :=
 \bigcup_{\substack{
       \epsilon_\ell\in\{-1,0,1\}\\
       \sum_\ell\epsilon_\ell r^{\rm sp}_{J,\ell}\ne0}}
 \left\{
   \alpha'\in\R/(2\pi\mathbb Z):
   \operatorname{Re}\!\left(
      e^{-i\alpha'}\sum_\ell\epsilon_\ell r^{\rm sp}_{J,\ell}
   \right)=0
 \right\}
\]
the set of directions excluded by the spatial pole-residue
condition. It is finite, since there are finitely many residue
sums and each nonzero sum excludes exactly two directions
modulo $2\pi$. In Painlev\'e I,
$\mathcal E^{\rm sp}_{\rm res}=\varnothing$.

For a fixed direction $\alpha$, denote by
$\mathcal M^{\rm gen}_{J,\alpha}$ the set of monodromy
parameters generic at phase $\alpha$. Equivalently,
\[
 \mathcal M^{\rm gen}_{J,\alpha}
 :=
 \left\{
 \boldsymbol\theta:
 \begin{array}{l}
 \boldsymbol\theta\text{ satisfies }\autoref{b:def:generic},
 \\[2pt]
 \alpha\notin
 \mathcal E^{\rm sp}_{\rm res}(\boldsymbol\theta)
 \end{array}
 \right\}.
\]
\end{definition}

The corresponding conditions for the six Painlev\'{e} cases are given in \autoref{x:tab:spatialresidueconditions}.

\begin{table}[H]\centering\small
\setlength{\tabcolsep}{4pt}
\renewcommand{\arraystretch}{1.65}
\begin{tabular}{|c|p{.46\textwidth}|p{.40\textwidth}|}
\hline
Case & Spatial residue condition at phase $\alpha$
 & Algebraic genericity of \autoref{b:def:generic}\\
\hline
I & No restriction. & No restriction.\\
\hline
II & $e^{-i\alpha}\theta\notin i\R^*$ & $\theta\ne0$\\
\hline
III & $\begin{aligned}[t]
 &e^{-i\alpha}\theta_0,\ e^{-i\alpha}\theta_\infty\notin i\R^*,\\
 &e^{-i\alpha}(\theta_0\pm\theta_\infty)\notin i\R^*
 \end{aligned}$
 & $\theta_0\theta_\infty(\theta_0^2-\theta_\infty^2)\ne0$\\[3pt]
\hline
IV & $\begin{aligned}[t]
 &e^{-i\alpha}\theta_0,\ e^{-i\alpha}\theta_\infty\notin i\R^*,\\
 &e^{-i\alpha}(\theta_0\pm\theta_\infty)\notin i\R^*
 \end{aligned}$
 & $\theta_0(\theta_0^2-\theta_\infty^2)\ne0$\\[3pt]
\hline
V & $\begin{aligned}[t]
 &e^{-i\alpha}\theta_j\notin i\R^*
       &&(j\in\{0,1,\infty\}),\\
 &e^{-i\alpha}(\theta_i\pm\theta_j)\notin i\R^*
       &&(i<j),\\
 &e^{-i\alpha}(\theta_0\pm\theta_1\pm\theta_\infty)
       \notin i\R^*
 \end{aligned}$
 & $\begin{aligned}[t]
 &\theta_0\theta_1\theta_\infty(\theta_0^2-\theta_1^2)\bigl((\theta_0-\theta_1)^2-\theta_\infty^2\bigr)\\
 &\quad{}\times\bigl((\theta_0+\theta_1)^2-\theta_\infty^2\bigr)\ne0
 \end{aligned}$\\[3pt]
\hline
VI & $\begin{aligned}[t]
 &e^{-i\alpha}\theta_j\notin i\R^*
       &&(j\in\{0,1,t,\infty\}),\\
 &e^{-i\alpha}(\theta_i\pm\theta_j)\notin i\R^*
       &&(i<j),\\
 &e^{-i\alpha}(\theta_i\pm\theta_j\pm\theta_k)\notin i\R^*
       &&(i<j<k),\\
 &e^{-i\alpha}(\theta_0\pm\theta_1\pm\theta_t\pm\theta_\infty)
       \notin i\R^*
 \end{aligned}$
 & $\begin{aligned}[t]
 &\theta_j\ne0\quad(j\in\{0,1,t,\infty\}),\\
 &\theta_i\pm\theta_j\ne0\quad(i<j),\\
 &\theta_\infty\pm\theta_0\pm\theta_1\pm\theta_t\ne0
 \end{aligned}$\\[3pt]
\hline
\end{tabular}
\caption{Combined pole-residue and algebraic genericity conditions
of \autoref{x:def:spatialresidue}: both columns are required.
The middle column excludes the indicated nonzero purely imaginary
rotated combinations; the last column additionally excludes the
listed zero combinations. All signs are independent. Index inequalities
refer to the fixed order of labels $0,1,t,\infty$, omitting labels
absent from the case. The restrictions on the chosen time and leading
branch remain in force.}
\label{x:tab:spatialresidueconditions}
\end{table}

The Hamiltonian Borel sums require admissibility of the
time-Stokes graph in addition to genericity at phase $\alpha$.
The following theorem combines these assumptions with
\autoref{x:cor:admissiblewaves}.

\begin{theorem}[Exact WKB wave matrices for the six Painlev\'e systems]
\label{x:thm:painleveexact}
Fix $J\in\{\mathrm I,\ldots,\mathrm{VI}\}$, a direction $\alpha$,
and monodromy parameters
$\boldsymbol\theta\in\mathcal M^{\rm gen}_{J,\alpha}$, generic
at phase $\alpha$ in the sense of \autoref{x:def:spatialresidue}.
Assume that the time-Stokes graph is admissible in direction
$\alpha$ in the sense of \autoref{b:def:chambers}.
Choose a leading branch and a time-action chamber $V$ as in
\autoref{b:thm:completed}, and let $V_{\mathrm{reg}}$ be its
set of spatially regular times from
\autoref{x:def:spatialregularity}.

The set
\[
 V_{\rm good}:=\{t\in V_{\mathrm{reg}}:
       \Gamma_{J,\alpha}(t)\text{ is spatially admissible}\}
\]
is open and dense in $V_{\mathrm{reg}}$ and has full planar measure.
Its complement is contained in a countable union of smooth
real-analytic curves. Every $t_*\in V_{\rm good}$ lies in a
sufficiently small simply connected time chamber for the spatial
Stokes graph $V_0\Subset V_{\rm good}$, as defined in
\autoref{x:def:spatialgraph}. For each spatial Stokes region
$U_i(t)$ in this chamber, and any base points, phase constants
and Borel-summable formal units prescribed as in
\autoref{thm:spatial}, there is a jointly holomorphic invertible wave
matrix on the chosen simply connected lifted region family,
\[
 \Psi_i=E_i e^{\frac{1}{\hbar}S_i},\qquad
 E_i=\mathrm s_\alpha(\widehat E_i),\qquad
 \hbar\partial_x\Psi_i=L\Psi_i,\qquad
 \hbar\partial_t\Psi_i=A\Psi_i.
\]
Here $(L,A)$ are obtained from the Hamiltonian Borel sums of
\autoref{b:thm:completed}. The domains, uniqueness for prescribed
formal data, and compact-set factorial remainder bounds are
those of \autoref{thm:spatial}. In particular, for each fixed
$t\in V_0$, $\Psi_i$ is defined throughout the chosen lift of
$U_i(t)$ for $\hbar$ in a sufficiently small Borel disk.
No additional strip or coefficient-bound assumption is required.
\end{theorem}
\begin{proof}
The residue condition and relative spatial-action calculation
in \autoref{x:app:spatialgeometry} show that spatial
nonadmissibility is confined to a countable union of smooth
real-analytic curves, while admissible times form an open set.
This gives $V_{\rm good}$. Apply
\autoref{x:cor:admissiblewaves} at each $t_*\in V_{\rm good}$.
\end{proof}

\begin{corollary}[Explicit parameter and phase conditions for I and II]
\label{x:rem:explicitphases}
For Painlev\'e I, the conclusions of
\autoref{x:thm:painleveexact} hold for every direction $\alpha$.
For Painlev\'e II, they hold whenever
\begin{equation}\label{x:eq:PIIexactphases}
 \theta\ne0
 \qquad\text{and}\qquad
 \arg\theta\not\equiv\alpha+\frac{\pi}{2}\pmod\pi.
\end{equation}
In both cases, choose the leading branch and time-action chamber
as in that theorem and restrict to its set of spatially regular
times $V_{\mathrm{reg}}$ from
\autoref{x:def:spatialregularity}. Thus exact WKB wave matrices exist in every spatial
Stokes region on the resulting time chambers for the spatial
Stokes graph.
\end{corollary}
\begin{proof}
For Painlev\'{e} I, there is no monodromy restriction, the spatial residue
condition is empty, and every direction is time-admissible by
\autoref{PropAdminP1}. For Painlev\'{e} II, \eqref{x:eq:PIIexactphases} is equivalent to
$\operatorname{Re}(e^{-i\alpha}\theta)\ne0$, which is both the
combined parameter condition of \autoref{x:def:spatialresidue}
and the time-admissibility criterion of
\autoref{b:prop:PIIclassification}. Apply
\autoref{x:thm:painleveexact}.
\end{proof}

Note that the degenerate case $\theta=0$ for Painlev\'{e} II is treated separately in
\autoref{b:rem:PIIzero}.

\begin{corollary}[Generic directions and monodromy parameters in Painlev\'{e} III--VI]
\label{x:rem:genericchoices}
Fix $J\in\{\mathrm{III},\mathrm{IV},\mathrm V,\mathrm{VI}\}$.
\begin{enumerate}
\item \emph{Fixed monodromy parameters.}
Fix algebraically generic monodromy parameters in the sense of
\autoref{b:def:generic}, a leading branch, and a spatially
regular time $t_*$ in the sense of
\autoref{x:def:spatialregularity}. Outside an at most countable set
of directions $\alpha$, \autoref{x:thm:painleveexact} applies on a time chamber
for the spatial Stokes graph containing $t_*$. In particular,
exact WKB wave matrices exist locally in time in every spatial
Stokes region for almost every direction.

\item \emph{Fixed direction.}
For a prescribed direction $\alpha$, there is an exceptional
set of monodromy parameters contained in a countable union of
smooth real-analytic submanifolds of positive codimension.
Outside this set, the hypotheses on the parameters and the
time-Stokes graph in \autoref{x:thm:painleveexact} hold.
Consequently, in each chosen time-action chamber, its exact WKB
construction applies on an open dense set of full planar measure
of the spatially regular times.
\end{enumerate}
The measure statements concern the complex parameter space and
complex time; an imposed real slice may lie in an exceptional set.
\end{corollary}
\begin{proof}
For fixed algebraically generic parameters, the time-nonadmissible
directions are at most countable by
\autoref{b:prop:fixedphase}, and
$\mathcal E^{\rm sp}_{\rm res}(\boldsymbol\theta)$ is finite.
At fixed $t_*$, a spatial saddle has nonzero relative
spatial-action $s_\gamma$ and requires
$\alpha\equiv\arg s_\gamma\pmod\pi$. There are only countably
many relative path classes on the punctured normalized spectral
curve, so these directions are at most countable. The directions
placing the chosen leading point on a time critical trajectory
are likewise at most countable, by its nonzero relative
time-action from a critical endpoint. Outside their union,
$t_*$ lies in a time-action chamber and its spatial graph is
admissible. \autoref{x:cor:admissiblewaves} proves (1).

For fixed $\alpha$, the excluded algebraic parameter sets and
the finitely many residue hyperplanes
$\operatorname{Re}(e^{-i\alpha}c(\boldsymbol\theta))=0$ in
\autoref{x:tab:spatialresidueconditions} have measure zero.
Stratify the algebraic sets into smooth strata.
\autoref{b:prop:parameterwalls} adds only a countable union of
smooth real-analytic submanifolds of positive codimension for
time nonadmissibility. Apply \autoref{x:thm:painleveexact}
outside this union to obtain (2).
\end{proof}
These are sufficient conditions; no failure of analytic solutions
is asserted at the excluded parameters or directions.

\subsection{Borel summation through spatial double zeros}
\label{x:subsec:node}
We now construct an exact WKB wave matrix on a neighbourhood
of the moving double zero, including the zero itself. Although
the spatial eigenvalue gap vanishes there, the auxiliary time
gap remains nonzero. A moving spatial coordinate allows us to
apply the scalar summation lemma to the time equation and hence
sum the formal WKB prefactor through the node. This local
construction uses time admissibility and the monodromy
restrictions of \autoref{x:def:nodedata}. \autoref{x:prop:nodalregularity} shows that
the finite-time nodal conditions then hold throughout every
lifted strip. Spatial admissibility is not required.
When sectorial wave matrices have also been constructed, the
same formal data and normalization identify them with this
nodal wave matrix on their overlaps.

\begin{definition}[Time strips and nodal regularity]
\label{x:def:nodedata}
Fix $J\in\{\mathrm I,\ldots,\mathrm{VI}\}$ and monodromy
parameters satisfying the algebraic genericity conditions of
\autoref{b:def:generic}. Fix a direction $\alpha$ for which
the time-Stokes graph is admissible in the sense of
\autoref{b:def:chambers}, and choose a regular leading branch
$(q_0,p_0)$ on a time-action chamber $V$ as in
\autoref{b:thm:completed}.
Use the time-action of \autoref{sec:borel}, with
$\kappa^2=\Delta_J=\partial_q\Phi_J(q_0,t)$, and fix
$z_{J,*}=z_J(t_*)$ at a given $t_*\in V$. Choose a lift to $V$ of
the complete strip
\begin{equation}\label{x:eq:nodalstrip}
 z_J=\int\lambda_J=\int\kappa(t)\,\dd t,\qquad
 H_d(z_{J,*})=
 \left\{z_J:|\operatorname{Im}(e^{-i\alpha}(z_J-z_{J,*}))|<d\right\}\,
 \text{ with } d>0,
\end{equation}
as in \eqref{b:eq:strip}, with both ends at infinite-time-action
endpoints. Write $t=t(z_J)$ on this lift.

The data are \emph{regular for the nodal construction} if the
conditions in the following table hold at every finite point of
this lifted strip. Throughout the table, $q_0$ denotes the value
$q_0(t)$ of the chosen leading branch. For Painlev\'e V, the
spatial node \eqref{w:eq:Vnode} is written explicitly as
\[
 k_{\mathrm V}(t)
 =
 \frac{
   p_*^{\mathrm V}(q_0(t),t)\,q_0(t)+\theta_0
 }{
   p_*^{\mathrm V}(q_0(t),t)\bigl(q_0(t)-1\bigr)
   +\theta_0
   -\frac{\theta_0-\theta_1+\theta_\infty}{2q_0(t)}
 },
\]
where $p_*^{\mathrm V}$ is the critical momentum defined in
\autoref{subsec:branch-domains}. Thus all entries are algebraic
tests on time and monodromy parameters along the selected leading
branch. The last column is additional to
\autoref{b:def:generic}.

\begin{table}[H]
\centering\small
\setlength{\tabcolsep}{4pt}
\renewcommand{\arraystretch}{1.35}
\begin{tabular}{|c|c|p{.60\textwidth}|>{\raggedright\arraybackslash}p{.17\textwidth}|}
\hline
$J$ & Node $a_J$ & Conditions at finite times
& Extra parameter conditions\\
\hline
I & $q_0$
& $q_0\ne0$, equivalently $t\ne0$
& none\\
\hline
II & $q_0$
& $6q_0^2+t\ne0$
& none\\
\hline
III & $-\frac{1}{q_0}$
& $tq_0(tq_0^2-\theta_\infty q_0-t)\ne0$ and\newline
  $tq_0^4+3t+2\theta_\infty q_0\ne0$
& none\\
\hline
IV & $q_0$
& $q_0\ne0$ and $3q_0^4+2tq_0^3+\theta_0^2\ne0$
& $\theta_\infty\ne0$\\
\hline
V & $k_{\mathrm V}(t)$
& $tq_0(q_0-1)\ne0$,
  $k_{\mathrm V}(t)\in\C\setminus\{0,1\}$, and\newline
  $\begin{aligned}[t]
  &t^2k_{\mathrm V}(t)^3\bigl(k_{\mathrm V}(t)-1\bigr)^3
    +\theta_1^2k_{\mathrm V}(t)^3\\
  &\qquad{}-\theta_0^2\bigl(k_{\mathrm V}(t)-1\bigr)^3\ne0
  \end{aligned}$
& none\\
\hline
VI & $q_0$
& $\begin{aligned}[t]
  &t(t-1)q_0(q_0-1)(q_0-t)\ne0,\\
  &\theta_\infty^2q_0^3(q_0-1)^3
    +\theta_1^2(t-1)^2q_0^3\\
  &\qquad{}-\theta_0^2t^2(q_0-1)^3\ne0
  \end{aligned}$
& $\theta_\infty\ne\pm\theta_0\pm\theta_1$\newline
  (all sign choices)\\
\hline
\end{tabular}
\caption{Conditions on time and monodromy parameters for the
regular nodal construction.}
\label{tab:nodal-admissibility}
\end{table}
\end{definition}

The Painlev\'e III condition
$tq_0(t)^2-\theta_\infty q_0(t)-t\ne0$ is precisely
$p_*^{\mathrm{III}}(q_0(t),t)\ne0$ in the original Lax gauge,
since
\[
 p_*^{\mathrm{III}}(q_0(t),t)
 =
 \frac{tq_0(t)^2-\theta_\infty q_0(t)-t}{2q_0(t)^2}.
\]
The finite-time conditions in
\autoref{tab:nodal-admissibility} verify the node-related
requirements of \autoref{x:def:spatialregularity}, together
with the regularity of the displayed Lax chart.
In particular, the spatial node $a_J(t)$ is finite, avoids
the spatial poles, and remains an ordinary double zero:
\[
 y^2=(x-a_J(t))^2U_J(x,t),
 \qquad U_J(a_J(t),t)\ne0.
\]
The last nonvanishing expression in each row is obtained
by evaluating the factorization in
\autoref{w:tab:casecurves} at the node and clearing the
displayed nonzero denominators. Here these conditions are required at every finite point
of the lifted time-action strip. The construction is local
near the node and does not require spatial admissibility.
No uniform lower bound for the distance from the node to
the other zeros or poles is imposed at the strip ends:
the node may approach a pole or infinity there.
The uniform scales and coefficient bounds needed for
summation are established in \autoref{x:app:node}.

The extra Painlev\'{e} IV and VI parameter restrictions are the sufficient
conditions of \cite[Assumption~4.2]{IMS}. They are not claimed
necessary. The uniform spatial scales and coefficient bounds
are proved in \autoref{x:app:node} and are not assumed here.

\begin{proposition}[Nodal regularity from the time hypotheses]
\label{x:prop:nodalregularity}
Fix a Painlev\'e case $J$ and algebraically generic monodromy
parameters in the sense of \autoref{b:def:generic}. Assume also
$\theta_\infty\ne0$ for Painlev\'e IV and
$\theta_\infty\ne\pm\theta_0\pm\theta_1$ for Painlev\'e VI,
with all sign choices. Let $\alpha$ be a direction for which
the time-Stokes graph is admissible in the sense of
\autoref{b:def:chambers}, and choose a regular leading branch
on a time-action chamber $V$ as in \autoref{b:thm:completed}.
Then every lifted complete time-action strip in $V$, with
both ends at infinite-time-action endpoints, is regular for
the nodal construction in the sense of
\autoref{x:def:nodedata}. In particular, every $t_*\in V$
admits such a strip $H_d(z_J(t_*))$ for some $d>0$.
\end{proposition}

\begin{proof}We show that the finite-time conditions in
\autoref{tab:nodal-admissibility} hold automatically at every
$t\in V$. Since the additional parameter conditions are assumed,
and the required complete time-action strips are supplied by
\autoref{b:app:stripgeometry}, this establishes all requirements
of \autoref{x:def:nodedata}. 
Throughout the proof, all leading quantities are evaluated at
the chosen time $t$. Regularity of the leading branch gives
the restrictions defining $\Omega_J$ and
\[
 \Delta_J=\partial_q\Phi_J(q_0(t),t)\ne0.
\]
For Painlev\'e I, $\Delta_{\mathrm I}=12q_0$. For Painlev\'e II,
the finite-time condition is $\Delta_{\mathrm{II}}\ne0$ itself.
On the critical branches, \eqref{PhiJExpression} gives
\[
 tq_0^4+3t+2\theta_\infty q_0
   =\frac{tq_0^2}{4}\Delta_{\mathrm{III}},\quad
 3q_0^4+2tq_0^3+\theta_0^2
   =\frac{q_0^2}{4}\Delta_{\mathrm{IV}}.
\]
These expressions are therefore nonzero. In Painlev\'e III, the simultaneous equalities
$p_*^{\mathrm{III}}(q_0(t),t)=0$ and
$\Phi_{\mathrm{III}}(q_0(t),t)=0$ would imply
$\theta_0+\theta_\infty=0$, which is excluded by
\autoref{b:def:generic}.

In Painlev\'e V, substituting
$p_*^{\mathrm V}(q_0(t),t)$ from
\autoref{subsec:branch-domains} into \eqref{w:eq:Vnode}
and using $\Phi_{\mathrm V}(q_0(t),t)=0$ shows that
a zero denominator would force
$\theta_0+\theta_1-\theta_\infty=0$.
Likewise, $k_{\mathrm V}(t)=0$ or $k_{\mathrm V}(t)=1$
would force, respectively,
\[
 \theta_0(\theta_0+\theta_1-\theta_\infty)=0,
 \qquad
 \theta_1(\theta_0+\theta_1-\theta_\infty)=0.
\]
Algebraic genericity excludes all these possibilities.
Consequently, $k_{\mathrm V}(t)$ is finite and avoids $0,1$.

Using the critical-branch equations, the last polynomials
in the Painlev\'e V and VI rows of
\autoref{tab:nodal-admissibility} equal, respectively,
\[
 t^2k_{\mathrm V}(t)^2
       \bigl(k_{\mathrm V}(t)-1\bigr)^2\Delta_{\mathrm V},
 \quad t^2(t-1)^2q_0(t)^2
       \bigl(q_0(t)-1\bigr)^2\Delta_{\mathrm{VI}}.
\]
They are therefore nonzero. All remaining finite-time factors
are nonzero by the restrictions defining $\Omega_J$.
Thus the conditions in the table hold at every point of $V$,
and hence on every lifted strip contained in it.

Finally, the algebraic genericity assumptions ensure the
endpoint hypotheses of \autoref{b:lem:stripdecomposition},
as verified for the six Painlev\'e cases in
\autoref{b:app:stripgeometry}. Together with the assumed
time-admissibility, that lemma shows that $V$ is a strip
or a half-plane in the phase-rotated time-action coordinate.
Thus, for every $t_*\in V$, a sufficiently small transverse
width $d>0$ gives a complete strip $H_d(z_J(t_*))$ whose
lift lies in $V$ and whose two longitudinal ends approach
infinite-time-action poles. Since the finite-time nodal
conditions hold throughout $V$, they hold on this lifted strip.
\end{proof}

At an ordinary double zero $a_J(t)$, the spatial coordinate $s$
is critical, but the auxiliary matrix has distinct eigenvalues.
The identities established in \autoref{sec:wkb} are
\begin{equation}\label{x:eq:nodegap}
 L_0(a_J(t),t)=0,\qquad
 -4\det A_0(a_J(t),t)=\kappa(t)^2\ne0,
 \qquad \kappa^2=\partial_q\Phi_J(q_0,t).
\end{equation}
The moving Morse-coordinate construction and the resulting
Borel summation through the spatial double zero closely follow
the Painlev\'e I argument of \cite{AMNO2026}. The same mechanism
applies here: the nonvanishing auxiliary time gap compensates
for the vanishing spatial gap at the node. For the other
Painlev\'e systems, the argument requires additional restrictions
on the monodromy parameters, stated in
\autoref{x:def:nodedata}. Under the time-admissibility hypothesis,
their consequences for nodal regularity and the uniform
estimates are established in \autoref{x:prop:nodalregularity}
and \autoref{x:app:node}, respectively. These parameter
restrictions are absent in Painlev\'e I, whose equation
contains no monodromy parameters.

Choose the simultaneous eigenvalues so that
$\rho(a_J(t),t)=\frac{1}{2}\kappa(t)$. On the chosen lift of
$H_d(z_{J,*})$, the closed leading form has a
primitive with $Z(a_J(t),t)=\frac{1}{2}z_J(t)$. Under \autoref{x:def:nodedata}, the uniform Morse construction of \autoref{x:app:node} gives
\begin{equation}\label{x:eq:movingmorse}
 x=X(\zeta,z_J),\qquad X(0,z_J)=a_J(t(z_J)),
 \qquad Z(X(\zeta,z_J),t(z_J))=\frac{z_J}{2}+\zeta^2
\end{equation}
on a fixed small $\zeta$-disc times a smaller full strip.
Keeping $\zeta$ fixed gives the equation
\begin{equation}\label{x:eq:movinggap}
 \hbar\partial_{z_J}\Psi=K\Psi,
 \qquad K=X_{z_J}L+\kappa^{-1}A,
 \qquad \operatorname{spec}K_0=\left\{\frac{1}{2},-\frac{1}{2}\right\}.
\end{equation}
Its leading gap is $1$ even at $\zeta=0$. Thus the same scalar
summation lemma applies across the double zero. In contrast,
the companion $\zeta$-equation has leading eigenvalues
$\pm2\zeta$; its vanishing gap is never divided out.

\begin{theorem}[Borel summation through ordinary spatial double zeros]
\label{m:thm:node}
Fix a Painlev\'e case $J$, monodromy parameters satisfying
\autoref{b:def:generic} and the additional restrictions
$\theta_\infty\ne0$ for Painlev\'e IV and
$\theta_\infty\ne\pm\theta_0\pm\theta_1$ for Painlev\'e VI
(all sign choices), and a direction $\alpha$ for which
the time-Stokes graph is admissible in the sense of
\autoref{b:def:chambers}. Choose a regular leading branch
$(q_0,p_0)$ and a time-action chamber $V$ as in
\autoref{b:thm:completed}. Fix $t_*\in V$ and a lifted complete
time-action strip $H_d(z_{J,*})$ contained in $V$, with
$z_{J,*}=z_J(t_*)$, as in \eqref{x:eq:nodalstrip}.
Such strips exist and are regular for the nodal construction
by \autoref{x:prop:nodalregularity}: no separate finite-time
test from \autoref{tab:nodal-admissibility} is required.
Let $(L,A)$ be the exact Lax pair obtained by inserting the
Hamiltonian Borel sums of \autoref{b:thm:completed} into the
matrices of \autoref{sec:systems}.
Neither spatial admissibility nor the spatial pole-residue
condition of \autoref{x:def:spatialresidue} is assumed.

Then, for every $0<d'<d$, there is $r>0$ such that the moving coordinate
\eqref{x:eq:movingmorse} is defined on
$D_r\times H_{d'}(z_{J,*})$, where $D_r=\{\zeta:|\zeta|<r\}$.
Let
\[
 \mathcal V_{r,d'}:=
 \{(X(\zeta,z_J),t(z_J)):
       (\zeta,z_J)\in D_r\times H_{d'}(z_{J,*})\}
\]
denote its image on the chosen continuation cover. This is an
open neighbourhood of the whole lifted nodal locus
$\{(a_J(t(z_J)),t(z_J)):z_J\in H_{d'}(z_{J,*})\}$.
The formal projective directions of \autoref{w:prop:riccati}
are locally uniformly Borel summable in direction $\alpha$ on
$\mathcal V_{r,d'}$, including at $\zeta=0$. In a regular scalar
chart, their sums are $r_\pm=\mathrm s_\alpha(\widehat r_\pm)$
and satisfy both Riccati equations.

Fix a lifted base point $P_*\in\mathcal V_{r,d'}$ in a regular
projective chart, phase constants $\kappa_\pm$ and
direction-$\alpha$ Borel-summable formal units
$\widehat b_\pm$, as in \autoref{x:lem:reconstruction}.
The corresponding formal prefactor $\widehat E$ of
\autoref{w:thm:wkb}, with $m_+=m_-=0$, is locally uniformly
Borel summable there. With $Z=\frac{z_J}{2}+\zeta^2$ and
$S_\varepsilon(P)=\varepsilon(Z(P)-Z(P_*))-\kappa_\varepsilon$,
its sum defines
\[
 \Psi=E e^{\frac{1}{\hbar}\diag(S_+,S_-)},\qquad
 E=\mathrm s_\alpha(\widehat E),\qquad
 \hbar\partial_x\Psi=L\Psi,\qquad
 \hbar\partial_t\Psi=A\Psi.
\]
Precisely, for every compact $K\Subset\mathcal V_{r,d'}$, there
are $R_K>0$, $C_K>0$, $A_K>0$ such that $\Psi$ is holomorphic and
invertible near $K\times S_{\alpha,R_K}$ and
\[
 \sup_{P\in K}\left\|E(P;\hbar)-
       \sum_{n=0}^{N-1}E_n(P)\hbar^n\right\|
 \le C_K(A_K)^N N!|\hbar|^N,
 \qquad N\ge0,\quad\hbar\in S_{\alpha,R_K}.
\]
The compact set may meet the double-zero locus; no point of
that locus is removed from the summation domain.
\end{theorem}
\begin{proof}
The algebraic genericity and time-admissibility hypotheses give
the Hamiltonian Borel sums and the exact flat Lax pair by
\autoref{b:thm:completed}. By \autoref{x:prop:nodalregularity},
the chosen strip satisfies \autoref{x:def:nodedata}. Hence
\autoref{x:app:node} constructs the uniform moving chart
and verifies the coefficient hypothesis of
\autoref{x:lem:ratios} for the constant-gap equation
\eqref{x:eq:movinggap}. Its sums are then reconstructed by
\autoref{x:lem:reconstruction}, giving an invertible wave matrix
solving both Lax equations, including on the nodal locus.
\end{proof}

\begin{corollary}[Borel summation and topological recursion]
\label{x:cor:topologicalrecursion}
Assume the hypotheses of \autoref{x:thm:painleveexact}
and the genericity conditions of \cite[Assumption~4.2]{IMS}.
Use the spectral-curve and $\tau$-function conventions of
\cite{IMS}. For each fixed $n\ge1$, the formal $n$-point correlator
identified with topological recursion in
\cite[Theorem~5.4]{IMS} is locally uniformly Borel summable
in $\hbar$ in direction $\alpha$, after separating its
possible negative-power term. Its sum is the determinantal
correlator of the exact wave matrix $\Psi_i$, for pairwise
distinct spatial points in the chosen lifted Stokes region.

Let $F_J^{(g)}$ be the corresponding topological-recursion
free energies and let $\tau_J$ be the isomonodromic
$\tau$-function of the Hamiltonian Borel sum, with the
conventions of \cite[Section~2.2]{IMS}.
Fix $t_*\in V_0$ and write
$\Delta F_J^{(g)}(t):=F_J^{(g)}(t)-F_J^{(g)}(t_*)$.
The normalized formal partition function is Borel summable,
and
\[
 \mathrm s_\alpha\!\left(
   \exp\!\left[-\sum_{g\ge1}
       \hbar^{2g-2}\Delta F_J^{(g)}(t)\right]\right)
 =
 \exp\!\left(\frac{\Delta F_J^{(0)}(t)}{\hbar^2}\right)
 \frac{\tau_J(t,\hbar)}{\tau_J(t_*,\hbar)}.
\]
These assertions hold locally uniformly on the indicated
domains, with a common Borel disk on each compact subset.
\end{corollary}

\begin{proof}
The exponential factors cancel in the projector: $\Psi_i\diag(1,0)\Psi_i^{-1}
 =E_i\diag(1,0)E_i^{-1}$. Since $E_i=\mathrm s_\alpha(\widehat E_i)$, stability of
Borel summation under products and inversion gives the
summability of this projector and its determinantal
correlators. Their formal identification with topological
recursion is \cite[Theorem~5.4]{IMS}. The logarithmic derivative of $\tau_J$, including the
scalar Hamiltonian corrections prescribed in
\cite[Section~2.2]{IMS}, is obtained from the Hamiltonian
Borel sums by holomorphic operations, after separating
the negative powers of $\hbar$.
Integration from $t_*$ commutes with locally uniform
Borel summation on the simply connected domain $V_0$.
The formal identity
$\log\widehat\tau_J=-\underset{g\geq 0}{\sum}\hbar^{2g-2}F_J^{(g)}$
therefore identifies the summed logarithm after removal
of its leading term. Exponentiation gives the displayed
formula and division by $\tau_J(t_*,\hbar)$ removes the
time-independent normalization.
\end{proof}

\section{Connection matrices and column normalization}\label{sec:connections}
Under the hypotheses of \autoref{thm:spatial}, let $V_0$
be a simply connected time chamber for the spatial Stokes graph,
and let $\Psi_i$ be the exact WKB wave matrix constructed there
on the chosen lift of each spatial Stokes region $U_i(t)$.
These matrices solve both equations of \eqref{LaxPair}.
For the six Painlev\'e systems, sufficient conditions for this
construction are given in \autoref{x:thm:painleveexact}.
We work on a sufficiently small common Borel disk
$S_{\alpha,R}$.

\begin{definition}[Connection matrices]
\label{def:connectionmatrices}
Continue $\Psi_i$ and $\Psi_j$ along prescribed paths to a common
connected open domain in $(x,t)$ on which the exact Lax matrices
are holomorphic, and express both wave matrices in the same gauge.
The \emph{connection matrix} from the representative $\Psi_j$
to the representative $\Psi_i$ is the unique invertible matrix
$S_{ij}(\hbar)$ satisfying
\begin{equation}\label{eq:connections}
 \Psi_i=\Psi_j S_{ij},
 \qquad
 S_{ij}=\Psi_j^{-1}\Psi_i.
\end{equation}
The continuation paths and the column normalizations are part
of this definition. When several comparisons between the same
regions are considered, we write $S_{ij}^{(e)}$ to specify the
chosen comparison across an edge $e$.
\end{definition}

Both Lax equations imply
\[
 \partial_x(\Psi_j^{-1}\Psi_i)=0,
 \qquad
 \partial_t(\Psi_j^{-1}\Psi_i)=0.
\]
Thus $S_{ij}$ is independent of $(x,t)$ on the comparison domain,
but may depend on $\hbar$ and the prescribed monodromy parameters.
For reversed or compatibly composed continuation paths,
\[
 S_{ji}=S_{ij}^{-1},
 \qquad
 S_{ik}=S_{jk}S_{ij}.
\]
In this paper, as stated in \autoref{def:connectionmatrices}, we use the directed convention of \cite[Section~6]{AMNO2026} for the notation of connection matrices.

We now normalize the columns and choose the spectral and
spatial-action cuts so that connection matrices across uncut Stokes
arcs are triangular with unit diagonal. The cut matrices also
record the diagonal and sheet-exchange factors associated with
continuation around cycles. Under the hypotheses of
\autoref{m:thm:node}, the ordinary double zero contributes no
intrinsic jump. The resulting normalization is established in
\autoref{thm:connections}, and the explicit connection matrices
for the six illustrated Painlev\'e chambers are given in
\autoref{thm:explicitconnections}.

\subsection{Column normalization and the choice of cuts}
\label{subsec:unitriangular}\label{subsec:spatialcuts}
Work over a fixed time chamber for the spatial Stokes graph, with the lifts regular
for spatial summation of \autoref{sec:exact}, and take a sufficiently small
common Borel disk for the comparisons under consideration.
Orient $\gamma_j$ and $\eta_{j,k}$ from their zero towards their
pole endpoint; the $+$ bank is on the left, and a displayed jump
means $\Psi_+=\Psi_-S_e$, where $S_e=S_{XY}^{(e)}$ if the
left and right regions are $(X,Y)$. Thus $\Psi_X=\Psi_Y S_{XY}^{(e)}$.

\paragraph{Determinants and column factors.}
Choose opposite leading phases, $S_-=-S_+$. Tracelessness gives
$\det\Psi_i=d_i(\hbar)$, independent of $(x,t)$; the reconstruction
of \autoref{x:lem:reconstruction} makes $d_i$ a nonzero summable
unit. Multiplying the second column by $d_i^{-1}$ therefore gives
$\det\Psi_i=1$. All connection matrices are then in $\mathrm{SL}_2(\C)$.
The remaining determinant-one column changes are diagonal:
\begin{equation}\label{eq:columngauge}
 \Psi_i\longmapsto\Psi_i C_i,\qquad
 S_{ij}\longmapsto C_j^{-1}S_{ij}C_i,
 \qquad C_i=\diag(c_i,c_i^{-1}),\quad c_i\ne0.
\end{equation}
They are independent of $(x,t)$. A common root normalization will
be fixed below and all subsequent factors are determined by the waves.

\paragraph{Spectral and spatial-action cuts.}\label{subsec:casecuts}
Let $\Gamma$ be the spatial critical graph completed at its poles
on $\mathbb P^1$. Its spectral cover is branched at $b_1,\infty$
in Painlev\'{e} I and at $(b_1,b_2)$ in Painlev\'{e} II--VI. The double zero is unramified.
Choose a tree $\mathcal T_{\rm cut}$ through the branch points and every
pole of $y\,\dd x$. Its path $\Gamma_{\rm sp}$ between the two branch
points is the spectral cut, and
$\Gamma_{\rm act}=\mathcal T_{\rm cut}\setminus\Gamma_{\rm sp}$ consists of additional
spatial-action cuts. Off $\Gamma_{\rm sp}$, $y$ is single valued; off
$\mathcal T_{\rm cut}$, its primitive is single valued as well, since the
complement of an embedded tree in the sphere is simply connected.
This fixes the sheet and spatial-action branches together.
For each global Stokes region in the cut surface, use one continued
regional representative: its different accesses are restrictions
of that same matrix.

For the reference embeddings in \autoref{x:fig:I-II}, \autoref{x:fig:III-IV} and \autoref{x:fig:V-VI},
and their continuations within the same time chamber for the
spatial Stokes graph, use
\begin{table}[H]
\centering\small
\renewcommand{\arraystretch}{1.3}
\begin{tabular}{|c|l|l|}
\hline
Case & Spectral cut $\Gamma_{\rm sp}$ & Additional spatial-action cuts $\Gamma_{\rm act}$\\
\hline
I & $\eta_{1,0}$ & $\varnothing$\\
\hline
II & $\eta_{1,1}\cup\eta_{2,1}$ & $\varnothing$\\
\hline
III & $\eta_{1,1}\cup\eta_{2,0}$ & $\eta_{1,0}$\\
\hline
IV & $\eta_{1,1}\cup\eta_{2,0}$ & $\eta_{1,0}$\\
\hline
V & $\eta_{1,0}\cup\eta_{2,0}$ & $\eta_{1,1}\cup\gamma_1\cup\gamma_2$\\
\hline
VI & $\eta_{1,1}\cup\eta_{2,1}$ & $\eta_{1,0}\cup\eta_{2,0}\cup\eta_{2,2}$\\
\hline
\end{tabular}
\caption{Spectral and spatial-action cuts for the labelled graph embeddings.}
\label{tab:chosen-cuts}
\end{table}
Each tree is supported on existing critical arcs, so it adds no
region. The spectral path goes through infinity. The additional
arcs attach $\{0\}$ in Painlev\'{e} III--IV, $\{0,1\}$ in Painlev\'{e} V, and $\{0,1,t\}$ in  Painlev\'{e} VI.
Only the Painlev\'{e} V tree passes through the node: it joins $0$ to infinity
along $\gamma_1\cup\gamma_2$. These are precisely the spectral
and spatial-action cuts marked in the figures.

Anchor the ordered eigenvalue and the spatial-action in local sector $D$
at a base point $x_*$, using the nodal primitive
$s_a(x)=2\int_a^x y_a\,\dd x$. On the cut complement put
\[
 s(x)=s_a(x_*)+2\int_{x_*}^x y\,\dd x.
\]
The integral is path independent. These branches, the base-point
data and the arc labels are continued with $t$: they are not reset
by a new principal logarithm. A positive loop about an unramified
pole with residue $r_b=\operatorname{res}_b(y\,\dd x)$ changes
$s$ by $4\pi i r_b$.

\paragraph{The column shared across an edge.}
The following consequence of the complete-strip construction is
what makes triangular normalization possible.
\begin{lemma}[A shared recessive column]\label{lem:edgesharedline}
Consider an edge joining a zero to a pole, with spatial lifts
regular for summation as in \autoref{sec:exact}. Compare its adjacent
waves on the same continuation lift, undoing the specified sheet
exchange and spatial-action-branch change. For sufficiently small admitted
$\hbar\ne0$, their columns recessive at that pole span the same
exact solution line. The connection matrix is upper triangular when
this is the first column and lower triangular when it is the second.
\end{lemma}
\begin{proof}
In the balanced system of \autoref{x:app:spatialends}, write
$s=s_*+e^{i\alpha}u$. The two summed directions are $O(\hbar)$
from the coordinate axes, and the logarithmic growth rates of
their scalar factors are
$\pm\frac{1}{2}\operatorname{Re}\!\left(\frac{e^{i\alpha}}{\hbar}\right)+O(1)$,
uniformly at the end. On a smaller Borel disk one solution decays
and the other grows. Hence the decaying solution space on a
fixed lifted ray is one dimensional.

The endpoint expansions used in \autoref{x:app:spatialends}
give a common lifted half-strip for the two adjacent tails, with
bounded balanced coefficients. Transport between rays at bounded
imaginary spatial-action distance is bounded independently of $u$, for
fixed $\hbar$. It therefore preserves decay and identifies both
columns with this same one-dimensional space. The algebraic
balancing weight in I does not affect exponential separation.
The equality of lines extends along the edge by the linear
equation. Its proportionality scalar is independent of $x,t$
because both columns solve the two Lax equations.
\end{proof}
In this convention the first column is recessive at
$u\to-\infty$ and the second at $u\to+\infty$. Once the shared
column has the same scalar normalization on both sides, determinant
one gives respectively
\[
 U_+(s)=\begin{pmatrix}1&s\\0&1\end{pmatrix},\qquad
 U_-(s)=\begin{pmatrix}1&0\\s&1\end{pmatrix}.
\]

\paragraph{Normalization across the graph.}
Fix a root region and its ordered columns. Along a dual adjacency
tree, normalize the column shared with each new region. If its
first column is $a$ times the already chosen one and the existing
factor is $\diag(d_i,d_i^{-1})$, set $d_j:=\frac{d_i}{a}$; for a shared
second column set $d_j=a d_i$. This determines diagonal factors
$D_i$ and normalized exact waves
\begin{equation}\label{eq:normalizedwaves}
 \Phi_i=\Psi_i^{\mathrm B}D_i,\qquad \det\Phi_i=1,
\end{equation}
where $\Psi_i^{\mathrm B}$ denotes the determinant-normalized
wave from \autoref{sec:exact} in its specified cut convention.
Diagonal rescaling preserves the two solution lines; it cannot
create a shared line. The factors $D_i$ are exact normalization
factors. To assert summability of the renormalized formal
prefactors as well, they must additionally be summable units;
the connection theorem below only uses the exact waves.

\paragraph{The node and the displayed cut frames.}
\label{subsec:labelledjumps}\label{subsec:cutjumps}
Use the same ordered formal columns and base-point normalization
in the four nodal sectors. By \autoref{m:thm:node}, they have a
single holomorphic sum across the node. On overlaps with the
spatial sums, formal uniqueness and uniqueness of Borel summation
identify the columns. Thus the intrinsic nodal connection matrices are
\begin{equation}\label{eq:labellednodaljumps}
 S_{AD}=S_{BA}=S_{CB}=S_{DC}=I_2.
\end{equation}
A displayed cut frame may have a different ordering or spatial-action
branch. If $\Psi_L^{\rm cut}=\Psi_L^{\rm loc}C_L$, then
\begin{equation}\label{eq:cutjump}
 \widetilde S_e=C_-^{-1}S_eC_+.
\end{equation}
For sheet ordering and column or phase changes, $C_L$ is monomial.
We use
\[
 \mathsf D(\beta)=\diag(\beta,\beta^{-1}),\qquad
 P=\begin{pmatrix}0&-1\\1&0\end{pmatrix}.
\]
Spatial-action changes have diagonal factors; sheet exchange has the form
$P\mathsf D(\beta)$. The diagonal factor includes the spatial-action
period and the scalar normalization, so a spectral-cut matrix
need not be the bare permutation $P$.

In Painlev\'{e} I--IV and VI the cut tree avoids the node. In Painlev\'{e} V it separates sector $B$ from the local component containing $A,C,D$, without
exchanging sheets. Anchoring the local frame in $D$ gives
$C_A=C_C=C_D=I_2$ and a diagonal $C_B=H$. Consequently
\begin{equation}\label{eq:cutnodaljumps}
 (\widetilde S_{AD}^{(\gamma_0)},\widetilde S_{BA}^{(\gamma_1)},
  \widetilde S_{CB}^{(\gamma_2)},\widetilde S_{DC}^{(\gamma_3)})
 =\begin{cases}
 (I_2,H,H^{-1},I_2),&J=\mathrm V,\\
 (I_2,I_2,I_2,I_2),&J=\mathrm{I,II,III,IV,VI}.
 \end{cases}
\end{equation}
The explicit list below computes $H$ from the regular pole $0$. In V the
two local sectors $B,C$ project to the same global region
$U_{BC}$, but their prescribed continuation paths differ around
$0$. Region names therefore do not replace the lift and path data.

\paragraph{The general connection theorem.}\label{subsec:connectiontheorem}
Here is an explicit way to evaluate every matrix entry from the
columns already constructed. Write $\Phi_-=[u_-,v_-]$ and
$\Phi_+=[u_+,v_+]$, after continuation to a common ordinary point
in the indicated bank frames. Since their determinants are one,
\begin{equation}\label{eq:directdata}
 S_e=\Phi_-^{-1}\Phi_+
 =\begin{pmatrix}
 \det(u_+,v_-)&\det(v_+,v_-)\\
 \det(u_-,u_+)&\det(u_-,v_+)
 \end{pmatrix}
 =:\begin{pmatrix}a_e&b_e\\c_e&d_e\end{pmatrix}.
\end{equation}
These determinants are independent of the evaluation point and
of $t$. They are exact values, with no new arbitrary constants.
For an uncut upper or lower jump, respectively,
$s_e=\det(v_+,v_-)$ or $s_e=\det(u_-,u_+)$.

\begin{theorem}[Normalized connection matrices for Painlev\'e I--VI]
\label{thm:connections}\label{prop:unitriangular}
Fix the Hamiltonian sum, time chamber for the spatial Stokes graph and lifts regular
for spatial summation of \autoref{sec:exact}, over a relatively compact regular
time patch and for sufficiently small admitted $\hbar\ne0$.
Assume the nodal hypotheses of
\autoref{m:thm:node}, and use the graph embeddings, cuts and
normalizations of \autoref{subsec:unitriangular}. Then the
diagonal factors $D_i$ can be chosen so that the exact waves
$\Phi_i$ solve both Lax equations and their displayed connection matrices
are
\begin{equation}\label{eq:normalizedjumpclass}
 S_e=U_e\mathsf M_e,\qquad
 U_e\in\{U_+(s_e),U_-(s_e)\},\qquad
 \mathsf M_e=\begin{cases}
 I_2,&e\notin\mathcal T_{\rm cut},\\
 \mathsf D(\beta_e),&e\in\Gamma_{\rm act},\\
 P\mathsf D(\beta_e),&e\in\Gamma_{\rm sp}.
 \end{cases}
\end{equation}
The upper or lower choice is fixed by the shared-column rule
above, with the prescribed sheet ordering. Every nodal arc has
$s_e=0$. In particular all uncut nodal connection matrices are $I_2$.

For a loop crossing successive edges from $-$ to $+$, with all
jumps in their successive comparison frames, the right monodromy
$\Phi^{\rm cont}=\Phi M_\gamma$ satisfies
\begin{equation}\label{eq:jumpmonodromy}
 S_{e_1}\cdots S_{e_m}=M_\gamma^{-1}.
\end{equation}
An opposite crossing replaces that factor by its inverse. Hence
a last edge closing a cycle is determined by
$S_{e_m}=(S_{e_1}\cdots S_{e_{m-1}})^{-1}M_\gamma^{-1}$,
in this crossing convention. It need not be unitriangular.
At an ordinary contractible vertex $M_\gamma=I_2$; around a fixed
pole its monodromy must be retained. All these matrices are
independent of $x,t$ on the chosen chamber.
\end{theorem}
\begin{proof}
If $\mathcal T_{\rm cut}$ contains the node, it is a primal spanning tree,
and the edges dual to $\Gamma\setminus\mathcal T_{\rm cut}$ form a dual
spanning tree. If it omits the node, adjoining one nodal edge
gives a primal spanning tree. Before that addition, the dual
graph complementary to $\mathcal T_{\rm cut}$ has one extra cycle,
surrounding the node. Its four intrinsic
connection matrices are identities by \eqref{eq:labellednodaljumps}.
The shared-column normalization can therefore be propagated
consistently on all uncut adjacencies as described above. It
makes their jumps unitriangular and keeps the nodal ones equal
to $I_2$.

On a cut edge, first undo the monomial bank factors. The
connection is triangular by \autoref{lem:edgesharedline}, hence
is a unitriangular matrix times a diagonal matrix. Restoring
the bank factors preserves the upper-or-lower unitriangular
class under conjugation and gives the stated $\mathsf M_e$, with its
prescribed sheet parity. At the node the intrinsic matrix is
$I_2$, so only the cut factor remains. Finally, crossing $\Phi_+=\Phi_-S_e$ continues the incoming
solution as $\Phi_+S_e^{-1}$. Iterating gives
\eqref{eq:jumpmonodromy} and the closing-edge formula. Constancy
in $(x,t)$ follows from \eqref{eq:connections} throughout.
\end{proof}

\subsection{Connection matrices in the illustrated chambers}
\label{subsec:explicitconnections}
We now evaluate the matrices for the labelled embeddings of
\autoref{x:fig:I-II}, \autoref{x:fig:III-IV} and \autoref{x:fig:V-VI}. Their labels, sheet
ordering and cuts are continued within these chambers, with the
analytic hypotheses of \autoref{thm:connections} retained as
explained after \autoref{x:tab:figureparameters}. For the monodromy
indices present in each case, set
\begin{equation}\label{eq:connectionparameters}
 \mu=e^{-\frac{2\pi i\theta}{\hbar}}\quad\text{in Painlev\'{e} II},\qquad
 \nu_b=e^{\frac{i\pi\theta_b}{\hbar}}\quad\text{in Painlev\'{e} III--VI}.
\end{equation}
The signs in the formulas below use the ordered sheet fixed by
$\gamma_0$ in \hyperref[subsec:nodallabels]{the nodal labelling convention}.

\begin{theorem}[Explicit connection matrices in the illustrated chambers]
\label{thm:explicitconnections}
Under the hypotheses of \autoref{thm:connections}, restrict to a
chamber with the labelled embedding of the corresponding figure.
The remaining common diagonal column normalization can be chosen
so that the connection matrices are the following. We use
\[
 \Phi_X=\Phi_Y S_{XY}^{(e)},\qquad
 S_{YX}^{(e)}=\left(S_{XY}^{(e)}\right)^{-1},
\]
where the superscript records the intervening arc and its prescribed
comparison paths. It is needed when the same regions have several
accesses. The matrices solve the connection problem for the exact
solutions of both Lax equations, and are independent of $(x,t)$.

For Painlev\'{e} I--IV and VI the four nodal connections are identities:
\begin{equation}\label{eq:explicitnode}
 S_{AD}^{(\gamma_0)}=S_{BA}^{(\gamma_1)}
 =S_{CB}^{(\gamma_2)}=S_{DC}^{(\gamma_3)}=I_2.
\end{equation}
For Painlev\'{e} V their displayed values are instead
\begin{equation}\label{eq:explicitnodeV}
 S_{AD}^{(\gamma_0)}=S_{DC}^{(\gamma_3)}=I_2,\qquad
 S_{BA}^{(\gamma_1)}=\mathsf D(\nu_0),\qquad
 S_{CB}^{(\gamma_2)}=\mathsf D(\nu_0^{-1}).
\end{equation}
These last two factors are the chosen spatial-action cut: the intrinsic
nodal connection matrices are still identities. Here $B,C$ denote the two
specified local accesses to $U_{BC}$. Together with the appropriate nodal matrices in
\eqref{eq:explicitnode}--\eqref{eq:explicitnodeV}, the following
lists give all connection matrices in the six Painlev\'{e} cases.

\begin{itemize}
\item \textbf{Painlev\'e I (\autoref{x:fig:I-II}).}
Using the relative normalization $a=i$ and the directed
convention of \cite[Section~6.3]{AMNO2026}, we obtain
\begin{equation}\label{eq:connectionsI}
 S_{DE}^{(\eta_{1,1})}=U_+(i),\qquad
 S_{EF}^{(\eta_{1,2})}=U_-(i),\qquad
 S_{FD}^{(\eta_{1,0})}=
 \begin{pmatrix}0&-i\\-i&1\end{pmatrix}.
\end{equation}
In particular the outgoing jump on $\eta_{1,0}$ is the inverse matrix $S_{DF}$.

\item \textbf{Painlev\'e II (\autoref{x:fig:I-II}).}
\begin{align}\label{eq:connectionsII}
 S_{DF}^{(\eta_{1,0})}&=U_-(-1),&
 S_{ED}^{(\eta_{1,1})}&=\begin{pmatrix}1&-1\\1&0\end{pmatrix},&
 S_{FE}^{(\eta_{1,2})}&=U_+(1),\notag\\
 S_{FH}^{(\eta_{2,0})}&=U_-(\mu),&
 S_{GF}^{(\eta_{2,1})}&=\begin{pmatrix}1&\mu^{-1}\\-\mu&0\end{pmatrix},&
 S_{HG}^{(\eta_{2,2})}&=U_+(-\mu^{-1}).
\end{align}

\item \textbf{Painlev\'e III (\autoref{x:fig:III-IV}).}
\begin{align}\label{eq:connectionsIII}
 S_{DE}^{(\eta_{1,0})}&=\begin{pmatrix}\nu_0^{-1}&0\\-1&\nu_0\end{pmatrix},&
 S_{BD}^{(\eta_{1,1})}&=\begin{pmatrix}\nu_0&-1\\1&0\end{pmatrix},&
 S_{EB}^{(\eta_{1,2})}&=U_+(\nu_0^{-1}),\notag\\
 S_{FG}^{(\eta_{2,0})}&=\begin{pmatrix}1&\nu_\infty^{-1}\\-\nu_\infty&0\end{pmatrix},&
 S_{CF}^{(\eta_{2,1})}&=U_+(-\nu_\infty^{-1}),&
 S_{GC}^{(\eta_{2,2})}&=U_-(\nu_\infty).
\end{align}

\item \textbf{Painlev\'e IV (\autoref{x:fig:III-IV}).}
\begin{align}\label{eq:connectionsIV}
 S_{CD}^{(\eta_{1,0})}&=\begin{pmatrix}\nu_0^2&1\\0&\nu_0^{-2}\end{pmatrix},&
 S_{EC}^{(\eta_{1,1})}&=\begin{pmatrix}0&-1\\1&\nu_0^2\end{pmatrix},&
 S_{DE}^{(\eta_{1,2})}&=U_-(-\nu_0^{-2}),\notag\\
 S_{EG}^{(\eta_{2,0})}&=\begin{pmatrix}1&\nu_\infty^2\\-\nu_\infty^{-2}&0\end{pmatrix},&
 S_{FE}^{(\eta_{2,1})}&=U_+(-\nu_\infty^2),&
 S_{GF}^{(\eta_{2,2})}&=U_-(\nu_\infty^{-2}).
\end{align}

\item \textbf{Painlev\'e V (\autoref{x:fig:V-VI}).}
\begin{align}\label{eq:connectionsV}
 S_{AE}^{(\eta_{1,0})}&=\begin{pmatrix}0&-1\\1&\nu_1^{-1}\end{pmatrix},&
 S_{DA}^{(\eta_{1,1})}&=\begin{pmatrix}\nu_1^{-1}&0\\-1&\nu_1\end{pmatrix},&
 S_{ED}^{(\eta_{1,2})}&=U_+(\nu_1),\notag\\
 S_{FG}^{(\eta_{2,0})}&=\begin{pmatrix}0&\frac{\nu_\infty}{\nu_0}\\-\frac{\nu_0}{\nu_\infty}&1\end{pmatrix},&
 S_{EF}^{(\eta_{2,1})}&=U_-\left(\frac{\nu_0}{\nu_\infty}\right),&
 S_{GE}^{(\eta_{2,2})}&=U_+\left(-\frac{\nu_\infty}{\nu_0}\right).
\end{align}

\item \textbf{Painlev\'e VI (\autoref{x:fig:V-VI}).}
\begin{align}\label{eq:connectionsVI}
 S_{E^+E^-}^{(\eta_{1,0})}&=\begin{pmatrix}\nu_0^{-1}&0\\-1&\nu_0\end{pmatrix},&
 S_{DE}^{(\eta_{1,1})}&=\begin{pmatrix}\nu_0&-1\\1&0\end{pmatrix},&
 S_{ED}^{(\eta_{1,2})}&=U_+(\nu_0^{-1}),\notag\\
 S_{AB}^{(\eta_{2,0})}&=\begin{pmatrix}\nu_t&-\frac{\nu_1}{\nu_\infty}\\0&\nu_t^{-1}\end{pmatrix},&
 S_{CA}^{(\eta_{2,1})}&=\begin{pmatrix}0&\nu_\infty^{-1}\\-\nu_\infty&\frac{\nu_t}{\nu_1}\end{pmatrix},&
 S_{BC}^{(\eta_{2,2})}&=\begin{pmatrix}\nu_1^{-1}&0\\\frac{\nu_\infty}{\nu_t}&\nu_1\end{pmatrix}.
\end{align}
Here $E^-,E^+$ are the two banks of the spatial-action cut
$\eta_{1,0}$ inside the same projected region $U_E$.
\end{itemize}
All connection matrices have determinant one. The lists give the connection matrices
for these embeddings and their continuation within the same chambers. The formulas extend holomorphically to any resonant value of $\hbar$ admitted by the exact construction.
\end{theorem}
\begin{proof}
The identity nodal connection matrices follow from \autoref{m:thm:node}.
The cyclic identity at each simple zero, together with the pole
exponents, determines the other entries up to the common diagonal
normalization. The six short computations are in
\autoref{app:connectioncomputations}.
\end{proof}

\section{The Riemann--Hilbert problem}\label{sec:rhp}
Let $\alpha$ be given. Fix a nonzero $\hbar$ in the common summation domain $S_{\alpha,R}$ and a simply
connected regular time patch $V_0\Subset V$ on which the labelled
spatial graph and its chosen lifts persist. We use the spatial Stokes graph,
branches, cuts and explicit jumps of \autoref{thm:explicitconnections}.
The RHP prescribes the local normal form at every finite pole and
the asymptotic form at infinity, with a normalization at one
reference infinity access. At the remaining finite vertices we
require only local boundedness. All local expansions below are
expansions in the spatial variable at fixed $\hbar$.

\subsection{Local normal forms and normalization at infinity}
\label{subsec:rhp-asymptotics}\label{subsec:endpointmatching}
An access $e$ specifies a continuation path, an angular patch,
and branches of the powers and logarithms. At an irregular pole,
choose canonical patches with closed proper subsectors covering
a full punctured neighbourhood, including the one-sided contour
boundaries.

At irregular poles and at infinity, let $K_{i,e}\in\mathrm{SL}_2(\C)$
be the constant change from the regional column basis to the
ordered local basis. Its inverse is the right connection factor
in the local normal form. These matrices are computed from the
prescribed jumps and the ordered recessive lines; at the regular
infinity of Painlev\'{e} VI, use the ordered monodromy eigenlines instead.
Their construction is given in \eqref{eq:rhp-endpointbasis} in
\autoref{ep:subsec:completion}. Their column scales are fixed
before stating the RHP: the reference scales in Painlev\'{e} I are those of
\cite{AMNO2026}. Thus they introduce no additional
free connection parameters.

The common left time gauge is explicit. For a fixed base time
$t_*\in V_0$, put
\begin{equation}\label{eq:rhp-timegauge}
 F_\infty(t,\hbar)=
 \exp\!\left(\frac{\sigma_3}{\hbar}
       \int_{t_*}^{t}r_{J,\infty}(\tau,\hbar)\,\dd\tau\right)
       F_{\infty,*},\qquad
 F_{\infty,*}=\diag(c_\infty,c_\infty^{-1}).
\end{equation}
The six integrands are given in \autoref{tab:rhp-infinity}:
$q=q(t,\hbar)$ and $p=p(t,\hbar)$ are the exact Hamiltonian sums.
The integral is path independent on the regular simply connected
patch $V_0$. The constant $c_\infty\ne0$ is fixed by the reference
infinity normalization below. In Painlev\'{e} I take $r_{\mathrm I,\infty}=0$
and $c_\infty=1$, so $F_\infty=I_2$. This common left change
preserves every right jump matrix. Put
\[
 P_{\mathrm I}(x)=
 \begin{pmatrix}\frac{1}{2}x^{\frac{1}{4}}&-\frac{1}{2}x^{\frac{1}{4}}\\x^{-\frac{1}{4}}&x^{-\frac{1}{4}}\end{pmatrix},
 \qquad P_J(x)=I_2\quad \forall\, J\in\{\mathrm{II},\ldots,\mathrm{VI}\}.
\]
At each infinity access the local form is
\begin{equation}\label{m:eq:infinity}
 \Psi_i(x,t;\hbar)K_{i,e}
 =P_J(x)\mathcal H_{\infty,e}(x,t;\hbar)
       e^{\frac{1}{\hbar}\Theta_{J,\infty}(x,t)\sigma_3}.
\end{equation}
At a finite regular pole, $\mathcal H_b$ denotes the holomorphic invertible
factor remaining after the Frobenius power and a constant right
connection factor have been removed. Thus, with $\xi_b=x-b$,
\[
 \mathcal H_b=G_b\left(I_2+\sum_{n\ge1}\mathcal H_{b,n}\xi_b^n\right),\qquad
 G_b=\mathcal H_b(b,t;\hbar)\in\mathrm{GL}_2(\C),
\]
where the series converges near $b$. At the irregular pole $0$
of Painlev\'{e} III, the analogous factor $\mathcal H_{0,e}$ is sectorial and has an
asymptotic series. These factors and their coefficients are
unknowns of the RHP. For its Lax solution, $G_b$ is an ordered
eigenbasis of the residue of $F_\infty^{-1}LF_\infty$ at a regular
pole; in Painlev\'{e} III, $G_0$ diagonalizes its leading $x^{-2}$ coefficient.
Their construction is recalled in \autoref{app:endpointproofs}.

\autoref{tab:rhp-infinity} collects the local factors at all poles.
The graphs and non-nodal jumps are respectively
\autoref{x:fig:I-II} and \eqref{eq:connectionsI}--\eqref{eq:connectionsII}
for Painlev\'{e} I--II, \autoref{x:fig:III-IV} and
\eqref{eq:connectionsIII}--\eqref{eq:connectionsIV} for Painlev\'{e} III--IV,
and \autoref{x:fig:V-VI} and
\eqref{eq:connectionsV}--\eqref{eq:connectionsVI} for Painlev\'{e} V--VI.
The nodal factors are \eqref{eq:explicitnode}--\eqref{eq:explicitnodeV}.
\begin{table}[H]
\centering\small
\setlength{\tabcolsep}{4pt}
\renewcommand{\arraystretch}{1.6}

\begin{tabular}{|c|p{.35\textwidth}|p{.27\textwidth}|p{.265\textwidth}|}
\hline
\multicolumn{4}{|l|}{\textbf{Infinity:}
 $F_\infty$ is given by \eqref{eq:rhp-timegauge},
 $\Psi_iK_{i,e}=P_J\mathcal H_{\infty,e}
 e^{\frac{1}{\hbar}\Theta_{J,\infty}\sigma_3}$.}\\
\hline
Case & $r_{J,\infty}$ defining $F_\infty$
 & $\Theta_{J,\infty}$ & $\mathcal H_{\infty,e}D_e^{-1}$\\
\hline
I & $0$; $F_\infty=I_2$
 & $\frac{4}{5}x^{\frac{5}{2}}+tx^{\frac{1}{2}}$
 & $I_2+\frac{d\sigma_3}{\sqrt{x}}+O(x^{-1})$\\
\hline
II & $\frac{q}{2}$
 & $\frac{x^3}{3}+\frac{tx}{2}-\theta\log x$
 & $I_2+O(x^{-1})$\\
\hline
III & $q-\frac{\theta_\infty}{2t}
                 +\frac{\theta_0+\theta_\infty}{2p}$
 & $\frac{tx}{2}-\frac{\theta_\infty}{2}\log x$
 & $I_2+O(x^{-1})$\\
\hline
IV & $q+t$
 & $\frac{x^2}{2}+tx-\theta_\infty\log x$
 & $I_2+O(x^{-1})$\\
\hline
V & $\begin{aligned}[t]
 &-\frac{p(q-1)^2}{2t}+\frac{\theta_0}{2t}-\frac{q(\theta_0+\theta_1+\theta_\infty)}{4t}\\
 &-\frac{\theta_0-\theta_1+\theta_\infty}{4tq}
 \end{aligned}$
 & $\frac{tx}{2}-\frac{\theta_\infty}{2}\log x$
 & $I_2+O(x^{-1})$\\
\hline
VI & $-\frac{(q-t)(\theta_\infty-\hbar)}{2t(t-1)}$
 & $-\frac{\theta_\infty}{2}\log x$
 & $I_2+O(x^{-1})$; holomorphic at $x^{-1}=0$\\
\hline
\end{tabular}

\medskip

\begin{tabular}{|c|c|p{.36\textwidth}|p{.42\textwidth}|}
\hline
\multicolumn{4}{|l|}{\textbf{Finite poles:}
 $\Psi=\mathcal H_b e^{\frac{1}{\hbar}\Theta_{J,b}\sigma_3}C_b$
 at a regular pole,}\\
\multicolumn{4}{|l|}{$\Psi_iK_{i,e}
 =\mathcal H_{0,e}e^{\frac{1}{\hbar}\Theta_{\mathrm{III},0}\sigma_3}$
 in Painlev\'{e} III.}\\
\hline
Case & $b$ & $\Theta_{J,b}$ & Local prefactor\\
\hline
I--II & --- & No finite poles & ---\\
\hline
III & $\{0\}$ & $-\frac{t}{2x}-\frac{\theta_0}{2}\log x$
 & $\mathcal H_{0,e}\sim G_0
 \left(I_2+\underset{n\geq 1}{\sum}\mathcal H_{0,n}x^n\right)D_{0,e}$\\
\hline
IV & $\{0\}$ & $\theta_0\log x$
 & $\mathcal H_0=G_0(I_2+O(x))$; holomorphic\\
\hline
V & $\{0,1\}$ & $\frac{\theta_b}{2}\log(x-b)$
 & $\mathcal H_b=G_b(I_2+O(x-b))$; holomorphic\\
\hline
VI & $\{0,1,t\}$ & $\frac{\theta_b}{2}\log(x-b)$
 & $\mathcal H_b=G_b(I_2+O(x-b))$; holomorphic\\
\hline
\end{tabular}

\caption{Time gauge, phases and local prefactors for the six RHPs.
All $G_b$ are invertible. The diagonal factors $D_e,D_{0,e}$ and
regular-pole connection factors $C_b$ are unknown: only
$D_{e_\infty}=I_2$ is imposed. The abbreviated infinity forms stand
for the full expansions specified in
\eqref{eq:PIinfinitynormalization}--\eqref{eq:rhp-integerexpansion}.}
\label{tab:rhp-infinity}
\end{table}
For Painlev\'{e} I require the full half-power expansion with
\begin{equation}\label{eq:PIinfinitynormalization}
 \mathcal H_{\infty,e}=
 \left(I_2+\frac{d(t,\hbar)\sigma_3}{\sqrt{x}}+O(x^{-1})\right)D_e.
\end{equation}
For Painlev\'{e} II--V require
\begin{equation}\label{eq:rhp-integerexpansion}
 \mathcal H_{\infty,e}\sim
 \left(I_2+\sum_{n\ge1}\mathcal H_{\infty,n}(t,\hbar)x^{-n}\right)D_e.
\end{equation}
Here $D_e$ is an unspecified invertible determinant-one diagonal
matrix, and the continued formal coefficients are common to the
patches. For Painlev\'{e} VI, $\mathcal H_{\infty,e}$ is holomorphic in $\xi_\infty=x^{-1}$ at
$\xi_\infty=0$ and $\mathcal H_{\infty,e}(0)=D_e$. Fix one reference access
$e_\infty$ and impose
\begin{equation}\label{eq:rhp-referenceinfinity}
 D_{e_\infty}=I_2.
\end{equation}
All other $D_e$ and prefactor coefficients are unknown. At fixed
$\hbar$, the expansions are locally uniform in $t\in V_0$ on closed
proper subsectors covering all accesses and their one-sided boundaries.

\subsection{RHP formulation, existence and uniqueness}
\label{subsec:graphrhp}
\begin{definition}[Nonresonant regular singularities]\label{def:rhpnonresonance}
For a fixed nonzero $\hbar\in S_{\alpha,R}$, the pole parameters are
\emph{nonresonant} if the difference of the two residue eigenvalues,
divided by $\hbar$, is not an integer at any regular singular pole.
For the six Painlev\'{e} systems this means
\begin{equation}\label{eq:rhpnonresonance}
 \begin{array}{ll}
 \text{Painlev\'{e} }\mathrm{IV}:&\frac{2\theta_0}{\hbar}\notin\mathbb Z,\\
  \text{Painlev\'{e} }\mathrm{V}:&\frac{\theta_b}{\hbar}\notin\mathbb Z\quad(b\in\{0,1\}),\\
  \text{Painlev\'{e} }\mathrm{VI}:&\frac{\theta_b}{\hbar}\notin\mathbb Z\quad(b \in \{0,1,t,\infty\}).
 \end{array}
\end{equation}
There is no such restriction in Painlev\'{e} I--III. These conditions concern
the chosen fixed nonzero $\hbar$, not an entire Borel disk.
\end{definition}

\begin{definition}[RHP on the illustrated spatial Stokes graph]\label{def:graphrhp}
Fix the spatial Stokes graph, oriented jumps and branch conventions of
\autoref{thm:explicitconnections}, nonresonant parameters in the
sense of \autoref{def:rhpnonresonance}, and the constant local
column changes $K_{i,e}$ described above. Find determinant-one
regional matrices $\Psi_i$ on the chosen lifts of $U_i(t)$ such that:
\begin{enumerate}
\item \emph{Analyticity and jumps.}
Each $\Psi_i$ is holomorphic on the chosen lift of $U_i(t)$ and has
continuous one-sided boundary values on the open contour arcs. These satisfy
\begin{equation}\label{m:eq:rhpjump}
 \Psi_+=\Psi_-S_e.
\end{equation}
Use the full jumps, including the cut factors, of
\autoref{thm:explicitconnections} in $S_e$, inverting a listed matrix
when its bank order is opposite. Each arc $e$ is oriented as in the
figures, with the $+$ bank on the left.

\item \emph{Ordinary vertices.}
At every finite spatial Stokes graph vertex that is not a pole of the Lax matrix,
$\Psi_i$ remains bounded in each incident region, including its
one-sided boundary values. No value at the vertex is prescribed.

\item \emph{Local behavior at finite poles.}
At a regular singular pole $b$, the solution continued from one
fixed access has the Frobenius form
\begin{equation}\label{m:eq:localrhp}
 \Psi=\mathcal H_b(x,t;\hbar)(x-b)^{\frac{1}{\hbar}T_b}C_b,\qquad
 T_b=\begin{cases}
 \theta_0\sigma_3,&J=\mathrm{IV},\ b=0,\\
 \frac{\theta_b}{2}\sigma_3,&J=\mathrm V,\ b\in\{0,1\},\\
 \frac{\theta_b}{2}\sigma_3,&J=\mathrm{VI},\ b\in \{0,1,t\}.
 \end{cases}
\end{equation}
Here $\mathcal H_b$ is holomorphic and invertible at $x=b$, and $C_b$ is
invertible and independent of $x$. Both are unknown. The jumps
determine the continuation to other accesses and imply
\[
 M_b=C_b^{-1}e^{\frac{2\pi iT_b}{\hbar}}C_b,
\]
where $M_b$ is their monodromy product around a positive local loop.
Thus $C_b$ is compatible with the prescribed monodromy: it is
not an additional freely chosen datum.

At the irregular pole $0$ of Painlev\'{e} III, require on every canonical patch
\begin{equation}\label{eq:rhp-IIIzero}
 \begin{split}
 \Psi_i&=\mathcal H_{0,e}(x,t;\hbar)
       e^{-\frac{1}{\hbar}(\frac{t}{2x}+\frac{\theta_0}{2}\log x)\sigma_3}K_{i,e}^{-1},\\
 \mathcal H_{0,e}&\sim G_0(t,\hbar)
       \left(I_2+\sum_{n\ge1}\mathcal H_{0,n}(t,\hbar)x^n\right)D_{0,e}.
 \end{split}
\end{equation}
The common leading matrix $G_0$ is invertible and the common formal
coefficients and the invertible diagonal matrices $D_{0,e}$ are
unknown. The expansions hold on the closed subsectors specified
above, so both $\mathcal H_{0,e}$ and $\mathcal H_{0,e}^{-1}$ are bounded there.
There are no finite-pole conditions in Painlev\'{e} I and II.

\item \emph{Infinity.}
Impose \eqref{m:eq:infinity} with the phase in
\autoref{tab:rhp-infinity}, the expansions
\eqref{eq:PIinfinitynormalization}--\eqref{eq:rhp-integerexpansion}
(or the convergent Painlev\'{e} VI form), and the reference normalization
\eqref{eq:rhp-referenceinfinity}.
\end{enumerate}
\end{definition}

The ordinary-vertex condition is the usual local regularity
requirement for a RHP with contour junctions. Since the full jumps
already have cyclic product $I_2$ there, boundedness is equivalent
to holomorphic extension after constant changes of regional frame.
It imposes no further algebraic relation on the jumps. This also
applies at a double zero: its intrinsic jumps are identities by
\autoref{m:thm:node}.

\begin{theorem}[Existence and uniqueness for the RHP]\label{thm:graphrhp}
Under the hypotheses of \autoref{thm:explicitconnections} and
\autoref{def:rhpnonresonance}, the RHP of \autoref{def:graphrhp}
has a unique solution. It is obtained from the exact WKB wave matrices of
\autoref{sec:connections} by
\[
 \Psi_i=F_\infty^{-1}\Phi_i,
\]
with the initial value of $F_\infty$ chosen to satisfy
\eqref{eq:rhp-referenceinfinity}. It depends locally holomorphically
on $t\in V_0$ and satisfies both gauged Lax equations
\begin{equation}\label{eq:rhp-flatpair}
 \begin{aligned}
 \hbar\partial_x\Psi_i&=\mathcal L\Psi_i,&
 \mathcal L&=F_\infty^{-1}LF_\infty,\\
 \hbar\partial_t\Psi_i&=\mathcal A\Psi_i,&
 \mathcal A&=F_\infty^{-1}AF_\infty
             -\hbar F_\infty^{-1}\partial_tF_\infty.
 \end{aligned}
\end{equation}
In particular, $F_\infty\Psi_i$ solves the original Lax system.
These assertions hold for every nonzero $\hbar\in S_{\alpha,R}$ satisfying
the stated nonresonance conditions.
\end{theorem}

\begin{proof}
The waves and their jumps are given by
\autoref{x:thm:painleveexact} and \autoref{thm:explicitconnections}. At an ordinary vertex the spatial
Lax matrix is holomorphic, so each continued fundamental matrix
extends holomorphically and invertibly through that point. The
local normal forms and their matching, proved in
\autoref{app:section7}, give the finite-pole conditions and
the reference infinity normalization. The common left gauge
preserves the jumps and gives \eqref{eq:rhp-flatpair}, proving
existence.

For uniqueness, let $M=\Psi^{(1)}\left(\Psi^{(2)}\right)^{-1}$ for two
solutions. The jumps cancel. At an ordinary vertex, boundedness
and determinant one make both matrices and their inverses bounded,
so the single-valued quotient has a removable singularity.
At a regular finite pole put $E_b=e^{\frac{2\pi iT_b}{\hbar}}$.
The same prescribed monodromy gives
$C_1^{-1}E_bC_1=C_2^{-1}E_bC_2$. Nonresonance implies that
$C_1C_2^{-1}$ commutes with $T_b$, whence
\[
 M=\mathcal H_1C_1C_2^{-1}\mathcal H_2^{-1}
\]
is holomorphic at $b$. At the irregular pole $0$ of Painlev\'{e} III, the fixed
connection factors and the exponential cancel on each patch,
giving $M=\mathcal H_0^{(1)}\left(\mathcal H_0^{(2)}\right)^{-1}$. This is bounded on a finite
sectorial cover, including its one-sided boundaries, so the
singularity is removable. Thus $M$ is entire.

In Painlev\'{e} II--VI the infinity conditions make $M$ bounded in all directions,
and the reference access gives $M\to I_2$. Liouville's theorem yields
$M=I_2$. In Painlev\'{e} I,
$\|P_{\mathrm I}\|\|P_{\mathrm I}^{-1}\|=O\left(|x|^{\frac{1}{2}}\right)$,
so $M$ is entire with sublinear growth and is constant. On the
reference access, with $\delta=d_1-d_2$ and
$\mathsf e_{1,2}:=\begin{pmatrix}0&1\\0&0\end{pmatrix}$,
\[
 M=P_{\mathrm I}\left(I_2+\frac{\delta\sigma_3}{\sqrt{x}}
                     +O(x^{-1})\right)P_{\mathrm I}^{-1}
   =I_2+\frac{\delta}{2}\mathsf e_{1,2}+O(x^{-\frac{1}{2}}).
\]
But
$P_{\mathrm I}^{-1}\mathsf e_{1,2}P_{\mathrm I}
=x^{-\frac{1}{2}}\left(\begin{smallmatrix}1&1\\-1&-1\end{smallmatrix}\right)$;
comparison with the prescribed diagonal first half-power coefficient
forces $\delta=0$. Hence $M=I_2$ also in Painlev\'{e} I.
\end{proof}

\section{Exact removal of \texorpdfstring{$\hbar$}{hbar} and identification with the standard Painlev\'{e} II RHP}
\label{sec:rescaling}
\subsection{Exact rescalings for the six Painlev\'e systems}
The variable and parameter weights below are those used to introduce
$\hbar$ in the six Painlev\'{e} systems by
\cite{IMS}.
The corresponding homogeneity construction for rational
$\mathfrak{sl}_2(\C)$ isomonodromic systems is developed by
\cite{MarchalOrantin2020}.
Here we write the inverse change of variables, specify the constant
wave gauges in our rational Lax conventions, and transport the
complete RHP, including its endpoint normalizations.

Fix $\hbar\ne0$ and a branch of $\log\hbar$. The
$\hbar$-dependent Hamiltonian and Lax systems of \autoref{SectionHam} can be transformed
exactly into their $\hbar=1$ versions. Set
\begin{equation}\label{eq:rescalingvariables}
 x=\hbar^{d_x}X,\quad t=\hbar^{d_t}T,\quad
 q=\hbar^{d_q}Q,\quad p=\hbar^{d_p}P,\quad
 \theta_j=\hbar\vartheta_j.
\end{equation}
In Painlev\'{e} II the last relation is $\theta=\hbar\vartheta$. There is no
monodromy parameter in Painlev\'{e} I. For the wave matrices in the original
rational Lax gauge, set
\begin{equation}\label{eq:rescalingwave}
 \Phi^\hbar(x,t)=W_\hbar\Phi^1(X,T).
\end{equation}
The exponents and constant determinant-one gauges are
\begin{table}[H]
\centering
\renewcommand{\arraystretch}{1.4}
\begin{tabular}{|c|c|c|c|c|l|}
\hline
Case & $d_t$ & $d_x$ & $d_q$ & $d_p$ & $W_\hbar$\\
\hline
I & $\frac{4}{5}$ & $\frac{2}{5}$ & $\frac{2}{5}$ & $\frac{3}{5}$
  & $\diag\left(\hbar^{\frac{1}{10}},\hbar^{-\frac{1}{10}}\right)$\\

II & $\frac{2}{3}$ & $\frac{1}{3}$ & $\frac{1}{3}$ & $\frac{2}{3}$
  & $\diag\left(\hbar^{-\frac{1}{6}},\hbar^{\frac{1}{6}}\right)$\\

III & $1$ & $0$ & $0$ & $1$ & $I_2$\\

IV & $\frac{1}{2}$ & $\frac{1}{2}$ & $\frac{1}{2}$ & $\frac{1}{2}$
  & $\diag\left(\hbar^{-\frac{1}{4}},\hbar^{\frac{1}{4}}\right)$\\

V & $1$ & $0$ & $0$ & $1$ & $I_2$\\

VI & $0$ & $0$ & $0$ & $1$
  & $\diag\left(\hbar^{-\frac{1}{2}},\hbar^{\frac{1}{2}}\right)$\\
\hline
\end{tabular}
\caption{Exact rescaling exponents and constant wave gauges for removal of $\hbar$.}
\label{tab:hbar-rescalings}
\end{table}

\begin{proposition}[Exact rescaling to $\hbar=1$]
\label{prop:exactrescaling}
Under \eqref{eq:rescalingvariables}--\eqref{eq:rescalingwave},
the Hamilton equations and both Lax equations of \autoref{SectionHam} become their
$\hbar=1$ versions, with monodromy parameters $\vartheta_j$.
The RHP is transported by
\[
 \Gamma^1(T)=\hbar^{-d_x}\Gamma^\hbar(\hbar^{d_t}T),\qquad
 \Phi_i^1(X,T)=W_\hbar^{-1}
       \Phi_i^\hbar(\hbar^{d_x}X,\hbar^{d_t}T).
\]
The corresponding spatial-action differences satisfy $s^\hbar=\hbar s^1$.
Consequently a phase-$\alpha$ contour is transported to phase
$\alpha^1=\alpha-\arg\hbar$ (modulo $\pi$ for the unoriented graph,
or modulo $2\pi$ with the spatial-action orientation retained).
Transport the labels, orientations, cuts, branches and comparison
paths by the same map. Every right connection matrix is unchanged:
\[
 S_{AB}^1=S_{AB}^\hbar.
\]
In particular, the parameters of \eqref{eq:connectionparameters} become
\[
 \mu=e^{-2\pi i\vartheta}\quad\text{for Painlev\'{e} II},\qquad
 \nu_b=e^{\pi i\vartheta_b}\quad\text{for Painlev\'{e} III--VI}.
\]
Vertex regularity and all endpoint conditions are transported with
the wave matrices, with the endpoint normalization factors described
below.
\end{proposition}
\begin{proof}
The displayed Hamiltonians satisfy
\[
 H_J(q,p,t;\hbar,\theta)
 =\hbar^{d_H}H_J(Q,P,T;1,\vartheta),\qquad
 d_H=1+d_q+d_p-d_t.
\]
For Painlev\'{e} I--VI their weights are respectively
$\frac{6}{5},\frac{4}{3},1,\frac{3}{2},1,2$.
The chain rule gives the $\hbar=1$ Hamilton equations.
Substitution in the displayed Lax matrices gives
\[
 \hbar^{d_x-1}W_\hbar^{-1}L^\hbar W_\hbar=L^1,\qquad
 \hbar^{d_t-1}W_\hbar^{-1}A^\hbar W_\hbar=A^1,
\]
with arguments related by \eqref{eq:rescalingvariables}.
These identities include every explicit $\hbar$-dependent shift.
They prove both transformed Lax equations. The common left
factor $W_\hbar^{-1}$ cancels from each right connection relation.
\end{proof}

\paragraph{Endpoint normalization.}
The regular-pole normal-form conditions transport directly under
\eqref{eq:rescalingvariables}. At the other accesses write
$\Psi_i^\hbar K_{i,e}^\hbar=Y_e^\hbar D_e^\hbar$.
If the normalized $\hbar=1$ endpoint frame is $Y_e^1=W_\hbar^{-1}Y_e^\hbar R_e$,
transport the fixed column-basis convention by $K_{i,e}^1=K_{i,e}^\hbar R_e$, 
 $D_e^1=R_e^{-1}D_e^\hbar R_e$.
At infinity the $R_e$ below are diagonal (and $R_e=I_2$ in Painlev\'{e} I), so
the unspecified diagonal factors and the reference condition
$D_{e_\infty}=I_2$ are preserved. Multiplying the chosen coefficient
vectors by these known factors is a permitted change of scale in
\eqref{eq:rhp-endpointbasis}. For the time-gauged RHP, transport
$F_\infty^1=W_\hbar^{-1}F_\infty^\hbar W_\hbar$ and
the same relations hold for the gauged waves and endpoint frames.

At infinity in Painlev\'{e} II--VI, the phases of \autoref{tab:rhp-infinity}
satisfy
\[
 \frac{\Theta_{J,\infty}
       (\hbar^{d_x}X,\hbar^{d_t}T)}{\hbar}
 =\Theta_{J,\infty}^{\,1}(X,T)+c_{\hbar,J},
 \qquad
 c_{\hbar,J}=\begin{cases}
 -\frac{\vartheta}{3}\log\hbar,&J=\mathrm{II},\\
 -\frac{\vartheta_\infty}{2}\log\hbar,&J=\mathrm{IV},\\
 0,&J \in\{\mathrm{III,V,VI}\}.
 \end{cases}
\]
The superscript $1$ means that the monodromy parameters are
$\vartheta_j$. In the corresponding canonical time gauges, take
$R_\infty=e^{-c_{\hbar,J}\sigma_3}W_\hbar$.
For Painlev\'{e} I the phase and ramified prefactor scale exactly: $W_\hbar^{-1}P_{\mathrm I}\left(\hbar^{\frac{2}{5}}X\right)=P_{\mathrm I}(X)$.
Thus $R_\infty=I_2$, and the scalar half-power coefficient becomes
$\hbar^{-\frac{1}{5}}d$. At the regular finite poles, the exponent ratios
$\frac{T_b}{\hbar}$ are the corresponding matrices with parameters
$\vartheta_b$ and constants from any rescaled local coordinate are
retained in $R_e$.

This transformation applies at each fixed nonzero $\hbar$.
The resulting parameters are $\vartheta_j=\frac{\theta_j}{\hbar}$.
In Painlev\'{e} VI the independent variables are unchanged, $X=x$ and $T=t$.

\subsection{Identification with the Jimbo--Miwa RHP for Painlev\'e II}
\label{subsec:PIIstandardRHP}
We first recall the $\hbar$-free formulation associated with the
Jimbo--Miwa pair of \cite[Appendix~C]{JimboMiwaII}, as written in
\cite[Eqs.~(2.1)--(2.6)]{BCG2024}. We use the six-ray convention of
\cite[Sect.~3.1]{BCG2024}, placing the logarithmic cut on the
negative real axis as in \cite{BCG2024}.
The letter $a$ denotes the standard Painlev\'e parameter, distinct
from our summation phase $\alpha$.

\begin{proposition}[Standard Jimbo--Miwa RHP, {\cite{JimboMiwaII,BCG2024}}]
\label{prop:standardPIIRHP}
Fix $a\in\C$, set $\vartheta=\frac{1}{2}-a$, and write
\[
 \Theta_{\rm JM}(X,T)=\frac{X^3}{3}+\frac{TX}{2},\qquad
 \mu=e^{-2\pi i\vartheta}=-e^{2\pi ia},\qquad
 D=\diag\left(\mu,\mu^{-1}\right).
\]
Let $\Sigma_k=e^{\frac{ik\pi}{3}}\R_{>0}$, $k\in \llbracket 0,5\rrbracket$, be oriented
outwards, with the $+$ bank on the left, and use
$-\pi<\arg X<\pi$ for $\log X$. Prescribe constant multipliers
$(s_0,\ldots,s_5)$ and put
\[
 S_{2j}^{\rm JM}=U_-(s_{2j}),\qquad
 S_{2j+1}^{\rm JM}=U_+(s_{2j+1}),\qquad \forall\, j \in \{0,1,2\}.
\]
The full jumps are $V_k:=S_k^{\rm JM}$ for $k\ne3$ and
$V_3:=S_3^{\rm JM}D^{-1}$ and we assume the cyclic relation $\underset{i=0}{\overset{5}{\prod}} V_i=I_2$.
The standard Jimbo--Miwa RHP asks for a determinant-one matrix $Y$, holomorphic
off the six rays and bounded at their common vertex $X=0$, such that
\begin{equation}\label{eq:PIIstandardRHP}
 \begin{split}
 Y_+&=Y_-V_k\quad\text{on }\Sigma_k, \,\, \forall \, k\in \llbracket 0,5\rrbracket \\
 Y(X,T)&\overset{X\to \infty}{\sim}\left(I_2+\sum_{n\ge1}Y_n(T)X^{-n}\right)
          X^{-\vartheta\sigma_3}e^{\Theta_{\rm JM}(X,T)\sigma_3}.
 \end{split}
\end{equation}
The expansion is sectorial, including one-sided ray limits.
The factor $D^{-1}$ records the principal logarithmic cut on
$\Sigma_3$. Equivalently, $M=Ye^{-\Theta_{\rm JM}\sigma_3}$ has
jumps $e^{\Theta_{\rm JM}\sigma_3}V_ke^{-\Theta_{\rm JM}\sigma_3}$
and satisfies $MX^{\vartheta\sigma_3}\to I_2$.

Whenever it exists, the solution is unique. On any regular time
patch where it depends holomorphically on $T$ and $[Y_1]_{1,2}\ne0$,
define
\begin{equation}\label{eq:PIIstandardrecovery}
 v=-2[Y_1]_{1,2},\qquad
 Q=-\partial_T\log [Y_1]_{1,2},\qquad
 P=2[Y_1]_{1,2}[Y_1]_{2,1}.
\end{equation}
Then $Y$ satisfies the Jimbo--Miwa Lax pair
\begin{equation}\label{eq:PIIstandardpair}
 \begin{aligned}
 \partial_XY&=\mathcal L_{\rm JM}Y \text{ with }
 \mathcal L_{\rm JM}:=
 \begin{pmatrix}
 X^2+P+\frac{T}{2}&v(X-Q)\\
 -2v^{-1}(XP+QP+\vartheta)&-X^2-P-\frac{T}{2}
 \end{pmatrix},\\
 \partial_TY&=\mathcal A_{\rm JM}Y \text{ with }
 \mathcal A_{\rm JM}:=
 \begin{pmatrix}\frac{X}{2}&\frac{v}{2}\\-\frac{P}{v}&-\frac{X}{2}\end{pmatrix}.
 \end{aligned}
\end{equation}
In particular $\frac{\dd^2Q}{\dd T^2}=2Q^3+TQ+a$ and $v_T=-Qv$.
The variables $(u,w,v,\alpha)$ of \cite{BCG2024} are
$(Q,P,v,a)$ in this notation.
\end{proposition}
\begin{proof}
This is the RHP formulation of the Jimbo--Miwa Lax pair and we refer to \cite{JimboMiwaII,BCG2024} for details. For completeness,
the quotient of two solutions of the RHP has no jumps, is removable at zero
and tends to $I_2$ at infinity, proving uniqueness. For a regular
family, $Y_XY^{-1}$ and $Y_TY^{-1}$ have no jumps and are entire
in $X$. Their expansions at infinity give the polynomials in
\eqref{eq:PIIstandardpair}. The coefficient of $X$ in the first
identity gives $[Y_1]_{1,2}=-\frac{v}{2}$ and $[Y_1]_{2,1}=-\frac{P}{v}$.
Compatibility of the Lax system gives
$Q_T=Q^2+P+\frac{T}{2}$, $P_T=-2QP-\vartheta$ and $v_T=-Qv$,
which prove \eqref{eq:PIIstandardrecovery} and the stated Painlev\'{e} II equation.
\end{proof}

\begin{theorem}[Identification with the standard Jimbo--Miwa Painlev\'{e} II RHP]
\label{thm:PIIstandardRHP}
Fix the labelled Painlev\'{e} II chamber of \autoref{x:fig:I-II}, a
nonzero $\hbar\in S_{\alpha,R}$, and the branches used in
\autoref{prop:exactrescaling}. On $T\in\hbar^{-\frac{2}{3}}V_0$ set
\begin{equation}\label{eq:PIIstandarddictionary}
 X=\hbar^{-\frac{1}{3}}x,\quad
 Q(T)=\hbar^{-\frac{1}{3}}q\left(\hbar^{\frac{2}{3}}T\right),\quad
 P(T)=\hbar^{-\frac{2}{3}}p\left(\hbar^{\frac{2}{3}}T\right),\quad
 a=\frac{1}{2}-\frac{\theta}{\hbar}.
\end{equation}
After this rescaling, the diagonal time gauge
$F_\infty=\diag(f,f^{-1})$, $f_T=\frac{1}{2}Qf$, and constant changes
of regional column bases and contour deformation, the Painlev\'{e} II RHP of
\autoref{def:graphrhp} is equivalent to the standard problem of
\autoref{prop:standardPIIRHP}, with $v=f^{-2}$ and the multipliers in
\autoref{tab:PIIstandardmultipliers}.
\begin{table}[H]\centering
\[
\begin{array}{|c|c|c|c|c|c|c|}\hline
 k&0&1&2&3&4&5\\ \hline
 s_k&-1&1-\mu^{-1}&\mu&(1-\mu)\mu^{-2}&0&0\\ \hline
 \end{array}
\]
\caption{Stokes multipliers of the rescaled Painlev\'{e} II problem, with $\mu=e^{-\frac{2\pi i\theta}{\hbar}}$.}
\label{tab:PIIstandardmultipliers}
\end{table}
Here the time gauge is applied to the rescaled original waves
$W_\hbar^{-1}\Phi_i^\hbar$ of \eqref{eq:rescalingwave}.
The residual constant diagonal normalization is fixed by $s_0=-1$.
The two consecutive multipliers $s_4,s_5$ vanish, and
\[
 S_0^{\rm JM}S_1^{\rm JM}\cdots S_5^{\rm JM}=D,
 \qquad V_0V_1\cdots V_5=I_2.
\]
The standard RHP therefore has a solution on the stated time domain,
and its reconstruction \eqref{eq:PIIstandardrecovery} is exactly
the rescaled Hamiltonian solution $(Q,P)$ above.
\end{theorem}
\begin{proof}
The gauge computation in \eqref{eq:PIIstandardpair} follows
directly from \eqref{LaxPairP2}. For the jumps, continue the nodal
frame $\Phi_D^1$ to the finite $X$-plane; the polynomial spatial
Lax matrix has no finite singularity. In this reference frame,
the recessive lines at the six successive directions are
\[
 (\ell_0,\ldots,\ell_5)=
 \bigl(\C e_1,\ \C(e_1+e_2),\ \C(e_1+(1-\mu)e_2),\
       \C e_2,\ \C e_1,\ \C e_2\bigr).
\]
This follows by multiplying \eqref{eq:connectionsII} in the
recorded cyclic order. The line is recessive for the minus phase
at even $k$, and for the plus phase at odd $k$.
For the sector $\frac{k\pi}{3}<\arg X<\frac{(k+1)\pi}{3}$, with the last three
sectors represented in $(-\pi,0)$, take
\begin{equation}\label{eq:PIIstandardbases}
 \begin{gathered}
 C_0=\begin{pmatrix}-1&1\\-1&0\end{pmatrix},\qquad
 C_1=\begin{pmatrix}-1&\mu^{-1}\\-1&\mu^{-1}-1\end{pmatrix},\qquad
 C_2=\begin{pmatrix}0&\mu^{-1}\\-\mu&\mu^{-1}-1\end{pmatrix},\\
 C_3=C_4=C_5=C_*:=\begin{pmatrix}0&1\\-1&0\end{pmatrix},
 \qquad Y_k=F_\infty^{-1}\Phi_D^1C_k.
 \end{gathered}
\end{equation}
Each basis has determinant one and selects the two consecutive
recessive lines. Normalize the reference access
$-\frac{\pi}{3}<\arg X<0$ by choosing the initial value of $F_\infty$
as in \autoref{thm:graphrhp}. Canonical matching from
\autoref{ep:subsec:completion} then gives the same normalized
formal prefactor in all sectors: their diagonal comparison
factors agree because the intervening Stokes factors have unit
diagonal. Across $\Sigma_3$ the logarithm supplies $D^{-1}$.
The products $C_{k-1}^{-1}C_k$, with cyclic indices, are precisely
the $V_k$ above, proving the values in \autoref{tab:PIIstandardmultipliers}.
Ordinary-vertex regularity permits the contour deformation to
$\bigcup_k\Sigma_k$. This also constructs the inverse change of
frames, proving equivalence. The ray labelling is continued from
the phase-zero embedding; for general admitted $\hbar$ the
transported rays are deformed within the corresponding canonical
sectors, preserving their order and logarithmic cut.
\end{proof}

\section{Conclusion and outlook}
\label{sec:conclusion}

This article establishes a common construction of zero-parameter
solutions for the six Painlev\'e equations, from formal power series to
analytic solutions and their monodromy data. The main results comprise
four steps.

First, \autoref{g:thm:main} proves existence and uniqueness of the formal
power-series Hamiltonian solution associated with a nondegenerate
leading critical branch, together with locally uniform factorial
bounds. 

Second, the general summation theorem (\autoref{b:thm:sum}) and its application in \autoref{b:thm:completed} upgrade these formal series to analytic solutions by directional Borel summation on admissible time domains.

Third, \autoref{w:thm:wkb} and \autoref{w:cor:matrix} construct the
formal WKB wave matrix solving both Lax equations, with uniqueness
once the leading branches, phases and column normalizations are fixed. In each case, the leading spatial spectral discriminant has a
double zero at which the auxiliary leading eigenvalue gap remains
nonzero, under the stated nondegeneracy assumptions.

Fourth, \autoref{thm:spatial} upgrades this formal WKB construction
to analytic wave matrices on spatial Stokes regions with lifts
regular for summation. \autoref{x:cor:admissiblewaves} applies
it to the six Painlev\'e systems under time and spatial
admissibility, while \autoref{x:thm:painleveexact} gives
explicit sufficient parameter conditions. \autoref{m:thm:node} establishes Borel summability through
the double zeros under the stated regularity conditions for the nodal construction. After normalization, \autoref{thm:connections} and
\autoref{thm:explicitconnections} determine the connection matrices
explicitly in the illustrated chambers. These matrices depend only
on the prescribed monodromy parameters and $\hbar$, with no additional
free constants. Together with the Riemann--Hilbert problem characterization
of \autoref{thm:graphrhp}, this solves the direct monodromy problem
for the corresponding zero-parameter solutions.

\medskip

A first natural extension concerns Lax systems arising from isomonodromic
deformations in $\mathfrak{gl}_2(\C)$. Many ingredients developed
here, particularly the Borel summation theorems, are already
formulated in a general setting. The principal additional formal
problem is to construct a power-series Hamiltonian solution
compatible with all deformation times. On the linear side,
\cite[Appendix~E.4]{AMNO2026} already provides a formal construction
in several variables under suitable flatness, normalization and
eigenvalue-gap assumptions. Once compatible formal solutions are
available, the summation theorems can be applied along a suitable
time direction, treating the remaining times as parameters,
provided the required uniform estimates hold. For each system, one must establish the appropriate factorization
of the leading spatial spectral discriminant into double and
simple zeros, and identify an auxiliary time direction with a
nonvanishing leading eigenvalue gap at the spatial double zeros.
The endpoint coefficient bounds, admissibility of the time-action and spatial-action
domains and restrictions on monodromy parameters must also be
verified. The relevant nondegeneracy conditions are expected to
hold generically, while the global time-action and spatial-action geometry requires
separate analysis. Concrete candidates include the two-variable
Garnier system, associated with rank-two Fuchsian meromorphic connections
with five poles, and higher members of the Painlev\'e I
hierarchy, whose Hamiltonian and Lax descriptions are available
in~\cite{MarchalOrantinAlameddine2022,MarchalAlameddineP1Hierarchy2023}.
The fourth-order member of this hierarchy governs certain
singular-edge scaling limits in Hermitian random
matrices~\cite{ClaeysVanlessen2007}, providing a concrete motivation
for extending the present analytic construction.

\medskip

A second direction is the extension from zero-parameter
power-series solutions to two-parameter transseries for the six
Painlev\'e equations. This requires constructing the coupled
exponential sectors of the Hamiltonian and WKB solutions,
establishing their summability, and describing the nonlinear
Stokes transformations of the transseries parameters.
The resulting connection matrices would encode the additional
monodromy data associated with these parameters. Determining
this correspondence would extend the present direct monodromy
construction to general two-parameter families of solutions.

\appendix
\section{Proof of \autoref{b:thm:sum}}\label{b:app:analyticproof}\label{subsec:projective}
We construct the continued Borel transform by a contraction along
the characteristics in the normalized coordinate $z$, then take its Laplace transform.

\paragraph{Step 1: Reduction from (A) to (S).}
We first verify that hypothesis~(A) implies hypothesis~(S).
Let $M>0$ be a uniform bound for $\mathcal F$ on $H_d(z_*)\times\{|\hbar|<r\}\times\{\|f\|<\rho\}$ and fix $0<r_0<r$ and $0<\rho_0<\rho$.
For $\beta\in\mathbb N^m$, with
$\beta!:=\underset{j=1}{\overset{m}{\prod}}\beta_j!$, define
\[
 c_\beta(z,\hbar)
 :=\frac{1}{\beta!}\partial_f^\beta\mathcal F(z,\hbar,0),
 \qquad
 c_{\beta,k}(z)
 :=\frac{1}{k!\beta!}
   \partial_\hbar^k\partial_f^\beta\mathcal F(z,0,0).
\]
Thus
\[
 \mathcal F(z,\hbar,f)=\sum_{\beta\in\mathbb N^m}
                         c_\beta(z,\hbar)f^\beta,
 \qquad
 c_\beta(z,\hbar)=\sum_{k\ge0}c_{\beta,k}(z)\hbar^k,
\]
Indeed, the expansion in $f$ is the multivariable Taylor expansion
provided by the holomorphy assumption in~(A); it converges
absolutely and uniformly on smaller $f$-polydiscs, uniformly
in $z$ and on smaller $\hbar$-discs, as the Cauchy estimates
below show. Each $c_\beta$ is holomorphic in $\hbar$ at zero.
We write
$\widehat c_\beta:=\underset{k\geq0}{\sum}c_{\beta,k}(z)\hbar^k$
for its Taylor series when used as formal input in assumption (S).
For the polynomial dependence on $\hbar$ occurring in the
six Painlev\'e applications, this last sum is finite.

Applying Cauchy's formula first on the torus
$|f_j|=\rho_0$ and then on the circle $|\hbar|=r_0$ gives
\begin{equation*}
 \sup_{\substack{z\in H_d(z_*)\\|\hbar|\le r_0}}
       \|c_\beta(z,\hbar)\|
 \le M\rho_0^{-|\beta|}, \quad
 \sup_{z\in H_d(z_*)}\|c_{\beta,k}(z)\|
 \le r_0^{-k}
       \sup_{\substack{z\in H_d(z_*)\\|\hbar|=r_0}}
       \|c_\beta(z,\hbar)\|
 \le M r_0^{-k}\rho_0^{-|\beta|}.
\end{equation*}
In particular, the constant terms $c_{\beta,0}$ are holomorphic
on the full strip and satisfy $\underset{z\in H_d(z_*)}{\sup}\|c_{\beta,0}(z)\|
 \le M\rho_0^{-|\beta|}$ as requested in assumption (S).
The shifted Borel transforms are
\[
 \widetilde c_\beta(z,\xi)
 :=\bigl(\B[\widehat c_\beta(z,\cdot)]\bigr)(\xi)
 =\sum_{k\ge1}c_{\beta,k}(z)
                  \frac{\xi^{k-1}}{(k-1)!}.
\]
Consequently,
\begin{equation*}
 \sup_{z\in H_d(z_*)}\|\widetilde c_\beta(z,\xi)\|
 \le M\rho_0^{-|\beta|}
       \sum_{k\ge1}r_0^{-k}
                    \frac{|\xi|^{k-1}}{(k-1)!}
 =\frac{M}{r_0}\rho_0^{-|\beta|}
       \sum_{\ell\ge0}\frac{\left(\frac{|\xi|}{r_0}\right)^\ell}{\ell!}
 =\frac{M}{r_0}\rho_0^{-|\beta|}
       e^{\frac{|\xi|}{r_0}}.
\end{equation*}
For each fixed $\beta$, the series defining
$\widetilde c_\beta(z,\xi)$ converges uniformly for
$z\in H_d(z_*)$ and $\xi$ in any bounded subset of $\C$.
It therefore defines a jointly holomorphic function on
$H_d(z_*)\times\C$.
In particular, the continuation required in~(S) exists on
$H_d(z_*)\times\Xi_{\alpha,\delta_0}$ for any $\delta_0>0$.
Both bounds in \eqref{b:eq:coefficientbounds} hold with $\rho=\rho_0$, 
 $c=\frac{1}{r_0}$ and $C=M\max\left\{1,\frac{1}{r_0}\right\}$.
Choose any $0<R_0<r_0$, for example $R_0=\frac{r_0}{2}$.
Then $R_0^{-1}>c$, and the common Borel disk $S_{\alpha,R_0}
 =\left\{\hbar\ne0:
   \operatorname{Re}\left(\frac{e^{i\alpha}}{\hbar}\right)
   >R_0^{-1}\right\}$
is contained in $\{|\hbar|<R_0\}$.
For $\hbar$ in this disk, the Laplace integral converges
absolutely, with the uniform estimate
\[
 \sup_{z\in H_d(z_*)}
 \left\|
 \int_0^{e^{i\alpha}\infty}
 e^{-\frac{\xi}{\hbar}}\widetilde c_\beta(z,\xi)\,\dd\xi
 \right\|
 \le
 \frac{\frac{M}{r_0}\rho_0^{-|\beta|}}
 {\operatorname{Re}\left(\frac{e^{i\alpha}}{\hbar}\right)
       -\frac{1}{r_0}}
 \le
 \frac{M R_0}{r_0-R_0}\rho_0^{-|\beta|}.
\]
The same exponential majorant permits termwise integration.
Since for all $k\geq 1$: $\int_0^{e^{i\alpha}\infty}
 e^{-\frac{\xi}{\hbar}}
 \frac{\xi^{k-1}}{(k-1)!}\,\dd\xi=\hbar^k$, 
we obtain, throughout $H_d(z_*)\times S_{\alpha,R_0}$,
\[
 c_\beta(z,\hbar)=c_{\beta,0}(z)
 +\int_0^{e^{i\alpha}\infty}
 e^{-\frac{\xi}{\hbar}}\widetilde c_\beta(z,\xi)\,\dd\xi
 =\sum_{k\ge0}c_{\beta,k}(z)\hbar^k.
\]
Thus all coefficient requirements of assumption~(S) hold uniformly in
$z$ and $\beta$. It therefore suffices to prove the theorem under hypothesis~(S).

\medskip

\paragraph{Step 2: Normalization.}
Rotate $(z-z_*,\xi,\hbar)$ by $e^{-i\alpha}$ to reduce to
$\alpha=0$, retaining $\Lambda$ as the leading linearization.
We use the maximum norm on $\C^m$ and successively smaller strips.

First record the closure operations needed for the normalization.
For $\widehat a=\underset{n\geq 0}{\sum}a_n\hbar^n$ and
$\widetilde a=\B[\widehat a]$, our shifted convention gives
\begin{equation}\label{b:eq:boreldivision}
 \B\left[\frac{\widehat a-a_0}{\hbar}\right]
       =\partial_\xi\widetilde a,
 \qquad
 \B[\widehat a\widehat b]
       =a_0\widetilde b+\widetilde a\,b_0+
          \widetilde a*\widetilde b.
\end{equation}
Here $(u*v)(z,\xi)=\int_0^\xi u(z,\xi-\eta)v(z,\eta)\,\dd\eta$.
Cauchy estimates on a smaller tube preserve the exponential bound
under $\partial_\xi$; those on a smaller strip do the same for
$\partial_z$. Products preserve it after increasing the exponential
rate. Integration by parts and absolute Laplace convergence give
the corresponding identities for the exact sums.

Write $\mathcal F=\Lambda f+\mathcal R$ and
$\mathcal R=\underset{\beta}{\sum} r_\beta(z,\hbar)f^\beta$. Then
$r_{0,0}=0$ and $r_{e_j,0}=0$, where $e_j$ is the $j$th coordinate
multi-index. If $b_1(z)$ is the coefficient of $\hbar$ in $r_0$,
comparison at order one gives the bounded holomorphic function
$f_1=-\Lambda^{-1}b_1$. The substitution $f=\hbar(f_1+g)$ gives
\[
 \hbar g_z=\Lambda g+\hbar G(z,\hbar,g),\qquad
 G=\frac{\mathcal R(z,\hbar,\hbar(f_1+g))-\hbar b_1}{\hbar^2}
       -\partial_zf_1,
 \qquad g_0=0.
\]
The quotient is a formal power series: its constant monomial is
$\frac{1}{\hbar^2}(r_0-\hbar b_1)$, its degree-one monomials are
$\frac{1}{\hbar}r_{e_j}(f_1+g)_j$, and its degree-$\ell\ge2$ monomials are
$\hbar^{\ell-2}r_\beta(f_1+g)^\beta$.
The first two kinds satisfy the required Borel bounds by
\eqref{b:eq:boreldivision}. To control the infinite sum of the
remaining monomials, let $\mathcal I[u]:=\int_0^\xi u(z,\eta)\,\dd\eta$.
We have
\[ \forall \,k\geq 1 \text{ and } |\widetilde a|\le Ce^{c|\xi|}\,:\, 
 \B\left[\hbar^k\widehat a\right]
   =a_0\frac{\xi^{k-1}}{(k-1)!}+\mathcal I^k[\widetilde a],
 \qquad
 \left|\mathcal I^k[\widetilde a]\right|
   \le C e^{c|\xi|}\frac{|\xi|^k}{k!}.
\]
On a fixed bounded $g$-polydisc,
these factorial denominators dominate the geometric coefficient
bounds and the polynomial number of degree-$\ell$ monomials.
The sum therefore converges normally and has an exponential bound,
uniformly in $g$. Cauchy estimates in $g$, on a smaller polydisc,
now give, for $G=\underset{\beta}{\sum} a_\beta(z,\hbar)g^\beta$,
\begin{equation}\label{b:eq:normalizedbounds}
 \|a_{\beta,0}(z)\|\le C_1\rho_1^{-|\beta|},\qquad
 \|\widetilde a_\beta(z,\xi)\|\le
 C_1\rho_1^{-|\beta|}e^{c_2|\xi|},\qquad
 \widetilde a_\beta(z,\xi):=(\B[\widehat a_\beta(z,\cdot)])(\xi).
\end{equation}
All finitely many strip and tube shrinkings are made before the
contraction below. Reducing the Borel disk also ensures that
$\hbar(f_1+g)$ stays in the original unknown-variable polydisc.

\paragraph{Step 3: A domain stable under characteristics and convolution.}
Choose $d'<d_1<d$ and $\delta>0$ so that the bounds from Step~2
hold on $H_{d_1}\times\Xi_{0,\delta}$ and $d'+\delta<d_1$.
Use the joint Borel domain
\begin{equation}\label{DefD}\mathcal D=\{(z,\xi):\xi\in\Xi_{0,\delta},
|\operatorname{Im}(z-z_*)|+|\operatorname{Im}\xi|<d_1\}.
\end{equation}
Because every integration segment is radial in $\xi$, this domain is stable
under convolution segments and the characteristic evaluations
$(z,\xi)\mapsto(z\pm(\xi-\eta),\eta)$.
For $\eta=\theta\xi$, $0\le\theta\le1$, one has
\[
 |\operatorname{Im}(z\pm(\xi-\eta)-z_*)|
      +|\operatorname{Im}\eta|
 \le |\operatorname{Im}(z-z_*)|+|\operatorname{Im}\xi|.
\]
Also both $\eta$ and $\xi-\eta$ remain in the tube.
Thus the asserted stability holds for every evaluation in the
integral equation, including the disc around $\xi=0$.
Both real translations are available for arbitrarily large positive
Borel distance because the complete coordinate strip extends in
both directions. For the Hamiltonian application, the required
time-action strips are supplied by \autoref{b:app:stripgeometry};
the spatial-action strips used for the WKB equations are supplied
by \autoref{x:app:admissiblewaves}. A characteristic reaching a
critical endpoint at finite $z$ could not be continued within
the regular strip.

\paragraph{Step 4: Quantitative integral estimates.}
For positive constants $a$ and $b$ put
\[
 \|u\|_{a,b}:=\sup_{\mathcal D}
 e^{-a|\xi|}(1+b^2|\xi|^2)|u(z,\xi)|.
\]
For radial convolution, define:
\[
 (u*v)(z,\xi):=\int_0^\xi u(z,\xi-\eta)v(z,\eta)\,d\eta,
 \qquad
 (\mathcal I_\varepsilon u)(z,\xi)
 :=\int_0^\xi u(z+\varepsilon(\xi-\eta),\eta)\,d\eta.
\]
The elementary convolution and characteristic integral estimates are
\begin{equation}\label{DefCb}
 \begin{aligned}
 \|u*v\|_{a,b}&\le C_{\mathrm{conv}}(b)\|u\|_{a,b}\|v\|_{a,b},
 & C_{\mathrm{conv}}(b)&=\frac{4\pi}{b},\\
 \|\mathcal I_{\pm 1} u\|_{a,b}&\le c_{a,b}\|u\|_{a,b},
 & c_{a,b}&=\frac{2}{a}+\frac{4b^2}{a^3}.
 \end{aligned}
\end{equation}
We now prove both estimates. The case $\xi=0$ is immediate since both integrals vanish. Let $\xi\ne0$, put $r=|\xi|$,
and parametrize the radial integration segment by
$\eta=\frac{s}{r}\xi$, with $0\le s\le r$. For convolution, the definition of the weighted norm gives
\begin{align*}
 |(u*v)(z,\xi)|
 &\le
 \|u\|_{a,b}\|v\|_{a,b}
 \int_0^r
 \frac{e^{a(r-s)}e^{as}}
 {(1+b^2(r-s)^2)(1+b^2s^2)}\,\dd s\\
 &=\|u\|_{a,b}\|v\|_{a,b}\,e^{ar}
 \int_0^r
 \frac{\dd s}
 {(1+b^2(r-s)^2)(1+b^2s^2)}.
\end{align*}
After multiplication by $e^{-ar}(1+b^2r^2)$, it remains
to bound the last integral with the factor $1+b^2r^2$.
The integrand is symmetric under $s\mapsto r-s$.
On $0\le s\le\frac{r}{2}$, we have $r-s\ge\frac{r}{2}$,
hence $\frac{1+b^2r^2}{1+b^2(r-s)^2}\le4$. Consequently,
\begin{align*}
 \int_0^r
 \frac{(1+b^2r^2)\dd s}
 {(1+b^2(r-s)^2)(1+b^2s^2)}=
 2\int_0^{\frac{r}{2}}
 \frac{1+b^2r^2}{1+b^2(r-s)^2}
 \frac{\dd s}{1+b^2s^2}
 \le
 8\int_0^{\frac{r}{2}}\frac{\dd s}{1+b^2s^2}
 =
 \frac{8}{b}\arctan\left(\frac{br}{2}\right)
 \le\frac{4\pi}{b}.
\end{align*}
Taking the supremum over $(z,\xi)\in\mathcal D$ proves $\|u*v\|_{a,b}
 \le C_{\mathrm{conv}}(b)\|u\|_{a,b}\|v\|_{a,b}$ with $C_{\mathrm{conv}}(b)=\frac{4\pi}{b}$.

For the characteristic integral, put $r=|\xi|$.
For $0\le s\le r$, the inequality
$r^2\le2s^2+2(r-s)^2$ gives
$\frac{1+b^2r^2}{1+b^2s^2}\le2+2b^2(r-s)^2.
$
Using the weighted norm along the radial integration
segment, and then setting $\tau=r-s$, we obtain
\begin{align*}
 e^{-ar}(1+b^2r^2)
 |(\mathcal I_\varepsilon u)(z,\xi)|
 &\le
 \|u\|_{a,b}\int_0^r
 e^{-a(r-s)}
 \frac{1+b^2r^2}{1+b^2s^2}\,\dd s
 \\&\le
 2\|u\|_{a,b}\int_0^\infty
 e^{-a\tau}(1+b^2\tau^2)\,\dd\tau
 =
 \left(\frac{2}{a}+\frac{4b^2}{a^3}\right)\|u\|_{a,b}.
\end{align*}
Taking the supremum over $\mathcal D$ proves the estimate
with $c_{a,b}=\frac{2}{a}+\frac{4b^2}{a^3}$.
Neither estimate requires a further shrinking of the domain.

\paragraph{Step 5: The Borel equation and its contraction.}
Recall the normalized equation obtained in Step~2:
\begin{equation}\label{eeee}
 \hbar\partial_zg=\Lambda g+\hbar G(z,\hbar,g),
 \qquad
 \Lambda=\diag(\varepsilon_1,\ldots,\varepsilon_m),
 \qquad
 \varepsilon_j\in\{1,-1\}.
\end{equation}
We will construct the Borel transform of its formal solution
$\widehat g=O(\hbar)$ as a fixed point in a complete space
of holomorphic functions.

\medskip
\noindent\emph{The Banach space and its convolution algebra.}
For $a>0$ and $b>0$, define
\[
 \mathscr X_{a,b}
 :=
 \left\{
 u\in\mathcal O(\mathcal D):
 \|u\|_{a,b}
 :=
 \sup_{(z,\xi)\in\mathcal D}
 e^{-a|\xi|}(1+b^2|\xi|^2)|u(z,\xi)|<\infty
 \right\}.
\]
Here $\mathcal O(\mathcal D)$ denotes the space of
scalar-valued functions jointly holomorphic in $(z,\xi)$
on $\mathcal D$ defined in \eqref{DefD}. 

The space $\mathscr X_{a,b}$ is complete. Indeed, a Cauchy sequence in this norm
has a limit in the weighted supremum norm. On every compact
subset of $\mathcal D$, the weight is bounded below by a
positive constant, so convergence is also locally uniform.
The limit is therefore holomorphic and belongs to
$\mathscr X_{a,b}$.

By Steps~3--4, radial convolution is well defined on this
space and satisfies
\[
 \|u*v\|_{a,b}
 \le C_{\mathrm{conv}}(b)\|u\|_{a,b}\|v\|_{a,b},
 \qquad C_{\mathrm{conv}}(b)=\frac{4\pi}{b}.
\]
It is associative and commutative, as follows from the
corresponding iterated integral formulas.
Thus $\mathscr X_{a,b}$ is a convolution Banach algebra
without an identity after the equivalent renormalization
\[
 \|u\|_{\mathrm{alg}}:=C_{\mathrm{conv}}(b)\|u\|_{a,b}
 \quad \Rightarrow\quad 
 \|u*v\|_{\mathrm{alg}}
 \le\|u\|_{\mathrm{alg}}\|v\|_{\mathrm{alg}}.
\]
For the estimates below, we retain the original norm.
We also use the vector-valued Banach space
$(\mathscr X_{a,b})^{\,m}$, equipped with the norm
\[
 \|u\|_{a,b}
 :=\max_{1\le j\le m}\|u_j\|_{a,b},
 \qquad u=(u_1,\ldots,u_m).
\]
Multiplication by a bounded holomorphic coefficient $c(z)$
preserves the corresponding scalar or vector-valued spaces:
\[
 \|c(z)u\|_{a,b}
 \le
 \left(\sup_{z\in H_{d_1}}\|c(z)\|\right)\|u\|_{a,b}.
\]

\medskip
\noindent\emph{From the differential equation to the Borel equation.}
Let $\widehat G(z,\hbar,g)
 =\underset{\beta\in\mathbb N^m}{\sum}
       \widehat a_\beta(z,\hbar)g^\beta$ 
denote the formal coefficient expansion of $G$.
Since $\Lambda$ is invertible, comparison of powers of $\hbar$
recursively determines a unique formal solution
$\widehat g=O(\hbar)$ of the normalized equation \eqref{eeee}.
Initially, the following Borel-transform identities are
understood formally: no convergence of
$\B[\widehat g]$ is assumed.

For a multi-index $\beta=(\beta_1,\ldots,\beta_m)\in\mathbb N^m$
with $|\beta|\ge1$, define
\[
 \widetilde g^{*\beta}
 :=
 \mathop{\ast}\limits_{\substack{1\le j\le m\\\beta_j>0}}
 \underbrace{\widetilde g_j*\cdots*\widetilde g_j}_{\beta_j\ \text{copies}}.
\]
where convolution is taken in the Borel variable $\xi$,
with $z$ held fixed: $(u*v)(z,\xi)
 :=\int_0^\xi u(z,\xi-\eta)v(z,\eta)\,\dd\eta$.
Indices with $\beta_j=0$ contribute no factor.
For example,
$\widetilde g^{*e_j}=\widetilde g_j$, while for $m=2$ and
$\beta=(2,1)$ we have $\widetilde g^{*(2,1)}=\widetilde g_1*\widetilde g_1*\widetilde g_2$.
This notation is the Borel-plane counterpart of the monomial
$\widehat g^\beta=\underset{j=1}{\overset{m}{\prod}}\widehat g_j^{\beta_j}$:
since every component of $\widehat g$ has zero constant term,
the formal identity
\[ \forall\, |\beta|\geq 1\,:\,
 \B\left[\widehat g^\beta\right]=\widetilde g^{*\beta},
 \, \text{ where } \widetilde g:=\B[\widehat g],
\]
follows from the product formula
\eqref{b:eq:boreldivision}.
Define
\begin{equation}\label{b:eq:borelnonlinearity}
 \mathscr N[\widetilde g]
 :=
 \widetilde a_0+
 \sum_{|\beta|\ge1}
 \left(
 a_{\beta,0}\widetilde g^{*\beta}
 +\widetilde a_\beta*\widetilde g^{*\beta}
 \right).
\end{equation}
At this stage, $\mathscr N[\widetilde g]$ is understood as a
formal series of homogeneous convolution polynomials in
the components of $\widetilde g$, graded by their total degree:
\[
 \mathscr N[\widetilde g]
 =\widetilde a_0+\sum_{\ell\ge1}\mathscr N_\ell[\widetilde g],
 \qquad
 \mathscr N_\ell[\widetilde g]
 :=
 \sum_{|\beta|=\ell}
 \left(
 a_{\beta,0}\widetilde g^{*\beta}
 +\widetilde a_\beta*\widetilde g^{*\beta}
 \right).
\]
For each $\ell$, the sum defining $\mathscr N_\ell$ is
finite and homogeneous of degree $\ell$ in $\widetilde g$.
No convergence of the sum over $\ell$ is asserted yet.
Its convergence in the Banach norm on the ball specified
below will follow from \eqref{b:eq:normalizedbounds}
and the convolution estimate.

If $\widetilde g=\B[\widehat g]$, the product identity
\eqref{b:eq:boreldivision} gives
\[
 \mathscr N[\widetilde g]
 =\B\!\left[\widehat G(z,\hbar,\widehat g)\right].
\]
Put
\[
 (\mathcal Iu)(z,\xi):=\int_0^\xi u(z,\eta)\,\dd\eta.
\]
Since $\widehat g$ has zero constant term, whereas the
constant term of $\widehat G(z,\hbar,\widehat g)$ is
$a_{0,0}(z)$, the shifted Borel transform of the normalized
differential equation \eqref{eeee} is 
\[
 \mathcal I(\partial_z\widetilde g)
 =\Lambda\widetilde g+a_{0,0}
     +\mathcal I\left(\mathscr N[\widetilde g]\right).
\]
Setting $\xi=0$ in the preceding integral identity makes
both integral terms vanish. Its $j$th component therefore gives
\[
 0=\varepsilon_j\widetilde g_j(z,0)+a_{0,0,j}(z).
\]
Thus the value of $\widetilde g_j$ at $\xi=0$ is determined by
the equation itself. Next, differentiate the integral identity with respect to
$\xi$, holding $z$ fixed. Since
\[
 \partial_\xi(\mathcal Iu)(z,\xi)=u(z,\xi)
 \qquad\text{and}\qquad
 \partial_\xi a_{0,0,j}(z)=0,
\]
we obtain
\[
 \partial_z\widetilde g_j(z,\xi)
 =
 \varepsilon_j\partial_\xi\widetilde g_j(z,\xi)
 +\mathscr N_j[\widetilde g](z,\xi).
\]
Multiplying by $\varepsilon_j$ and using
$\varepsilon_j^2=1$ gives the transport equation and its
initial condition:
\begin{align}
 (\partial_\xi-\varepsilon_j\partial_z)\widetilde g_j
 &=-\varepsilon_j\mathscr N_j[\widetilde g],
 &
 \widetilde g_j(z,0)
 &=-\varepsilon_j a_{0,0,j}(z),
 \qquad \forall \,1\le j\le m.
 \label{b:eq:boreltransport}
\end{align}
These identities hold formally at this stage and analytically
once the required convergence has been established.
Conversely, integration in $\xi$ recovers the preceding
Borel identity from this system and its initial condition.
In particular, the initial value at $\xi=0$ is forced by
the differential equation: it introduces no free datum. Integrating \eqref{b:eq:boreltransport} along its
characteristics gives the equivalent fixed-point equation
\begin{equation}\label{b:eq:borelfixedpoint}
 \widetilde g_j(z,\xi)
 =
 -\varepsilon_j a_{0,0,j}(z+\varepsilon_j\xi)
 -\varepsilon_j\int_0^\xi
 \mathscr N_j[\widetilde g]
 \bigl(z+\varepsilon_j(\xi-\eta),\eta\bigr)\,\dd\eta.
\end{equation}
All evaluations remain in the required domains by Step~3.
Define the operator $\mathcal T$ componentwise by
\begin{equation}\label{DefTT}
 (\mathcal T\widetilde g)_j(z,\xi)
 :=
 -\varepsilon_j a_{0,0,j}(z+\varepsilon_j\xi)
 -\varepsilon_j\int_0^\xi
 \mathscr N_j[\widetilde g]
 \bigl(z+\varepsilon_j(\xi-\eta),\eta\bigr)\,\dd\eta,
 \qquad \forall\, 1\le j\le m.
\end{equation}
Thus $\mathcal T$ maps a vector-valued function $\widetilde g$
to the vector-valued function
$\mathcal T\widetilde g=((\mathcal T\widetilde g)_1,\ldots,
(\mathcal T\widetilde g)_m)$, and
\eqref{b:eq:borelfixedpoint} is equivalent to the fixed point equation
\begin{equation}\label{FixedT}\widetilde g=\mathcal T\widetilde g.
\end{equation}

\medskip
\noindent\emph{The closed ball and the contraction estimates.}
Recall that $(\rho_1,c_2)$ are given in Step~2 and $C_{\mathrm{conv}}(b)=\frac{4\pi}{b}$ in \eqref{DefCb}. Fix $M>2\underset{z\in H_{d_1}(z_*)}{\sup}\|a_{0,0}(z)\|+1$ and choose $b>0$ sufficiently large that $\frac{C_{\mathrm{conv}}(b)M}{\rho_1}<1$. For $a\ge c_2+2b$, the coefficient bounds
\eqref{b:eq:normalizedbounds} imply
\begin{equation}\label{boundds}
   \sup_{z\in H_{d_1}}\|a_{\beta,0}(z)\|
 \le C_1\rho_1^{-|\beta|},
 \qquad
 \|\widetilde a_\beta\|_{a,b}
 \le C_1\rho_1^{-|\beta|}.  
\end{equation}
The second estimate follows from $(1+b^2|\xi|^2)e^{-(a-c_2)|\xi|}\le1$. Bounds  \eqref{boundds} are independent of further increases in $a$.

Consider the closed ball $\mathscr B_M$ in $(\mathscr X_{a,b})^{m}$ defined by 
\[
 \mathscr B_M
 :=
 \left\{
 \widetilde g\in(\mathscr X_{a,b})^{m}:
 \|\widetilde g\|_{a,b}\le M
 \right\}.
\]
The closed ball $\mathscr B_M$ is a complete metric space for the distance induced
by $\|\cdot\|_{a,b}$ because it is a closed subset of the Banach space
$(\mathscr X_{a,b})^{\,m}$.
Moreover, for $|\beta|=\ell\ge1$ and $(\widetilde g^{(1)},\widetilde g^{(2)})\in(\mathscr B_M)^2$,
repeated convolution and a telescoping expansion give
\begin{equation*}
 \begin{aligned}
 \|\bigl(\widetilde g^{(1)}\bigr)^{*\beta}\|_{a,b}
 &\le \bigl(C_{\mathrm{conv}}(b)\bigr)^{\ell-1}M^\ell,\\
 \|\bigl(\widetilde g^{(1)}\bigr)^{*\beta}-\bigl(\widetilde g^{(2)}\bigr)^{*\beta}\|_{a,b}
 &\le \ell \bigl(C_{\mathrm{conv}}(b)\bigr)^{\ell-1}M^{\ell-1}
             \|\widetilde g^{(1)}-\widetilde g^{(2)}\|_{a,b}.
 \end{aligned}
\end{equation*}
using \eqref{DefCb}. There are $\binom{m+\ell-1}{\ell}$ multi-indices of degree
$\ell$. Consequently, \eqref{b:eq:borelnonlinearity} provides
\begin{equation}\label{ineq}
 \begin{aligned}
 \|\mathscr N[\widetilde g^{(1)}]\|_{a,b}
 &\le A_b,\\
 \|\mathscr N[\widetilde g^{(1)}]-\mathscr N[\widetilde g^{(2)}]\|_{a,b}
 &\le L_b\|\widetilde g^{(1)}-\widetilde g^{(2)}\|_{a,b}.
 \end{aligned}
\end{equation}
where one may take
\begin{align}\label{DefAbLb}
 A_b
 &:=
 C_1+C_1(1+C_{\mathrm{conv}}(b))
 \sum_{\ell\ge1}
 \binom{m+\ell-1}{\ell}
 (\rho_1)^{-\ell}\bigl(C_{\mathrm{conv}}(b)\bigr)^{\ell-1}M^\ell,\\
 L_b
 &:=
 C_1(1+C_{\mathrm{conv}}(b))
 \sum_{\ell\ge1}
 \binom{m+\ell-1}{\ell}
 \ell(\rho_1)^{-\ell}\bigl(C_{\mathrm{conv}}(b)\bigr)^{\ell-1}M^{\ell-1}.
\end{align}
To justify these bounds, note that for any scalar
$u\in\mathscr X_{a,b}$,
\[
 \|a_{\beta,0}u+\widetilde a_\beta*u\|_{a,b}
 \le C_1(1+C_{\mathrm{conv}}(b))\rho_1^{-|\beta|}\|u\|_{a,b}.
\]
Indeed, multiplication by $a_{\beta,0}(z)$ contributes
the factor $C_1\rho_1^{-|\beta|}$, whereas convolution
with $\widetilde a_\beta$ contributes the additional
factor $C_{\mathrm{conv}}(b)$.

Both series in \eqref{DefAbLb} defining $(A_b,L_b)$ converge because $\frac{C_{\mathrm{conv}}(b)M}{\rho_1}<1$.
Their finiteness proves that
\eqref{b:eq:borelnonlinearity} defines a holomorphic
vector-valued function in $(\mathscr X_{a,b})^{m}$
for every $\widetilde g\in\mathscr B_M$.
The constants $A_b$ and $L_b$ are independent of
$a\ge c_2+2b$.

The initial term $-\varepsilon_j a_{0,0,j}(z+\varepsilon_j\xi)$ in \eqref{b:eq:borelfixedpoint} has norm
at most $\underset{z\in H_{d_1}(z_*)}{\sup}\|a_{0,0}(z)\|<\frac{M}{2}$ following from the fact that we took earlier $M>2\underset{z\in H_{d_1}(z_*)}{\sup}\|a_{0,0}(z)\|+1$.
Therefore using \eqref{DefTT} and \eqref{DefCb} we obtain from \eqref{ineq}:
\begin{align*}
 \|\mathcal T\widetilde g^{(1)}\|_{a,b}
 &\le \underset{z\in H_{d_1}(z_*)}{\sup}\|a_{0,0}(z)\|+c_{a,b}A_b\leq \frac{M}{2}+c_{a,b}A_b ,\\
 \|\mathcal T\widetilde g^{(1)}-\mathcal T\widetilde g^{(2)}\|_{a,b}
 &\le c_{a,b}L_b\|\widetilde g^{(1)}-\widetilde g^{(2)}\|_{a,b},
 \qquad
 c_{a,b}=\frac{2}{a}+\frac{4b^2}{a^3}.
\end{align*}
With $b$ fixed, choose $a$ sufficiently large that
\[
 c_{a,b}A_b\le\frac{M}{2},
 \qquad
 c_{a,b}L_b<1.
\]
Then $\mathcal T$ maps $\mathscr B_M$ into itself and
is a strict contraction.
Banach's fixed-point theorem gives a unique fixed point
in this ball. It is holomorphic on $\mathcal D$, solves
\eqref{b:eq:boreltransport}, and satisfies
\[
 \|\widetilde g(z,\xi)\|
 \le \frac{M e^{a|\xi|}}{1+b^2|\xi|^2}.
\]
following from the fact that $\|\widetilde g\|_{a,b}\leq M$.
Thus we have constructed an analytic solution of the
Borel-transformed normalized differential equation \eqref{b:eq:boreltransport}.
The next step identifies its Taylor series at $\xi=0$
with $\B[\widehat g]$ and uses Laplace transformation
to recover a solution of the original differential equation.

\paragraph{Step 6: Identification of the Borel germ and Laplace summation.}
We continue to work with $\alpha=0$.
By Step~5, the fixed point $\widetilde g$ is jointly holomorphic
on $\mathcal D$, which contains
$H_{d'}(z_*)\times\Xi_{0,\delta}$.
In particular, it equals its convergent Taylor expansion
in $\xi$ near $\xi=0$.
Substituting this expansion into
\eqref{b:eq:boreltransport}, including its initial condition,
gives precisely the formal Borel transform of the recursion
for the normalized equation \eqref{eeee}.
Since that equation has a unique formal solution
$\widehat g=\underset{n\geq1}{\sum}g_n\hbar^n$ with zero constant term,
we obtain
\[
 \frac{\partial^{n-1}\widetilde g}{\partial\xi^{n-1}}(z,0)
 =g_n(z),
 \qquad \forall\,n\ge1.
\]
Consequently,
\[
 \widetilde g(z,\xi)
 =\sum_{n\ge1}g_n(z)\frac{\xi^{n-1}}{(n-1)!}
 =\bigl(\B[\widehat g(z,\cdot)]\bigr)(\xi)
\]
for $|\xi|<\delta$.
Thus Step~5 constructs a holomorphic continuation of the
Borel germ of $\widehat g$ to the required tube.

We now take its Laplace transform in direction $\alpha=0$.
For functions for which the integral converges absolutely,
write
\[
 \bigl(\mathcal L_0[u(z,\cdot)]\bigr)(\hbar)
 :=\int_0^\infty e^{-\frac{\xi}{\hbar}}
                    u(z,\xi)\,\dd\xi.
\]
Choose $R>0$ sufficiently small that $R^{-1}>a$ and that
the coefficient Laplace representations obtained in Step~2
hold on $S_{0,R}$.
The bound from Step~5 implies absolute convergence of
\[
 g_{\rm sum}(z,\hbar)
 :=\bigl(\mathcal L_0[\widetilde g(z,\cdot)]\bigr)(\hbar),
 \qquad
 (z,\hbar)\in H_{d'}(z_*)\times S_{0,R},
\]
with
\[
 \sup_{z\in H_{d'}(z_*)}\|g_{\rm sum}(z,\hbar)\|
 \le
 \frac{M}{\operatorname{Re}(\hbar^{-1})-a}
 \le
 \frac{M}{R^{-1}-a}.
\]
The integral converges locally uniformly in $(z,\hbar)$,
so $g_{\rm sum}$ is jointly holomorphic.
Decreasing $R$ further makes the last bound smaller than
$\rho_1$, ensuring that $G(z,\hbar,g_{\rm sum})$ is defined.

Absolute convergence and Fubini's theorem give
\[
 \mathcal L_0[u*v]
 =\mathcal L_0[u]\,\mathcal L_0[v],
 \qquad
 \mathcal L_0[\mathcal Iu]=\hbar\mathcal L_0[u],
\]
where the arguments $(z,\hbar)$ are suppressed.
Differentiation with respect to $z$ commutes with
$\mathcal L_0$, by Cauchy estimates on slightly larger
$z$-neighbourhoods and dominated convergence.
Moreover, Laplace transformation is continuous for the
weighted norm used in Step~5, since
\[
 \sup_{\substack{z\in H_{d'}(z_*)\\\hbar\in S_{0,R}}}
 \left\|\bigl(\mathcal L_0[u(z,\cdot)]\bigr)(\hbar)\right\|
 \le \frac{\|u\|_{a,b}}{R^{-1}-a}.
\]
The norm convergence established in Step~5 therefore
permits termwise Laplace transformation of
\eqref{b:eq:borelnonlinearity}.
Using the coefficient Laplace representations from Step~2,
we obtain
\[
 \bigl(\mathcal L_0[(\mathscr N[\widetilde g])(z,\cdot)]\bigr)(\hbar)
 =G(z,\hbar,g_{\rm sum}(z,\hbar))-a_{0,0}(z).
\]
Applying $\mathcal L_0$ to the integrated Borel equation
\[
 \mathcal I(\partial_z\widetilde g)
 =\Lambda\widetilde g+a_{0,0}
    +\mathcal I\bigl(\mathscr N[\widetilde g]\bigr),
\]
and using $\mathcal L_0[a_{0,0}]=\hbar a_{0,0}$, now gives
\[
 \hbar\partial_z g_{\rm sum}
 =\Lambda g_{\rm sum}
    +\hbar G(z,\hbar,g_{\rm sum}).
\]
Thus the Laplace transform solves the normalized
differential equation analytically.

Finally, undo the normalization by setting
\[
 \widetilde f(z,\xi)
 :=f_1(z)+\int_0^\xi\widetilde g(z,\eta)\,\dd\eta,
 \qquad
 f_{\rm sum}(z,\hbar)
 :=\hbar\bigl(f_1(z)+g_{\rm sum}(z,\hbar)\bigr)
 =\bigl(\mathcal L_0[\widetilde f(z,\cdot)]\bigr)(\hbar).
\]
Since $\widehat f=\hbar(f_1+\widehat g)$, the function
$\widetilde f$ is the continued Borel transform of $\widehat f$.
It has a uniform exponential bound on
$H_{d'}(z_*)\times\Xi_{0,\delta}$.
The substitution from Step~2 shows that $f_{\rm sum}$
solves \eqref{dff}.
Since $|\hbar|<R$ on $S_{0,R}$, a further reduction of $R$
keeps $f_{\rm sum}$ in the original unknown-variable polydisc.

\paragraph{Step 7: Factorial remainder estimates and the remaining conclusions.}
We first establish the remainder estimates uniformly on
the whole Borel disk.
Fix $0<r_2<\delta$.
The exponential bound for $\widetilde f$ and Cauchy's formula
on circles of radius $r_2$ centred on the positive ray give
constants $C>0$, $c_1>0$ such that
\[
 \sup_{z\in H_{d'}(z_*)}
 \|\partial_\xi^N\widetilde f(z,\xi)\|
 \le C (N!)r_2^{-N}e^{c_1\xi},
 \quad \forall\, \xi\ge0,\, N\ge0.
\]
Decrease $R$ so that $R^{-1}>c_1$.
Integrating the Laplace integral by parts $N$ times yields
\[
 f_{\rm sum}(z,\hbar)-\sum_{n=1}^{N-1}f_n(z)\hbar^n
 =
 \hbar^N\left(
 f_N(z)+
 \int_0^\infty e^{-\frac{\xi}{\hbar}}
       \partial_\xi^N\widetilde f(z,\xi)\,\dd\xi
 \right),
 \quad \forall\, N\ge1,
\]
where $f_N(z)=\partial_\xi^{N-1}\widetilde f(z,0)$.
Consequently, throughout $S_{0,R}$,
\[
 \sup_{z\in H_{d'}(z_*)}
 \left\|f_{\rm sum}(z,\hbar)
       -\sum_{n=1}^{N-1}f_n(z)\hbar^n\right\|
 \le
 C|\hbar|^N
 \left(
 (N-1)!r_2^{-(N-1)}
 +\frac{(N!)r_2^{-N}}{R^{-1}-c_1}
 \right).
\]
This gives the claimed bound
$M'A^NN!|\hbar|^N$ with constants independent of $N$,
$z$ and $\hbar$.
Uniqueness among holomorphic functions with these
factorial remainder estimates on the whole Borel disk
follows from the Nevanlinna--Sokal theorem
\cite{Sokal1980}.

We next justify preservation under holomorphic substitutions.
Suppose that $u$ is the continued Borel transform of a
formal series with zero constant term and satisfies
$|u(z,\xi)|\le K e^{c|\xi|}$.
For $a\ge c+2b$, one has $\|u\|_{a,b}\le K$.
If a holomorphic substitution has Taylor coefficients
bounded by $C\rho^{-\ell}$, its substituted Borel series
is controlled by
\[
 \sum_{\ell\ge1}
 C\rho^{-\ell}\|u^{*\ell}\|_{a,b}
 \le
 C\sum_{\ell\ge1}
 \rho^{-\ell}\bigl(C_{\mathrm{conv}}(b)\bigr)^{\ell-1}K^\ell.
\]
Choose $b$ sufficiently large that $C_{\mathrm{conv}}(b)K<\rho$, and then
choose $a\ge c+2b$.
The series converges in the weighted norm and therefore
defines a holomorphic Borel transform with an exponential
bound.
For several inputs, the number of monomials of degree
$\ell$ grows only polynomially, so the same argument applies.
Explicit holomorphic dependence on $\hbar$ is included
by treating $\hbar$ as an additional input, whose Borel
transform is $1$.
These estimates hold locally uniformly near the leading
values of the inputs.
Absolute Laplace convergence identifies the resulting sum
with the corresponding holomorphic substitution of the
exact sums, and the preceding Cauchy argument gives its
factorial remainder estimates.

When the coefficients depend holomorphically on spectator
parameters and the domains and bounds are uniform on
smaller parameter domains, the same contraction estimates
hold uniformly there.
The Picard iterates are jointly holomorphic in these
parameters, and their locally uniform limit preserves
this dependence.
Differentiation on smaller domains preserves the Borel
bounds by Cauchy's estimates; integration along regular
parameter paths of uniformly bounded length preserves
them by integration under the Borel transform.

Finally, on overlapping strips representing the same
formal branch, the continued Borel transforms agree
near $\xi=0$ by the identification in Step~6.
The identity theorem makes them agree throughout their
common tube, and their Laplace sums therefore coincide
on a common smaller Borel disk.
Undoing the rotation from Step~2 proves all assertions
for the original direction $\alpha$. This ends the proof of \autoref{b:thm:sum}.

\section{Proof of \autoref{b:thm:completed}}
\label{app:section3}\label{b:app:painleveproof}
Throughout this appendix, $\|f\|=\max\{|f_+|,|f_-|\}$
is the maximum norm on $\C^2$, also used for the vector-valued
coefficients. Scalar quantities are measured by their complex
absolute value, and uniform bounds are taken over the indicated
strip and unknown-variable ball.

Fix a Painlev\'e equation $J$, parameters satisfying
\autoref{b:def:generic}, and an admissible direction $\alpha$ as in
\autoref{b:def:chambers}. We verify the hypotheses of
\autoref{b:thm:sum}(A) on each time-action chamber, following the
time-action-strip strategy of \cite{AMNO2026}. The distinction between
trajectory domains and normalized coefficient bounds also underlies
the nonlinear summation framework of \cite{nikolaev_2022_3}.
The same time-action differential appears in
\cite[Sections~0--2]{KamimotoKoike2013}, where trajectories ending
at poles of that differential are central to the summability
criterion for zero-parameter solutions. Here we verify both the
complete-strip geometry and the uniform bounds for the explicitly
normalized fields of our six $\hbar$-dependent Hamiltonian systems.

Throughout this appendix, $\sigma^{\mathrm{init}}$ denotes the
meromorphic initial scale listed in \autoref{b:tab:normalizationscales},
whereas $\sigma$ denotes the holomorphic nonvanishing corrected scale
constructed in \autoref{b:app:coefficientcheck}. We first state the
bounds required of $\sigma$, then establish endpoint estimates for
$\sigma^{\mathrm{init}}$ and show that the correction preserves them.
The equation to which the theorem is applied uses the corrected
scale $\sigma$:
\[
 \begin{gathered}
 \hbar\partial_z f^{[\sigma]}
 =\mathcal F_J^{[\sigma]}(z,\hbar,f^{[\sigma]}),\\
 \mathcal F_J^{[\sigma]}(z,0,0)=0,\qquad
 \partial_f\mathcal F_J^{[\sigma]}(z,0,0)=\diag(1,-1).
 \end{gathered}
\]
The right-hand side is given explicitly in
\eqref{b:eq:painlevefields-f}.
In statements about the domain of this field, $f=(f_+,f_-)^{\mathsf T}$
denotes an independent vector argument: the scale-dependent solution
is denoted $f^{[\sigma]}$. With $(z,f)$ held fixed, write
\begin{equation}\label{b:eq:painlevefieldcoefficients}
 \mathcal F_J^{[\sigma]}(z,\hbar,f)
 =\sum_{k=0}^{2}\mathcal F_{J,k}^{[\sigma]}(z,f)\hbar^k.
\end{equation}
Thus holomorphy
in $\hbar$ is automatic, and hypothesis~(A) reduces to two requirements:
each $\left(\mathcal F_{J,k}^{[\sigma]}\right)_{0\leq k\leq 2}$ must be jointly holomorphic on
$H_d(z_*)\times\{\|f\|<\rho\}$ for one radius $\rho>0$, and
\begin{equation}\label{b:eq:fullstripcoefficientbounds}
 M_{J,k}^{\mathrm{strip}}:=\sup_{\substack{z\in H_d(z_*)\\ \|f\|<\rho}}
       \|\mathcal F_{J,k}^{[\sigma]}(z,f)\|<\infty,
 \qquad k\in\{0,1,2\}.
\end{equation}
The radius and the bounds may depend on the strip and the fixed
monodromy parameters, but not on $z$ along that strip.

The dependence of the coefficients $\left(\mathcal F_{J,k}^{[\sigma]}\right)_{0\leq k\leq 2}$ on $f$ is rational: its possible poles come from
the scalar poles $q=a(t)$ after the substitution
$q=q_0(z)+\sigma(z)(f_++f_-)$. For a fixed regular $z$, $f=0$
is not a pole, so holomorphy and boundedness on a sufficiently small
closed $f$-ball are immediate. However, the radius $\rho$ must be chosen
\emph{uniformly in $z$}. The pole condition becomes
\[
 f_++f_-=\frac{a(t(z))-q_0(z)}{\sigma(z)}.
\]
It is therefore necessary to control the positions of these poles
in the normalized coordinates as $z$ tends to either end. A uniform
bound for $\frac{\sigma}{q_0-a(t)}$ supplies a common pole-free ball.
There are no such scalar poles for Painlev\'e I and II.

All remaining $z$-dependence in \eqref{b:eq:painlevefields-f} is
through the known functions $t(z),q_0(z),\kappa(z),\sigma(z)$ and
the derivatives $q_{0,z}$, $(\log\sigma)_z$ and $(\log\kappa)_z$.
On a compact subset of a regular strip $H_d(z_*)$ these functions are holomorphic,
and the relevant denominators do not vanish. Compactness therefore
gives a common smaller $f$-ball and uniform coefficient bounds there.
The substantive analytic verification is at the two unbounded ends of the strip:
we must keep the scalar poles outside a fixed ball and bound every
normalized coefficient on that ball. The endpoint balances determine
the initial scales $\sigma^{\mathrm{init}}$ in
\autoref{b:tab:normalizationscales}. Their endpoint estimates transfer
to the corrected scale $\sigma$ and, together with compactness on
the middle part, yield
\eqref{b:eq:fullstripcoefficientbounds}.

Accordingly, \autoref{b:app:stripgeometry} first establishes the
complete time-action strips and identifies their two ends. Then
\autoref{b:app:coefficientcheck} fixes the scale and verifies
holomorphy and uniform bounds. The algebraic conditions of
\autoref{b:def:generic} supply the endpoint types and nonzero leading
constants; admissibility excludes the trajectories obstructing the
strip decomposition. Neither admissibility alone nor polynomial
dependence on $\hbar$ implies the required coefficient bounds.

\subsection{Complete time-action strips}
\label{b:app:stripgeometry}
The purpose of this step is to determine where the two ends of a
complete time-action strip can go. We work on the compact normalized
leading curve $\mathcal C_J$, with
$\varphi_J=\partial_q\Phi_J(q_0,t)\,\dd t^2$ as in
\eqref{b:eq:Delta}. The relevant poles are those of this
\emph{time-action} differential on $\mathcal C_J$: their orders
include the ramification of the time projection.

\begin{figure}[H]
\centering
\includegraphics[width=\textwidth]{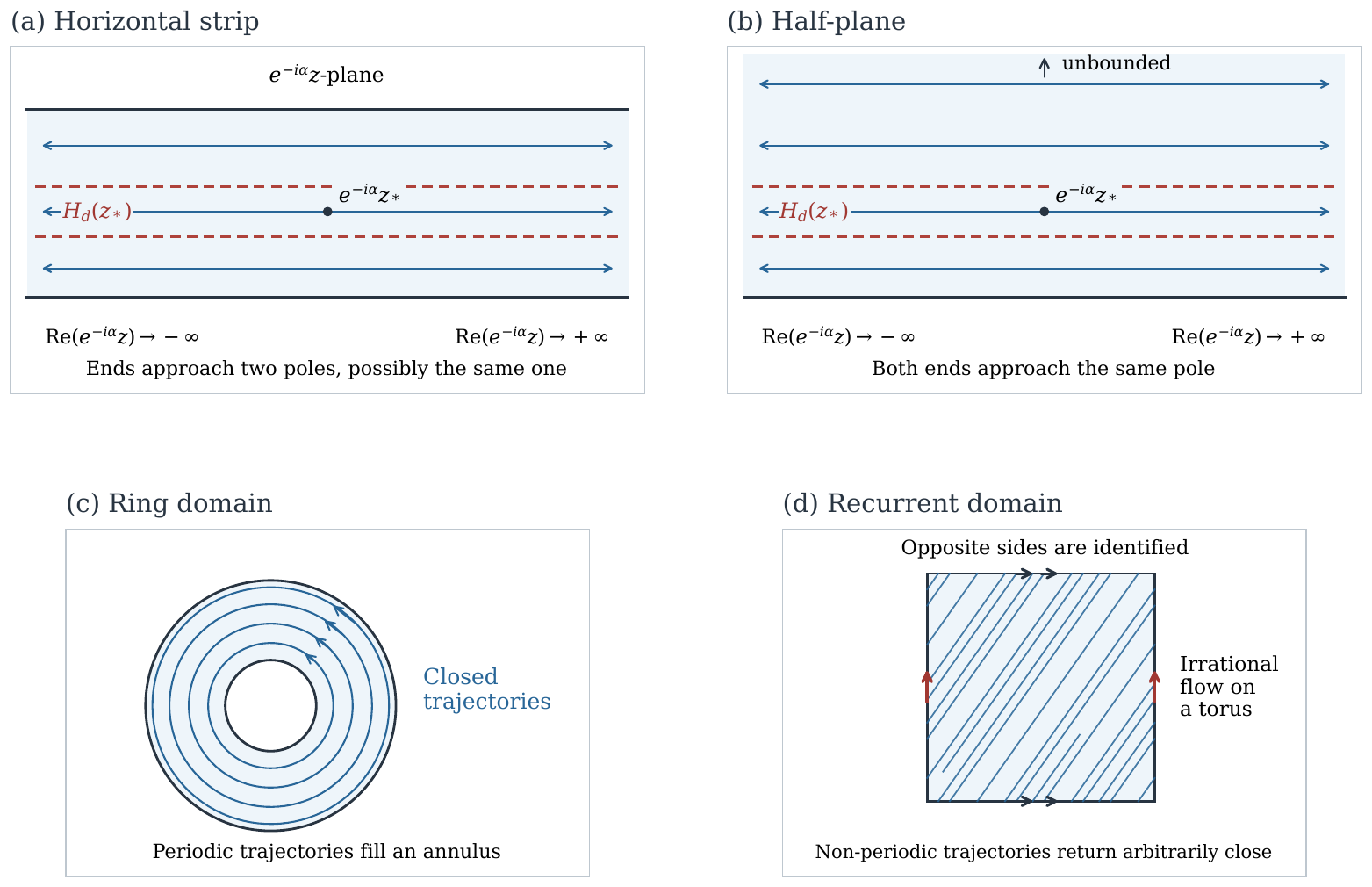}
\caption{Schematic models of the four trajectory-domain types.
In (a) and (b), the drawing is in the phase-rotated time-action plane:
blue lines are horizontal trajectories, and the red dashed lines
bound the image of a smaller complete strip $H_d(z_*)$ through the
marked chamber point. The longitudinal ends are at infinite time-action;
on the normalized leading curve they approach poles, possibly the
same pole at both ends. Panel (c) shows closed trajectories in an
annulus. Panel (d) illustrates recurrence by one irrational straight
flow on a flat torus: opposite sides of the square are identified,
and the displayed segments belong to the same nonclosed trajectory. Under admissibility and the
endpoint properties verified below, only types (a) and (b) remain.}
\label{b:fig:trajectorydomains}
\end{figure}

\paragraph{The four types of trajectory domains.}
Remove the vertices, the saddle trajectories (joining two
finite-time-action endpoints, possibly the same one), and the separating
trajectories (joining a finite-time-action endpoint to an infinite-time-action
pole). Ordinary trajectories joining two infinite-time-action poles
remain in the domains. Apart from the exceptional configurations
without finite critical points excluded in the lemma below,
the trajectory decomposition of
\cite[Sections~9--11]{Strebel}, recalled in \cite[Section~3.4]{BS},
gives the following four types of connected domains:
\begin{enumerate}
\item \emph{Horizontal strips.} In a branch of the phase-rotated
time-action coordinate $e^{-i\alpha}z$, the domain is a horizontal strip.
Its trajectories approach poles of order at least two at both ends;
the two poles may coincide.
\item \emph{Half-planes.} In the same coordinate, the domain is a
half-plane with horizontal boundary. Both ends of each trajectory
approach the same pole of order greater than two.
\item \emph{Ring domains.} These are annular domains filled by
closed trajectories.
\item \emph{Recurrent domains.} A nonclosed trajectory returns
arbitrarily close to its earlier points, and the interior of its
closure forms a recurrent domain. No infinite-time-action pole belongs
to its closure.
\end{enumerate}
These are types of \emph{regions}, rather than four types of
individual critical trajectories. They are illustrated in
\autoref{b:fig:trajectorydomains}.

\begin{lemma}[Strip and half-plane decomposition]
\label{b:lem:stripdecomposition}
Assume that the time-Stokes graph $\mathscr S_{J,\alpha}$ is
admissible in direction $\alpha$. Suppose that every connected
component of the compact normalized leading curve $\mathcal C_J$
satisfies the following two conditions:
\begin{enumerate}
\renewcommand{\labelenumi}{(\arabic{enumi})}
\item\label{b:cond:infinitepole} it contains at least one pole of
$\varphi_J$ of order at least two;
\item\label{b:cond:notwopoles} it is neither a sphere carrying a
single pole of order four, nor a sphere carrying exactly two double
poles of $\varphi_J$, with no other critical points in either case.
\end{enumerate}
Then the trajectory decomposition contains only horizontal strips
and half-planes. In particular, every time-action chamber is a
strip or a half-plane in a branch of the phase-rotated time-action
coordinate $e^{-i\alpha}z$.
\end{lemma}
\begin{proof}
By the divisor-degree formula for a quadratic differential,
condition~(\ref{b:cond:infinitepole}) implies that a component
without finite critical points would be a sphere with either one
pole of order four or two double poles. Both are excluded by
condition~(\ref{b:cond:notwopoles}); the first would give a full
plane rather than a strip or half-plane.
The boundary structure of the trajectory domains is described in
\cite[Sections~9--11]{Strebel}; we use the argument of
\cite[Section~3.4 and the proof of Lemma~3.1]{BS}, whose boundary
reasoning also applies to zeros of higher order. No pole of order at least two lies in the closure of a recurrent
domain. Condition~(\ref{b:cond:infinitepole}) therefore prevents
that closure from filling a connected component of $\mathcal C_J$.
Its nonempty boundary contains saddle trajectories, contrary to
admissibility. Thus recurrent domains are excluded. Each boundary component of a maximal ring domain consists of
saddle trajectories or of a single double pole. Admissibility
excludes the first possibility. If both boundary components are
single double poles, the connected component is a sphere with
exactly those two poles and no other critical points, contrary to
condition~(\ref{b:cond:notwopoles}). Thus ring domains are also
excluded, leaving only strips and half-planes.
\end{proof}

We now verify conditions~(\ref{b:cond:infinitepole}) and
(\ref{b:cond:notwopoles}) of \autoref{b:lem:stripdecomposition}
for the six Painlev\'e equations. We first recall the possible
infinite-time-action poles and then compute the pole orders needed
for these two conditions.

\paragraph{Which time-action poles must be studied?}
The differential is determined by \eqref{b:eq:Delta} and the six
forces in \eqref{PhiJExpression}. Its infinite-time-action ends are
listed, with their leading branches and scales, in
\autoref{b:tab:endpointbounds}. Their time projections are
$t=\infty$ for Painlev\'e I, II and IV,
$t\in\{0,\infty\}$ for Painlev\'e III and V and
$t\in\{0,1,\infty\}$ for Painlev\'e VI. Several points of the normalized
curve can lie over the same time value, so the leading branch must
be retained. In particular, the simple-pole lifts in Painlev\'e VI
described below have finite time-action and cannot be longitudinal ends
of complete time-action strips.

The pole ends and trajectory domains for the illustrated parameter
choices can also be seen in \autoref{fig:timeI-II-overview},
\autoref{fig:timeIII-IV-overview} and
\autoref{fig:timeV-VI-overview}. The following computations establish
the two conditions of \autoref{b:lem:stripdecomposition} on every connected component of the normalized
leading curve under \autoref{b:def:generic}.

Recall that poles of order at least two of $\varphi_J$ have
infinite time-action, whereas simple poles have finite time-action.
All pole orders are measured on the normalized leading curve
$\mathcal C_J$.

\paragraph{Nondegenerate endpoint balances and the algebraic conditions.}
The algebraic conditions of \autoref{b:def:generic} make the
relevant leading constants nonzero and the balance roots simple.
To obtain the endpoint data, substitute the possible leading
balances into $\Phi_J(q_0,t)=0$, using \eqref{PhiJExpression},
and extract the leading powers of the local time variable.
After this rescaling, the limiting algebraic equation has a simple
root for the leading coefficient. The implicit function theorem,
after the finite ramification needed for the chosen branch, then
gives a convergent Puiseux expansion with the specified nonzero
leading coefficient. The same procedure is applied to a shifted
quantity, such as $q_0-1$, when its first nonzero term is required.

Next differentiate $\Phi_J(q,t)$ with respect to $q$ at fixed $t$
and substitute the branch into
$\kappa^2=\partial_q\Phi_J(q_0,t)$. The nonvanishing conditions in
\autoref{b:def:generic} ensure that the resulting leading coefficient
of $\kappa^2$ is nonzero. This gives the orders of $q_0$ and $\kappa$
in \autoref{b:tab:endpointbounds}. In particular, the notation
$\asymp$ in this table means that the ratio to the displayed power
has a finite nonzero limit on the selected local branch. For example,
an entry $\kappa\asymp t^\nu$ at infinity means
\[
 \kappa(t)=c\,t^\nu(1+o(1)) \,\, \text{ with }\,\, c\ne0,
\]
with the local branch of the power fixed. Thus the listed orders
determine pole orders: they are not merely one-sided $O$-bounds
whose leading coefficient might vanish.

Only infinite-time-action ends are included in the table. Its $\kappa$
column is used below to verify the two conditions of
\autoref{b:lem:stripdecomposition}. The final column records the
endpoint orders of the initial scales $\sigma^{\mathrm{init}}$ from
\autoref{b:tab:normalizationscales}, with their auxiliary constants
chosen as specified there. The correction constructed in
\autoref{b:app:coefficientcheck} preserves these orders.

\begin{center}
\small
\renewcommand{\arraystretch}{1.15}
\captionsetup{hypcap=false}
\begin{tabular}{|c|l|l|l|l|}
\hline
$J$ & Time end & Leading branch & $\kappa\asymp$ & $\sigma^{\mathrm{init}}\asymp$\\
\hline
I & $\infty$ & $q_0\asymp t^{\frac{1}{2}}$ & $t^{\frac{1}{4}}$ & $t^{\frac{1}{2}}$\\
\hline
II & $\infty$ & $q_0\sim\frac{\theta}{t}$ or $q_0\asymp t^{\frac{1}{2}}$
   & $t^{\frac{1}{2}}$ & $t^{\frac{1}{2}}$\\
\hline
III & $\infty$ & $q_0^4\to1$ & $1$ & $1$\\

 & $0$ & $q_0\sim-\frac{t}{\theta_\infty}$ & $t^{-1}$ & $t$\\

 & $0$ & $q_0\sim-\frac{\theta_0}{t}$ & $t^{-1}$ & $t^{-1}$\\
\hline
IV & $\infty$ & $q_0\sim-t,-\frac{t}{3}$ & $t$ & $t$\\

 & $\infty$ & $q_0\sim\pm\frac{\theta_0}{t}$ & $t$ & $t^{-1}$\\
\hline
V & $\infty$ & $q_0\asymp t,\ t^{-1}$, or $q_0\to-1$
  & $1$ & $t,\ t^{-1},\ 1$\\

 & $0$ & $q_0\to r$, $\mathsf a_{\mathrm V}r^2+\mathsf b_{\mathrm V}=0$
 & $t^{-1}$ & $1$\\

 & $0$ & $q_0-1\sim \frac{t}{\mathsf c_{\mathrm V}}$ & $t^{-1}$ & $t$\\
\hline
VI & $0,1$ & separated finite branches & $\epsilon^{-1}$ & $1$\\

 & $0,1$ & $q_0\asymp t$ or $q_0-1\asymp t-1$
 & $\epsilon^{-1}$ & $\epsilon$\\

 & $\infty$ & bounded or $q_0\asymp t$ & $t^{-1}$ & $1,\ t$\\
\hline
\end{tabular}
\captionof{table}{Endpoint orders used in the strip geometry and normalized coefficient bounds; $\epsilon=t$ at $0$
and $\epsilon=t-1$ at $1$. Multiple entries correspond in the displayed order.
The corrected scale $\sigma$ has the same endpoint orders as
$\sigma^{\mathrm{init}}$.}
\label{b:tab:endpointbounds}
\end{center}

\paragraph{Verification of the two conditions for Painlev\'e I--V.}
Every component of $\mathcal C_J$ maps nonconstantly, hence
surjectively, to the $t$-sphere, and therefore contains a point
over $t=\infty$. Substituting the leading balances into
$\kappa^2=\partial_q\Phi_J(q_0,t)$, using
\eqref{PhiJExpression} and \autoref{b:tab:endpointbounds}, gives
\[
 \kappa\asymp t^{\frac{1}{4}},\quad t^{\frac{1}{2}},\quad
 1,\quad t,\quad 1
 \qquad\text{for }J \in \{\mathrm I,\ldots,\mathrm V\},
\]
respectively. These are the nonvanishing leading orders justified
above by \autoref{b:def:generic}. In particular, $\kappa^2$ either
has a nonzero finite limit or diverges at a point over $t=\infty$,
so its order there is nonpositive. To determine the pole order of
the quadratic differential $\varphi_J=\kappa^2\,\dd t^2$, choose
a local coordinate $s$ at that point with $t=s^{-e}$, where $e\ge1$ is
the ramification index of the time projection. Then
\[
 \dd t=-e s^{-e-1}\,\dd s,\qquad
 \operatorname{ord}_{s=0}(\varphi_J)
 =\operatorname{ord}_{s=0}(\kappa^2)-2e-2\le -4.
\]
Here the order of $\varphi_J$ is the order of its coefficient in
the local coordinate $s$. Thus each component has a pole of order
greater than two, proving condition~(\ref{b:cond:infinitepole})
and excluding the sphere carrying only two double poles.
For I, II and IV the displayed orders of $\kappa$ give a pole
of order strictly greater than four, also excluding the sphere
with a single pole of order four. For III and V, substitution
of the local balances at $t=0$ into \eqref{PhiJExpression} gives
a simple or double pole on every lift. Surjectivity therefore
supplies a second pole, distinct from the one over infinity.
This proves condition~(\ref{b:cond:notwopoles}) in all five cases.

\paragraph{Verification of the two conditions for Painlev\'e VI.}
The local balances of \eqref{PhiJExpression} give poles above each
of $t\in\{0,1,\infty\}$. Above each of these three time values there is
exactly one finite-time-action puncture, with respective forms
\[
 q_0\asymp\sqrt t,\qquad q_0-1\asymp\sqrt{t-1},\qquad
 q_0\asymp\sqrt t.
\]
Each is a simple pole of $\varphi_{\mathrm{VI}}$ on the normalized
curve and has ramification index two for $t$. All other puncture
lifts are double poles, with the balances in
\autoref{b:tab:endpointbounds}. The nonvanishing and distinct-square
conditions of \autoref{b:def:generic} prevent the leading
constants in these balances from vanishing.

For condition~(\ref{b:cond:infinitepole}), we check each connected
component without assuming irreducibility. A component containing
only finite-time-action punctures would have exactly one point over
each of $0,1,\infty$, with ramification index two, hence $\deg t=2$.
The cleared leading equation is a degree-six polynomial in $q_0$
with polynomial coefficients in $t$ and constant leading
coefficient $\theta_\infty^2\ne0$. Consequently, $q_0$ has no pole
over finite $t$. On the hypothetical component its only pole,
above infinity, would be simple, since $q_0\asymp\sqrt t$.
Thus $\deg q_0=1$ and the component would be a sphere. A
degree-two map from this sphere has total ramification two by
Riemann--Hurwitz, whereas the three specified points already
contribute three. This contradiction proves
condition~(\ref{b:cond:infinitepole}).

For condition~(\ref{b:cond:notwopoles}), surjectivity of the time
projection gives at least three distinct poles on each component,
lying over $0,1,\infty$. Both exceptional configurations in
condition~(\ref{b:cond:notwopoles}) are therefore impossible.

\medskip

Both conditions of \autoref{b:lem:stripdecomposition} now hold
for all six Painlev\'{e} equations. Together with the assumed admissibility,
they show that every time-action chamber is a strip or a half-plane.
We can therefore construct the complete strips required by
\autoref{b:thm:sum}.

For an interior time-action value $z_*$, choose $d>0$ strictly smaller
than its transverse distance to the chamber boundary. The complete
strip $H_d(z_*)$ of \eqref{b:eq:strip}, and a slightly wider strip,
then lift inside the chamber. Both longitudinal ends approach
infinite-time-action poles, possibly the same pole. Every portion with
bounded longitudinal coordinate, including its transverse closure,
lifts to a compact subset of the regular chamber. Consequently,
the only noncompact parts on which coefficient bounds remain to be
checked are the two pole-approaching ends. The following subsection
establishes those bounds: they do not follow from admissibility alone.

\subsection{Uniform coefficient bounds for hypothesis (A)}
\label{b:app:coefficientcheck}
Fix one of the complete strips just obtained in \autoref{b:app:stripgeometry}, with a slightly
wider strip still inside the chamber. We construct the corrected
scale $\sigma$ before
applying the summation theorem. The scale must balance the growth
of the known coefficients and keep the scalar poles outside one
fixed ball in $f$. The functions to be bounded are the normalized
combinations in \eqref{b:eq:painlevefields-f}, rather than $q_0$,
$\kappa$ or the original scalar force separately. A closely related holomorphic rescaling is used for Riccati
equations in \cite[Theorem~5.1 and Proposition~5.4]{nikolaev_riccati_2023}.
In those results, the existence of a suitable WKB half-strip
and the uniform estimates on the rescaled coefficients are
separate assumptions. The same distinction guides our proof:
\autoref{b:app:stripgeometry} establishes the required domains,
while the present subsection verifies the coefficient bounds.

To state the finite list of estimates compactly, for the independent
argument $f$ write $u=f_++f_-$ and $w=f_+-f_-$ only as abbreviations.
From \eqref{b:eq:painlevefields}, it suffices to choose the corrected
scale $\sigma$ so that the following functions are
jointly holomorphic and uniformly bounded for $z\in H_d(z_*)$ and
$|u|<\rho_0$, with one fixed $\rho_0>0$:
\begin{equation}\label{b:eq:sevenbounds}
 \begin{gathered}
 \frac{\Phi_J(q_0+\sigma u,t)}{\kappa^2\sigma},\qquad
 \sigma B_J^{\mathrm{sc}}(q_0+\sigma u,t),\qquad
 \frac{C_J^{\mathrm{sc}}(q_0+\sigma u,t)}{\kappa},\\[3pt]
 \frac{\Phi_{J,1}(q_0+\sigma u,t)}{\kappa^2\sigma},\qquad
 \frac{\Phi_{J,2}(q_0+\sigma u,t)}{\kappa^2\sigma},\qquad
 \frac{q_{0,z}}{\sigma},\qquad
 (\log\sigma)_z,\qquad (\log\kappa)_z.
 \end{gathered}
\end{equation}
The remaining factors are polynomials in $(u,w,\hbar)$ with
numerical coefficients: all dependence on $z$ is contained
in the functions listed in \eqref{b:eq:sevenbounds}.
We first establish the endpoint estimates with
$\sigma^{\mathrm{init}}$ in place of $\sigma$. We then transfer them
to the corrected scale $\sigma$, obtaining a common pole-free disc
and the bounds in \eqref{b:eq:sevenbounds} at both ends. Compactness
handles the middle part of the strip. In these estimates, $u$ is
an independent scalar argument for either scale.

\paragraph{Choice of endpoint scales.}
We use the nondegenerate endpoint balances of
\autoref{b:tab:endpointbounds}, established in
\autoref{b:app:stripgeometry}. Only infinite-time-action ends occur
at the longitudinal ends of the complete strips constructed in
\autoref{b:app:stripgeometry}. No coefficient estimate near a
finite-time-action boundary vertex is needed on a strip chosen strictly
inside a chamber. The last column of the table specifies the orders
of $\sigma^{\mathrm{init}}$ used to balance the nonlinear terms and
keep the scalar poles outside a fixed $u$-disc.

The initial scales $\sigma^{\mathrm{init}}$ in
\autoref{b:tab:normalizationscales} have these endpoint orders, with
the constants chosen as specified there. They are meromorphic and
may have zeros or poles in the compact middle part. The next two
paragraphs concern only $\sigma^{\mathrm{init}}$ on the end
half-strips. We subsequently construct $\sigma$ by removing these
interior zeros and poles while preserving the endpoint estimates.

\paragraph{A fixed unknown-variable disc at each end.}
For every scalar pole $q=a(t)$ in \eqref{PhiJExpression} or
\autoref{b:tab:scalarcoefficients}, the listed scales satisfy
$\frac{\sigma^{\mathrm{init}}}{q_0-a(t)}=O(1)$. Choose an end half-strip on which
the absolute values of these finitely many ratios are bounded by
$C_{\mathrm{pole}}$. If
$\rho_0 C_{\mathrm{pole}}<\frac{1}{2}$, then
\[
 q_0+\sigma^{\mathrm{init}} u-a(t)
 =(q_0-a(t))\left(1+\frac{\sigma^{\mathrm{init}}}{q_0-a(t)}u\right),\qquad
 \left|1+\frac{\sigma^{\mathrm{init}}}{q_0-a(t)}u\right|\ge\frac{1}{2}
 \quad \forall\, |u|<\rho_0.
\]
Thus all scalar poles stay outside one fixed $u$-disc throughout
that end. In the Painlev\'{e} I and II polynomial cases there are no scalar
poles to exclude.

With these denominators controlled, substitution of the balances
in the explicit rational coefficients gives, uniformly on a
smaller fixed $u$-disc,
\begin{equation}\label{b:eq:endpointcoefficientbounds}
 \begin{gathered}
 \Phi_J(q_0+\sigma^{\mathrm{init}} u,t)=O(\kappa^2\sigma^{\mathrm{init}}),\qquad
 \Phi_{J,j}(q_0+\sigma^{\mathrm{init}} u,t)=O(\kappa^2\sigma^{\mathrm{init}})
 \quad \forall\, j\in \{1,2\},\\
 \sigma^{\mathrm{init}} B_J^{\mathrm{sc}}(q_0+\sigma^{\mathrm{init}} u,t)=O(1),\qquad
 \frac{C_J^{\mathrm{sc}}(q_0+\sigma^{\mathrm{init}} u,t)}{\kappa}=O(1).
 \end{gathered}
\end{equation}
These are finite checks using \eqref{PhiJExpression} and
\autoref{b:tab:scalarcoefficients}: numerator and denominator
orders are compared after rescaling, with the remaining
denominator factors bounded away from zero uniformly in $u$.
For example, on a Painlev\'e VI branch $q_0\asymp t$ at zero,
$\sigma^{\mathrm{init}}\asymp t$ and $\kappa^2\sigma^{\mathrm{init}}\asymp t^{-1}$; the formula
for $\Phi_{\mathrm{VI},2}$ gives
$\Phi_{\mathrm{VI},2}(q_0+\sigma^{\mathrm{init}} u,t)=O(t^{-1})$. The purpose of
these checks is to exclude growth of the normalized coefficients
at the ends. This conclusion does not follow from the trajectory
decomposition.

\paragraph{Derivatives and uniformity along the end half-strips.}
On the square-root cover, let $s$ be a local uniformizer at an
infinite-time-action end. Write
\[
 \lambda_J=c s^{-\mu}(1+O(s))\,\dd s \,\text{ with }\,  c\ne0\, \text{ and }\,
 \mu\ge1.
\]
For a nonzero meromorphic function $g=s^\ell g_*(s)$, with
$g_*(0)\ne0$, one has
\[
 \partial_z\log g
 =\frac{s^\mu}{c(1+O(s))}
   \left(\frac{\ell}{s}+\frac{g_*'(s)}{g_*(s)}\right)
 =O\left(s^{\mu-1}\right)=O(1).
\]
Apply this to $g=\sigma^{\mathrm{init}}$ and $g=\kappa$. Differentiating the first
nonconstant term of the $q_0$ balances in
\autoref{b:tab:endpointbounds} likewise gives
$\frac{q_{0,z}}{\sigma^{\mathrm{init}}}=O(1)$. All these estimates hold uniformly
as $s\to0$ on the chosen lifts. Along the pole-approaching ends obtained in
\autoref{b:app:stripgeometry}, the inverse time-action approaches the
endpoint exponentially when $\mu=1$, and algebraically when
$\mu>1$, uniformly for a bounded transverse time-action coordinate.
They therefore give uniform bounds on each whole end half-strip,
rather than merely on its central trajectory.

\paragraph{One holomorphic scale on the whole strip.}
The initial scale $\sigma^{\mathrm{init}}$ has no zeros or poles
sufficiently far along either end. Its remaining zeros and poles
lie in a compact middle part and form a finite set. Shrink the
width, if necessary, so none lies on the transverse boundary.
Let $z_j$ be these points and let $m_j$ be the order of
$\sigma^{\mathrm{init}}$ at $z_j$, positive for a zero and negative
for a pole. Choose $b_j\notin\overline{H_d(z_*)}$ and define the
corrected scale by
\begin{equation}\label{b:eq:correctedscale}
 \sigma(z):=\sigma^{\mathrm{init}}(z)
     \prod_j\left(\frac{z-b_j}{z-z_j}\right)^{m_j}.
\end{equation}
Each factor cancels the corresponding zero or pole of
$\sigma^{\mathrm{init}}$ at $z_j$. Thus $\sigma$ extends
holomorphically and is nonzero throughout the strip.
At both ends, the correction satisfies
\[
 \frac{\sigma}{\sigma^{\mathrm{init}}}=1+O(z^{-1}),\qquad
 \partial_z\log\left(\frac{\sigma}{\sigma^{\mathrm{init}}}\right)
 =O(z^{-2}).
\]
In particular, this ratio and its inverse are bounded there.
Replacing $u$ by $\frac{\sigma}{\sigma^{\mathrm{init}}}u$ in the
initial estimates \eqref{b:eq:endpointcoefficientbounds} transfers
them to $\sigma$ on a smaller fixed $u$-disc. The bounded ratio and
its logarithmic derivative also preserve the bounds for
$\frac{q_{0,z}}{\sigma}$ and $(\log\sigma)_z$.
Consequently, the quantities in \eqref{b:eq:sevenbounds}, with the
corrected scale $\sigma$, are uniformly bounded on both end
half-strips. This is the scale used in
\eqref{b:eq:painlevefields} and in the rest of the proof.

\paragraph{From endpoint bounds to hypothesis~(A).}
Choose $L>0$ so that both regions
$\pm\operatorname{Re}(e^{-i\alpha}(z-z_*))>L$ are covered by the
endpoint estimates just transferred to the corrected scale $\sigma$. The remaining closed rectangle
\[
 \left\{z:\ |\operatorname{Re}(e^{-i\alpha}(z-z_*))|\le L,
          \ |\operatorname{Im}(e^{-i\alpha}(z-z_*))|\le d\right\}
\]
lifts to a compact subset of the regular chamber. On it,
$\kappa$, $\sigma$ and the scalar-pole distances $q_0-a(t)$ are
nonzero. Holomorphy and compactness therefore give a positive
middle-part radius and a bound for all expressions in
\eqref{b:eq:sevenbounds}. Take $\rho_0$ smaller than this radius
and both endpoint radii, and take the largest of the three
coefficient bounds. This proves one uniform bound on the
\emph{entire} strip.

Choose $0<\rho<\frac{\rho_0}{2}$. Then $\|f\|<\rho$
implies $|u|,|w|<\rho_0$. Each coefficient
$\mathcal F_{J,k}^{[\sigma]}(z,f)$ in
\eqref{b:eq:painlevefieldcoefficients} is a finite combination
of the uniformly bounded functions in \eqref{b:eq:sevenbounds}
and bounded powers of $u,w$. It is therefore jointly holomorphic
and has the finite full-strip supremum $M_{J,k}^{\mathrm{strip}}$ required in
\eqref{b:eq:fullstripcoefficientbounds}. For every fixed $r>0$,
the finite sum in $\hbar$ consequently satisfies
\[
 \sup_{\substack{z\in H_d(z_*),\ |\hbar|<r\\\|f\|<\rho}}
 \|\mathcal F_J^{[\sigma]}(z,\hbar,f)\|
 \le M_{J,0}^{\mathrm{strip}}+rM_{J,1}^{\mathrm{strip}}+r^2M_{J,2}^{\mathrm{strip}}<\infty.
\]
Joint holomorphy also holds at $\hbar=0$, since the sum is
polynomial in $\hbar$. This is precisely hypothesis~(A).
Throughout the construction, only the transverse strip width
may have been reduced: neither longitudinal end has been
truncated.

\subsection{Borel summation and Hamiltonian reconstruction}
\label{b:app:sumconclusion}
The complete-strip domain, the leading-field identities, and
hypothesis~(A) are now verified for the corrected scale $\sigma$
of \eqref{b:eq:correctedscale}. Apply \autoref{b:thm:sum} on
each smaller strip $H_{d'}(z_*)$, with $0<d'<d$.
The theorem gives the Borel sum $f^{[\sigma]}$ of
$\widehat f^{[\sigma]}$. Restoring
$q=q_0+\sigma(f_+^{[\sigma]}+f_-^{[\sigma]})$ and
$v=\kappa\sigma(f_+^{[\sigma]}-f_-^{[\sigma]})$ gives a solution of
\eqref{b:eq:scalarall}. Since $H_{J,0,pp}\ne0$ on $\Omega_J$,
the implicit function theorem gives a unique holomorphic $p$ near
$p_0$ solving $H_p(q,p,t;\hbar)=v$, after shrinking the Borel disk
on each compact subset if necessary. These substitutions preserve
summability locally. Differentiating $H_p=v$ and using the scalar
equation, as in the elimination calculation of
\autoref{g:lem:elimination}, gives
$H_{pp}(\hbar\dot p+H_q)=0$. Thus the reconstructed pair satisfies
both exact Hamilton equations.
The corrected scale $\sigma$ need not be
bounded on the whole strip for this last step: the theorem asserts
locally uniform summability in the original variables, and the
restoring factors are bounded on each compact subset.

Formal uniqueness from \autoref{g:thm:main} identifies the
resulting series with $\widehat U$. For two corrected holomorphic
nonvanishing scales $\sigma$ and $\widetilde\sigma$ satisfying the
required bounds, the normalized formal solutions satisfy
\[
 \widehat f^{[\widetilde\sigma]}
 =\frac{\sigma}{\widetilde\sigma}\widehat f^{[\sigma]}.
\]
Multiplication by this holomorphic, $\hbar$-independent factor
commutes with Borel summation locally in $z$. Thus changing the
scale changes the normalized coordinates but leaves the reconstructed
$(q,v)$, and hence $(q,p)$, unchanged on common summation domains.
On overlaps, both constructions continue the same Borel germ
$\B[\widehat U]$. Uniqueness of directional Borel summation makes
the reconstructed Hamiltonian solutions agree on a common smaller
Borel disk.
A finite covering of any compact subset of the chosen time-action lift
gives common Borel-tube, exponential-growth and factorial-remainder
bounds, and a sufficiently small common Borel disk. These are
\eqref{b:eq:laplace}--\eqref{b:eq:remainder}, proving
\autoref{b:thm:completed}.

\section{Proofs for the formal WKB wave matrix}
\label{w:app:cases}

We adapt the proofs of \cite{AMNO2026} to the
six Lax pairs, keeping the time Riccati construction and the
column normalizations. The proofs below follow the order of the
results in \autoref{sec:wkb}. Writing the Riccati polynomials
in terms of matrix entries makes the construction common to all
six cases: only formal flatness and the nonzero time eigenvalue
gap are used. The case-specific checks are retained in
\autoref{w:subsec:casechecks}.

\subsection{Proof of \autoref{w:prop:riccati}}
\label{w:app:riccati}\label{AppendixC1}

Work on a sufficiently small polydisc about $P_*$ in the regular
projective chart, with $(x,t)$ as local coordinates. Fix
$\varepsilon\in\{+1,-1\}$ and suppress it when no ambiguity arises.

\paragraph{The time Riccati series and its spatial compatibility.}
The coefficient identity \eqref{w:eq:riccaticoefficient},
derived in the proof of \autoref{w:prop:riccati}, gives
the recursion \eqref{w:eq:rrecursion}. It constructs the unique
formal solution $\widehat r$ of
$\hbar\partial_t\widehat r=\mathcal R_t(\widehat r;\hbar)$ with
leading term $r_0=r_{\varepsilon,0}$. Its coefficients are
holomorphic because the only recursion denominator is
$2\varepsilon\rho\ne0$. It remains to prove that this same
series satisfies the spatial Riccati equation.

Let $\mathcal R_t,\mathcal R_x$ be the polynomials in
\eqref{w:eq:timeRiccati} and \eqref{w:eq:spaceRiccati}. A direct
expansion of the entries of \eqref{w:eq:flat} gives the polynomial
identity
\begin{equation}\label{w:eq:projectiveflatness}
 \hbar(\partial_t\mathcal R_x-\partial_x\mathcal R_t)
       +(\partial_r\mathcal R_x)\mathcal R_t-(\partial_r\mathcal R_t)\mathcal R_x=0.
\end{equation}
Here $r$ is held fixed in $\partial_x,\partial_t$, whereas
$\partial_r$ differentiates the Riccati polynomials. This is the
entrywise version of the polynomial identity used in
\cite{AMNO2026}. Define the spatial defect
\[
 \widehat R=\hbar\partial_x\widehat r
                         -\mathcal R_x(\widehat r;\hbar).
\]
Using the time Riccati equation and then
\eqref{w:eq:projectiveflatness}, we obtain
\begin{align*}
 \hbar\partial_t\widehat R
  &=\hbar(\partial_x\mathcal R_t)(\widehat r)
     +\hbar(\partial_r\mathcal R_t)(\widehat r)\partial_x\widehat r
     -\hbar(\partial_t\mathcal R_x)(\widehat r)
     -(\partial_r\mathcal R_x)(\widehat r)\mathcal R_t(\widehat r)\\
  &=(\partial_r\mathcal R_t)(\widehat r)\widehat R
     +\bigl(\hbar(\partial_x\mathcal R_t)-\hbar(\partial_t\mathcal R_x)
           +(\partial_r\mathcal R_t)\mathcal R_x-(\partial_r\mathcal R_x)\mathcal R_t\bigr)
                                      (\widehat r)\\
  &=(\partial_r\mathcal R_t)(\widehat r)\widehat R.
\end{align*}
The constant coefficient of $(\partial_r\mathcal R_t)(\widehat r)$ is
$-2\varepsilon\rho$. Comparison at order zero therefore gives
$R_0=0$. If $(R_i)_{0\leq i\leq n-1}$ vanish, comparison at order
$n$ gives $-2\varepsilon\rho R_n=0$. Thus $\widehat R=0$,
which proves the spatial Riccati equation and completes the
proof of \autoref{w:prop:riccati}. This step never
divides by $y$ or by an entry of $L_0$.

\subsection{Proof of the common-kernel identity}
\label{w:app:kernel}\label{AppendixC2}

We prove the common-kernel assertion following
\autoref{w:def:formal-algebra}: $\ker(\hbar\partial_x)\cap\ker(\hbar\partial_t)=\mathcal T_0$
in the algebra of formal exponential germs defined there. In this finite-exponential algebra,
\[
 \hbar\partial_u\left(\widehat f e^{\frac{S}{\hbar}}\right)
       =\left(\hbar\partial_u\widehat f+S_u\widehat f\right)e^{\frac{S}{\hbar}},
       \qquad \forall \, u\in\{x,t\}.
\]
If a finite sum with distinct phases is annihilated by both
operators $\hbar\partial_x$ and $\hbar \partial_t$, independence of the exponential symbols gives this
equation with right-hand side zero for each summand. Let
$\hbar^m f_m$ be its first nonzero amplitude term. At order $m$
we obtain $S_x f_m=S_t f_m=0$. Holomorphic germs have no zero
divisors, hence $S$ is constant. All coefficients of
$\widehat f$ are then constant as well. This proves that the
common constant algebra is exactly $\mathcal T_0$.
Conversely, every element of $\mathcal T_0$ has constant phases
and constant amplitude coefficients, so both operators $\hbar\partial_x$ and $\hbar \partial_t$ annihilate it.

\subsection{Proof of \autoref{w:thm:wkb}}
\label{w:app:existence}\label{AppendixC3}
Fix $\varepsilon\in\{+1,-1\}$ and work on a sufficiently small
polydisc about $P_*$ in the regular projective chart. Let
$\widehat r_\varepsilon$ be the simultaneous Riccati
solution constructed in \autoref{AppendixC1}.

\paragraph{Closed logarithmic derivatives and existence of the column.}
Define $(\widehat P_\varepsilon,\widehat T_\varepsilon)$ by
\eqref{w:eq:PT}. Differentiating them, using both Riccati equations
and the entries of flatness, gives
\begin{equation*}
 \hbar(\partial_t\widehat P_\varepsilon
             -\partial_x\widehat T_\varepsilon)
   =-[\widehat L,\widehat A]_{1,1}
     -[\widehat L,\widehat A]_{1,2}\widehat r_\varepsilon
   +\widehat L_{1,2}\mathcal R_t(\widehat r_\varepsilon)
     -\widehat A_{1,2}\mathcal R_x(\widehat r_\varepsilon)=0.
\end{equation*}
For completeness, the constant terms in the last two polynomials
give $[\widehat L,\widehat A]_{1,1}$, their coefficients of
$\widehat r_\varepsilon$ give $[\widehat L,\widehat A]_{1,2}$,
and their quadratic terms cancel. Since multiplication by $\hbar$
is injective on formal series,
$\partial_t\widehat P_\varepsilon=\partial_x\widehat T_\varepsilon$.

The vector $(1,r_{\varepsilon,0})^T$ is an eigenvector of $A_0$
with eigenvalue $\varepsilon\rho$. Leading flatness shows that
it is also an eigenvector of $L_0$, with eigenvalue
$\varepsilon y$. Consequently,
$P_{\varepsilon,0}=\varepsilon y$ and
$T_{\varepsilon,0}=\varepsilon\rho$.
The constant coefficient of the preceding compatibility identity
is $\varepsilon\partial_t y=\varepsilon\partial_x\rho$.
Since $\varepsilon\ne0$, this proves the closedness of
$y\,\dd x+\rho\,\dd t$ from \autoref{w:subsec:spectral}.
Choose its local primitive $Z$. The form
\[
 \widehat\beta_\varepsilon
 =\frac{(\widehat P_\varepsilon-\varepsilon y)\,\dd x
       +(\widehat T_\varepsilon-\varepsilon\rho)\,\dd t}{\hbar}
\]
of \eqref{w:eq:beta} is an ordinary formal series because its
numerator has zero constant coefficient, and it is closed
coefficientwise.

On a smaller simply connected polydisc it has a unique
coefficientwise primitive vanishing at $P_*$. Set
\[
 \widehat a_\varepsilon:=\widehat b_\varepsilon
       \exp\!\left(\int_{P_*}^{P}\widehat\beta_\varepsilon\right).
\]
This is an invertible formal power series with holomorphic
coefficients, prescribed initial value $\widehat b_\varepsilon$,
and nowhere zero leading coefficient
$b_{\varepsilon,0}\exp(\int_{P_*}^{P}\beta_{\varepsilon,0})$.
For $S_\varepsilon=\varepsilon(Z-Z(P_*))-\kappa_\varepsilon$, put
\[
 \widehat\psi_\varepsilon
   =\hbar^{m_\varepsilon}\widehat a_\varepsilon
      e^{\frac{S_\varepsilon}{\hbar}},
 \qquad
 \widehat{\mathbf v}_\varepsilon
   =\binom{\widehat\psi_\varepsilon}
          {\widehat r_\varepsilon\widehat\psi_\varepsilon}.
\]
The identity
$\dd\widehat a_\varepsilon
 =\widehat a_\varepsilon\widehat\beta_\varepsilon$ and
$\dd S_\varepsilon=\varepsilon\,\dd Z$ give $\hbar\partial_x\widehat\psi_\varepsilon
    =\widehat P_\varepsilon\widehat\psi_\varepsilon$, 
 $\hbar\partial_t\widehat\psi_\varepsilon
    =\widehat T_\varepsilon\widehat\psi_\varepsilon$.
These are the first-row Lax equations. For the second row,
\begin{align*}
 \hbar\partial_x(\widehat r_\varepsilon\widehat\psi_\varepsilon)
   &=\bigl(\mathcal R_x(\widehat r_\varepsilon)
            +\widehat r_\varepsilon\widehat P_\varepsilon\bigr)
                                              \widehat\psi_\varepsilon
   =\widehat L_{2,1}\widehat\psi_\varepsilon
          +\widehat L_{2,2}(\widehat r_\varepsilon\widehat\psi_\varepsilon),\\
 \hbar\partial_t(\widehat r_\varepsilon\widehat\psi_\varepsilon)
   &=\bigl(\mathcal R_t(\widehat r_\varepsilon)
            +\widehat r_\varepsilon\widehat T_\varepsilon\bigr)
                                              \widehat\psi_\varepsilon
   =\widehat A_{2,1}\widehat\psi_\varepsilon
          +\widehat A_{2,2}(\widehat r_\varepsilon\widehat\psi_\varepsilon).
\end{align*}
Thus the column satisfies both equations, and
$\widehat\psi_\varepsilon(P_*;\hbar)=\widehat c_\varepsilon(\hbar)$.
This proves existence and the reconstruction formulas without
any assumption on the nonvanishing of the spatial determinant.

\paragraph{Uniqueness of the normalized column.}
Suppose two columns have the prescribed phase, leading eigenline
and normalization for this fixed $\varepsilon$. Their ratios satisfy
the same time Riccati equation. If they agree through order $n-1$,
subtraction at order $n$ gives
$2\varepsilon\rho\left(r_{\varepsilon,n}^{(1)}
                      -r_{\varepsilon,n}^{(2)}\right)=0$.
Induction therefore identifies the ratios, and hence also
$\widehat P_\varepsilon,\widehat T_\varepsilon,
\widehat\beta_\varepsilon$. The two invertible amplitudes satisfy
$\dd\widehat a_\varepsilon^{(j)}
 =\widehat a_\varepsilon^{(j)}\widehat\beta_\varepsilon$, so $\dd\left(\frac{\widehat a_\varepsilon^{(1)}}
              {\widehat a_\varepsilon^{(2)}}\right)=0$.
Their quotient has constant coefficients on the connected
neighbourhood and value $1$ at $P_*$. The amplitudes coincide,
proving \autoref{w:thm:wkb}.

\subsection{Proof of \autoref{w:cor:matrix}}
\label{w:app:matrix}\label{AppendixC4}

Apply the column theorem for both signs and restrict to a common
neighbourhood. The resulting matrix satisfies both Lax equations
and has the prescribed initial value. Its reduced prefactor
\[
 \widehat F=
 \begin{pmatrix}\widehat a_+&\widehat a_-\\
       \widehat a_+\widehat r_+&\widehat a_-\widehat r_-
 \end{pmatrix}
\]
has determinant with nonzero leading coefficient, since
\[
 \det F_0=a_{+,0}a_{-,0}(r_{-,0}-r_{+,0})
       =-\frac{2\rho}{[A_0]_{1,2}}a_{+,0}a_{-,0}\ne0.
\]
Therefore $\widehat F$ has an ordinary formal inverse. Moreover,
the two Lax matrices are traceless, so the determinant of the
wave matrix is independent of $(x,t)$. The sum of its phases is
$S_++S_-=-\kappa_+-\kappa_-$, also constant. It follows that
$\det\widehat F$ is constant; evaluating its leading coefficient
at $P_*$ gives \eqref{w:eq:leadingprefactor}.
For general $m_\pm\geq0$,
\[
 \widehat E^{-1}
       =\diag(\hbar^{-m_+},\hbar^{-m_-})\widehat F^{-1},
\]
so invertibility holds in the Laurent localisation. Uniqueness
follows from uniqueness of the two columns. This proves
\autoref{w:cor:matrix}.

\subsection{Proof of \autoref{w:prop:continuation}}
\label{w:app:continuation}\label{AppendixC5}

We follow \cite{AMNO2026}, using the common-kernel
identity proved in \autoref{AppendixC2}.

When $m_+=m_-=0$, the inverse of $\widehat\Psi$ is the diagonal
exponential inverse followed by the ordinary formal inverse of
$\widehat E$. For any formal solution $\widehat{\mathbf v}$ in
the stated algebra, differentiation of
$\widehat\Psi^{-1}\widehat{\mathbf v}$ shows that both operators
annihilate its entries. By \autoref{AppendixC2}, they therefore belong to $\mathcal T_0$.
Invertibility proves uniqueness of these two constants and hence
the basis assertion. With the ordered phases fixed, each
column has the unique ratio on its eigenline, and the quotient
of two amplitudes is an invertible constant formal series by
\autoref{AppendixC3}. This proves the diagonal comparison.
Changes in additive phase constants and the ordering of the
eigenlines have the stated effects.

The recursion \eqref{w:eq:rrecursion} uses only holomorphic
coefficients, differentiation, and the inverse of $2\varepsilon\rho$.
Starting from the globally defined slopes on the projective
chart, it therefore gives holomorphic coefficient functions
throughout $\mathring{\mathsf\Sigma}_{\rm pr}$. The closed forms
$y\,\dd x+\rho\,\dd t$ and $\beta_{\varepsilon,n}$ have primitives on the
universal cover. Their primitives and the exponentials in
\eqref{w:eq:amplitudeprimitive} continue the column along every
path. The continued leading amplitude is a nonzero initial
constant times the exponential of a holomorphic primitive,
so it never vanishes. The $\hbar$-adic order is consequently
preserved, as is formal invertibility of the wave matrix.

For a general regular cover, choose constant gauges in
overlapping neighbourhoods so that both leading eigenvectors
have nonzero first components. A constant gauge
$C=(C_{i,j})_{1\leq i,j\leq 2}$ sends a ratio to
$\frac{C_{2,1}+C_{2,2}r}{C_{1,1}+C_{1,2}r}$. Where the two charts
overlap, its denominator has nonzero leading term. The same
linear transformation of the reconstructed column, together
with local uniqueness, glues the two descriptions. A pole of
one scalar coordinate is thus not a singularity of the formal
horizontal section. In contrast to the particular PI primitive
in \cite{AMNO2026}, the phase primitive itself may have periods;
its continuation is included in the universal-cover statement.

\subsection{Proof of \autoref{w:thm:gevrey}}
\label{w:app:gevrey}\label{AppendixC6}

\begin{proof}
We adapt the Nagumo-norm proof of \cite{AMNO2026}
to the entrywise time Riccati recursion. Fix $\varepsilon$ and
write $\widehat r=\underset{n\geq 0}{\sum}r_n\hbar^n$. Choose a polydisc
\[
 D_R=\{|x-x_*|<R,\ |t-t_*|<R\}
\]
whose closure lies in a slightly larger regular projective
chart. All coefficients considered below are holomorphic on a
neighbourhood of $\overline{D_R}$. Put
\[
 d(x,t)=R-\max\{|x-x_*|,|t-t_*|\},\qquad
 \|f\|_{\mathrm{Nag},n}=\sup_{D_R}d(x,t)^n|f(x,t)|.
\]
These distance-weighted norms satisfy \cite{Nagumo1941}
\begin{equation}\label{w:eq:Nagumo}
 \|fg\|_{\mathrm{Nag},n+m}
 \leq\|f\|_{\mathrm{Nag},n}\|g\|_{\mathrm{Nag},m},\quad
 \|\partial_uf\|_{\mathrm{Nag},n+1}
 \leq e(n+1)\|f\|_{\mathrm{Nag},n},\,\, \forall\,u\in\{x,t\}.
\end{equation}
The product estimate is immediate. For the derivative estimate
at a point of distance $d$ and $n\geq1$, use the coordinate
circle of radius $\frac{d}{n+1}$. Its distance to the boundary is at
least $\frac{nd}{n+1}$, so Cauchy's estimate gives the factor
$(n+1)(1+\frac{1}{n})^n\leq e(n+1)$. For $n=0$, the circle of radius
$\frac{d}{2}$ gives the stronger factor $2<e$. The argument applies in
either coordinate.

\paragraph{The ratio estimates.}
Write
\[
 \widehat c=\widehat A_{2,1}=\sum_{n\geq0}c_n\hbar^n,\quad
 \widehat d=\widehat A_{2,2}-\widehat A_{1,1}
                  =\sum_{n\geq0}d_n\hbar^n,\quad
 \widehat b=\widehat A_{1,2}=\sum_{n\geq0}b_n\hbar^n.
\]
Here the coefficient functions $d_n$ are distinct from the
boundary-distance function $d(x,t)$, and $b_0=[A_0]_{1,2}$.
For $n\geq1$, \eqref{w:eq:rrecursion} reads
\begin{equation}\label{w:eq:expandedrecursion}
2\varepsilon\rho r_n={}c_n-\partial_t r_{n-1}
      +\sum_{k=1}^{n}d_k r_{n-k}
      -\sum_{k=1}^{n}b_k\sum_{j=0}^{n-k}r_jr_{n-k-j}
      -b_0\sum_{j=1}^{n-1}r_jr_{n-j}.
\end{equation}
By the assumed factorial estimates on $\overline{D_R}$, there
are $C>0$, $K>0$ such that each of
$\|c_n\|_{\mathrm{Nag},n}$, $\|d_n\|_{\mathrm{Nag},n}$, $\|b_n\|_{\mathrm{Nag},n}$ is at
most $CK^n n!$ for $n\geq1$. Indeed, multiply the corresponding
supremum bound by $R^n$. Set
\[
 u_n=\frac{\|r_n\|_{\mathrm{Nag},n}}{n!},\qquad
 M=\sup_{D_R}|(2\varepsilon\rho)^{-1}|<\infty,
 \qquad B=\sup_{D_R}|b_0|<\infty.
\]
Using \eqref{w:eq:Nagumo}, $(k!)(j!)(\ell!)\leq(k+j+\ell)!$
and $n(n-1)!=n!$, we obtain
\begin{equation}\label{w:eq:majorantinequality}
 u_n\leq M\left(CK^n+e u_{n-1}
     +C\sum_{k=1}^nK^k u_{n-k}
     +C\sum_{k=1}^nK^k\sum_{j=0}^{n-k}u_j u_{n-k-j}
     +B\sum_{j=1}^{n-1}u_j u_{n-j}\right),\quad \forall\, n\geq1.
\end{equation}
All sums with an empty index set are zero. Compared with the
Painlev\'{e} I recursion in \cite{AMNO2026}, the two additional convolution
terms come from the higher coefficients of $\widehat d$ and
$\widehat b$. They are handled by the same convergent majorant.

Let $\mathcal R(s)=\frac{Ks}{1-Ks}$ and consider
\begin{equation}\label{w:eq:analyticmajorant}
 \mathcal V=M\bigl(C\mathcal R
      +e s(u_0+\mathcal V)
      +C\mathcal R(u_0+\mathcal V)
      +C\mathcal R(u_0+\mathcal V)^2+B\mathcal V^2\bigr),
 \qquad \mathcal V(0)=0.
\end{equation}
Subtracting the right-hand side from $\mathcal V$ defines a
holomorphic function of $(s,\mathcal V)$ that vanishes at
$(0,0)$ and whose derivative with respect to $\mathcal V$ is
$1$ there. The holomorphic implicit-function theorem gives a
convergent solution $\mathcal V(s)=\underset{n\geq 1}{\sum}v_n s^n$.
Coefficient comparison in \eqref{w:eq:analyticmajorant} gives
nonnegative $v_n$. At order $n$, the right-hand side depends
only on $u_0,v_1,\ldots,v_{n-1}$, since $\mathcal R(0)=0$
and $\mathcal V(0)=0$. Induction using
\eqref{w:eq:majorantinequality} proves $u_n\leq v_n$ for
all $n\geq1$.

Choose $\eta>0$ with $\mathcal V$ holomorphic on a neighbourhood
of $|s|\leq\eta$. Cauchy's coefficient formula gives
$v_n\leq L_\eta\eta^{-n}$, where
$L_\eta=\underset{|s|=\eta}{\max}|\mathcal V(s)|$. Enlarging the
constant to include $u_0$, we obtain
$\|r_n\|_{\mathrm{Nag},n}\leq C_1K_1^n n!$ for all $n\geq0$.
On the smaller polydisc $D_r$, $0<r<R$, the distance is at
least $R-r$, and therefore
\begin{equation}\label{w:eq:r-factorial}
 \sup_{D_r}|r_n|\leq
    C_1\left(\frac{K_1}{R-r}\right)^n n!,\quad \forall\, n\geq0.
\end{equation}
This proves the local factorial estimate for $\widehat r$.
The argument remains valid at a spatial double point: the only
gap inverse appearing here is $(2\varepsilon\rho)^{-1}$.

\paragraph{Reconstruction of the other factorial series.}
On a compact domain, factorial series are closed under products
and exponentials, and a factorial series whose leading
coefficient is bounded away from zero has a factorial inverse.
To see this directly, divide the coefficient bounds by $n!$
and majorise products by ordinary convergent series, using
$j!(n-j)!\leq n!$. For an inverse, factor out the leading
coefficient and use a geometric majorant with zero constant
term; for an exponential, separate its constant term and use
the exponential of a convergent majorant. These arguments apply
in the supremum norm on every smaller compact set.

Equations~\eqref{w:eq:PT} and
\eqref{w:eq:beta} give those for $\widehat P_\varepsilon$,
$\widehat T_\varepsilon$ and $\widehat\beta_\varepsilon$.
The division by $\hbar$ shifts a series with zero constant
coefficient; the resulting factor $n+1$ in $(n+1)!$ is absorbed
by increasing the exponential constant. Integrating the
coefficients of $\widehat\beta_\varepsilon$ along radial
segments in a smaller polydisc preserves their bounds, because
the path lengths are uniformly bounded. Finally,
\eqref{w:eq:amplitudeprimitive} and the factorial normalization
$\widehat b_\varepsilon$ give the estimates for
$\widehat a_\varepsilon$, for the reduced column prefactors,
and for $\widehat E$. Multiplication by a fixed nonnegative
power of $\hbar$ preserves factorial type, proving the assertion
for the full prefactors as well.

To extend these estimates, continue along a fixed path using
finitely many overlapping coordinate polydiscs. At each step
the amplitude at a point of overlap is a factorial series, and
integration followed by exponentiation preserves this property.
The primitives accumulate only finitely many such integrals.
Thus the continued quantities are locally uniformly factorial
at every point of the universal cover. A compact subset admits
a finite cover by neighbourhoods with these estimates; maxima
of their constants give \eqref{w:eq:gevrey}. This completes the
proof of \autoref{w:thm:gevrey} for all six systems.
\end{proof}

\subsection{The six Painlev\'e time gaps and the spatial nodes}
\label{w:subsec:casechecks}

Evaluate the displayed Lax matrices at $(q_0(t),p_0(t))$, using
the critical momentum from \autoref{subsec:branch-domains}
and $\Phi_J(q_0(t),t)=0$. This gives the
spatial and auxiliary determinant formulas in
\autoref{w:tab:casecurves}, now listed together with their zeros in
\hyperref[w:subsec:painleve]{the paragraph on the six classical spectral curves}.

The spatial identity $L_{J,0}(a_J,t)=0$ follows entrywise from
the same critical equations. Evaluating the formulas in \autoref{w:tab:casecurves}
at $a_J$ gives the second identity of \eqref{w:eq:gapidentity}.
For example, in Painlev\'{e} I it is
$4\chi_{\mathrm I}(q_0,t)=12q_0=\partial_q\Phi_{\mathrm I}(q_0,t)$;
in Painlev\'{e}  II it is
$4\chi_{\mathrm{II}}(q_0,t)=6q_0^2+t=\partial_q\Phi_{\mathrm{II}}(q_0,t)$.
In Painlev\'{e}  III the leading equation gives
$\theta_0=\frac{\theta_\infty}{q_0^2}-tq_0+\frac{t}{q_0^3}$, and hence
\[
 4\chi_{\mathrm{III}}(-\frac{1}{q_0},t)
 =4\left(q_0^2+\frac{3}{q_0^2}+\frac{2\theta_\infty}{tq_0}\right)
 =\partial_q\Phi_{\mathrm{III}}(q_0,t).
\]
For Painlev\'{e} IV one obtains
$\chi_{\mathrm{IV}}(q_0,t)=3q_0^2+2tq_0+\frac{\theta_0^2}{q_0^2}
=\frac{\partial_q\Phi_{\mathrm{IV}}(q_0,t)}{4}$ after using
$\Phi_{\mathrm{IV}}(q_0,t)=0$.
The Painlev\'{e} V and Painlev\'{e}  VI formulas in \autoref{w:tab:casecurves} give the same identity after substitution of their critical momenta and reduction
by $\Phi_J(q_0,t)=0$. These are rational identities on the stated
charts, so the conclusions extend across removable expressions
whenever the Lax pair and the finite node remain regular.

The scalar construction uses the entry $[A_{J,0}]_{1,2}$. Directly
from the six displayed Lax pairs,
\begin{table}[H]\centering
\[
\begin{array}{|c|cccccc|}\hline
 J&\mathrm I&\mathrm{II}&\mathrm{III}&\mathrm{IV}&\mathrm V&\mathrm{VI}\\[2pt]\hline
 [A_{J,0}]_{1,2}&\frac{x+2q_0}{2}&\frac{1}{2}&\frac{p_0(1-q_0x)}{tx}
    &1&-\frac{D_{\mathrm V}}{t}
    &\frac{q_0-t}{t(t-1)(x-t)}\\\hline
\end{array}
\]
\caption{Upper-right entries of the leading time Lax matrices.}
\label{tab:time-chart-entries}
\end{table}
where $D_{\mathrm V}=p_0(q_0-1)+\theta_0
-\frac{\theta_0-\theta_1+\theta_\infty}{2q_0}$ is the denominator
in \eqref{w:eq:Vnode}. On the regular finite-node charts described in
\hyperref[w:subsec:painleve]{the paragraph on the six classical spectral curves}, all these entries are nonzero
away from the already excluded auxiliary zeros and poles. In Painlev\'{e} I,
$[A_{\mathrm I,0}]_{1,2}=\frac{\rho^2}{2}$. In Painlev\'{e} III, its only additional
spatial zero is $x=\frac{1}{q_0}$, already a zero of $\chi_{\mathrm{III}}$;
the chart requires $p_0\ne0$. In Painlev\'{e} V, $D_{\mathrm V}\ne0$ is exactly
the stated finite-node chart condition. Thus no further finite
points must be deleted to use the ratios of
\autoref{w:subsec:riccati} in these gauges. In particular,
the same chart contains a full neighbourhood of each regular
spatial double point.

Finally, the Painlev\'{e} III exclusion $p_0\ne0$ is automatic on the generic
branches of \autoref{sec:borel}: $H_{0,p}=0$ with $p_0=0$
would give $-tq_0^2+\theta_\infty q_0+t=0$, while $H_{0,q}=0$
would force $\theta_0+\theta_\infty=0$. A node at infinity or a
singular rational chart requires a different local statement.

\section{Proofs and estimates for the exact wave matrices}
\label{app:section5}
\autoref{x:app:ratios} proves the general summation statement
\autoref{x:cor:originalratios} from the assumed regularity for
spatial summation. \autoref{x:app:admissiblewaves} proves
\autoref{x:cor:admissiblewaves}, deriving the strip geometry and
uniform coefficient bounds from spatial admissibility.
\autoref{x:app:spatialgeometry} proves
\autoref{x:thm:painleveexact} by showing that the parameter
conditions imply spatial admissibility at generic spatially regular times.
Finally, \autoref{x:app:node}
proves \autoref{m:thm:node}, including the uniform moving
coordinate and the six-case nodal estimates.

\subsection{Proof of \autoref{x:cor:originalratios}}
\label{x:app:ratios}
By \autoref{w:prop:riccati}, the formal ratios already satisfy
both formal Riccati equations. Choose one persisting complete
strip family $(s,t)\mapsto(X(s,t),t)$ from the assumed
regularity for spatial summation. By
\autoref{x:def:spatialgraph}, an $\hbar$-independent frame $G$
transforms the exact spatial equation into the constant-gap
equation of \autoref{x:lem:ratios}, with a remainder satisfying
hypothesis~(S) uniformly on the full strip and smaller time
neighbourhoods. Apply that lemma with $(z,k)=(s,t)$.

Transform the already constructed formal lines
$(1,\widehat r_\pm)^T$ by $G^{-1}$.
Their leading directions are $\mathbb C e_1$ and $\mathbb C e_2$,
respectively, by \eqref{w:eq:eigenform} and the chosen ordering of the leading eigenbasis.
Their scalar coordinates therefore have zero constant term and
solve the formal equations of \autoref{x:lem:ratios}.
Formal uniqueness in that lemma identifies them with
$\widehat g_\pm$ and proves their uniform summability on smaller
strips. Returning by $G$ and taking component quotients proves
local uniform summability of $\widehat r_\pm$ on the stated
projective charts. Their two formal Riccati identities from
\autoref{w:prop:riccati} pass to the sums by analytic composition
and Cauchy differentiation. The factorial remainder bounds follow from
\autoref{x:lem:ratios} and the same closure properties.
A finite strip covering gives the asserted constants on each
compact $K\Subset\mathcal U$, and uniqueness of the Borel sums
identifies the constructions on overlaps.
The spatial normalization applies in any nonvanishing component
chart wherever $y\ne0$. If an auxiliary eigenvalue gap vanishes
at an interior point, the nonzero spatial gap still gives the
unique formal spatial Riccati solution, agreeing with the
continued formal line on overlaps. Its companion identity then
extends holomorphically. Thus changes of projective chart do not
restrict the summation of the invariant lines inside a Stokes
region. In particular, this covers the auxiliary zero
$x=\frac{1}{q_0}$ in Painlev\'{e} III without an additional
spatial exclusion.

\subsection{Proof of \autoref{x:cor:admissiblewaves}}
\label{x:app:admissiblewaves}
\label{x:app:spatialends}
By \autoref{b:thm:completed}, algebraic time genericity and
time admissibility give the Hamiltonian Borel sums on $V$ and
the exact flat Lax pair. We show that spatial admissibility at
$t_*$ supplies persisting complete spatial-action strips, and
then verify the uniform coefficient bounds needed to apply
\autoref{thm:spatial}.

\paragraph{The normalized spectral sphere and its endpoints.}
For Painlev\'{e} II--VI, removing the squared nodal factor leaves
$w^2=Q_J(x)$ with two distinct roots. For Painlev\'{e} I it leaves
$w^2=x+2q_0$, with branch points at $-2q_0$ and infinity.
Thus the compact normalized spectral curve is a sphere in all
six Painlev\'{e} cases. We work on this normalization, where
$\omega_J=y\,\dd x$ is a meromorphic one-form.
All poles of $\varphi_0$ have order at least two, by
\autoref{w:tab:casecurves} and their lifts are infinite-spatial-action
ends. Spatial regularity in the sense of
\autoref{x:def:spatialregularity} keeps their leading coefficients
nonzero and the finite zeros distinct from them.

\paragraph{Spatial admissibility and complete strips.}
A meromorphic one-form on a genus-zero surface has no recurrent
minimal component: such a component has positive genus (see
\cite[Section~4.2]{Tahar2021}). A maximal cylinder of closed
regular trajectories has a boundary made of saddle trajectories,
unless the whole punctured surface is a cylinder without zeros (
see \cite[Sections~9--11]{Strebel} and
\cite[Sections~3.4--3.5]{BS}). The latter case is excluded by
our spatial zero data. A boundary saddle would project to a
spatial saddle connection or saddle loop, contradicting spatial
admissibility. Hence there are no ring domains, including
circular neighbourhoods of double poles of $\varphi_0$.

The trajectory decomposition (see \autoref{b:app:stripgeometry}) therefore leaves strips and
half-planes. Both ends of every regular trajectory in a region
approach infinite-spatial-action poles. Through every interior
point choose a lifted complete spatial-action strip, with a
slightly wider strip still inside the region. The bounded middle
of a narrower strip has compact closure in the regular domain.

At an irregular pole, the inverse spatial-action has algebraic
leading behavior, possibly with logarithmic corrections, on
each selected end. At a double pole, in a local coordinate $u$
vanishing there,
\[
 s=2r_b\log u+\text{a holomorphic function},\, \text{ with }\, r_b\ne0.
\]
If $\operatorname{Re}\left(e^{-i\alpha}r_b\right)=0$, a punctured
neighbourhood is foliated by closed trajectories, which has just
been excluded. Thus the appropriate longitudinal strip end
approaches $u=0$ exponentially. The endpoint expansions are
uniform on smaller time neighbourhoods and narrower closed
strips. Holomorphic dependence on the compact middle gives
jointly holomorphic strip lifts $(s,t)\mapsto(X(s,t),t)$.

Every outgoing critical trajectory at $t_*$ tends to a pole.
Follow the finitely many such trajectories through compact parts
into pole neighbourhoods where their escape behavior is stable.
Continuous dependence and the local models at the zeros and
poles preserve their incidences for all nearby times. Hence
$t_*$ has a sufficiently small simply connected time chamber
for the spatial Stokes graph $V_0\Subset V_{\mathrm{reg}}$, and every region
family has the complete-strip property. This argument also shows
that spatially admissible times form an open subset of
$V_{\mathrm{reg}}$.

\paragraph{The uniform coefficient condition.}
Fix a persisting strip
family $(s,t)\mapsto(X(s,t),t)$ obtained above, with
$\dd s=2y\,\dd x$, over a time neighbourhood
$V_0\Subset V_{\mathrm{reg}}$. The preceding argument has supplied the full
strip and its two pole ends from the spatial Stokes graph assumptions. We now
prove the coefficient bounds for the six displayed Lax pairs:
these are conclusions of the corollary, not additional input.
We verify the following three points, after
narrowing the strip and shrinking $V_0$:
\begin{enumerate}
\item[(a)] an $\hbar$-independent holomorphic invertible frame
gives the leading matrix $\frac{1}{2}\sigma_3$,
\item[(b)] the Borel transform of the remainder
$\widehat B=\underset{n\geq 1}{\sum}B_n\hbar^n$ has a common tube of
continuation and an exponential bound uniform on the entire
strip and the time neighbourhood,
\item[(c)] the exact remainder is the Laplace sum of that
transform on a common Borel disk.
\end{enumerate}
Only the spatial variable tends to an endpoint here: $t$ stays
in a relatively compact subset of $V_{\mathrm{reg}}$. The algebraic
conditions inherited from \autoref{b:thm:completed}, together
with spatial regularity from \autoref{x:def:spatialregularity}, keep the
leading constants and denominators below nonzero. No spatial
residue condition is used in the coefficient argument: the
complete strips and noncircular pole ends already obtained
are sufficient.

\paragraph{Spatial endpoint bounds.}
Temporarily regard $U=(q,p)$ as independent variables near
$U_0(t)$. For Painlev\'{e} I take
$S=\diag\left((X-q_0)^{\frac{1}{4}},(X-q_0)^{-\frac{1}{4}}\right)$ on the chosen lift:
$X-q_0$ never vanishes on this strip. For Painlev\'{e} II--VI take $S=I_2$.
The Lax matrices of \autoref{SectionHam} and the spectral curves in
\autoref{w:tab:casecurves} give the following endpoint orders, up to
the sign of $y$:
\begin{table}[H]
\centering\small
\renewcommand{\arraystretch}{1.25}
\begin{tabular}{|c|l|l|l|}
\hline
Case & End & Leading term of $y$ & Order of $S^{-1}LS$\\
\hline
I & $\infty$ & $2x^{\frac{3}{2}}$ & $O(x^{\frac{3}{2}})$\\
\hline
II & $\infty$ & $x^2$ & $O(x^2)$\\
\hline
III & $\infty,0$ & $\frac{t}{2},\ \frac{t}{2x^2}$
 & $O(1),\ O(x^{-2})$\\
\hline
IV & $\infty,0$ & $x,\ \frac{\theta_0}{x}$
 & $O(x),\ O(x^{-1})$\\
\hline
V & $\infty,0,1$
 & $\frac{t}{2},\ \frac{\theta_0}{2x},\ \frac{\theta_1}{2(x-1)}$
 & $O(1),\ O(x^{-1}),\ O((x-1)^{-1})$\\
\hline
VI & $b=0,1,t$ & $\frac{\theta_b}{2(x-b)}$
 & $O((x-b)^{-1})$\\
 & $\infty$ & $-\frac{\theta_\infty}{2x}$ & $O(x^{-1})$\\
\hline
\end{tabular}
\caption{Spatial endpoint orders used in the constant-gap coefficient bounds.}
\label{tab:spatial-end-orders}
\end{table}
At the infinite-spatial-action ends of the chosen strip these leading
terms are nonzero. The matrix orders hold uniformly for $U$ in
one fixed neighbourhood of $U_0(t)$, by the Lax-matrix regularity
in \autoref{x:def:spatialregularity}. In particular,
\[
 M(s,t,U;\hbar):=
 \frac{S^{-1}L(X(s,t),t,U;\hbar)S}{2y(X(s,t),t)}
\]
is bounded and holomorphic there, including at $\hbar=0$.
The compact middle of a narrower strip has the same property
because it avoids the spatial poles and zeros of $y$.
Moreover $S^{-1}\partial_sS$ is bounded: it is zero for Painlev\'{e} II--VI
and equals $\frac{\sigma_3}{8y(X-q_0)}=O\left(x^{-\frac{5}{2}}\right)$ at infinity for Painlev\'{e} I.
Thus these bounds hold on the whole strip, not only on compact
spatial subsets.

\emph{A bounded leading eigenbasis.}
Set $M_0=M(s,t,U_0(t);0)$ and
$\Pi_\pm=\frac{1}{2}I_2\pm M_0$.
Since $M_0^2=\frac{1}{4}I_2$, these are bounded holomorphic rank-one
projectors. Their endpoint expansions have finite limits.
More precisely, the local endpoint expansions and
$\partial_s=(2y)^{-1}\partial_x$ give corrections
$O(|s|^{-\nu})$ and derivatives $O(|s|^{-1-\nu})$ for some
$\nu>0$ at the irregular ends of Painlev\'{e} I--V, decreasing
$\nu$ if necessary to absorb logarithmic corrections. At the logarithmic
ends of Painlev\'{e} IV--VI both decay exponentially along the strip.
Thus $\partial_s\Pi_+$ is integrable along the complete strip
lines, uniformly on a narrower strip and a smaller $V_0$.
Choose a holomorphic ordered eigenbasis at $s=s_*$ and extend it by
\[
 \partial_s G_{\rm eig}=[\partial_s\Pi_+,\Pi_+]G_{\rm eig}.
\]
The identity
$[[\partial_s\Pi_+,\Pi_+],\Pi_+]=\partial_s\Pi_+$ implies
$G_{\rm eig}^{-1}M_0G_{\rm eig}=\frac{1}{2}\sigma_3$.
The uniform integral bound on the coefficient of this equation
bounds both $G_{\rm eig}$ and $G_{\rm eig}^{-1}$; Cauchy's estimates then bound
$\partial_s G_{\rm eig}$ on a narrower strip. All three are holomorphic in
$(s,t)$.

Put $G=S G_{\rm eig}$ and write $\mathbf v=G\mathbf w$. Then
\begin{equation}\label{eq:spatialbalanced}
 \hbar\partial_s\mathbf w=\left(\frac{1}{2}\sigma_3+B\right)\mathbf w,
 \qquad
 B=G_{\rm eig}^{-1}M(s,t,U(t;\hbar);\hbar)G_{\rm eig}
       -\hbar G^{-1}\partial_sG-\frac{1}{2}\sigma_3,
 \qquad B_0=0.
\end{equation}
This proves (a).
By \autoref{b:thm:completed}, $U(t;\hbar)$ is the uniformly
Borel-summed Hamiltonian solution on smaller time neighbourhoods.
The bounded holomorphic dependence on $U$ just proved, together
with the analytic-substitution property of \autoref{b:thm:sum},
gives a common Borel tube and constants $C>0$, $c>0$ such that
\[
 \sup_{(s,t)\in H_{d_0}(s_*)\times V_0}
 \bigl\|\B[\widehat B(s,t;\cdot)](\xi)\bigr\|
 \le Ce^{c|\xi|},
 \qquad B=\mathrm s_\alpha(\widehat B),
 \quad \forall\,\xi\in\Xi_{\alpha,\delta}.
\]
Here $d_0>0$ and $V_0$ denote the final smaller domains.
Choose a common Borel disk $S_{\alpha,R_0}$ with $R_0^{-1}>c$,
small enough for the Hamiltonian sums and the substitutions above.
This proves (b) and (c), hence the uniform coefficient condition
of \autoref{x:def:spatialgraph}. Together with the complete-strip
property, it proves regularity for spatial summation. The exact
Lax matrices are holomorphic on the lifted region families on a
common Borel disk after shrinking $V_0$: their spatial poles lie
outside the regions, and their Hamiltonian coefficients are
uniformly summable there. Applying \autoref{thm:spatial} gives
the wave matrices and all the conclusions of the corollary.

\subsection{Proof of \autoref{x:thm:painleveexact}}
\label{x:app:spatialgeometry}
By \autoref{x:cor:admissiblewaves}, it remains to prove spatial
admissibility outside the stated exceptional set in
$V_{\mathrm{reg}}$. We use the spatial pole-residue condition included in
$\boldsymbol\theta\in\mathcal M^{\rm gen}_{J,\alpha}$.

\paragraph{Spatial residues and periods.}
The normalized spectral curve is a sphere, as recalled in
\autoref{x:app:admissiblewaves}. The pole orders in
\autoref{x:tab:spatialresidues} follow from
\autoref{w:tab:casecurves}: at infinity, $y\sim c x^p$ gives
an order-$2p+4$ pole of $y^2\,\dd x^2$.
Expanding $y\,\dd x$ at these poles gives the opposite residue
pairs in \autoref{x:tab:spatialresidues}. The sheet involution
reverses every residue. On the sheets with the displayed leading
term at infinity, the coefficients of $x^{-1}$ in $y$ are
$-\theta$, $-\frac{\theta_\infty}{2}$, $-\theta_\infty$,
$-\frac{\theta_\infty}{2}$ and $-\frac{\theta_\infty}{2}$
for Painlev\'{e} II--VI, respectively. The finite-pole residues follow from
the same determinant formulas; at the irregular pole of Painlev\'{e} III one
uses $\Phi_{\mathrm{III}}(q_0,t)=0$ to obtain
$y=\frac{t}{2x^2}-\frac{\theta_0}{2x}+O(1)$ on one sheet.
For I, the coordinate $w=\sqrt{x+2q_0}$ gives
$\omega_{\mathrm I}=4w^2(w^2-3q_0)\,\dd w$, whose sole pole
has zero residue. 

For a Jordan curve $\gamma$ on this normalized sphere,
avoiding the poles, the residue theorem gives
\[
 \int_\gamma\omega_J
   =2\pi i\sum_{p\ {\rm inside}\ \gamma}
                   \operatorname{res}_{p}\omega_J
   =2\pi i\sum_\ell\epsilon_\ell r^{\rm sp}_{J,\ell},
 \qquad \epsilon_\ell\in\{-1,0,1\}.
\]
By \eqref{x:eq:spatialresiduecondition}, a nonzero such period
cannot have phase $\alpha$ modulo $\pi$.

\paragraph{Exceptional times and relative spatial-actions.}
Fix $\alpha\notin\mathcal E^{\rm sp}_{\rm res}(\boldsymbol\theta)$ and work on a
simply connected time neighbourhood in $V_{\mathrm{reg}}$. Transport paths between
lifted zeros without crossing poles, and write
$s_\gamma(t)=2\int_{\gamma(t)}y\,\dd x$.
The closedness of $y\,\dd x+\rho\,\dd t$ from
\autoref{w:subsec:spectral} gives
\begin{equation}\label{x:eq:spatialsaddlederivative}
 \dot{s}_\gamma(t)
 =2\bigl(\rho(\text{endpoint})
              -\rho(\text{starting point})\bigr).
\end{equation}
Indeed, the moving-endpoint terms involving $y$ vanish at the
zeros. By \autoref{w:tab:casecurves}, $\rho$ extends to each
simple zero with value zero, while at the two lifts
$a_\pm$ of the node we may choose the local sign of $\kappa$
so that $\rho(a_\pm)=\pm\frac{\kappa}{2}$, by
\eqref{w:eq:gapidentity}. Thus $\dot{s}_\gamma$ is one of
$0,\pm\kappa,\pm2\kappa$. For a node--simple-zero path this
is the usual relation between the spatial-action and time-action; compare
\cite[Proposition~3.5]{IwakiSegments}.

The zero-derivative cases cannot support a saddle in the chosen
direction. A saddle returning to the same lifted zero is a
closed contour, so its nonzero spatial-action is a residue period.
For a saddle between the two simple zeros, joining its lift to
the reverse lift on the other sheet gives a Jordan curve whose
period is twice the original integral. In both cases the residue
condition rules out the required alignment. A node loop that
joins opposite lifts of the node instead has derivative
$\pm2\kappa$ and is included in the remaining cases.

Consequently every possible saddle not already excluded belongs
to a relative path class with
\[
 \dot{s}_\gamma(t)=c_\gamma\kappa(t),
 \qquad c_\gamma\in\{-2,-1,1,2\}.
\]
There are only countably many such classes. On each chart their
alignment loci are
\begin{equation}\label{x:eq:spatialsaddlewalls}
 \operatorname{Im}(e^{-i\alpha}s_\gamma(t))=0,
 \qquad s_\gamma(t)\ne0.
\end{equation}
Since $\kappa\ne0$, every nonempty locus is a smooth real-analytic
curve. In a local time-action coordinate it is a level line,
because $s_\gamma=c_\gamma z_J+C_\gamma$ and
$\dd z_J=\kappa\,\dd t$. Alignment is necessary, not sufficient,
for an actual saddle. A countable covering of $V_{\mathrm{reg}}$
proves the measure-zero assertion. Together with the
openness proved in \autoref{x:app:admissiblewaves}, it shows
that $V_{\rm good}$ is open and dense and has full planar
measure. At every $t_*\in V_{\rm good}$, the hypotheses of
\autoref{x:cor:admissiblewaves} are satisfied. Its conclusion
gives the time chambers and exact WKB wave matrices asserted
in the theorem.

\subsection{Proof of \autoref{m:thm:node}}\label{x:app:node}
The Hamiltonian Borel sums and their uniform normalized bounds
are supplied by \autoref{app:section3}, while
\autoref{x:prop:nodalregularity} establishes ordinary nodality
along the chosen complete time-action strip. At each fixed
regular time, the ordinary double-zero condition recalled in
\autoref{w:subsec:spectral} gives a local holomorphic Morse
coordinate, and the nonvanishing auxiliary eigenvalue gap
allows a regular local diagonalization. These local facts do
not, however, provide a common coordinate neighbourhood or
uniform coefficient bounds along the entire strip. The substantial work is therefore to make this construction
uniform over a complete time-action strip. In \autoref{m:app:morsecoordinate}, we establish a sufficient
condition for a moving Morse coordinate on a fixed
spatial-coordinate disc (\autoref{m:lem:morse}).
In \autoref{m:app:constantgap}, we derive the transformed
time equation and its constant-gap normalization
\eqref{m:eq:constantgap}.
The six Painlev\'e verifications are then divided into two
parts: \autoref{m:app:nodes} establishes the uniform coordinate
condition, while \autoref{m:app:ends} proves the bounds on
the normalized Lax coefficients. Both verifications combine
estimates at the two strip ends with compactness in the middle.
Finally, \autoref{m:app:completion} applies
\autoref{x:lem:ratios} to obtain Borel summability of the
projective directions and \autoref{x:lem:reconstruction}
to reconstruct the exact columns.

The construction remains local near the moving spatial node:
its uniformity concerns the whole time-action strip.
No spatial-admissibility or spatial pole-residue condition
is used. Fix $0<d'<d$ as in the theorem. Estimates are first
made on an intermediate strip so that Cauchy differentiation
leaves $H_{d'}(z_{J,*})$ available. We retain the notation
$a_J(t)$ for the spatial node. The inverse time map on the
lift of \eqref{x:eq:nodalstrip} is written $t(z_J)$, and
compositions with this map are displayed explicitly in the
moving-coordinate formulas.

\subsubsection{Uniform moving Morse coordinates}
\label{m:app:morsecoordinate}
By \eqref{x:eq:nodegap}, choose the eigenvalue branch with
$\rho(a_J(t),t)=\frac{\kappa}{2}$. Since $y(a_J(t),t)=0$ and
$\dd Z=y\,\dd x+\rho\,\dd t$ is closed,
$\frac{\dd}{\dd t}Z(a_J(t),t)=\frac{\kappa}{2}$. Adjusting its additive
constant gives
\begin{equation}\label{m:eq:action}
 Z(a_J(t),t)=\frac{z_J(t)}{2},\qquad
 Z(x,t)-\frac{z_J(t)}{2}=\int_{a_J(t)}^x y(\xi,t)\,\dd\xi.
\end{equation}
At every fixed regular time, ordinary nodality makes $x\mapsto Z(x,t)$ nondegenerate at $a_J(t)$, so a local holomorphic Morse coordinate exists. It remains to obtain a fixed coordinate disc over a smaller complete time-action strip: the following scaled lemma provides this uniformity.

\begin{lemma}[Uniform moving Morse coordinates]\label{m:lem:morse}
Let $\gamma(t)=\partial_x y(a_J(t),t)\ne0$. Suppose a nonvanishing
holomorphic scale $\ell(t)$ satisfies, with $m(t)=\gamma(t)\ell(t)^2$,
\begin{equation}\label{m:eq:scaledaction}
 \int_{a_J(t)}^{a_J(t)+\ell(t)s_{\mathrm{loc}}}y(x,t)\,\dd x=m(t)F(s_{\mathrm{loc}},t),\qquad
 F(s_{\mathrm{loc}},t)=\frac{s_{\mathrm{loc}}^2}{2}+O(s_{\mathrm{loc}}^3),
\end{equation}
where $(s_{\mathrm{loc}},z_J)\mapsto F(s_{\mathrm{loc}},t(z_J))$ is uniformly bounded and
holomorphic on a fixed $s_{\mathrm{loc}}$-disc times $H_d(z_{J,*})$, and
$\inf_{z_J\in H_d(z_{J,*})}|m(t(z_J))|>0$.
Then, on a fixed smaller disc $D_r$ times a smaller full strip,
there is a holomorphic moving coordinate
\begin{equation}\label{m:eq:morse}
 X(0,z_J)=a_J(t(z_J)),\qquad
 Z(X(\zeta,z_J),t(z_J))=\frac{z_J}{2}+\zeta^2.
\end{equation}
The map $(\zeta,z_J)\mapsto(X(\zeta,z_J),t(z_J))$ is locally
biholomorphic, including at $\zeta=0$.
\end{lemma}
\begin{proof}
Uniform Cauchy estimates give a fixed disc on which
\[
 b(s_{\mathrm{loc}},t(z_J))=s_{\mathrm{loc}}\sqrt{\frac{2F(s_{\mathrm{loc}},t(z_J))}{s_{\mathrm{loc}}^2}}
\]
satisfies $|\partial_{s_{\mathrm{loc}}} b(s_{\mathrm{loc}},t(z_J))-1|<\frac{1}{2}$.
It is injective in $s_{\mathrm{loc}}$ there and has a jointly holomorphic
inverse in its first argument on a fixed smaller disc.
On the simply connected strip choose $\sqrt{m(t(z_J))}$ and put
\[
 X(\zeta,z_J)=a_J(t(z_J))
 +\ell(t(z_J))\,b^{-1}\left(
       \sqrt{\frac{2}{m(t(z_J))}}\,\zeta,t(z_J)\right).
\]
The lower bound for $|m(t(z_J))|$ gives a single positive radius $r$.
Moreover,
\[
 X_\zeta(0,z_J)^2=\frac{2}{\gamma(t(z_J))},
 \qquad \frac{\dd t(z_J)}{\dd z_J}=\frac{1}{\kappa(t(z_J))},
\]
so the Jacobian is nonzero. The image stays inside any pole-free
scaled neighbourhood used to define $F$.
For the endpoint estimates below, set
\[
 s_{\mathrm{loc}}(\zeta,z_J)=\frac{X(\zeta,z_J)-a_J(t(z_J))}{\ell(t(z_J))}.
\]
Differentiating $m(t(z_J))F(s_{\mathrm{loc}}(\zeta,z_J),t(z_J))=\zeta^2$
at fixed $\zeta$ gives
\[
\begin{aligned}
 \partial_{z_J}s_{\mathrm{loc}}
 &=-\frac{\dot m(t(z_J))}{\kappa(t(z_J))m(t(z_J))}
          \frac{F(s_{\mathrm{loc}},t(z_J))}{\partial_{s_{\mathrm{loc}}}F(s_{\mathrm{loc}},t(z_J))}
   -\frac{\partial_tF(s_{\mathrm{loc}},t(z_J))}
          {\kappa(t(z_J))\partial_{s_{\mathrm{loc}}}F(s_{\mathrm{loc}},t(z_J))},\\
 X_{z_J}
 &=\frac{\dot a_J(t(z_J))+\dot\ell(t(z_J))s_{\mathrm{loc}}}
          {\kappa(t(z_J))}
       +\ell(t(z_J))\partial_{z_J}s_{\mathrm{loc}}.
\end{aligned}
\]
Here $s_{\mathrm{loc}}=s_{\mathrm{loc}}(\zeta,z_J)$, and dots denote differentiation in the
original time before evaluation at $t(z_J)$. The quotients extend
at $s_{\mathrm{loc}}=0$, with
\[
 \frac{F(s_{\mathrm{loc}},t(z_J))}{\partial_{s_{\mathrm{loc}}}F(s_{\mathrm{loc}},t(z_J))}=O(s_{\mathrm{loc}}),
 \qquad
 \frac{\partial_tF(s_{\mathrm{loc}},t(z_J))}
      {\kappa(t(z_J))\partial_{s_{\mathrm{loc}}}F(s_{\mathrm{loc}},t(z_J))}=O(s_{\mathrm{loc}}^2)
\]
uniformly on a smaller product.
\end{proof}
The image is taken on the continuation cover; its projection
need not be globally injective. The coordinate used to label
the spatial arcs in \hyperref[subsec:nodallabels]{the nodal labelling convention} satisfies
\begin{equation}\label{m:eq:coordinateconversion}
 \zeta_{\rm lab}=\sqrt2\,e^{-\frac{i\alpha}{2}}\zeta,
 \qquad s_a=2\zeta^2,
\end{equation}
with the same continued eigenvalue branch and square-root signs.

\subsubsection{Constant-gap normalization of the time equation}
\label{m:app:constantgap}
Pulling back \eqref{LaxPair} by \eqref{m:eq:morse} gives
\begin{equation}\label{m:eq:pullback}
\begin{aligned}
 \hbar\partial_{z_J}\Psi&=K\Psi,\\
 K(\zeta,z_J;\hbar)
 &=X_{z_J}(\zeta,z_J)L(X(\zeta,z_J),t(z_J);\hbar)
   +\frac{A(X(\zeta,z_J),t(z_J);\hbar)}{\kappa(t(z_J))},\\
 \hbar\partial_\zeta\Psi
 &=X_\zeta(\zeta,z_J)L(X(\zeta,z_J),t(z_J);\hbar)\Psi.
\end{aligned}
\end{equation}
Differentiating the Morse identity gives
\begin{equation}\label{m:eq:gap}
\begin{gathered}
 y(X(\zeta,z_J),t(z_J))X_\zeta(\zeta,z_J)=2\zeta,\\
 y(X(\zeta,z_J),t(z_J))X_{z_J}(\zeta,z_J)
   +\frac{\rho(X(\zeta,z_J),t(z_J))}{\kappa(t(z_J))}
       =\frac{1}{2},\\
 \operatorname{spec}K_0=\left\{\frac{1}{2},-\frac{1}{2}\right\}.
\end{gathered}
\end{equation}
Only the $z_J$-gap is used, so its nonvanishing also covers the
node. Put
\begin{equation}\label{m:eq:uw}
\begin{aligned}
 q(t(z_J);\hbar)
   &=q_0(t(z_J))+\sigma(z_J)u(z_J;\hbar),\\
 v(t(z_J);\hbar)
   &=\hbar\dot q(t(z_J);\hbar)
     =\kappa(t(z_J))\sigma(z_J)w(z_J;\hbar),
\end{aligned}
\end{equation}
using the scale of \autoref{b:app:painleveproof} and
$u=f_+^{[\sigma]}+f_-^{[\sigma]}$,
$w=f_+^{[\sigma]}-f_-^{[\sigma]}$.
Their shifted Borel transforms
have uniform tube and exponential-growth bounds on smaller full
strips, with $u_0=w_0=0$.

The case checks below give a holomorphic spatial gauge and a
diagonal weight $S=\diag(1,\nu(z_J))$ for which
\begin{equation}\label{m:eq:balanced}
 K^{\rm b}=S^{-1}KS-\hbar S^{-1}S_{z_J}
\end{equation}
is bounded and holomorphic on a fixed product in
$(\zeta,z_J,u,w,\hbar)$ before substituting the Hamiltonian sum.
Its leading matrix has uniform limits at both strip ends.

\begin{lemma}[A uniformly bounded holomorphic eigenbasis]\label{m:lem:basis}
For the fixed $0<d'<d$, after decreasing $r>0$ if necessary,
there exists on $D_r\times H_{d'}(z_{J,*})$ an
$\hbar$-independent holomorphic eigenbasis $G_{\rm eig}$
of $K^{\rm b}_0$ such that
$G_{\rm eig}$, $G_{\rm eig}^{-1}$ and
$\partial_{z_J}G_{\rm eig}$ are uniformly bounded, and
$G_{\rm eig}^{-1}K^{\rm b}_0G_{\rm eig}
 =\frac{1}{2}\sigma_3$.
\end{lemma}

\begin{proof}
The bounded projectors $\Pi_\pm=\frac{1}{2}I_2\pm K^{\rm b}_0$ have
rank one. At $\zeta=0$, project a constant vector chosen outside
the kernels of the two endpoint limits. Its section is nonzero
at both ends and has only finitely many zeros on a narrower
strip. Remove a zero of order $n$ at $z_j$ by dividing by
$\left(\frac{z_J-z_j}{z_J-b}\right)^n$, with $b$ outside the closed strip.
The quotient extends and preserves the nonzero end limits.
The two repaired sections form an eigenbasis with bounded
inverse, by compactness in the middle and their end limits.
Applying $\Pi_\pm(\zeta,z_J)$ to these sections extends the basis
to a fixed small $\zeta$-disc; uniform Cauchy estimates and the
Neumann series preserve its bounded inverse. Cauchy estimates on
a smaller strip bound $(\partial_{z_J}G_{\rm eig})$.
\end{proof}

Writing $\mathbf v=S G_{\rm eig}\mathbf w$ in the chosen spatial gauge gives
\begin{equation}\label{m:eq:constantgap}
 \hbar\partial_{z_J}\mathbf w=(\frac{1}{2}\sigma_3+B)\mathbf w,
 \qquad
 B=G_{\rm eig}^{-1}K^{\rm b}G_{\rm eig}-\hbar G_{\rm eig}^{-1}(\partial_{z_J}G_{\rm eig})-\frac{1}{2}\sigma_3,
 \qquad B_0=0.
\end{equation}
Thus the scalar column directions obey precisely
\eqref{m:eq:riccati+}--\eqref{m:eq:riccati-}, with
$(z,k)=(z_J,\zeta)$ in \autoref{x:lem:ratios}.

\subsubsection{Verification of the uniform Morse condition}\label{m:app:nodes}

The finite-time tests of \autoref{x:def:nodedata}, already
established by \autoref{x:prop:nodalregularity}, can also be
read from \autoref{w:tab:casecurves}.
In Painlev\'{e} II--VI they say $Q_J(a_J(t))\ne0$
after multiplication by nonzero denominators. In particular,
the Painlev\'{e} III, IV, V and VI expressions are respectively
$tq_0^2Q_{\rm III}(-\frac{1}{q_0})$, $q_0^2Q_{\rm IV}(q_0)$,
$t^2k_{\rm V}^2(k_{\rm V}-1)^2Q_{\rm V}(k_{\rm V})$ and
$\theta_\infty^2q_0^2(q_0-1)^2Q_{\rm VI}(q_0)$.
We now verify uniformity at the strip ends; all formulas use
the chosen leading branch and the parameter restrictions of
\autoref{x:def:nodedata}.

Leading flatness implies $[L_0,A_0]=0$. Both are traceless and
$A_0$ has a nonzero gap near the node, so $L_0=fA_0$ there.
The following rational functions give $f$ on the leading curve:
\begin{table}[H]
\centering\small
\setlength{\tabcolsep}{4pt}
\renewcommand{\arraystretch}{1.4}
\begin{tabular}{|c|l|l|l|}
\hline
Case & $a_J(t)$ & $f$ & $\gamma=\frac{\kappa}{2}f_x(a_J(t))$\\
\hline
I & $q_0$ & $2(x-a_J(t))$ & $\kappa$\\
\hline
II & $q_0$ & $2(x-a_J(t))$ & $\kappa$\\
\hline
III & $-\frac{1}{q_0}$
 & $\frac{t(x-a_J(t))}{x(x+a_J(t))}$
 & $\frac{\kappa t q_0^2}{4}$\\[5pt]
\hline
IV & $q_0$
 & $\frac{x-a_J(t)}{x}$
 & $\frac{\kappa}{2a_J(t)}$\\[3pt]
\hline
V & $k_{\mathrm V}(t)$
 & $\frac{t(x-a_J(t))}{x(x-1)}$
 & $\frac{\kappa t}{2a_J(t)(a_J(t)-1)}$\\[7pt]
\hline
VI & $q_0$
 & $\frac{t(t-1)(x-a_J(t))}{(a_J(t)-t)x(x-1)}$
 & $\frac{\kappa t(t-1)}{2a_J(t)(a_J(t)-1)(a_J(t)-t)}$\\[5pt]
\hline
\end{tabular}
\caption{The nodal factor $L_0=fA_0$ and the Morse coefficient $\gamma$.}
\label{tab:nodal-factors}
\end{table}
The identities follow by taking the ratio of an off-diagonal entry,
then using commutation and \eqref{x:eq:nodegap}; equivalently they
are rational identities modulo $\Phi_J(q_0,t)=0$.

For completeness, the spectral curves have the factorized form
\[
 y^2=(x-a_J(t))^2\,U(x,t),\qquad U(a_J(t),t)=\gamma^2\ne0.
\]
For Painlev\'{e} I, $U=4(x+2q_0)$; for Painlev\'{e} II--VI the remaining numerator is
generically quadratic, with the fixed-pole denominators listed
in \cite[Table~4.1]{IMS}. This factorization and the nonzero
scaled limit of $U(a_J(t),t)$ give \eqref{m:eq:scaledaction} uniformly
at the ends. The following table records suitable orders of
$\ell$ and $m=\gamma\ell^2$. The notation $\as$ means that the
ratio tends to a finite nonzero constant on the chosen end.

\begingroup\small
\renewcommand{\arraystretch}{1.25}
\begin{longtable}{|p{.11\textwidth}|p{.53\textwidth}|c|c|}
\caption{Endpoint orders of the spatial scale $\ell$ and spatial-action scale
$m=\gamma\ell^2$.}
\label{tab:morse-end-scales}\\
\hline
Case & End and leading branch & $\ell\as$ & $m\as$\\
\hline
\endfirsthead

\caption[]{Endpoint orders of the spatial scale $\ell$ and spatial-action scale
$m=\gamma\ell^2$. (continued).}\\
\hline
Case & End and leading branch & $\ell\as$ & $m\as$\\
\hline
\endhead

\endfoot
\endlastfoot

I & $t=-6\tau^2$, $q_0=\tau\to\infty$
  & $\tau$ & $\tau^{\frac{5}{2}}$\\
\hline
II & $t\to\infty$, all three branches
   & $t^{\frac{1}{2}}$ & $t^{\frac{3}{2}}$\\
\hline
III & $t\to\infty$, $q_0^4\to1$
    & $1$ & $t$\\
III & $t\to0$, $q_0\as t$, $a_J(t)\as t^{-1}$
    & $t^{-1}$ & $1$\\
III & $t\to0$, $q_0\as t^{-1}$, $a_J(t)\as t$
    & $t$ & $1$\\
\hline
IV & $t\to\infty$, $q_0\sim-t,-\frac{t}{3}$
   & $t$ & $t^2$\\
IV & $t\to\infty$, $q_0\sim\pm\frac{\theta_0}{t}$
   & $t^{-1}$ & $1$\\
\hline
V & $t\to\infty$, $q_0\as t$, $a_J(t)-1\as t^{-1}$
  & $t^{-1}$ & $1$\\
V & $t\to\infty$, $q_0\as t^{-1}$, $a_J(t)\as t^{-1}$
  & $t^{-1}$ & $1$\\
V & $t\to\infty$, $q_0\to-1$, $a_J(t)\to\frac{1}{2}$
  & $1$ & $t$\\
V & $t\to0$, $q_0\to r\ne0,1$, finite $a_J(t)$
  & $1$ & $1$\\
V & $t\to0$, $q_0\to r\ne0,1$, $a_J(t)\as t^{-1}$
  & $t^{-1}$ & $1$\\
V & $t\to0$, $q_0-1\as t$, finite $a_J(t)$
  & $1$ & $1$\\
\hline
VI & $t\to0$, finite $a_J(t)\notin\{0,1\}$
   & $1$ & $1$\\
VI & $t\to0$, $a_J(t)\as t$
   & $t$ & $1$\\
VI & $t\to1$, finite $a_J(t)\notin\{0,1\}$
   & $1$ & $1$\\
VI & $t\to1$, $a_J(t)-1\as t-1$
   & $t-1$ & $1$\\
VI & $t\to\infty$, finite $a_J(t)\notin\{0,1\}$
   & $1$ & $1$\\
VI & $t\to\infty$, $a_J(t)\as t$
   & $t$ & $1$\\
\hline
\end{longtable}
\endgroup

Here and below the finite nonzero constants must be taken on the
selected branch. In Painlev\'{e} V, use $\mathsf c_{\mathrm V}$ from \eqref{b:eq:Vconstants}. The finite
$q_0$ branches at zero satisfy
\[
 (\theta_0-\theta_1-\theta_\infty)^2r^2
 -(\theta_0-\theta_1+\theta_\infty)^2=0.
\]
One has a finite node tending to
$\frac{\theta_0}{\theta_0-\theta_1}$ and the other a node of order
$t^{-1}$. The branch $q_0-1\sim \frac{t}{\mathsf c_{\mathrm V}}$ has node limit
$\frac{\theta_0}{\theta_0+\theta_1}$. These distinctions explain the
three zero-end rows; omitting the escaping node would miss one
uniformity check.

The scales can be chosen simultaneously at both ends. For Painlev\'{e} I, III,
and IV take respectively $q_0,a_J(t),a_J(t)$; for Painlev\'{e} II take $\kappa$.
For Painlev\'{e} V, $\frac{a_J(t)(a_J(t)-1)}{a_J(t)-c_*}$ has all the required end orders for
a generic constant $c_*$. For Painlev\'{e} VI use the scale $\sigma$ from
\autoref{sec:borel}, having orders $1$ or the coalescing time distance as
listed. Any finite zeros or poles introduced by these auxiliary
choices are removed on the strip by factors
$(\frac{z_{J}-z_{J,j}}{z_{J}-b})^n$, with $b$ outside it. These factors tend to
$1$ at both ends and therefore preserve every end order.

Here is also a matrix verification of the required uniform
spectral bound. With the balancing weights of the next subsection,
$\frac{S^{-1}L_0(a_J(t)+\ell(t)s_{\mathrm{loc}},t)S}{\gamma(t)\ell(t)}$ is bounded on one fixed
$s_{\mathrm{loc}}$-disc at every end. This follows from its entry-order table;
on the V branch $q_0-1\sim \frac{t}{\mathsf c_{\mathrm V}}$ use the sharper leading fact
$p_0=O(1)$, obtained by cancellation in $H_{0,p}=0$.
The normalized matrix vanishes at $s_{\mathrm{loc}}=0$. Divide it by $s_{\mathrm{loc}}$:
Cauchy estimates preserve a uniform bound on a smaller disc.
The negative determinant of this quotient is $1$ at $s_{\mathrm{loc}}=0$,
by the definition of $\gamma$, so its analytic square root is
uniformly defined near $1$. It gives $\frac{y}{\gamma\ell}$, divided
by $s_{\mathrm{loc}}$, and integration gives the bounded normalized $F$ in
\autoref{m:lem:morse}. Fixed poles stay outside the scaled disc.
The rational coefficients have holomorphic Puiseux limits before
the harmless finite-divisor repairs. The table gives
a nonzero limit for its normalized quadratic coefficient and
either a nonzero limit or growth for $m$. \autoref{m:lem:morse}
therefore applies at the ends. On the remaining compact part,
ordinary nodality and avoidance of fixed poles give one smaller
radius by compactness. This proves the uniform Morse hypotheses
on every such strip, including the logarithmic ends.

\subsubsection{Uniform bounds for the normalized Lax coefficients}\label{m:app:ends}

\paragraph{A regular chart for Painlev\'{e} III.}
The original Painlev\'{e} III pair contains $\frac{1}{p}$, which cannot be bounded
uniformly merely from \eqref{m:eq:uw}. On a chart with $p\ne0$ put
$G=\diag(\sqrt p,\frac{1}{\sqrt p})$ and $\Psi=G\widetilde\Psi$.
Use
\[
 L^{\rm g}=G^{-1}LG,\qquad
 A^{\rm g}=G^{-1}AG-\hh G^{-1}G_t.
\]
Since $\hh \dot{p}=-H_q$, the extra diagonal entry is $\frac{H_q}{2p}$.
It cancels the apparent pole, giving
\begin{align*}
 A^{\rm g}_{1,1}&=
 \frac{-\hh x+4pqx-2p-2qtx+tx^2+t+\theta_\infty x}{2tx}, \quad A^{\rm g}_{1,2}=\frac{\frac{1}{x}-q}{t},\\
 A^{\rm g}_{2,1}&=-\frac{pq(p-t)}{t}-\frac{p\theta_\infty}{t}
       +\frac{\theta_0+\theta_\infty}{2}-\frac{p(p-t)}{tx}, \quad L^{\rm g}_{1,2}=-\frac{q}{x}-\frac{1}{x^2},\\
 L^{\rm g}_{2,1}&=\frac{p[-q(p-t)-\theta_\infty]}{x}
       +\frac{t(\theta_0+\theta_\infty)}{2x}+\frac{p(p-t)}{x^2}.
\end{align*}
The diagonal of $L$ is unchanged and is polynomial in $p$;
the other diagonal of $A^{\rm g}$ is $-A^{\rm g}_{1,1}$.
These rational matrices extend across $p=0$ and their flatness
extends by identity. Thus this regular chart, rather than a
uniform lower bound on the exact $p$, is used in the strip proof.
Return to the original gauge locally wherever its leading $p_0$
is nonzero; there $G$ and $G^{-1}$ are Borel-summable units.

\paragraph{Orders which prove boundedness.}
The following table gives orders for \emph{arbitrary} normalized
$Q_*,P_*,X_*$ in compact regular sets, not just for their leading
critical values. Thus it checks the nonlinear coefficient
neighbourhood required for analytic composition with $u,w$.
Write $S=\diag(1,\nu)$, and let $L^{\rm b}=S^{-1}LS$,
$A^{\rm b}=S^{-1}AS$, using the regular Painlev\'{e} III chart. Each displayed
entry is an upper bound in the sense $O(\cdot)$.

\begingroup\small
\renewcommand{\arraystretch}{1.25}
\setlength{\tabcolsep}{4pt}
\begin{longtable}{|p{.24\textwidth}|p{.27\textwidth}|c|c|c|c|}
\hline
End & Substitution $(q,p,x)$ & $\nu$
    & $L^{\rm b}$ & $A^{\rm b}$ & $X_{z_J}$\\
\hline
\endfirsthead

\hline
End & Substitution $(q,p,x)$ & $\nu$
    & $L^{\rm b}$ & $A^{\rm b}$ & $X_{z_J}$\\
\hline
\endhead

\endfoot

\caption{Uniform endpoint bounds for the balanced Lax matrices
and moving coordinate.}
\label{tab:lax-end-bounds}\\
\endlastfoot

I: $t=-6e^4$, $e\to\infty$
 & $(e^2Q_*,e^3P_*,e^2X_*)$
 & $e^{-1}$ & $e^3$ & $e$ & $e^{-3}$\\[2pt]
\hline
II: $t=e^2\to\infty$
 & $(eQ_*,e^2P_*,eX_*)$
 & $e$ & $e^2$ & $e$ & $e^{-2}$\\[2pt]
\hline
III: $t\to\infty$
 & $(Q_*,tP_*,X_*)$
 & $t$ & $t$ & $1$ & $t^{-1}$\\[2pt]
III: $t\to0$, small $q$
 & $(tQ_*,\frac{P_*}{t},\frac{X_*}{t})$
 & $t^{-1}$ & $t$ & $t^{-1}$ & $t^{-1}$\\[2pt]
III: $t\to0$, large $q$
 & $(\frac{Q_*}{t},tP_*,tX_*)$
 & $t$ & $t^{-1}$ & $t^{-1}$ & $t$\\[2pt]
\hline
IV: $t\to\infty$, large $q$
 & $(tQ_*,tP_*,tX_*)$
 & $t$ & $t$ & $t$ & $t^{-1}$\\[2pt]
IV: $t\to\infty$, small $q$
 & $(\frac{Q_*}{t},tP_*,\frac{X_*}{t})$
 & $t$ & $t$ & $t$ & $t^{-3}$\\[2pt]
\hline
V: $t\to\infty$, large $q$
 & $(tQ_*,\frac{P_*}{t},1+\frac{X_*}{t})$
 & $t$ & $t$ & $1$ & $t^{-2}$\\[2pt]
V: $t\to\infty$, small $q$
 & $(\frac{Q_*}{t},tP_*,\frac{X_*}{t})$
 & $1$ & $t$ & $1$ & $t^{-2}$\\[2pt]
V: $t\to\infty$, $q\to-1$
 & $(Q_*,tP_*,X_*)$
 & $1$ & $t$ & $1$ & $t^{-1}$\\[2pt]
V: $t\to0$, finite $a_J(t)$
 & $(Q_*,P_*,X_*)$
 & $1$ & $1$ & $t^{-1}$ & $t$\\[2pt]
V: $t\to0$, escaping $a_J(t)$
 & $(Q_*,P_*,\frac{X_*}{t})$
 & $1$ & $t$ & $t^{-1}$ & $t^{-1}$\\[2pt]
V: $t\to0$, $q\to1$
 & $(1+tQ_*,\frac{P_*}{t},X_*)$
 & $1$ & $t^{-1}$ & $t^{-1}$ & $t$\\[2pt]
\hline
VI: $t\to0$, finite $q$
 & $(Q_*,P_*,X_*)$
 & $1$ & $1$ & $t^{-1}$ & $t$\\[2pt]
VI: $t\to0$, small $q$
 & $(tQ_*,\frac{P_*}{t},tX_*)$
 & $1$ & $t^{-1}$ & $t^{-1}$ & $t$\\[2pt]
VI: $t=1+e$, finite $q$
 & $(Q_*,P_*,X_*)$
 & $1$ & $1$ & $e^{-1}$ & $e$\\[2pt]
VI: $t=1+e$, $q\to1$
 & $(1+eQ_*,\frac{P_*}{e},1+eX_*)$
 & $1$ & $e^{-1}$ & $e^{-1}$ & $e$\\[2pt]
VI: $t\to\infty$, finite $q$
 & $(Q_*,P_*,X_*)$
 & $t$ & $1$ & $t^{-1}$ & $t^{-1}$\\[2pt]
VI: $t\to\infty$, large $q$
 & $(tQ_*,\frac{P_*}{t},tX_*)$
 & $t$ & $t^{-1}$ & $t^{-1}$ & $t$\\
\hline
\end{longtable}
\endgroup

The time factors are $\kappa\as t^{\frac{1}{2}}$ for Painlev\'{e} II at infinity,
$\kappa\as t$ for Painlev\'{e} IV at infinity, $\kappa\as1$ for Painlev\'{e} III and V
at infinity, and $\kappa\as\varepsilon^{-1}$ at every logarithmic
end with local distance $\varepsilon$. For Painlev\'{e} I, $\kappa\as e$.
Every row therefore gives
\[
\begin{aligned}
 X_{z_J}(\zeta,z_J)L^{\rm b}(X(\zeta,z_J),t(z_J);\hbar)&=O(1),\\
 \frac{A^{\rm b}(X(\zeta,z_J),t(z_J);\hbar)}{\kappa(t(z_J))}&=O(1).
\end{aligned}
\]
The $p$-orders follow by solving $H_p=v$ with
$v=\kappa\sigma w$. In particular, in the V branch
$q=1+tQ_*$ one must allow $p=\frac{P_*}{t}$ for arbitrary small
normalized $(u,w)$, even when $p_0$ happens to be finite.
The table includes this stronger requirement.

The $X_{z_{J}}$ orders follow by differentiating the uniform Morse
formula. At a logarithmic end $\varepsilon_{z_{J}}=O(\varepsilon)$;
a bounded spatial limit then has derivative $O(\varepsilon)$,
whereas $X\as\varepsilon^{-1}$ has derivative
$O(\varepsilon^{-1})$. At a nonlogarithmic end use
$m\as z_{J}$ when $m$ grows, and the algebraic Puiseux orders when
$m$ has a nonzero limit. This gives the stated, sometimes
nonsharp, bounds. All limits are taken within a fixed lifted
end neighbourhood.

For the VI cancellations it is useful to retain the invariant
residue construction of \autoref{sec:systems}:
\[
 L=\frac{M_0}{x}+\frac{M_1}{x-1}+\frac{M_t}{x-t},\qquad
 M_0+M_1+M_t=-\frac{\theta_\infty}{2}\sg.
\]
At $t\to0$ with finite $q$, large terms in $M_0,M_t$ cancel
in their sum; treating them separately would give a false
$O(t^{-1})$ estimate for $L$ at fixed $x$. At $t\to\infty$ with
$q,x\as t$, the corresponding cancellation in $M_0+M_1$ is
needed. The orders in the table are obtained after these cancellations.

One may choose weights with these orders simultaneously at the
two ends: for Painlev\'{e} I take $q_0^{-\frac{1}{2}}$, for Painlev\'{e}  II and IV take $\kappa$,
for Painlev\'{e}  III take $t+\frac{c_*}{q_0}$, for Painlev\'{e}  V take $q_0-c_*$ and for Painlev\'{e}  VI take
$t-c_*$. Generic constants and the finite-divisor repair used in
\autoref{m:app:nodes} remove auxiliary zeros and poles.
Their logarithmic $z_{J}$-derivatives are bounded. The omitted
derivative term $-\hh S^{-1}S_{z_{J}}$ is consequently bounded too.
Rational dependence, scaled pole separation, these end estimates,
and compactness in the middle prove bounded joint holomorphy on
one fixed normalized ball. This completes the case verification
for \autoref{m:thm:node} on the stated strips.

\subsubsection{Borel summation and reconstruction of the wave matrix}
\label{m:app:completion}
The preceding checks give a uniform Morse disc over
$H_{d'}(z_{J,*})$ and the bounded normalization
\eqref{m:eq:constantgap}. Analytic composition with the uniformly
summed Hamiltonian variables proves hypothesis~(S) for $B$.
Apply \autoref{x:lem:ratios} with $(z,k)=(z_J,\zeta)$.
Formal uniqueness identifies its solutions with the simultaneous
formal directions of \autoref{w:prop:riccati} and
\autoref{w:cor:painleve}: both Riccati identities pass to the
sums by composition and Cauchy differentiation. Returning through
the holomorphic coordinates and gauges proves local uniform
summability on $\mathcal V_{r,d'}$, including its nodal locus.

The local construction of \autoref{x:lem:reconstruction} gives
the normalized prefactor and both Lax equations. On each compact
set, integration paths can be chosen in a larger compact set
with bounded length, giving the stated factorial remainder bounds
on a common Borel disk. The independent leading directions give
invertibility. The normalizations and uniqueness of Borel sums
identify the local constructions on overlaps.

\section{Computations of the connection matrices}
\label{app:connectioncomputations}
We prove \autoref{thm:explicitconnections}. For the outgoing arc
$\eta_{j,k}$ write $S_{j,k}:=S_{XY}^{(\eta_{j,k})}$, where $X$
is its left region and $Y$ its right region. Since a simple zero
is an ordinary point of the exact Lax equation,
\begin{equation}\label{conn:eq:vertexcycle}
 S_{j,0}S_{j,1}S_{j,2}=I_2.
\end{equation}
Use the triangular types fixed by the recessive column in
\autoref{lem:edgesharedline}. Each spectral edge has a nonzero
lower-left entry, denoted $\beta_j$. Common conjugation by
$\diag(c,c^{-1})$ sends $\beta_j$ to $c^2\beta_j$; we set
$\beta_1=i$ in Painlev\'{e} I and $\beta_1=1$ in Painlev\'{e} II--VI. This fixes the
remaining relative column scale without changing either Lax matrix.

\paragraph{Reading the pole factors.}
Here is the common short calculation used at the poles. Order the
local eigenvalues as in \autoref{tab:rhp-infinity} and the finite-pole
forms of \autoref{sec:rhp}, and put $R_+=I_2$, $R_-=P$.
If the regional first column has eigenvalue sign $\sigma_-$ before
a crossing and $\sigma_+$ afterwards, the comparison in this local
ordering is $K=R_{\sigma_-}^{-1}S_eR_{\sigma_+}$ for a crossing
from the right bank to the left bank; the opposite crossing uses
the inverse of this comparison. At an irregular pole group together all arcs
approaching the same distinguished direction. The resulting $K$'s
are triangular. Define $\mathcal D_b$ as the product of their
upper-left diagonal entries over a positive circuit. At infinity
``positive'' means a large counterclockwise circle in the $x$-plane.

The sectors between consecutive groups are the pole half-planes
of the recorded embeddings. To identify both columns with one
canonical frame at an irregular end, write its leading phase as
$cX^r$, with $X=x$ at infinity and $X=\frac{1}{x}$ at the zero of Painlev\'{e} III.
Set $\delta=\arg\hbar-\alpha\in(-\frac{\pi}{2},\frac{\pi}{2})$. Consecutive
distinguished directions and the intervening canonical centre are
\[
 \vartheta_k=\frac{\alpha-\arg c+k\pi}{r},\qquad
 \omega_k=\vartheta_k+\frac{\frac{\pi}{2}+\delta}{r}.
\]
Since $\vartheta_k<\omega_k<\vartheta_{k+1}$, both end directions
lie strictly inside the single canonical sector
$(\omega_k-\frac{\pi}{r},\omega_k+\frac{\pi}{r})$
specified in \eqref{ep:eq:canonicalsectors} below. The two eigenvalue signs are recessive
at its two respective ends. This applies with $r=3,1,2,1$ at
infinity in Painlev\'{e} II--V and $r=1$, $c=-\frac{t}{2}$ at the zero of Painlev\'{e} III.
The ramified Painlev\'{e} I endpoint is treated by the cited Painlev\'{e} I normalization below.
The two regional columns are therefore proportional to the corresponding
canonical recessive columns of this one frame at their respective ends, by the same
bounded half-strip comparison as in \autoref{lem:edgesharedline}.
The proportionality matrices are diagonal. Canonical Stokes
transitions have unit diagonal, so these diagonal comparisons
telescope around a full turn, leaving the inverse formal monodromy.
At a regular pole the comparisons are triangular, since they share
the Frobenius recessive line; their diagonal entries telescope in
the same way. Thus, if $\rho_b\log(x-b)$, or $\rho_\infty\log x$,
is the logarithmic term of the first local phase, then
\begin{equation}\label{conn:eq:poleperiod}
 \mathcal D_b=\exp\left(-\frac{2\pi i\rho_b}{\hbar}\right).
\end{equation}
This argument uses each endpoint frame separately, and does not
require one regional frame to have canonical normalization at
several accesses. At a regular pole it suffices first to work off
resonance; the resulting identities extend to admitted resonant
values by holomorphy of the exact connection matrices.

The exact logarithmic coefficients are those of
\autoref{tab:rhp-infinity} and
\eqref{m:eq:localrhp}--\eqref{eq:rhp-IIIzero}.
They follow directly from the singular parts of the exact Lax matrices,
as recalled in \autoref{app:endpointproofs}.

\paragraph{Painlev\'e I}
The cut is $\eta_{1,0}$. The upper, upper and lower types of its
three outgoing connection matrices, including the sheet exchange on the
first, give from \eqref{conn:eq:vertexcycle}
\[
 S_{1,0}=\begin{pmatrix}1&-\beta_1^{-1}\\\beta_1&0\end{pmatrix},
 \qquad S_{1,1}=U_+(\beta_1^{-1}),\qquad
 S_{1,2}=U_-(-\beta_1).
\]
Set $\beta_1=i$ and invert to obtain the three directed matrices
in \eqref{eq:connectionsI}. This is precisely the folded-cut
normalization of \cite[Section~6.3]{AMNO2026}.

\paragraph{Painlev\'e II}
At each simple zero the lower, exchanged-upper and upper types give
\[
 S_{j,0}=U_-(-\beta_j),\quad
 S_{j,1}=\begin{pmatrix}1&-\beta_j^{-1}\\\beta_j&0\end{pmatrix},
 \quad S_{j,2}=U_+(\beta_j^{-1}).
\]
The four nodal factors are $I_2$. In the cyclic order at infinity,
the two spectral factors contribute $\beta_1$ and $-\beta_2^{-1}$
to \eqref{conn:eq:poleperiod}; all other diagonal contributions
are one. Hence
\[
 -\frac{\beta_1}{\beta_2}=\mu^{-1},\qquad
 \beta_1=1,\qquad \beta_2=-\mu.
\]
Substitution proves \eqref{eq:connectionsII}.

\paragraph{Painlev\'e III}
Write $\delta$ for the first diagonal entry of the spatial-action-cut
matrix $S_{1,0}$. The two vertex identities determine the remaining entries from
$\delta,\beta_1,\beta_2$.
Reading the zero and infinity circuits in their local eigenvalue
orderings gives respectively
\[
 \mathcal D_0=\delta^{-1}=\nu_0,\qquad
 \mathcal D_\infty=-\frac{\beta_2}{\beta_1}=\nu_\infty.
\]
Thus $\delta=\nu_0^{-1}$ and $\beta_2=-\nu_\infty\beta_1$.
Setting $\beta_1=1$ proves \eqref{eq:connectionsIII}. The factor
at the irregular pole $0$ is obtained from its formal logarithm,
not from a regular-pole residue argument.

\paragraph{Painlev\'e IV}
Put $d_0=\nu_0^2$. The spatial-action-cut factor at zero has first
diagonal entry $d_0$, by \eqref{conn:eq:poleperiod}. The two vertex identities determine the remaining entries from
$d_0,\beta_1,\beta_2$.
At infinity the diagonal product is
$\mathcal D_\infty=-\frac{\beta_1}{\beta_2}=\nu_\infty^2$.
Thus $\beta_2=-\nu_\infty^{-2}\beta_1$, and $\beta_1=1$ gives
\eqref{eq:connectionsIV}.

\paragraph{Painlev\'e V}
Set $d_0=\nu_0^{-1}$, $d_1=\nu_1^{-1}$. The circuits at the
regular poles give these spatial-action-cut factors and the nodal factors
$I_2,\mathsf D(d_0^{-1}),\mathsf D(d_0),I_2$. The two simple-vertex identities determine the remaining entries
from $d_1,\beta_1,\beta_2$.
The infinity circuit includes the cut on $\gamma_1$, and gives
\[
 \mathcal D_\infty=-\frac{\beta_1}{\beta_2d_0}=\nu_\infty,
 \qquad \beta_2=-\frac{\nu_0}{\nu_\infty}\beta_1.
\]
Now set $\beta_1=1$. This proves both
\eqref{eq:explicitnodeV} and \eqref{eq:connectionsV}.

\paragraph{Painlev\'e VI}
Set $d_0=\nu_0^{-1}$, $d_1=\nu_1^{-1}$ and $d_t=\nu_t$,
as fixed by the three finite-pole circuits. The two vertex identities determine the remaining entries from
$d_0,d_1,d_t,\beta_1,\beta_2$.
The infinity circle gives
$\mathcal D_\infty=-\frac{\beta_2}{\beta_1}=\nu_\infty$.
Hence $\beta_2=-\nu_\infty\beta_1$, and setting $\beta_1=1$
gives \eqref{eq:connectionsVI}. The first matrix compares two
different lifts of $U_E$, so it is not a connection of a frame
with itself. No nonresonant Frobenius series is asserted at
resonant parameters by this calculation.

\section{Local normal forms and matching}\label{app:section7}
We verify the local conditions used in \autoref{sec:rhp}.
Fix $t\in V_0$, an admitted nonzero $\hbar$ satisfying
\autoref{def:rhpnonresonance}, and the prescribed paths and branches.
The arguments are locally uniform on regular time and parameter
domains away from resonance.

\subsection{Local normal forms}\label{app:endpointproofs}
Expansion of the exact Lax matrices gives the singular phases and
residue exponents in \autoref{tab:rhp-infinity}. At a regular
pole, nonresonance and the convergent Frobenius construction give
\[
 Y_b=\mathcal H_b(x,t;\hbar)(x-b)^{\frac{T_b}{\hbar}},
\]
with $\mathcal H_b$ holomorphic and invertible at $b$. The same construction
applies to Painlev\'{e} VI at infinity in the coordinate $\xi_\infty=\frac{1}{x}$.
At the unramified irregular poles, \cite[Corollary~4.8]{CGM}
gives canonical fundamental matrices with the phases and full
asymptotic prefactors in the table. Explicitly, write the leading
phase as $cX^r$, with $X=x$ at infinity and $X=\frac{1}{x}$ at
the pole $0$ of Painlev\'{e} III. For fixed $(t,\hbar)$, the
canonical sectors at sufficiently large $|X|$ are
\begin{equation}\label{ep:eq:canonicalsectors}
 \omega_k-\frac{\pi}{r}<\arg X<\omega_k+\frac{\pi}{r},
 \qquad
 \omega_k=\frac{\arg\hbar-\arg c+\frac{\pi}{2}+k\pi}{r},
 \quad k\in\mathbb Z.
\end{equation}
The distinct leading eigenvalues ensure the applicability of that
result. The full expansions hold on every closed proper subsector;
the prefactors and their inverses are bounded there. As shown in
\autoref{app:connectioncomputations}, the two consecutive
distinguished spatial directions lie inside one such sector and
select its two different recessive columns. Their independence
therefore follows from the canonical fundamental matrix.
For Painlev\'{e} I, use
the ramified normalization of \cite{AMNO2026}, including
the diagonal first half-power coefficient.

Flatness allows these local frames to be chosen horizontal for
the time equation. At a finite regular pole, $A+\dot b L$ is
holomorphic, and the leading eigenbasis can be transported by
$\hbar\dot G_b=(A+\dot bL)|_{x=b}G_b$, the Frobenius recursion
then makes the time residual vanish. At an irregular pole, the
formal time equation fixes the leading factor, and uniqueness of
the canonical sectorial normalization gives the exact time equation.
At infinity this leading equation is
\[
 \hbar\partial_tF_\infty
   =r_{J,\infty}\sigma_3F_\infty,
\]
which gives \eqref{eq:rhp-timegauge}. Hence, after the common left
gauge, the local frames solve \eqref{eq:rhp-flatpair} and have the
normalizations stated in \autoref{sec:rhp}.

\subsection{Column bases and matching}\label{ep:subsec:completion}
The constant column changes can be computed before solving the RHP.
Choose a reference regional frame and let $Q_j$ be the ordered
jump word expressing the continued frame in region $j$ in this
reference frame. On an irregular canonical patch $e$, select the
columns recessive for the plus and minus phases along its two
distinguished tails, as in \autoref{app:connectioncomputations}.
Their coefficient vectors in the reference frame are
$v_+=Q_{j_+}e_{a_+}$ and $v_-=Q_{j_-}e_{a_-}$, where
$a_\pm\in\{1,2\}$ is fixed by the sheet and recessive-column
conventions of \autoref{sec:connections}. Set
\begin{equation}\label{eq:rhp-endpointbasis}
 \Delta_e=\det(v_+,v_-),\qquad
 B_e=[\,v_+\ \ \Delta_e^{-1}v_-\,],\qquad
 K_{i,e}=Q_i^{-1}B_e.
\end{equation}
All paths lie on the prescribed continuation cover. Rescaling
the selected line representatives changes $B_e$ by a diagonal
right factor; fix these choices once. To verify this construction, use the waves already obtained in
\autoref{sec:exact}. \autoref{x:lem:ratios} and the complete
spatial-action-strip bounds identify their selected columns with the unique
recessive lines at the two tails. The local canonical frame $Y_e$
has the same recessive lines. They are its two independent columns,
so $\Delta_e\ne0$, and in the common time gauge
\begin{equation}\label{ep:eq:fullmatching}
 \Psi_iK_{i,e}=Y_eD_e,\qquad
 D_e\in\mathrm{SL}_2(\C)\quad\hbox{diagonal}.
\end{equation}
Both frames solve the same Lax pair, so $D_e$ is independent of
$x,t$. Their common formal prefactor and the bounds on the canonical
patches give the irregular-pole and infinity conditions. At the
pole $0$ of III, the corresponding diagonal factor is denoted
$D_{0,e}$. At a regular finite pole, $Y_b^{-1}\Psi$ is constant in $x$, giving
\eqref{m:eq:localrhp}; its monodromy is
$M_b=C_b^{-1}e^{\frac{2\pi iT_b}{\hbar}}C_b$.
For the regular infinity of Painlev\'{e} VI, let $M_\infty$ be the monodromy
of the reference frame around a positive $\xi_\infty=\frac{1}{x}$ loop,
computed from \eqref{eq:jumpmonodromy}. Use its ordered eigenvectors
with eigenvalues $e^{\frac{\pi i\theta_\infty}{\hbar}}$ and
$e^{-\frac{\pi i\theta_\infty}{\hbar}}$ in \eqref{eq:rhp-endpointbasis}.
Nonresonance makes them independent and implies that their images
in the Frobenius basis are diagonal, giving
\eqref{ep:eq:fullmatching} also in Painlev\'{e} VI. Fix their scales on a local
parameter chart.

Finally, in Painlev\'{e} II--VI let $D_*$ be the diagonal comparison factor
at the reference infinity access. Replace an initial time gauge
$F_\infty^{(0)}$ by $F_\infty^{(0)}D_*$ and the canonical frame
$Y_e$ by $D_*^{-1}Y_eD_*$. Its leading coefficient remains $I_2$,
the reference factor becomes $I_2$, and all right jumps are preserved.
This proves \eqref{eq:rhp-referenceinfinity}. In I the reference
scales are fixed by the cited ramified normalization.

{\footnotesize
\bibliography{PainleveWKB_references}
\bibliographystyle{plain}
}

\end{document}